\documentclass[fleqn,10pt]{wlscirep}
\usepackage{graphicx}
\usepackage[utf8]{inputenc}
\usepackage[T1]{fontenc}
\usepackage{soul}
\usepackage{multirow}
\usepackage{array}
\usepackage{longtable}   
\usepackage{rotating}    
\usepackage{placeins}   
\usepackage{float}      

\usepackage{soul}
\usepackage{fontawesome5}
\DeclareRobustCommand{\corrAuthor}{\textsuperscript{\faEnvelope[regular]}}
\definecolor{uoblue}{HTML}{253C97}
\definecolor{uotint}{HTML}{E8EBF6}

\newcommand{\Figref}[1]{\textbf{Figure~#1}}           
\newcommand{\SuppFigref}[1]{\textbf{Supplementary Fig.~#1}}
\newcommand{\EDFigref}[1]{\textbf{Extended Data Figure~#1}} 
\newcommand{\SuppTabref}[1]{\textbf{Supplementary Table~#1}}
\newcommand{\SuppTabsref}[1]{\textbf{Supplementary Tables~#1}}
\newcommand{\wholefigurecaption}[2]{%
  \par\noindent\begin{minipage}{\linewidth}%
  \refstepcounter{figure}\label{#1}%
  \smallskip\noindent\textbf{\figurename~\thefigure.} #2\par
  \end{minipage}\par
}
\definecolor{paladintextcolor}{HTML}{6352a3}

\title{An AI framework for virtual spatial multi-omics and population-scale cancer discovery}

\author[1,2,*]{Wenhui Lei} 
\author[1,3,*]{Yan Cui} 
\author[4]{Yinuo Xu} 
\author[1]{Peixian Liang} 
\author[5]{Aaron T. Mayer} 
\author[5]{Alexandro E. Trevino} 
\author[6]{Dana Pueschl} 
\author[7,8,9]{Susan M. Domchek} 
\author[1,10]{Anupma Nayak} 
\author[11,12]{Andrew K. Godwin} 
\author[13]{Phuong L. Mai} 
\author[13]{Rohit Bhargava} 
\author[14,15]{kConFab Investigators} 
\author[15,16]{Paul A. James} 
\author[18]{Antonis C. Antoniou} 
\author[19]{Georgia Chenevix-Trench} 
\author[1,7]{Yanxiang Deng} 
\author[7,17]{Mingyao Li} 
\author[1,10]{Shunsuke Koga} 
\author[1,10]{Maria V. Rossi} 
\author[1,10]{Wei Du} 
\author[1,10]{Selemon M. Walle} 
\author[1,10]{Anna Davidian} 
\author[1,10]{Daniel Akuma} 
\author[1,10]{Niaz Z. Khan} 
\author[6,7]{Katherine L. Nathanson} 
\author[1,2,7,10,\corrAuthor]{MacLean P. Nasrallah} 
\author[1,2,7,17,\corrAuthor]{Zhi Huang} 

\affil[1]{Department of Pathology and Laboratory Medicine, Perelman School of Medicine, University of Pennsylvania, Philadelphia, PA, USA}
\affil[2]{Center for AI and Data Science for Integrated Diagnostics (AI2D), University of Pennsylvania, Philadelphia, PA, USA}
\affil[3]{Department of Bioengineering, University of Pennsylvania, Philadelphia, PA, USA}
\affil[4]{Department of Computer and Information Science, University of Pennsylvania, Philadelphia, PA, USA}
\affil[5]{Enable Medicine, Menlo Park, CA, USA}
\affil[6]{Division of Translational Medicine and Human Genetics, Department of Medicine, Perelman School of Medicine, University of Pennsylvania, Philadelphia, PA, USA}
\affil[7]{Abramson Cancer Center, University of Pennsylvania, Philadelphia, PA, USA}
\affil[8]{Basser Center for BRCA, University of Pennsylvania, Philadelphia, PA, USA}
\affil[9]{Division of Medical Oncology, Department of Medicine, University of Pennsylvania, Philadelphia, PA, USA}
\affil[10]{Department of Pathology and Laboratory Medicine, Hospital of the University of Pennsylvania, Philadelphia, PA, USA}
\affil[11]{Department of Pathology and Laboratory Medicine, University of Kansas Medical Center, Kansas City, USA}
\affil[12]{Kansas Institute for Precision Medicine, University of Kansas Medical Center, Kansas City, USA}
\affil[13]{Magee-Womens Hospital, University of Pittsburgh Medical Center, Pittsburgh, Pennsylvania, USA}
\affil[14]{Research Department, Peter MacCallum Cancer Centre, Melbourne, Australia}
\affil[15]{Sir Peter MacCallum Department of Oncology, The University of Melbourne, Melbourne, Victoria, Australia}
\affil[16]{Parkville Familial Cancer Centre, Peter MacCallum Cancer Centre and Royal Melbourne Hospital, Melbourne, Australia}
\affil[17]{Department of Biostatistics, Epidemiology and Informatics, Perelman School of Medicine, University of Pennsylvania, Philadelphia, PA, USA}
\affil[18]{Centre for Cancer Genetic Epidemiology, Department of Public Health and Primary Care, University of Cambridge, Cambridge, UK}
\affil[19]{QIMR Berghofer Medical Research Institute, Brisbane, Queensland 4029, Australia}

\affil[*]{~Equal contribution
\newline
\corrAuthor~To whom the correspondence should be addressed:\newline Zhi Huang (\href{zhi.huang@pennmedicine.upenn.edu}{\textcolor{blue}{zhi.huang@pennmedicine.upenn.edu}});
MacLean P. Nasrallah (\href{mailto:maclean.nasrallah@pennmedicine.upenn.edu}{\textcolor{blue}{maclean.nasrallah@pennmedicine.upenn.edu}})
}

\newcommand{\codeline}{%
  \par\vspace{-1.5em}%
  \begingroup
  \centering
  \href{https://github.com/zhihuanglab/Paladin}{%
    \raisebox{-0.2\height}{\includegraphics[height=1.1em]{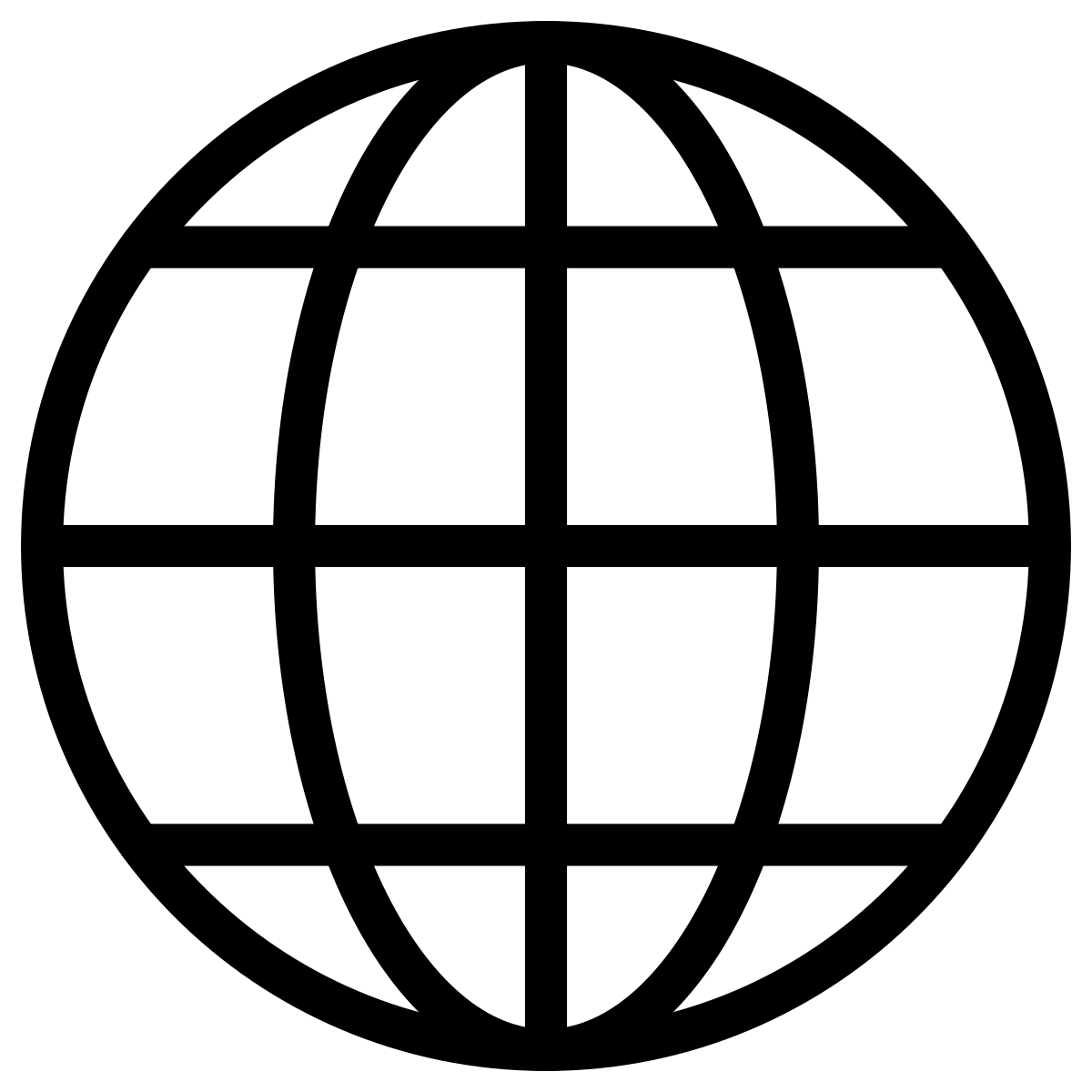}}%
    \hspace{0.45em}\textcolor{black}{\small{Source Code and Model Checkpoints}}}%
  \hspace{2.0em}%
  \href{https://zhihuang.ai/paladin}{%
    \raisebox{-0.2\height}{\includegraphics[height=1.1em]{Figures/globe_outline.png}}%
    \hspace{0.45em}\textcolor{black}{\small{Interactive Demo}}}%
  \par
  \endgroup
  \vspace{-1.5em}%
}

\makeatletter
\renewcommand{\@maketitle}{%
  {%
  \thispagestyle{empty}%
  \vskip-36pt%
  {\raggedright\sffamily\fontsize{20}{27}\selectfont\fontseries{b}\selectfont \@title\par}%
  \vskip10pt
  {\raggedright\sffamily\fontsize{12}{16}\selectfont \@author\par}
  \vskip12pt
  \codeline
  \vskip12pt
  \noindent
  {\parbox{\dimexpr\linewidth-2\fboxsep\relax}{\color{color1}\large\sffamily\fontseries{b}\selectfont ABSTRACT}}%
  \vskip10pt
  \noindent
  \colorbox{color2}{%
  \parbox{\dimexpr\linewidth-2\fboxsep\relax}{%
  \sffamily\small\theabstract
  }%
  }%
  \vskip25pt%
  }%
}
\makeatother

\begin{document}

\begin{abstract}
Spatial and multi-omic profiles are informative for cancer prognosis and treatment response, but their cost limits their use in clinical cohorts, where routine hematoxylin-and-eosin (H\&E) slides are widely available. We present Paladin, an artificial intelligence model that infers spatially aligned genomic, epigenomic, RNA and protein profiles from H\&E slides, trained on 38.9 million histology patches paired with bulk and spatial multi-omic measurements. Paladin outperformed existing methods in spatial and bulk benchmarks, with up to 71\% higher accuracy for spatial protein prediction and up to 2.9-fold higher accuracy for bulk molecular prediction. Pooled across ten independent clinical cohorts (1,643 patients), survival risk learned from Paladin profiles across cancers improved prediction, whereas risk learned from histology features did not ($P=0.017$). In these cohorts, low-risk patients had higher immune activity and high-risk patients more aneuploidy, and inferred RNA programs had the same survival associations as measured RNA. Paladin profiles also improved classification of ten molecular states, including microsatellite instability and tumor mutational burden (pooled AUROC, 0.817 versus 0.744), and, in preliminary analyses, response models transferred to external anti-HER2 and checkpoint-blockade cohorts. Spatial analysis identified niches associated with grade, survival and copy-number burden. In summary, Paladin shifts spatial multi-omic research from experimentally profiled cohorts to population-scale clinical investigations, opening new opportunities to discover and evaluate molecular determinants of cancer outcomes using routinely collected histology.
\end{abstract}

\raggedbottom

\renewcommand{\rmdefault}{phv}
\renewcommand{\sfdefault}{phv}
\renewcommand{\familydefault}{\sfdefault}
\fontsize{11}{13.2}\selectfont
\normalfont
\setlength{\parskip}{6pt}

\fancyhf{}
\rfoot{\small\sffamily\bfseries\thepage}
\renewcommand{\headrulewidth}{0pt}
\renewcommand{\footrulewidth}{0pt}
\pagestyle{fancy}

\setcounter{page}{1}
\maketitle
\thispagestyle{fancy}

\section*{Introduction}

Patients with the same cancer type and stage can differ widely in survival and in their response to therapy. Part of this variation reflects tumor molecular states and the organization of immune and stromal cells around the tumor: contemporary spatial omics studies~\cite{keren2018structured,schurch2020crc,jackson2020pathology,moncada2020pdac,ji2020cscc,pelka2021crc,wu2021atlas,lin2023orion,he2025starfysh,ravi2022glioblastoma} have linked these tissue ecosystems to clinically relevant differences among patients. Turning such observations into biomarkers requires testing them in large cohorts with outcome data, and in patients treated in different settings. Response to immune checkpoint blockade, for example, has been associated with pre-existing CD8 T-cell infiltration and B-cell-rich tertiary lymphoid structures~\cite{tumeh2014pd1,cabrita2020tls,helmink2020tls}, but these spatial immune features require multiplexed staining or spatial profiling that is not part of routine care. Predictive markers found in one treated population therefore remain difficult to test in others.

Hematoxylin-and-eosin (H\&E)-stained slides, in contrast, are produced during routine diagnosis for nearly every patient and are archived together with clinical follow-up. Deep learning can infer molecular features from these slides~\cite{he2020integrating,fu2025spatial,wu2025rosie,chen2025loki,zhang2026multiembed}, and virtual spatial profiles have begun to inform clinical questions. Inferred proteins have been used for prognosis and immunotherapy prediction in lung cancer (HEX~\cite{li2026ai}), inferred RNA has identified breast-cancer subgroups and markers of treatment response (Path2Space~\cite{shulman2026path2space}), and inferred protein combinations have been related to clinical features at population scale (GigaTIME~\cite{valanarasu2026multimodal}). Each of these studies focused on a single molecular layer, protein or RNA. It remains unclear whether virtual profiles spanning several molecular layers allow a risk model learned across cancers to be reused in new patient populations, and whether the risk groups such a model defines correspond to molecular programs that can be confirmed with measured assays.

Here we present Paladin, an AI framework that infers spatially aligned somatic-mutation variant allele frequency (VAF), DNA methylation, copy number (CNV), microRNA, messenger RNA and protein profiles from routine H\&E slides, including layers that are rarely measured spatially (\Figref{\ref{fig:overview}}). Local and neighborhood morphology condition a directed cross-omics hierarchy, and the patch-level maps can be averaged into patient-level profiles. Paladin was developed with PanTissue-18K, which combines 18,619 cohort-specific samples, 38.9 million H\&E patches and 3.0 million measured spatial units, with TCGA~\cite{weinstein2013tcga} bulk multi-omics providing patient-level supervision and measured spatial transcriptomics and proteomics providing local supervision. In internal and independent external benchmarks, including CPTAC~\cite{edwards2015cptac}, Paladin outperformed existing methods in most matched comparisons. For spatial proteomics, its mean Pearson correlation across nine shared markers was 0.750, compared with 0.481 for MIPHEI~\cite{balezo2026miphei} and 0.439 for GigaTIME~\cite{valanarasu2026multimodal}; for spatial transcriptomics, it was 0.321 versus 0.271 for Path2Space~\cite{shulman2026path2space}; and for bulk profiles, it approximately doubled the correlations of Path2Omics~\cite{hoang2025path2omics} and DeepPT~\cite{hoang2024deeppt} for mRNA, microRNA, copy number and DNA methylation in TCGA, with the advantage retained in CPTAC. Ablations attributed part of this gain to the cross-omics hierarchy, beyond the contribution of the pathology encoder.

We then applied these profiles to clinical cohorts. Across ten independent survival cohorts, pretraining on TCGA improved models built on Paladin's profiles but not matched models built on the underlying H\&E features, and survival associations of virtual RNA programs agreed with those of measured RNA. Treatment-response models were applied without adaptation between anti-HER2 breast-cancer cohorts and from colorectal cancer to melanoma under checkpoint blockade, providing preliminary evidence of portability, and virtual profiles improved pooled classification of ten measured molecular states in CPTAC. Finally, we developed Sword, a spatial tabular-attention model that integrates Paladin's aligned layers with neighborhood context. Across 20.5 million patches from 1,819 diagnostic slides in four cancers, Sword identified 24 recurrent tumor, immune and stromal niches whose abundance and spatial relationships were associated with grade, survival and measured CNV burden. These findings establish Paladin-derived virtual spatial multi-omics as a scalable framework for bridging molecular biology and clinical outcomes, enabling population-scale investigations of cancer biology and biomarker discovery in clinical cohorts previously inaccessible to molecular profiling.


\begin{center}
  \centering
  \includegraphics[width=165.1mm]{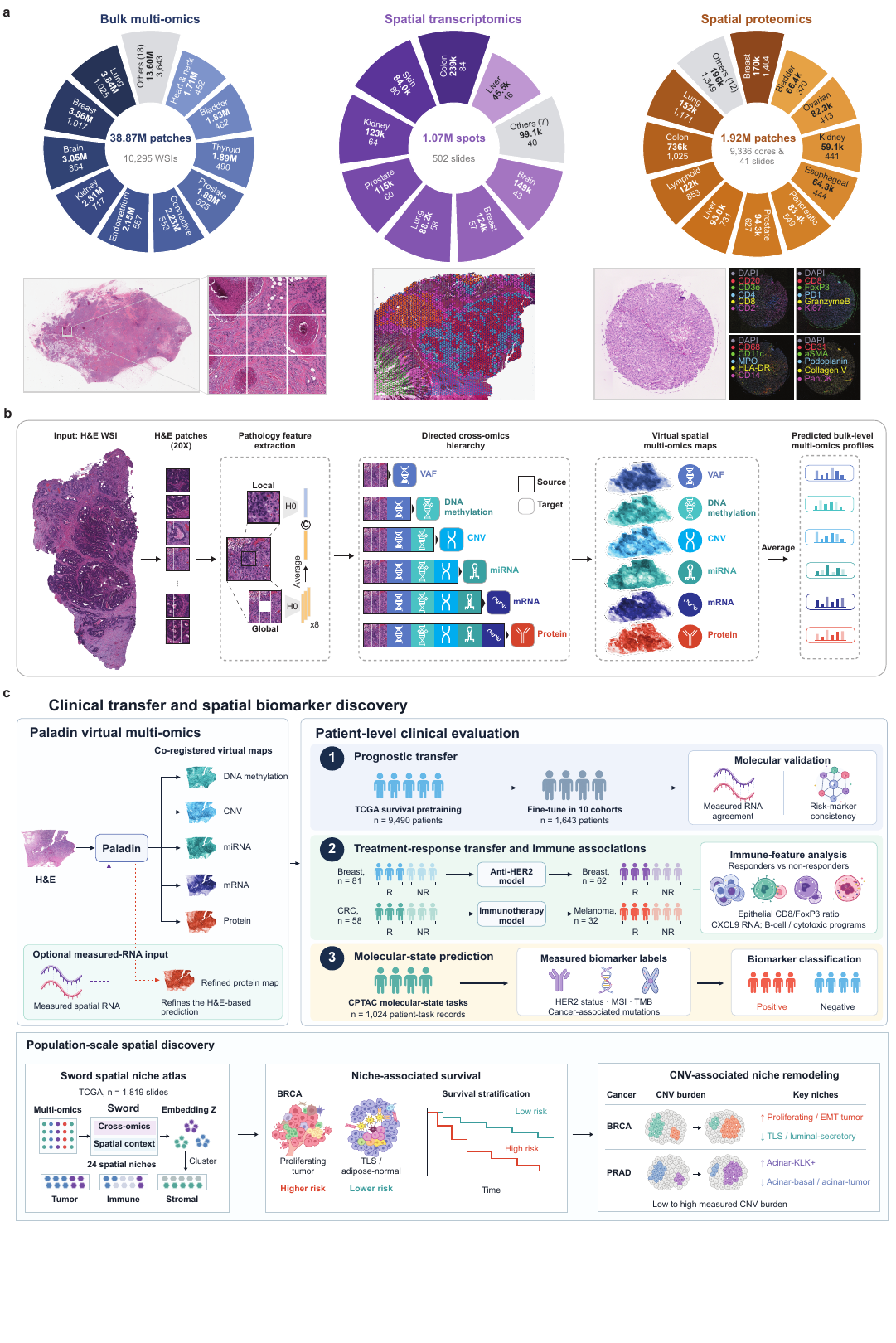}
\end{center}
\wholefigurecaption{fig:overview}{\textbf{Overview of the study design and Paladin model framework.} \textbf{a}, PanTissue-18K pairs H\&E histology with bulk multi-omics, spatial transcriptomics and spatial proteomics across 18,619 cohort-specific samples. It comprises 38.87 million H\&E patches from 10,295 whole-slide images, 1.07 million spatial transcriptomic spots from 502 slides and 1.92 million spatial proteomic patches from 9,336 tissue cores and 41 slides. Ring segments summarize tissue-specific coverage; example images illustrate the three assay settings. \textbf{b}, Local patch features and averaged neighborhood features condition a directed cross-omics hierarchy spanning variant allele frequency (VAF), DNA methylation, copy number (CNV), miRNA, mRNA and protein. In the hierarchy schematic, square and rounded outlines distinguish source and target layers. Patch-level outputs form aligned virtual spatial maps and are averaged to obtain bulk-level profiles. \textbf{c}, Clinical evaluation and population-scale spatial discovery using the virtual maps. Survival models are pretrained on 9,490 TCGA patients and fine-tuned in ten independent cohorts comprising 1,643 patients. Molecular analyses assess measured-RNA agreement and cross-cohort risk-marker consistency. Separate treatment models transfer between anti-HER2 breast-cancer cohorts and from colorectal cancer to melanoma under checkpoint blockade, without target-cohort adaptation. R and NR denote responders and non-responders, respectively. Response denotes pathological complete response in breast cancer, complete or partial response in colorectal cancer and disease control in melanoma. Separate immune-feature analyses compare response groups. CPTAC molecular-state classification uses measured HER2, MSI, TMB and cancer-associated mutation labels; 1,024 patient--task records do not represent 1,024 unique patients. Optional measured spatial RNA refines the H\&E-based protein map. Sword integrates virtual multi-omics and spatial context across 1,819 TCGA slides to identify 24 niches. The lower schematics illustrate niche-associated survival and composition differences across low to high measured CNV burden in BRCA and PRAD. Icons, curves and tissue maps in \textbf{c} are schematic, not quantitative results.}

\FloatBarrier

\section*{Results}

\subsection*{Establishing PanTissue-18K for population-scale cross-omics learning from histology}

Paladin needs supervision at two scales: patient-level tumor variation and local tissue organization. We therefore assembled \textbf{PanTissue-18K}, a pan-tissue compendium that pairs routine H\&E with multilayer bulk profiles and with spatial measurements (\Figref{\ref{fig:overview}a}; \SuppTabref{\ref{tab:pantissue_overview}}). Its bulk arm used the public TCGA cohort and comprised 8,741 patients across 31 cancer types, with diagnostic histology paired to somatic mutations, DNA methylation, copy number, microRNA and messenger RNA measurements~\cite{weinstein2013tcga}. Patient-level partitions from this arm supported model development and internal bulk evaluation (\SuppTabref{\ref{tab:pantissue_bulk}}).

Two spatial arms supplied local molecular supervision (\Figref{\ref{fig:overview}a}). For the spatial-transcriptomics arm, we selected 502 slides from HEST, a public collection of paired H\&E images and spatial transcriptomic measurements. These slides contributed 1.07 million spots from 418 donors across 15 organ groups~\cite{jaume2024hest} (\SuppTabref{\ref{tab:pantissue_st}}). The spatial-proteomics arm combined the ENABLE CODEX pan-tissue atlas, a proprietary CODEX-based multiplexed-immunofluorescence tissue-microarray cohort from Enable Medicine, with ORION-CRC, an independent colorectal mIF cohort. ENABLE CODEX contributed 1.29 million aligned CODEX patches from 9,336 tissue cores and 6,502 patients spanning 23 standardized tissue types~\cite{goltsev2018codex,wu2025rosie}; ORION-CRC contributed 625,916 spatial patches from 41 slides and 40 cases~\cite{lin2023orion}. Together, these cohorts supplied 1.92 million spatial-proteomic patches (\SuppTabref{\ref{tab:pantissue_codex}}). In total, PanTissue-18K pairs 38.87 million H\&E patches with these measurements (\SuppTabref{\ref{tab:pantissue_overview}}). To our knowledge, the PanTissue-18K is so far the largest dataset we have collected in this field for training a foundation model-level AI. Development partitions are summarized in \SuppTabref{\ref{tab:training_manifest}}; cohort selection, data harmonization, target construction and assay-specific preprocessing are described in Methods and Supplementary Methods.

\subsection*{Training Paladin to construct virtual populations for spatial multi-omics}

Paladin has two components (\Figref{\ref{fig:overview}b}): (i) a \textbf{local and neighborhood image-encoding module} and (ii) a \textbf{cross-omics module} that passes inferred upstream states along a hierarchy from genomic and epigenomic alterations to transcriptional and proteomic states. Bulk measurements provide weak supervision for the patch-level predictions, and spatial measurements supervise them directly.

As input, whole-slide H\&E images were cropped into non-overlapping $256\times256$-pixel patches at $0.5\,\mu$m per pixel (20$\times$ objective magnification) and resized to $224\times224$ pixels before feature extraction. Spatial transcriptomic and proteomic inputs used approximately $224\times224$-pixel windows spanning $112\,\mu$m on each side. A fixed pretrained H-optimus-0 encoder~\cite{hoptimus0} converted each patch into a 1,536-dimensional representation, which was concatenated with the mean embedding of its eight nearest spatial neighbors to form a 3,072-dimensional local and neighborhood context vector (\Figref{\ref{fig:overview}b}). The downstream Paladin cross-omics modules were initialized from scratch and jointly trained across tissues and modalities using 6,992 TCGA patients, 396 HEST slides, 7,064 ENABLE CODEX tissue cores and 6,280 ORION image regions.

Paladin jointly predicts 3,525 VAF, 7,387 DNA-methylation, 4,033 CNV, 743 microRNA, 4,048 mRNA and 73 multiplex immunofluorescence protein features, selected for high variance and cancer relevance (\textbf{Methods}). For each layer, an image-conditioned routing mechanism combines morphological evidence with the states already inferred for upstream layers (\EDFigref{\ref{fig:ext_architecture}}). Predictions stay in the original tissue coordinates, giving co-registered spatial multi-omic maps that can also be averaged into patient-level bulk profiles.

We first benchmarked these predictions against measured spatial and bulk assays, and then used them in the clinical and discovery analyses outlined in \Figref{\ref{fig:overview}c}.

\subsection*{Paladin maps spatial protein and immune architectures}

We first asked whether Paladin recovers the location of epithelial and immune compartments, using multiplexed immunofluorescence (mIF) from platforms such as CODEX~\cite{goltsev2018codex}, which measure many markers in the same tissue coordinates. The internal test set was ENABLE CODEX, a pan-tissue tissue-microarray cohort of 9,336 cores from 6,502 patients across 23 standardized tissue types, of which 2,272 held-out cores were used for evaluation. The external test set was a breast cancer cohort collected at UPenn (UPenn Breast; 24 patients, 58 registered cores). We compared Paladin with the methods whose inference code and pretrained checkpoints were public (ROSIE~\cite{wu2025rosie}, GigaTIME~\cite{valanarasu2026multimodal} and MIPHEI~\cite{balezo2026miphei}) on the same cores. Paladin predicts 73 protein markers; the measured and comparator panels each cover a subset. Cohort definitions, acquisition, registration and panel harmonization are detailed in \textbf{Methods} and \textbf{Supplementary Methods}.

Because each comparator uses a different panel, comparisons were made on shared markers: nine markers shared by Paladin, GigaTIME and MIPHEI across the 2,272 ENABLE CODEX cores, and eight markers shared by all four methods across the 58 UPenn Breast cores. Additional external panels covered ten markers shared with ROSIE, one marker (PD-1) shared with GigaTIME and four markers shared with MIPHEI. Pearson correlation (PCC) was calculated across patches within each core, so it measures agreement in local intensity patterns, not in average abundance. Core-level means were compared only within the same matched marker set.

Across the full ENABLE CODEX held-out set, Paladin achieved a mean PCC of 0.750 across the nine-marker intersection, compared with 0.481 for MIPHEI and 0.439 for GigaTIME (both $P<1\times10^{-300}$; \SuppTabref{\ref{tab:mif_comprehensive}}). \Figref{\ref{fig:st_sp}a} resolves this performance across the six organ groups with the largest matched-core sets and summarizes their marker-level comparisons. Within these six groups, DAPI reached 0.927 versus 0.826 for MIPHEI ($q=8.01\times10^{-167}$), providing a morphology-linked reference, and PanCK reached 0.749 versus 0.564 ($q=3.15\times10^{-144}$), reflecting epithelial organization. CD4 and CD20 recovered T- and B-cell compartments, with PCCs of 0.836 versus 0.564 for MIPHEI ($q=5.67\times10^{-213}$) and 0.815 versus 0.436 for GigaTIME ($q=7.68\times10^{-100}$), respectively. PD-L1 reached 0.839 versus 0.592 for GigaTIME ($q=4.27\times10^{-196}$), extending the comparison to checkpoint-associated protein patterns. Among the six displayed organs, core-macro PCC ranged from 0.696 in liver to 0.809 in colon, compared with 0.345 and 0.564 for MIPHEI ($q=2.82\times10^{-26}$ and $q=2.39\times10^{-66}$, respectively; \SuppTabref{\ref{tab:mif_internal_detailed}}). Paladin also predicted markers outside the comparator panels. TCF1 (PCC, 0.904; $n=101$) and FoxP3 (0.822; $n=2{,}271$) represented progenitor-like and regulatory T-cell states, while LAG3 (0.837; $n=2{,}271$) and CD11b (0.812; $n=2{,}270$) extended the maps to inhibitory signaling and myeloid localization (\EDFigref{\ref{fig:ext4}}).

On the external UPenn Breast cohort, in the eight-marker comparison shared by all four methods, Paladin reached a core-macro mean PCC of 0.540, compared with the second-best MIPHEI value of 0.513 ($P=0.312$), 0.182 for ROSIE ($P=4.80\times10^{-11}$) and $-0.154$ for GigaTIME ($P=3.69\times10^{-11}$; \Figref{\ref{fig:st_sp}b}). At marker level, Paladin exceeded the second-best method for PD-L1 (0.497 versus 0.239 for ROSIE, $P=2.23\times10^{-5}$) and CD20 (0.500 versus 0.363 for MIPHEI, $P=0.001$), preserving checkpoint and B-cell geography in the external panel. Outside this four-way intersection, across the ten-marker ROSIE overlap, Paladin reached 0.612 versus 0.082 ($P=3.51\times10^{-11}$; \Figref{\ref{fig:st_sp}c}), recovering epithelial organization through EpCAM (0.809 versus 0.158, $P=2.33\times10^{-10}$) and E-cadherin (0.728 versus $-0.003$, $P=4.66\times10^{-10}$), leukocyte geography through CD45 (0.763 versus 0.361, $P=2.46\times10^{-10}$) and LAG3 (0.660 versus $-0.136$, $P=5.61\times10^{-11}$), and mesenchymal structure through vimentin (0.777 versus 0.302, $P=1.16\times10^{-9}$). For PD-1, Paladin reached 0.393 versus $-0.026$ for GigaTIME ($P=1.21\times10^{-4}$; \Figref{\ref{fig:st_sp}d}). Across four additional markers shared with MIPHEI, the corresponding mean PCCs were 0.669 versus 0.577 ($P=2.62\times10^{-4}$; \Figref{\ref{fig:st_sp}e}; \SuppTabref{\ref{tab:mif_external_detailed}}). Representative ENABLE CODEX and UPenn Breast cores showed the corresponding organization of epithelial and immune markers (\SuppFigref{\ref{fig:ext5}}).

\subsection*{Paladin reconstructs spatial transcriptomic programs across tissues}

We next compared Paladin's RNA predictions with measured spatial transcriptomics (ST). Each spot has a measured expression profile at a known position, so accuracy can be assessed per gene and per tissue; for each gene, PCC measured agreement between predicted and measured spot maps.

We used HEST~\cite{jaume2024hest}, a public collection of histology-paired ST studies. Trainable H\&E-to-ST models were evaluated on the same donor-disjoint partitions, comprising 396 slides for training and 106 slides from 15 organ groups for internal validation. External generalization was evaluated on 40 slides from eight organ groups added in later HEST releases, and foundation models developed specifically for H\&E-to-ST prediction were compared on the external samples available to each model. Cohort composition, slide inclusion, preprocessing and scoring are detailed in \textbf{Methods} and \textbf{Supplementary Methods}.

On the internal validation slides, Paladin achieved a mean PCC of 0.321 across organ-specific panels of 100 highly variable genes selected from the training partition, compared with 0.271 for Path2Space~\cite{shulman2026path2space} ($P=3.04\times10^{-53}$) and 0.207--0.247 for EGN, HiST, MISO and EGGN~\cite{egn2023,li2026hist,schmauch2025miso,eggn2023} (\Figref{\ref{fig:st_sp}f}). The comparison across all measurable genes gave mean PCCs of 0.197 for Paladin and 0.152 for Path2Space ($P<1\times10^{-300}$; \SuppTabref{\ref{tab:hest_comprehensive}}).

On the external HEST slides, Paladin reached a mean PCC of 0.209 on the frozen organ-specific panels, compared with 0.204 for MISO (paired $P=0.245$; BH-adjusted $q=0.245$) and 0.104 or less for the other trainable comparators (\Figref{\ref{fig:st_sp}g}). When all measurable genes were included, Paladin and MISO performed comparably (mean PCC, 0.153 versus 0.154; paired $P=4.27\times10^{-69}$; \SuppTabref{\ref{tab:hest_comprehensive}}).

Tissue-specific patterns were preserved. In a breast section, \textit{FOXA1} reached a spot-level PCC of 0.91, while \textit{SCGB1A1} reached 0.82 in lung and retained its localized expression domain in the predicted map (\Figref{\ref{fig:st_sp}h}; \SuppFigref{\ref{fig:ext2}}). Across organ groups, internal mean PCC reached 0.549 in lung and 0.465 in breast, compared with 0.487 and 0.379 for Path2Space (paired $P=6.06\times10^{-10}$ and $P=3.58\times10^{-10}$, respectively; \Figref{\ref{fig:st_sp}i}; \SuppTabsref{\ref{tab:hest_tissue_all} and \ref{tab:hest_tissue_resolved}}).

Against foundation models developed specifically for H\&E-to-ST prediction, on the external HEST samples available to each method, Paladin reached mean PCCs of 0.398 versus 0.073 for DeepSpot~\cite{nonchev2025deepspot} in lung ($P=6.78\times10^{-13}$), 0.277 versus 0.102 for OmiCLIP~\cite{chen2025loki} across six organ groups ($P=8.83\times10^{-61}$) and 0.274 versus 0.250 for STPath~\cite{huang2025stpath} across five organ groups ($P=4.76\times10^{-6}$; \Figref{\ref{fig:st_sp}j}; \EDFigref{\ref{fig:ext1}}; \SuppTabsref{\ref{tab:hest_specialized_ablation} and \ref{tab:hest_foundation_detailed}}).

Gene-level PCC does not show whether tissue compartments are preserved. We therefore converted observed and predicted expression maps into matched lineage-composition maps with the same fixed-signature Starfysh deconvolution workflow~\cite{he2025starfysh}. The signature included six lineages shared across organs: epithelial, fibroblast, T/NK, B/plasma, myeloid and smooth muscle, together with organ-specific parenchymal lineages where applicable. The same marker sets, lineages and spot coordinates were used for the observed data and every method. Spatial PCC measured agreement in lineage variation across spots, whereas RMSE and Jensen--Shannon divergence quantified composition error. Paladin's mean cell-type PCC was 0.186 internally and 0.344 externally, with corresponding RMSE values of 0.230 and 0.212 and Jensen--Shannon divergences of 0.291 and 0.227; all six split-by-metric comparisons reached BH-adjusted $q\leq0.0156$ (\Figref{\ref{fig:st_sp}k}; \SuppTabsref{\ref{tab:starfysh_markers} and \ref{tab:composition_consistency}}). In a representative uterine section, the dominant lineage matched the reference in 43.7\% of spots (Paladin), compared with 31.4\% (MISO) or less for the other methods, and the predicted maps retained the major tissue compartments (\Figref{\ref{fig:st_sp}l}; \SuppFigref{\ref{fig:ext3}}).

\begin{center}
  \centering
  \includegraphics[width=165.1mm]{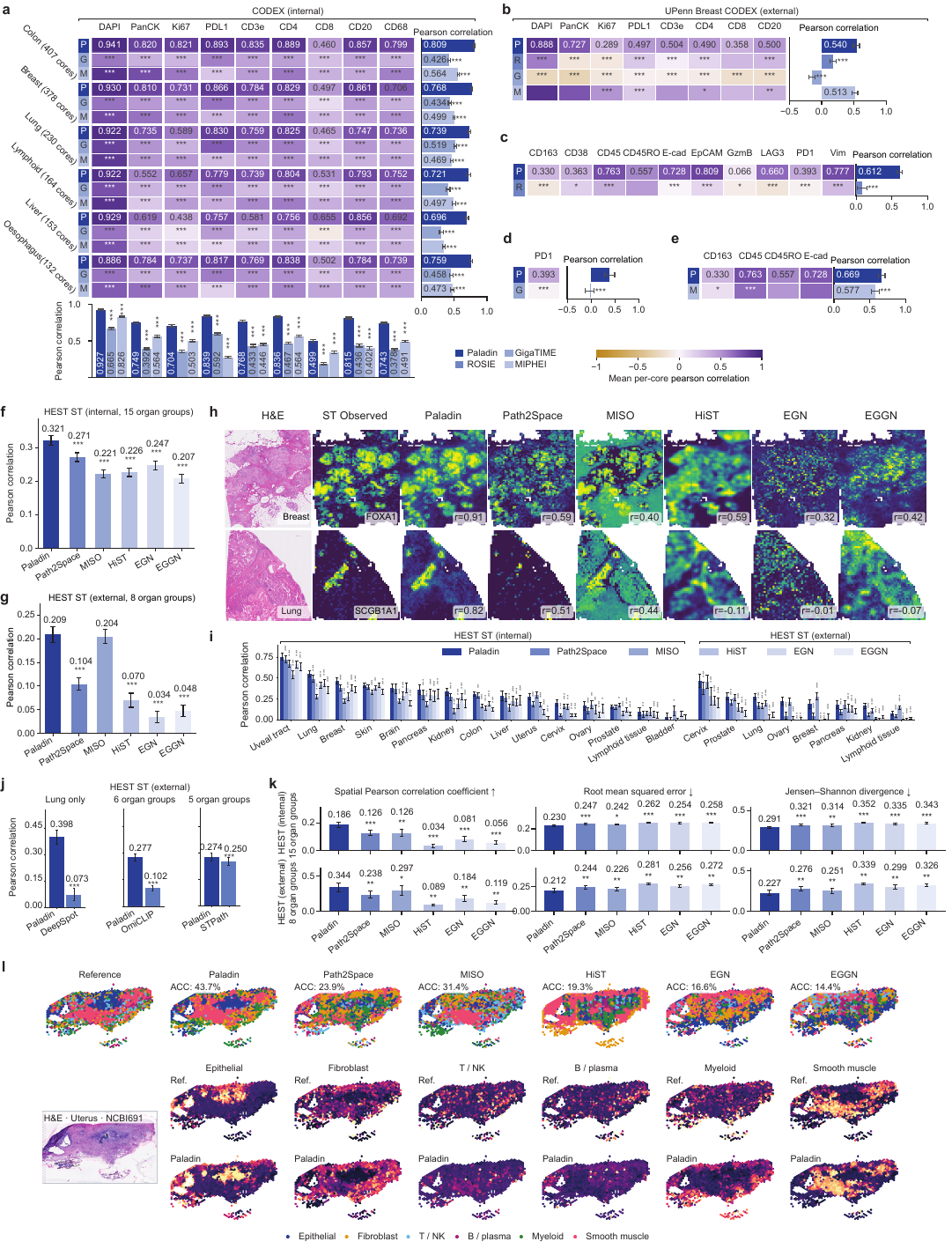}
\end{center}
\wholefigurecaption{fig:st_sp}{\textbf{Paladin reconstructs spatial proteomic and transcriptomic patterns from H\&E.} \textbf{a}, ENABLE CODEX comparisons across nine shared markers in the six organ groups with the largest matched-core sets. Heat maps show mean per-core marker PCCs; right-hand bars summarize marker PCCs within core and then across cores. Bottom bars pool matched cores from these six groups for each marker ($n=614$--$1{,}464$, depending on marker). The full internal validation partition contains 2,272 cores; its overall results are reported in \SuppTabref{\ref{tab:mif_comprehensive}}. \textbf{b}, External UPenn Breast comparison across eight markers shared by all four methods. \textbf{c}, Ten additional markers shared by Paladin and ROSIE. \textbf{d}, PD-1 comparison between Paladin and GigaTIME. \textbf{e}, Four additional markers shared by Paladin and MIPHEI. External marker comparisons use 33 or 58 matched cores, depending on marker; section-level summaries use 58 cores except for PD-1 in \textbf{d} (33 cores). Heat-map colors encode mean PCC, and stars in comparator rows indicate comparisons with Paladin; P, R, G and M denote Paladin, ROSIE, GigaTIME and MIPHEI, respectively. \textbf{f}, Internal HEST mean per-gene PCC for organ-specific 100-HVG panels selected from the training split and frozen before evaluation (1,481 complete-case organ--gene pairs from 106 slides and 15 organ groups). \textbf{g}, External HEST mean per-gene PCC for the frozen panels (711 pairs from 40 slides and eight organ groups). \textbf{h}, Observed and predicted spatial expression of \textit{FOXA1} in breast and \textit{SCGB1A1} in lung; $r$ denotes spot-level PCC. \textbf{i}, Per-organ HEST performance in the internal and external partitions. \textbf{j}, Comparisons with H\&E-to-ST foundation models on matched external overlaps. \textbf{k}, Starfysh-derived cell-composition consistency on method-matched sets of 106 internal and 40 external slides. Bars show unweighted organ-group means $\pm$ s.e.m. ($n=15$ internal and $n=8$ external organ groups). \textbf{l}, Dominant-lineage assignments and lineage-proportion maps for a representative uterine section. Reference denotes composition inferred from observed expression; ACC denotes spot-level dominant-lineage agreement. Other error bars show 95\% percentile-bootstrap CIs from 2,000 resamples of matched cores (\textbf{a}--\textbf{e}) or complete-case organ--gene PCCs (\textbf{f}, \textbf{g}, \textbf{i} and \textbf{j}). Method comparisons use two-sided paired Wilcoxon signed-rank tests. In \textbf{a}, heat-map tests retain BH adjustment across all eligible organ--marker--method comparisons; organ and bottom-marker bars use separate organ-overview and six-organ marker families. In \textbf{b}--\textbf{e}, marker tests share a 39-comparison BH family and section summaries a separate six-comparison family. Adjustment in \textbf{f} and \textbf{g} covers the five Paladin--baseline comparisons within each split, and \textbf{k} uses separate split--metric families. The organ and specialized-model families for \textbf{i} and \textbf{j} are specified in the supplementary tables. Stars denote $^{*}q<0.05$, $^{**}q<0.01$ and $^{***}q<0.001$. Exact $P$ and $q$ values, CIs and paired counts are reported in \SuppTabsref{\ref{tab:mif_internal_detailed}, \ref{tab:mif_external_detailed}, \ref{tab:hest_comprehensive}, \ref{tab:hest_foundation_detailed} and \ref{tab:composition_consistency}}.}

\FloatBarrier

\subsection*{Paladin reconstructs pan-cancer bulk multi-omic profiles}

Genomic and epigenomic layers have no spatial ground truth at cohort scale, so we evaluated them, together with RNA, against bulk assays. Paladin learns these patient-level measurements by weak supervision, averaging patch-level predictions into a bulk profile.

The TCGA cohort included 6,992 training patients and 1,749 internal validation patients across 31 cancer types, with no patient overlap between the two sets~\cite{weinstein2013tcga}. Path2Omics and DeepPT were evaluated on the same patients and target panels, while independent CPTAC cohorts were used to evaluate generalization without retraining~\cite{edwards2015cptac}. We evaluated the 100 most variable features for each omics modality and then extended the analysis to all available features. The main figure shows DNA methylation, CNV, miRNA and mRNA where available; VAF results are reported in the supplementary tables. Cohort selection, target construction, normalization and scoring are detailed in \textbf{Methods} and \textbf{Supplementary Methods}.

Across the 100 most variable features, mRNA gave the strongest internal reconstruction (PCC 0.351), exceeding the second-best Path2Omics value of 0.159 and DeepPT value of 0.158 (both $P<1\times10^{-300}$). Paladin also exceeded both comparators for miRNA (0.298 versus 0.104 for DeepPT, $P=2.19\times10^{-289}$; 0.103 for Path2Omics, $P=1.91\times10^{-289}$), CNV (0.282 versus 0.145 for Path2Omics, $P=2.97\times10^{-196}$; 0.122 for DeepPT, $P=9.71\times10^{-221}$), DNA methylation (0.260 versus 0.112 for DeepPT, $P=3.10\times10^{-227}$; 0.111 for Path2Omics, $P=1.87\times10^{-230}$) and VAF (0.091 versus 0.030 for Path2Omics, $P=4.63\times10^{-16}$; 0.028 for DeepPT, $P=1.85\times10^{-17}$; \Figref{\ref{fig:bulk}a}; \SuppTabref{\ref{tab:bulk_comprehensive}}). VAF, a sparse alteration measurement, was the most difficult target. Across the complete feature space, Paladin retained positive correlations in TCGA for mRNA (0.273 versus 0.135 for the second-best DeepPT, both $P<1\times10^{-300}$), DNA methylation (0.230 versus 0.120 for DeepPT, both $P<1\times10^{-300}$), miRNA (0.221 versus 0.100 for either comparator, both $P<1\times10^{-300}$), CNV (0.174 versus 0.107 for Path2Omics, both $P<1\times10^{-300}$) and VAF (0.066 versus 0.017 for Path2Omics, $P=1.36\times10^{-152}$; DeepPT, 0.014, $P=2.59\times10^{-183}$). The same analysis on independent CPTAC cohorts gave mRNA 0.216 versus 0.144 for DeepPT ($P<1\times10^{-300}$), CNV 0.144 versus 0.114 for DeepPT ($P=3.35\times10^{-269}$), miRNA 0.128 versus 0.106 for DeepPT ($P=3.36\times10^{-36}$) and VAF 0.021 versus 0.009 for Path2Omics ($P=5.25\times10^{-47}$; \SuppTabref{\ref{tab:bulk_comprehensive}}).

To separate the contributions of the pathology encoder and the cross-omics hierarchy, we replaced one while keeping the other fixed (\Figref{\ref{fig:bulk}b}; \SuppTabref{\ref{tab:bulk_ablation_comprehensive}}). For the backbone comparison, we kept the Paladin architecture and compared features extracted by H-optimus-0~\cite{hoptimus0}, UNI2~\cite{chen2024uni} and Virchow~\cite{vorontsov2024virchow}. For the architecture comparison, the same H-optimus-0 features were passed either through Paladin's directed hierarchy or through independent MLP heads.

On the internal TCGA 100-feature evaluation, H-optimus-0 features gave the highest PCC for every modality. Relative to the UNI2 and Virchow backbones, Paladin with H-optimus-0 (PA-H0) reached 0.351 for mRNA versus 0.320 and 0.310 ($P=2.06\times10^{-51}$ and $4.54\times10^{-81}$, respectively). Values for the remaining modalities are ordered PA-H0, PA-UNI2 (Paladin with UNI2 features) and PA-VI (Paladin model with Virchow backbone), with the two \textit{P} values testing PA-H0 against PA-UNI2 and PA-VI, respectively: CNV, 0.282 versus 0.266 versus 0.229 ($P=4.46\times10^{-22}$ and $2.99\times10^{-64}$); miRNA, 0.298 versus 0.284 versus 0.247 ($P=1.30\times10^{-11}$ and $4.14\times10^{-87}$); DNA methylation, 0.260 versus 0.240 versus 0.219 ($P=1.05\times10^{-22}$ and $2.48\times10^{-88}$); and VAF, 0.091 versus 0.088 versus 0.054 ($P=1.16\times10^{-4}$ and $9.57\times10^{-26}$; \Figref{\ref{fig:bulk}b}; VAF in \SuppTabref{\ref{tab:bulk_ablation_comprehensive}}). Holding H-optimus-0 features constant, the directed hierarchy improved over independent MLP heads (MLP-H0) for mRNA (0.351 versus 0.340, $P=1.14\times10^{-17}$), miRNA (0.298 versus 0.276, $P=3.69\times10^{-37}$), DNA methylation (0.260 versus 0.253, $P=0.00774$), VAF (0.091 versus 0.080, $P=5.39\times10^{-10}$), and CNV (0.282 versus 0.276, $P=0.0346$) (\Figref{\ref{fig:bulk}b}). Both the encoder and the cross-omics hierarchy therefore contributed to performance.

In independent CPTAC cohorts, Paladin remained strongest for mRNA (0.280 versus the DeepPT value of 0.141, $P=1.93\times10^{-88}$; Path2Omics, 0.141, $P=3.35\times10^{-88}$), CNV (0.239 versus 0.140 for DeepPT, $P=8.26\times10^{-54}$; Path2Omics, 0.139, $P=7.11\times10^{-61}$) and miRNA (0.155 versus 0.108 for DeepPT, $P=2.32\times10^{-17}$; Path2Omics, 0.099, $P=1.39\times10^{-22}$), while VAF remained the lowest-scoring modality but still exceeded Path2Omics (0.087 versus 0.038, $P=1.61\times10^{-4}$) and DeepPT (0.040, $P=7.65\times10^{-5}$; \Figref{\ref{fig:bulk}c}; VAF in \SuppTabref{\ref{tab:bulk_comprehensive}}). Under the same ablation setting as in \Figref{\ref{fig:bulk}b}, with H-optimus-0 features held fixed, our model architecture (PA-H0) exceeded the independent MLP baseline (MLP-H0) for VAF (0.087 versus 0.033, $P=4.68\times10^{-9}$), CNV (0.239 versus 0.192, $P=1.28\times10^{-48}$), mRNA (0.280 versus 0.257, $P=1.51\times10^{-18}$) and miRNA (0.155 versus 0.125, $P=4.16\times10^{-25}$; \Figref{\ref{fig:bulk}d}; VAF in \SuppTabref{\ref{tab:bulk_ablation_comprehensive}}). The external backbone comparison was strongest for mRNA (0.280 versus 0.264 with UNI2, $P=2.87\times10^{-6}$), CNV (0.239 versus 0.227, $P=4.25\times10^{-6}$) and VAF (0.087 versus 0.061, $P=0.007$). For miRNA, PCCs were ordered PA-VI (0.159), PA-UNI2 (0.156) and PA-H0 (0.155). Neither backbone variant differed significantly from PA-H0 ($P=0.170$ for PA-VI; $P=0.786$ for PA-UNI2).

Aggregate PCCs do not show performance on the genes that define subtype, lineage or treatment response, so we also examined a prespecified panel of 120 cancer--gene pairs selected independently of model performance. Paladin exceeded Path2Omics in 100 of 120 pairs and DeepPT in 101 of 120 pairs, and outperformed both methods in 99 pairs, including clinically relevant examples such as \textit{TP63} in ESCA and \textit{ESR1} in BRCA, as presented in \Figref{\ref{fig:bulk}e}. Paladin's advantage was observed in 79 of 93 TCGA pairs and 20 of 27 CPTAC pairs. The selection rationale and complete patient-level comparisons are provided in \SuppTabref{\ref{tab:clinical_gene_panel}} and \SuppTabref{\ref{tab:clinical_genes_all}}. In breast cancer, the estrogen- and progesterone-receptor genes \textit{ESR1} and \textit{PGR} reached $r=0.774$ and $r=0.610$, respectively, across 191 patients, exceeding the second-best DeepPT values of 0.583 ($P=1.00\times10^{-5}$) and 0.485 ($P=0.001$); the corresponding CPTAC correlations were 0.514 versus 0.280 ($P=6.00\times10^{-5}$) and 0.607 versus 0.457 ($P=0.005$), respectively, across 118 patients. The treatment-linked receptor gene \textit{ERBB2} was also positively associated in breast cancer (0.448 versus 0.182 for Path2Omics, $P=1.70\times10^{-4}$, in TCGA; 0.280 versus 0.247, $P=0.626$, in CPTAC), while the immune-checkpoint gene \textit{CD274} reached 0.616 in TCGA lung adenocarcinoma versus 0.485 for DeepPT ($P=0.104$) and 0.605 in CPTAC versus 0.531 ($P=0.244$). For the mismatch-repair gene \textit{MLH1}, correlations reached 0.687 in TCGA versus $-0.278$ for Path2Omics ($P=1.00\times10^{-5}$) and 0.550 in CPTAC versus $-0.357$ ($P=1.00\times10^{-5}$). Sarcoma amplification-associated markers \textit{MDM2} and \textit{CDK4} reached 0.586 versus $-0.035$ for Path2Omics ($P=0.003$) and 0.668 versus 0.091 for DeepPT ($P=4.30\times10^{-4}$), respectively. Additional lineage signals included the seminoma-associated receptor \textit{KIT} (0.643 versus 0.243 for Path2Omics, $P=0.008$), the squamous marker \textit{TP63} in esophageal cancer ($r=0.821$ versus 0.786, $P=0.172$) and the intestinal marker \textit{CDX2} in rectal cancer ($r=0.735$ versus 0.418 for DeepPT, $P=0.009$).

\subsection*{Paladin localizes copy-number burden to malignant tissue compartments}

Paladin learned CNV from bulk measurements but outputs a value for every patch. Direct spatial copy number measurements remain uncommon at cohort scale~\cite{liu2024spatial}, but somatic copy number alterations are expected to be concentrated in malignant clones, not in surrounding stromal or immune cells~\cite{beroukhim2010scna,zack2013scna}. We therefore compared tumor and non-tumor patches within the same slide, which controls for patient-specific baselines and specimen processing, using both unsigned regional burden and signed gene-level predictions.

We compared the mean absolute predicted CNV between tumor and non-tumor patches, annotated by pathologists in TissueLab~\cite{li2025tissuelab} with VISTA-PATH~\cite{liang2026vista-path}, on 1,817 TCGA slides spanning four cancers (\Figref{\ref{fig:bulk}f}; \textbf{Methods}). Tumor burden was consistently higher in breast (92\% of slides; median ratio 1.42), esophageal (93\%; 1.43), and colon (83\%; 1.28) cancers. Prostate showed a distinct pattern: tumor burden was higher in 212 of 388 slides (55\%), with a median ratio of 1.03, indicating little difference in predicted CNV burden between tumor and non-tumor regions. The predicted CNV burden in tumor and non-tumor regions was nevertheless correlated across all four cancers (Spearman $\rho=0.60$--$0.74$; $P=3.1\times10^{-92}$, $4.0\times10^{-62}$, $1.4\times10^{-53}$ and $3.9\times10^{-18}$ for breast, colon, prostate and esophageal cancer, respectively). Patch-level predictions therefore reflected each patient's overall CNV burden as well as tumor--non-tumor differences, and the weak contrast in prostate cancer suggests that the link between morphology and copy number varies between cancers.

Signed predictions for recurrent cancer-associated genes, in which positive and negative values denote gains and losses, placed specific alterations in the expected compartments (\Figref{\ref{fig:bulk}g}). For example, densely cellular breast tumor areas exhibited strong positive \textit{MYC} predictions ($+5.24$ versus $+1.05$ in non-tumor stroma). Similar patterns were seen for tumor-suppressor \textit{TP53} loss in colon cancer glands ($-3.95$ versus $-1.43$), \textit{CCND1} gains in esophageal cancer ($+3.57$ versus $+1.54$), and \textit{AR} gains in prostate cancer ($+3.54$ versus $+1.95$). The inset patches illustrate the same contrast, with high-scoring regions showing compact malignant morphology and low-scoring regions showing relatively sparse or stromal tissue. In these cases, the sign of the regional prediction matched the measured bulk CNV state. Such maps could help select regions for targeted genomic follow-up and support cohort-scale studies of intratumoral copy-number heterogeneity~\cite{liu2024spatial}. Additional maps across all four cancers showed the same regional organization (\SuppFigref{\ref{fig:ext6}}).

\begin{center}
  \centering
  \includegraphics[width=165.1mm]{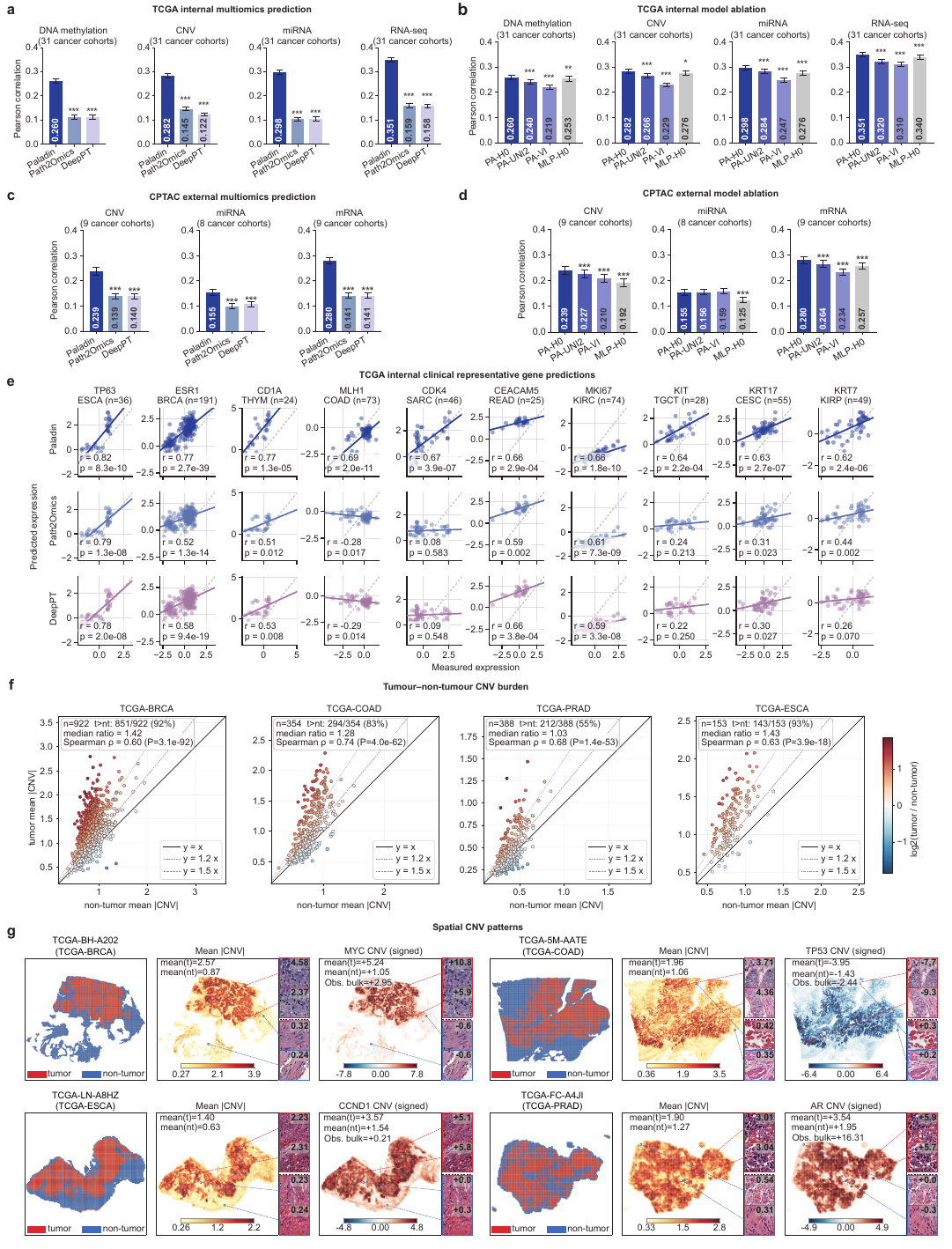}
\end{center}
\wholefigurecaption{fig:bulk}{\textbf{Histology-based prediction of bulk multi-omics and spatial localization of predicted copy-number alterations.} \textbf{a}, TCGA performance for cancer-specific 100-feature panels selected by variance in the training set, shown for DNA methylation, CNV, miRNA and mRNA. \textbf{b}, Internal TCGA ablations separating pathology-backbone choice from model architecture. PA denotes the Paladin architecture; PA-H0, PA-UNI2 and PA-VI denote Paladin with H-optimus-0, UNI2 and Virchow features, respectively; MLP-H0 denotes a direct multilayer-perceptron head using the same H-optimus-0 features. \textbf{c}, External CPTAC molecular-prediction performance for CNV, miRNA and mRNA. \textbf{d}, Corresponding external CPTAC backbone and architecture ablations. VAF benchmark and ablation results are reported in \SuppTabsref{\ref{tab:bulk_comprehensive} and \ref{tab:bulk_ablation_comprehensive}}. \textbf{e}, Patient-level examples for clinically selected genes; $r$ is Pearson correlation and the displayed two-sided $P$ value tests the null hypothesis of zero correlation, not a difference between methods. \textbf{f}, Predicted CNV burden in tumor and non-tumor regions across four cancer types. Each point represents one slide; $t>nt$ gives the number of slides with higher mean absolute CNV in tumor than non-tumor regions. Point colors encode the log$_2$ tumor-to-non-tumor burden ratio. In-panel annotations report the slide count, the number and proportion with higher tumor burden, the median tumor-to-non-tumor ratio, Spearman correlation and its two-sided $P$ value. \textbf{g}, Representative tumor masks, mean absolute CNV maps and signed driver-gene CNV maps, for which positive values denote gain and negative values denote loss. Labels report tumor and non-tumor regional means and the corresponding observed bulk CNV value. Connecting lines locate the H\&E inset patches; inset labels give the corresponding predicted CNV values. Error bars in \textbf{a}--\textbf{d} are 95\% percentile-bootstrap CIs from 2,000 non-parametric resamples of the matched cancer-type--feature PCC values. Asterisks above comparator bars denote raw two-sided paired Wilcoxon signed-rank tests against Paladin (\textbf{a}, \textbf{c}) or PA-H0 (\textbf{b}, \textbf{d}): ${}^{*}P<0.05$, ${}^{**}P<0.01$ and ${}^{***}P<0.001$.}

\FloatBarrier

\subsection*{Prognostic molecular programs inferred by Paladin transfer across cancer cohorts}

Molecular programs associated with prognosis, such as immune infiltration, cytolytic activity and chromosomal instability, have largely been defined in molecularly profiled research cohorts such as TCGA. Most clinical cohorts with long-term follow-up have only H\&E slides, so these programs cannot be measured there and their prognostic value cannot be tested in new populations. Paladin allows the same programs to be read from H\&E in any cohort. We used this to test whether survival risk learned from molecular layers in TCGA carries over to independent clinical cohorts, and whether the resulting risk groups retain the expected molecular differences. The ten evaluation cohorts, none used in Paladin training, comprised five CPTAC cohorts~\cite{edwards2015cptac}, a colorectal adjuvant-chemotherapy subset of CancerScout~\cite{bohnenberger2026cancerscout} and four anatomical sites from HANCOCK~\cite{dorrich2025hancock}. For each patient, attention-based multiple-instance learning (ABMIL)~\cite{ilse2018abmil} aggregated patch-level predictions for each of five layers (DNA methylation, CNV, miRNA, mRNA and protein), and the five percentile scores were averaged to give \textbf{Paladin-omics} (\Figref{\ref{fig:clinical}a}). The H\&E comparator was the same ABMIL model applied to the frozen H-optimus-0 patch features~\cite{hoptimus0} that Paladin itself uses, with identical patient splits, so the two models differed only in their input. Cohort definitions are given in \SuppTabref{\ref{tab:clinical_cohorts}}; training and scoring are detailed in \textbf{Methods} and Supplementary Methods.

Survival models for H\&E and for each virtual layer were first trained on overall survival in 9,490 TCGA patients across 32 cancer projects, so that they learned how molecular programs relate to outcome across cancers. Each model was then fine-tuned and evaluated by nested five-fold cross-validation in each of the ten cohorts, with Paladin's predictions kept fixed, and compared with the same model trained only on the target cohort. Across 1,643 patients with 530 deaths, fine-tuned Paladin-omics reached a cohort-stratified C-index of 0.663 (95\% CI, 0.635--0.690), compared with 0.627 for Paladin-omics trained from scratch ($P=0.003$), 0.611 for fine-tuned H\&E ($P=0.0002$) and 0.614 for H\&E trained from scratch ($P=0.0002$; \Figref{\ref{fig:clinical}b}; \SuppTabref{\ref{tab:downstream_survival_comprehensive}}). Cohort-specific results included CancerScout (0.693 versus 0.615 for fine-tuned H\&E; $n=183$, 90 deaths; $P=0.013$) and oropharyngeal cancer (0.688 versus 0.620; $n=312$, 80 deaths; $P=0.029$). Median-split Paladin-omics risk groups separated overall survival after BH correction in six of ten cohorts, including ccRCC, LSCC, CancerScout and three HANCOCK sites (\EDFigref{\ref{fig:clinical_km}}; \SuppTabref{\ref{tab:km_fig4}}).

Risk learned from TCGA transferred only through the molecular layers. Pretraining did not improve the pooled H\&E estimate (0.611 versus 0.614 from scratch; $P=0.823$), and the difference in pretraining gains favored Paladin-omics (difference, 0.039; 95\% CI, 0.007--0.071; $P=0.017$). The difference was positive in eight of ten cohorts (cohort-level Wilcoxon $P=0.16$), with hypopharyngeal cancer the main exception (\SuppTabref{\ref{tab:survival_pretraining_layers}}). All five single-layer models changed in the same direction after pretraining (C-index gains, 0.008--0.038). The gain was individually significant for mRNA (0.613 to 0.651; $P=0.010$), whose difference from the H\&E gain was also significant (0.041; 95\% CI, 0.005--0.080; $P=0.029$). The effect was already present in the mRNA layer alone, indicating that it arises from the molecular content of the profiles; combining the five layers gave the highest pooled C-index (0.663 versus 0.651 for mRNA alone; $P=0.26$).

If the transferred risk reflects real prognostic biology, programs read from H\&E should relate to survival in the same way as the corresponding measured programs. We compared survival associations of virtual and measured RNA in five CPTAC cancers for 59 programs, including MSigDB Hallmarks~\cite{liberzon2015hallmarks} and immune signatures covering cell-cycle, stress-response and microenvironmental variation. Across 295 program--cohort combinations, predicted and measured log hazard ratios were correlated (Spearman $\rho=0.567$, $P=1.57\times10^{-26}$; \Figref{\ref{fig:clinical}c}; \SuppTabref{\ref{tab:clinical_rna_programs}}). Of 62 programs associated with survival in measured RNA at $P<0.05$, 57 had the same association direction in predicted RNA.

We next examined which prognostic markers separated the risk groups. CPTAC patients were assigned to risk tertiles by the TCGA-trained model for each layer, without any CPTAC-specific fitting, and 42 immune, regulatory and genomic markers were compared between the lowest and highest tertiles. Low-risk patients had higher predicted cytolytic activity, defined by \textit{GZMA} and \textit{PRF1}~\cite{rooney2015cyt} (BH-adjusted $q=4.18\times10^{-7}$), and higher CD8 T-cell expression scores~\cite{danaher2017til} ($q=0.00552$). These RNA patterns were accompanied by higher miR-142-3p, a hematopoietic-enriched miRNA~\cite{landgraf2007mirna} ($q=4.37\times10^{-4}$), and the B-cell marker CD79a protein ($q=2.10\times10^{-11}$). High-risk patients instead had higher predicted \textit{TBX21}-promoter methylation ($q=0.00463$) and chromosome-arm aneuploidy scores~\cite{taylor2018aneuploidy} ($q=0.0196$; \Figref{\ref{fig:clinical}d}). The model learned in TCGA therefore separated patients in new cohorts along familiar prognostic axes: immune markers in several layers on the low-risk side, and regulatory and genomic alterations on the high-risk side. Full marker estimates and the complete panel are provided in \SuppTabref{\ref{tab:clinical_risk_markers}} and \EDFigref{\ref{fig:clinical_markers}}.

We then tested whether these marker associations were preserved more consistently across cohorts when the models were pretrained in TCGA than when they were trained in each cohort alone. For each marker, we counted the cohorts in which the high-minus-low-risk difference followed its predefined biological direction. Across the 32 candidates with a predefined high-risk direction, the number of concordant cohorts increased for 21 markers, was unchanged for three and decreased for eight. The main figure illustrates 13 selected markers, with the full 42-marker panel reported separately (\Figref{\ref{fig:clinical}e}; \EDFigref{\ref{fig:clinical_pretraining}}; \SuppTabref{\ref{tab:clinical_marker_consistency}}). Directional consistency increased particularly for immune RNA and lymphoid protein markers, whereas promoter-methylation markers varied more across cohorts.

Maps of predicted cytolytic activity in representative low- and high-risk ccRCC patients, drawn on a shared cohort reference and color scale, showed where this immune program was located within each tumor in patients with contrasting measured bulk RNA cytolytic-activity scores (\Figref{\ref{fig:clinical}f}).

\subsection*{Response models and immune markers transfer between treated cohorts}

Predictive markers for targeted and immune therapies are usually discovered in one treated population and then need to hold in another. We therefore trained response models on pretreatment slides from one treated cohort and applied them unchanged to a second: within the same therapy for anti-HER2 treatment, and across cancer types and response definitions for checkpoint blockade. The Paladin-omics and H\&E-only ABMIL models were the same as above, but trained from scratch without survival pretraining. Cohort selection, response definitions and nested cross-validation are detailed in \textbf{Methods} and Supplementary Methods.

The anti-HER2 analysis predicted pathological complete response versus residual disease after neoadjuvant treatment. The TransNEO anti-HER2 arm~\cite{sammut2022transneo} contained 81 patients, including 31 complete responses and 50 cases with residual disease. Its five cross-validation models were applied without adaptation to 62 IMPRESS patients~\cite{huang2023impress}, including 38 complete responses. Paladin-omics reached an internal AUROC of 0.703 versus 0.658 for H\&E ($P=0.294$). External AUROC was 0.722 versus 0.632 ($P=0.167$; \Figref{\ref{fig:clinical}g}; \SuppTabref{\ref{tab:downstream_response_comprehensive}}). The transferred models retained discrimination in the external cohort, with higher AUROCs for Paladin-omics than for H\&E in both settings.

Response to checkpoint blockade has been associated with pre-existing CD8 T cells~\cite{tumeh2014pd1} and B-cell-rich tertiary lymphoid structures~\cite{cabrita2020tls,helmink2020tls}, features represented in Paladin's protein and RNA maps. The MISSONI colorectal cohort~\cite{trahearn2025missoni} contained 58 patients, with 32 complete or partial responses and 26 cases of stable or progressive disease. Paladin-omics reached an AUROC of 0.688 versus 0.596 for H\&E ($P=0.249$). The five MISSONI models were then transferred unchanged to 32 melanoma patients from the held-out ENABLE CODEX atlas~\cite{wu2025rosie}. Here, the endpoint was disease control, defined as complete response, partial response or stable disease, versus progressive disease. External AUROC was 0.692 versus 0.563 for H\&E ($P=0.353$; \Figref{\ref{fig:clinical}g}; \SuppTabref{\ref{tab:downstream_response_comprehensive}}). As in the anti-HER2 setting, Paladin-omics AUROCs were higher than those of H\&E after transfer; this comparison is exploratory because response definitions differed between the cohorts.

Because checkpoint response depends on the immune context of the tumor, we also tested whether known response-associated immune markers, read from Paladin's maps, were associated with response across the four treated cohorts. Sixteen prespecified features were evaluated separately from the classifiers; ten are shown in the main figure and the complete panel in the extended data and supplementary table. Among the strongest pooled associations were epithelial-compartment CD8/FoxP3 balance (AUROC, 0.702; BH-adjusted $q=1.41\times10^{-7}$) and \textit{CXCL9} RNA (0.704; $q=2.15\times10^{-7}$), followed by B-cell RNA scores (0.691; $q=2.20\times10^{-7}$), cytotoxic expression (0.687; $q=3.07\times10^{-7}$) and miR-150-5p (0.692; $q=2.20\times10^{-7}$; \Figref{\ref{fig:clinical}h}; \EDFigref{\ref{fig:treatment_immune}}; \SuppTabref{\ref{tab:treatment_immune_features}}). The B-cell and cytotoxic associations agree with prior checkpoint-blockade studies~\cite{tumeh2014pd1,cabrita2020tls,helmink2020tls}. Predicted \textit{CD274} and \textit{JAK2} copy number were not associated with response ($q=0.563$ and $q=0.986$, respectively).

To illustrate the compartment-specific signal, we mapped predicted CD8 within epithelial regions of a representative MISSONI responder and non-responder (\Figref{\ref{fig:clinical}i}). Their out-of-fold Paladin-omics scores were at the 97th and 14th cohort percentiles, respectively; these ranks are not calibrated response probabilities.

\subsection*{Paladin-derived multi-omics predict clinically relevant molecular biomarkers}

Molecular tests such as MSI, tumor mutational burden and HER2 status guide treatment but are not performed for every patient. We therefore tested whether the virtual layers identify these subgroups in independent CPTAC patients with measured labels. Ten tasks covered breast-cancer HER2 status, \textit{TP53} and \textit{EGFR} mutations, MSI, high tumor mutational burden and endometrial \textit{CTNNB1} hotspots. Paladin-omics and H\&E-only ABMIL models were trained from scratch on matched partitions and evaluated by nested five-fold cross-validation. Label definitions and scoring are detailed in \textbf{Methods} and Supplementary Methods.

Across the ten tasks, task-stratified AUROC was 0.817 for Paladin-omics versus 0.744 for H\&E ($P<10^{-4}$; \Figref{\ref{fig:clinical}j}; \SuppTabref{\ref{tab:downstream_binary_comprehensive}}). The largest differences occurred in COAD for high tumor mutational burden (0.972 versus 0.802; $P<10^{-4}$) and MSI (0.970 versus 0.870; $P=0.0056$). Both endpoints capture the hypermutated phenotype. Breast-cancer \textit{TP53} status also improved (0.870 versus 0.782; $P=0.0002$). In LUAD, \textit{EGFR} discrimination was comparable (0.765 versus 0.754; $P=0.725$). The largest gains were seen for biomarkers linked to hypermutation and \textit{TP53} status.

\begin{center}
  \centering
  \includegraphics[width=165.1mm]{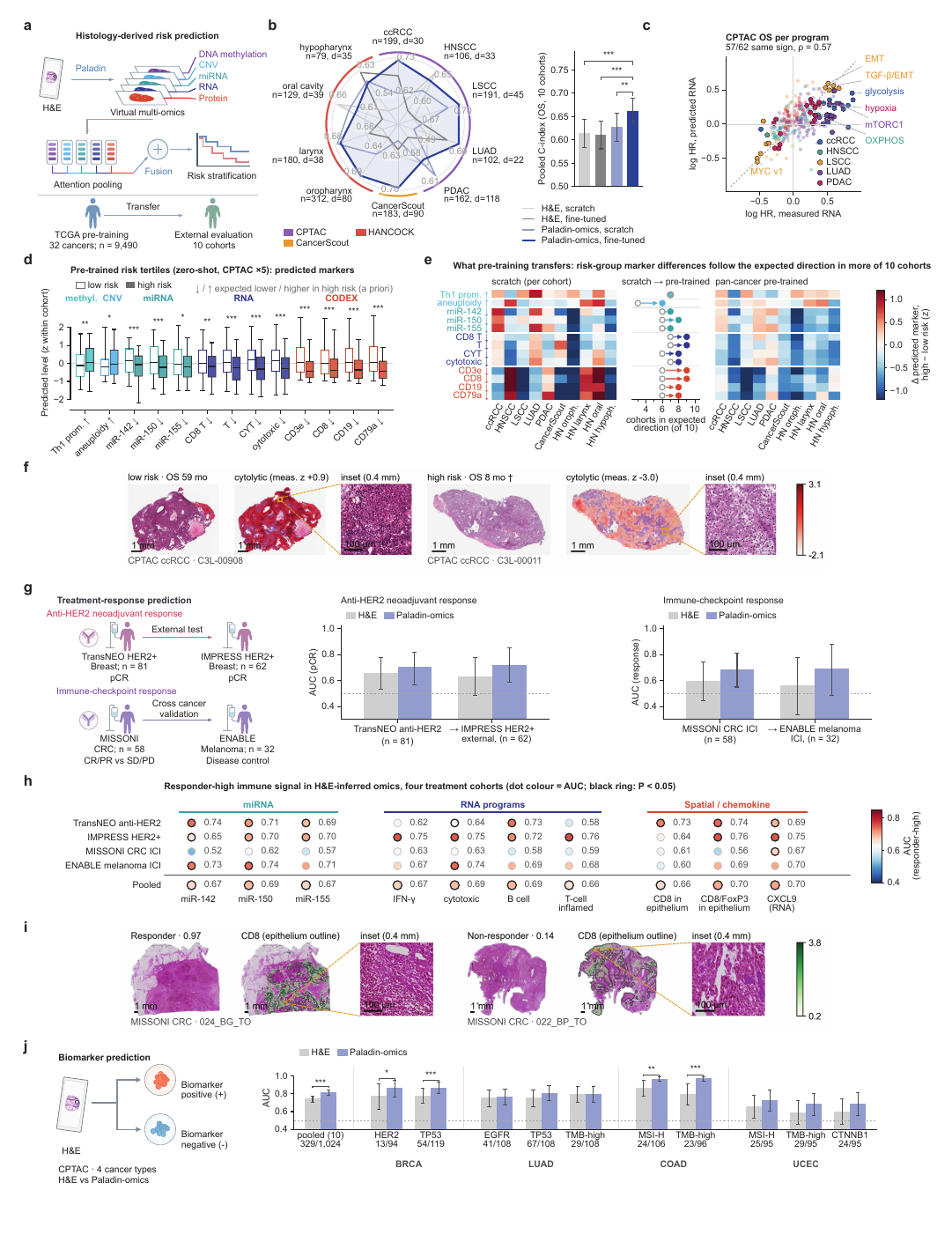}
\end{center}
\wholefigurecaption{fig:clinical}{\textbf{Transfer of prognostic and predictive molecular markers across cancer cohorts.} \textbf{a}, Patient-level ABMIL modeling of H\&E features or five Paladin-predicted molecular layers. Paladin-omics averages the five modality-specific percentile scores. TCGA survival pretraining and fine-tuning apply to the downstream survival models; Paladin's molecular predictions remain fixed. Treatment-response and molecular-state classifiers are trained from scratch. \textbf{b}, Overall-survival C-indices in ten cohorts and the cohort-stratified pooled estimate for 1,643 patients with 530 deaths. Here, $n$ denotes patients and $d$ denotes deaths. Radar-axis ranges vary by cohort. Scratch models are trained only on the target cohort; fine-tuned models are initialized from TCGA survival pretraining. \textbf{c}, Predicted- versus measured-RNA log hazard ratios for 59 programs across five CPTAC cohorts. Points highlighted with black borders have measured-RNA Cox $P<0.05$; predicted and measured analyses use their respective available patient sets. \textbf{d}, Molecular marker levels in the lowest and highest zero-shot risk tertiles, using the risk model for each marker's own layer. Scores are standardized within cohort before pooling five CPTAC cohorts. Open and filled boxes denote low- and high-risk groups, respectively. Boxes show medians and interquartile ranges; whiskers show the 5th and 95th percentiles. Arrows indicate predefined expected directions. The label ``Th1 prom.'' denotes \textit{TBX21}-promoter methylation. \textbf{e}, Marker directionality after cohort-specific scratch training or TCGA pretraining followed by fine-tuning. Cells show the high-minus-low-risk median difference. Middle plots count the cohorts following the expected direction: open gray circles denote scratch models, colored filled circles denote fine-tuned models, and arrows indicate the change. The 13 main-figure markers were selected from the fixed 42-marker candidate panel using the criteria in Supplementary Methods. \textbf{f}, Representative ccRCC H\&E and predicted cytolytic-activity maps, using a shared cohort reference and color scale. Meas.\ $z$ denotes the measured bulk RNA cytolytic-activity score standardized within the ccRCC cohort; $\dagger$ denotes death. Boxes and connecting lines locate the H\&E insets. \textbf{g}, Anti-HER2 pathological complete response and checkpoint-blockade response classification. Internal results use nested five-fold cross-validation; external results apply the five source-cohort models without adaptation. The melanoma endpoint is disease control, whereas MISSONI uses complete or partial response. \textbf{h}, Ten selected immune features across four cohorts and inverse-variance pooled AUROCs. Dot colors and numbers show AUROC; values above 0.5 indicate higher feature values in responders. Black rings denote raw $P<0.05$. These associations are evaluated separately from the fitted response classifiers. \textbf{i}, Representative MISSONI responder and non-responder H\&E images and predicted CD8 maps with epithelial outlines inferred from predicted protein markers. The labels 0.97 and 0.14 are within-cohort percentiles of out-of-fold Paladin-omics scores, not calibrated response probabilities. Green signal highlights patches above the pair's 60th percentile of predicted CD8; boxes and connecting lines locate the H\&E insets. \textbf{j}, Ten CPTAC molecular-state classification tasks and task-stratified pooled AUROC. Counts below each task give positive patients/total patients; pooled counts sum patient--task records, not unique patients. Error bars in \textbf{b}, \textbf{g} and \textbf{j} show patient-bootstrap 95\% percentile CIs; pooled \textbf{b} and all \textbf{j} analyses use 10,000 resamples, and cohort-specific \textbf{b} and \textbf{g} use 2,000. Model comparisons use two-sided paired patient-bootstrap tests. \textbf{c} reports Spearman association and two-sided Cox tests. Marker comparisons in \textbf{d} and \textbf{e} use two-sided Mann--Whitney tests. In \textbf{h}, individual-cohort comparisons use Mann--Whitney tests, while pooled estimates use a two-sided normal test against AUROC 0.5; CI procedures are specified in Methods. Asterisks denote raw ${}^{*}P<0.05$, ${}^{**}P<0.01$ and ${}^{***}P<0.001$. For marker analyses, BH-adjusted $q$ values are additionally reported in the supplementary tables: across 42 candidates for the zero-shot comparison, across 42 candidates within each model--cohort setting for directionality, and across 16 candidates within each cohort or pooled treatment analysis.}

\FloatBarrier

\subsection*{Measured spatial RNA refines Paladin's protein reconstruction}

Some specimens will already have a measured spatial assay. We tested whether Paladin can use measured spatial RNA to improve its prediction of an unmeasured protein layer. At inference, processed measured RNA was passed through the frozen RNA-to-protein branch to produce an additional contribution to the protein output, which was added to the H\&E-derived protein state before its final activation. Details of RNA preprocessing and cross-omics integration are provided in \textbf{Methods}.

We used a public DBiT+ lymph-node specimen with co-registered H\&E, spatial transcriptomics and protein measurements~\cite{enninful2026dbitplus}. Because all three measurements were available from the same tissue section, we directly compared three routes for spatial protein prediction: direct mapping from measured RNA, Paladin prediction from H\&E alone and Paladin prediction informed by measured spatial RNA (\EDFigref{\ref{fig:modality_completion}a}; \EDFigref{\ref{fig:modality_completion}b}). For the RNA-direct baseline, proteins were mapped to their encoding genes or clone-supported gene sets, and the resulting transcript scores were normalized and spatially smoothed (\textbf{Methods}; \SuppTabref{\ref{tab:dbit_mapping}}). This baseline tests whether gene-level correspondence alone recovers protein spatial patterns. Across the 30 markers with valid predictions from all three routes, RNA-direct mapping yielded a mean protein PCC of 0.110, compared with 0.262 for H\&E-only Paladin (two-sided paired Wilcoxon, $P=3.45\times10^{-4}$). The measured-RNA correction increased the mean PCC to 0.313 (two-sided paired Wilcoxon versus H\&E-only Paladin, $P=0.022$; \EDFigref{\ref{fig:modality_completion}c}; \SuppTabref{\ref{tab:dbit_marker_pcc}}). RNA conditioning improved selected markers with weak H\&E-only predictions, increasing PCC for vimentin from 0.002 to 0.410 and collagen IV from 0.010 to 0.328. Conversely, direct mapping remained stronger for CD20 and CD21 (PCC 0.602 and 0.454), which showed lower values after conditioning (0.267 and 0.239). Measured RNA was therefore most informative for markers poorly predicted from H\&E, while direct mapping remained a useful complement for B-cell markers.

\subsection*{Sword maps a pan-cancer landscape of spatial niches from Paladin-derived virtual multi-omics}

Spatial biomarkers are defined both by the molecular identity of a tissue region and by its relationship to neighboring regions. To find such features, we used Sword to integrate Paladin's co-registered maps, identify recurrent tissue states (niches) across cancers and relate their abundance and spatial relationships to grade and survival.

Applying Paladin to 1,819 diagnostic whole-slide images from four TCGA cohorts (BRCA, COAD, ESCA and PRAD) produced $20.5$~M patch-level predictions spanning RNA, DNA methylation, CNV, microRNA and CODEX protein. To learn joint spatial--multi-omic structure at this scale, we developed \emph{\textbf{Sword}}, a tabular-attention transformer trained by masked-feature reconstruction that applies dual attention across $72$ per-modality module tokens and spatial neighborhoods of an anchor patch and its $63$ nearest neighbors (\Figref{\ref{fig:sword}a}; Methods). A GPU minibatch implementation of MOFA~\cite{argelaguet2020mofap2,bredikhin2024mofaflex}, fitted to the same patches with the same latent dimension, served as the linear factor-model comparator. We compared Sword and MOFA in three settings: global organization of the learned representations, tumor-state classification across represented cancers, and leave-one-cancer-out generalization to an unseen cancer type.

In joint UMAP embeddings colored by cancer type and by pathologist-annotated tumor label (annotated in TissueLab~\cite{li2025tissuelab} with VISTA-PATH~\cite{liang2026vista-path}; \Figref{\ref{fig:sword}b}), Sword separated tumor from non-tumor patches more sharply than MOFA and preserved a partial overlap of COAD and ESCA, while BRCA and PRAD occupied distinct regions. On patch-level tumor-state classification (\textbf{Methods}), Sword factors reached within-cohort AUROCs of $0.935$ (BRCA), $0.934$ (COAD), $0.900$ (ESCA) and $0.937$ (PRAD) versus $0.801$, $0.834$, $0.793$ and $0.778$ for MOFA (five-fold paired $t$-test, $P=1.69\!\times\!10^{-14}$, $6.54\!\times\!10^{-11}$, $1.61\!\times\!10^{-9}$, $2.93\!\times\!10^{-11}$; macro-AUROC $0.926$ versus $0.801$, $P=8.97\!\times\!10^{-12}$; \Figref{\ref{fig:sword}c}). Under the leave-one-cancer-out (LOCO) protocol, which withholds an entire cancer at training time of the classifier, Sword retained a macro-AUROC of $0.839$ against $0.664$ for MOFA ($P=7.18\!\times\!10^{-3}$; per-cohort BRCA $0.891$ vs $0.759$ ($P=0.014$), COAD $0.887$ vs $0.636$ ($P=0.053$), ESCA $0.788$ vs $0.645$ ($P=0.035$), PRAD $0.789$ vs $0.615$ ($P=0.093$)), indicating that Sword factors carried stronger cross-cancer information than the matched linear factor representation.

We next partitioned this landscape into recurrent tissue states with GPU-accelerated $k$-means clustering at $k=24$ and named each niche from its one-versus-rest Welch $t$-test signatures across RNA, methylation, CNV, miRNA and CODEX features (\textbf{Methods}; niche embedding and sizes in \EDFigref{\ref{fig:ext7}a}; signatures in \EDFigref{\ref{fig:ext8}}). The resulting niche atlas records each niche's cancer-of-origin composition and tumor-label fraction, with representative H\&E patches for the EMT-associated (N3), colonic-tumor (N12), squamous-tumor (N15) and acinar-KLK$^+$ (N16) niches (\Figref{\ref{fig:sword}d}). N4, a BRCA proliferating-tumor niche, was enriched for tumor-associated molecular programs. N5, a TLS/IFN-$\gamma$ niche, captured an immune-rich state, whereas N10, an adipose-normal niche, marked normal-adjacent stromal architecture. N21 represented a Treg/myeloid program shared across cancer types. The remaining niches resolved cancer-specific epithelial, squamous and acinar states, together with additional shared stromal and immune programs; complete names and marker signatures are provided in \EDFigref{\ref{fig:ext8}}. Tumor fractions were high in N4 and low in N10, while the shared and immune signatures recurred across distinct tissue contexts.

To evaluate these tissue states as candidate patient-level biomarkers, we modeled grade and survival from niche abundance. Each BRCA patient was represented by the fractions of the fourteen BRCA-relevant niches, and multinomial $L_1$ logistic regression and elastic-net Cox models were used for Nottingham grade and overall survival, respectively (\textbf{Methods}; \Figref{\ref{fig:sword}e}). Grade classification reached five-fold macro-AUROC $0.738\pm 0.027$ ($n=792$; 7 of 14 niches retained; per-class AUC Grade~1 $0.758$, Grade~2 $0.655$, Grade~3 $0.797$; \Figref{\ref{fig:sword}f}). N4 carried the strongest Grade-3 coefficient ($\hat\beta_{G3}=+0.427$) and N3 the largest grade-3-versus-grade-1 difference ($+0.557$; \Figref{\ref{fig:sword}e}), whereas N10 was shifted toward Grade~1 ($\hat\beta_{G1}=+0.110$), linking proliferative tumor and normal-adjacent adipose states to opposing ends of the histological spectrum. The survival model reached a five-fold C-index of $0.604\pm 0.052$ ($n=909$, 123 events). N10 was the largest protective coefficient ($\hat\beta=-0.021$, $\mathrm{HR}=0.98$), N4 the largest adverse coefficient ($\hat\beta=+0.008$, $\mathrm{HR}=1.01$), and N5 was also selected with a protective coefficient ($\hat\beta=-0.003$), consistent with favorable outcomes reported for TLS-enriched breast tumors~\cite{narvaez2024tls,rochefort2025tls}. Kaplan--Meier stratification on the Cox linear predictor with a maximally-selected cut yielded HIGH-vs-LOW hazard ratio $\mathrm{HR}=2.06$ ($95\%$~CI $1.44$--$2.94$; unadjusted log-rank $P=4.85\!\times\!10^{-5}$; cut-adjusted $P=9.95\!\times\!10^{-3}$ from $B=200$ label permutations; \Figref{\ref{fig:sword}f}).

We finally characterized the spatial relationships between niches alongside their individual abundance. For each BRCA slide, MESA~\cite{mesa2024} divided the tissue into a $20\times20$ grid, identified diversity hotspots by local Moran's~$I$ on the Shannon diversity of niche composition, and recorded for each niche pair the fraction of hotspot cells containing both niches (\textbf{Methods}; \Figref{\ref{fig:sword}g}). In a representative grade~3, high-risk slide, hotspot cells contained mixtures of proliferating-tumor (N4), TLS/IFN-$\gamma$ (N5), EMT-associated (N3) and ESCA-squamous-like (N15) states, whereas low-diversity regions were dominated by a single niche (\Figref{\ref{fig:sword}g}, i--v). Averaged across slides, co-occurrence of the proliferating-tumor niche N4 with the EMT-associated niche N3 rose from $0.01$ in grade~1 to $0.14$ in grade~3 slides, whereas co-occurrence of the adipose-normal niche N10 with the luminal-secretory niche N6 fell from $0.28$ to $0.14$. In the risk analysis, N5 co-occurred with N10 more often in low-risk than in high-risk slides ($0.09$ versus $0.04$), while N4 co-occurred more often with the luminal+neural niche N1 in high-risk slides ($0.14$ versus $0.03$).

\begin{center}
  \centering
  \includegraphics[width=165.1mm]{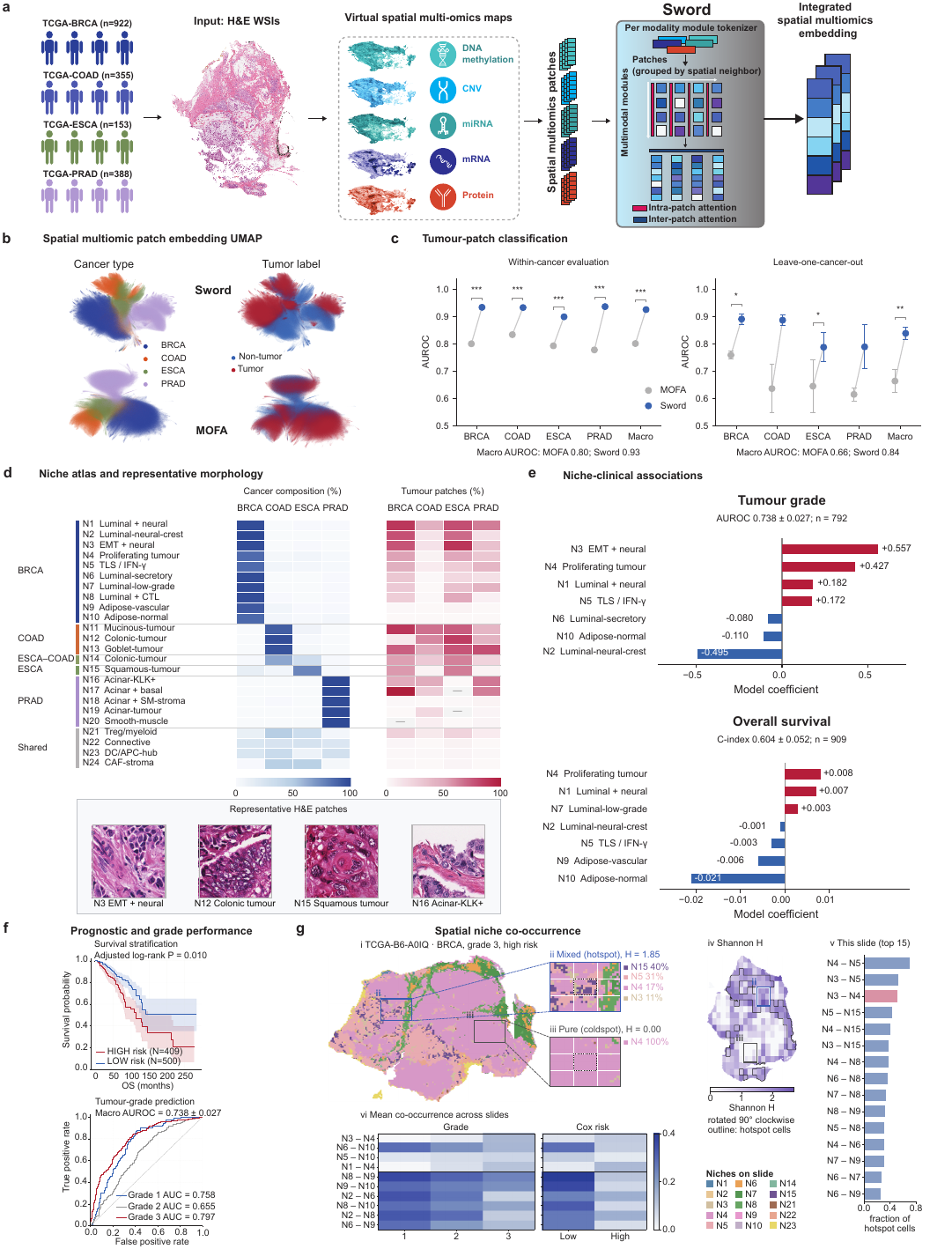}
\end{center}
\wholefigurecaption{fig:sword}{\textbf{Biological discovery from predicted spatial multi-omics.} \textbf{a}, Predicted patch-level multi-omics (RNA, DNA methylation, CNV, microRNA and CODEX protein) from breast (BRCA), colon (COAD), esophageal (ESCA) and prostate (PRAD) cancers are integrated by Sword, a tabular-attention transformer trained by masked-feature reconstruction over $72$ per-modality module tokens and spatial neighborhoods of an anchor patch and its $63$ nearest neighbors ($K=64$ patches; Methods). \textbf{b}, Joint UMAP embeddings colored by cancer type and tumor state for Sword ($L=15$) and MOFA ($L=15$; MOFAFLEX fitted on the same $20.5$~M patches). \textbf{c}, Patch-level tumor-state AUROC for Sword and MOFA factors fed to an $L_2$-penalized logistic regression, evaluated within each represented cancer by five-fold stratified cross-validation over patches and, for the leave-one-cancer-out (LOCO) protocol, on the held-out cancer after training on each of the three eligible training-cancer pairs. Points and error bars show the mean $\pm$ s.d. across the five within-cancer patch-level folds and across the three LOCO training pairs, respectively; because each within-cancer fold contains $0.4$--$2.0$~M patches, fold-to-fold variation is very small. Sword and MOFA are compared using two-sided paired $t$-tests on the matched per-fold AUROCs; significance is rendered as ${}^{*}P<0.05$, ${}^{**}P<0.01$ and ${}^{***}P<0.001$ (raw). \textbf{d}, Cancer-of-origin composition and tumor-label fraction of the $24$ inferred niches, obtained by GPU-accelerated $k$-means at $k=24$ on the $20.5$~M-patch factor matrix and named from their top-effect one-versus-rest Welch $t$-test signatures across RNA, methylation, CNV, microRNA and CODEX (two-sided; BH-FDR $<0.05$; Cohen's $d>0.5$; Methods). Representative H\&E patches ($224\times224$ pixels at $0.5~\mu$m per pixel) are those closest to the niche centroid in Sword embedding space, taking at most one patch per patient (Methods). \textbf{e}, Per-niche coefficients from a multinomial $L_1$-penalized logistic regression of Nottingham grade (top) and an elastic-net Cox proportional-hazards model of overall survival (bottom), both fitted on the fourteen BRCA-relevant per-patient niche-fraction vectors and evaluated by five-fold cross-validation (Methods). Grade bars show the difference between the grade~3 and grade~1 coefficients (positive, toward grade~3); only niches with a non-zero coefficient are shown. \textbf{f}, Kaplan--Meier stratification of overall survival by the Cox linear predictor with a maximally-selected risk-score threshold (top), and one-versus-rest ROC curves for tumor grade computed on concatenated out-of-fold probabilities (bottom); the log-rank $P$ value is corrected for threshold-search bias by $B=200$ label permutations, and the hazard ratio is estimated from a binary high-vs-low Cox model. \textbf{g}, Spatial niche co-occurrence computed with MESA~\cite{mesa2024} (\textbf{Methods}). (i) Niche map of a representative BRCA slide (TCGA-B6-A0IQ; grade~3, high Cox risk) with two fields of view, each spanning $3\times3$ cells of the slide's $20\times20$ MESA grid. (ii, iii) Zoomed fields of view centred on a diversity-hotspot cell (mixed) and a low-diversity coldspot cell in which one niche accounts for $\ge80\%$ of patches (pure); dotted squares mark the centre cell, whose niche percentages and Shannon diversity $H$ are listed. (iv) Shannon diversity of each grid cell projected onto the slide (rotated $90^\circ$ clockwise); outlined cells are diversity hotspots (local Moran's~$I$, high--high, permutation $P<0.05$). (v) Co-occurrence of the slide's top 15 niche pairs, defined as the fraction of its hotspot cells containing at least one patch of each niche; the pair cited in the text is highlighted. (vi) Mean per-slide co-occurrence by Nottingham grade (grade~1--3: $83$, $384$ and $324$ slides) and by Cox-risk group (low, $506$; high, $415$ slides); pairs above the line are those described in the text, and pairs below it are the six with the largest between-group differences. Pairs outside a slide's top 15 contribute zero to the mean. Values are descriptive; no inferential test was applied to the group differences. All niche names summarize the dominant predicted molecular programs and are hypotheses for experimental validation.}

\FloatBarrier

\subsection*{Sword identifies niche composition differences associated with CNV burden}

Chromosomal instability is associated with tumor progression~\cite{mennie2025cin}. We therefore related niche composition to copy-number burden measured in TCGA. Because predicted CNV also contributed to niche assignment, this analysis tests cross-layer associations and is not a fully independent validation of niche identity.

For each patient, copy-number burden was independently derived from measured TCGA CNV profiles as the mean absolute gene-level CNV log-ratio across the $4{,}033$ TCGA GISTIC~\cite{mermel2011gistic,goldman2020xena} ground-truth features (\textbf{Methods}). Patients were ranked within each cohort and divided into burden deciles, after which the mean tumor-patch niche-fraction vector was calculated for every bin (\Figref{\ref{fig:sword_cnv}}, left column; \textbf{Methods}). The primary spatial trajectories were evaluated in BRCA and PRAD, with corresponding analyses in colon and esophageal cancers presented in \EDFigref{\ref{fig:ext7}}.

In BRCA, higher-burden bins showed increasing EMT-associated and proliferating-tumor fractions, while luminal-secretory and TLS/IFN-$\gamma$ fractions declined (\Figref{\ref{fig:sword_cnv}}, left column). The shift toward EMT-associated and proliferative states is consistent with CIN-linked de-differentiation~\cite{mennie2025cin}; the declining TLS/IFN-$\gamma$ fraction shows that immune-rich states did not follow the same burden relationship. In PRAD, the acinar-KLK$^+$ fraction increased with burden, whereas acinar-basal and acinar-tumor fractions decreased. Kallikrein-family transcripts~\cite{fuhrmanluck2014klk}, including \textit{KLK2}, \textit{KLK3} and \textit{KLK4}, identify prostate epithelial programs, so this pattern reflects redistribution among acinar states rather than a uniform increase in all tumor-associated niches. Representative low-, intermediate- and high-burden slides showed corresponding spatial patterns (\Figref{\ref{fig:sword_cnv}}, right columns). These cross-sectional associations describe niche composition along a CNV-burden axis, rather than longitudinal changes within a patient. Additional niche and CNV-burden visualizations across colon and esophageal cancers are shown in \EDFigref{\ref{fig:ext7}}.

\clearpage
\begin{center}
  \centering
  \includegraphics[width=165.1mm]{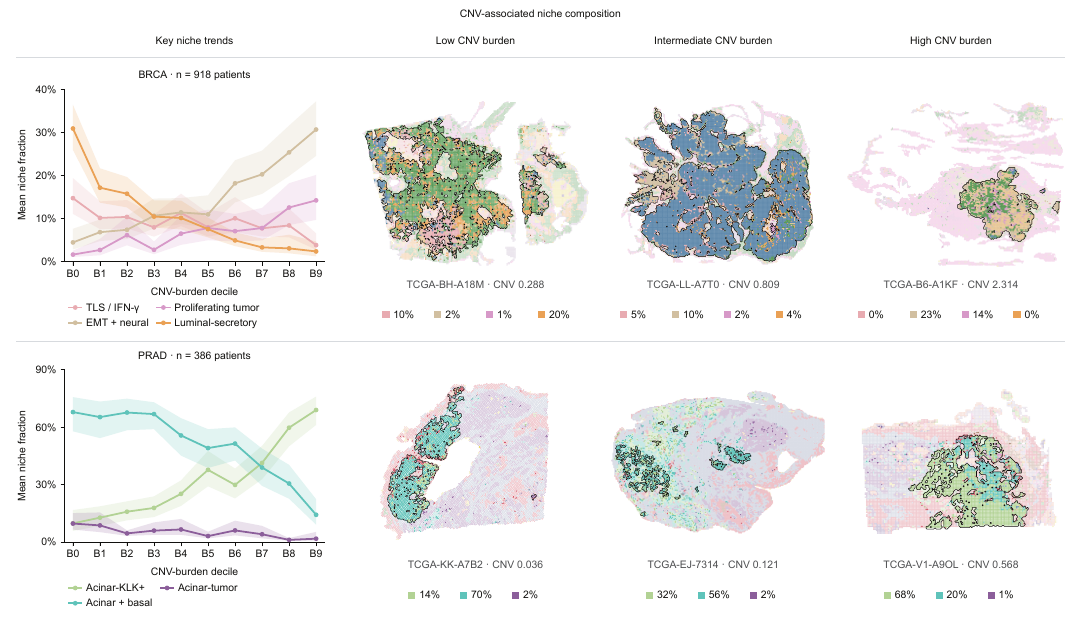}
\end{center}
\wholefigurecaption{fig:sword_cnv}{\textbf{Sword niche composition across measured CNV burden.} Top row, BRCA; bottom row, PRAD. Left column, mean tumor-patch niche fractions across per-patient CNV-burden deciles for breast (BRCA; $n=918$ patients) and prostate (PRAD; $n=386$ patients) cancer. Shaded bands show patient-level 95\% bias-corrected and accelerated (BCa) bootstrap confidence intervals of each decile mean ($10{,}000$ resamples of patients within the decile); they are pointwise intervals for the decile means, not the spread of patient values (Methods). Per-patient CNV burden is the mean absolute gene-level CNV log-ratio across the $4{,}033$ TCGA GISTIC~\cite{mermel2011gistic,goldman2020xena} ground-truth features and is used as a scalar proxy for genomic instability (Methods). Patients with fewer than ten tumor patches or without gene-level CNV records were excluded. Niches are named from their top-effect one-versus-rest Welch $t$-test signatures across RNA, DNA methylation, CNV, microRNA and CODEX protein (two-sided; BH-FDR $<0.05$; Cohen's $d>0.5$; consistent with \Figref{\ref{fig:sword}d}). Curves show niches selected for interpretation from those whose mean fraction differs by more than $0.05$ between the first and tenth burden deciles; the selection is descriptive, not every niche exceeding this threshold is shown, and no formal significance testing is performed on the decile trajectories. Right columns, representative low-, intermediate- and high-CNV-burden slides for BRCA and PRAD. Among patients with at least $300$ tumor patches, burden groups were defined as the bottom 20\%, the 40th--60th percentile and the top 20\% of per-patient CNV burden. In each group, the patient whose tumor-patch fractions of the selected niches in the left column were closest (Euclidean distance) to the group mean was selected, and that patient's slide with the most patches is shown. Maps display all patches of the slide, with non-tumor patches shown lighter; black outlines mark pathologist-annotated tumor regions. The listed percentages are the fractions of the slide's tumor patches assigned to each selected niche, computed in the same way as the tumor-only fractions in the left column. The $|\mathrm{CNV}|$ value printed below each map is the displayed patient's own CNV burden $B_i$; per-patient burdens and decile assignments are provided as Source Data. The CNV-burden ranking is derived from TCGA GISTIC ground-truth values, whereas the underlying niche assignments and spatial maps are derived from Paladin-predicted molecular profiles and inherit the corresponding prediction uncertainty; the cross-sectional patterns define hypotheses for evaluation with directly measured spatial multi-omics and longitudinal samples.}

\FloatBarrier

\section*{Discussion}

Prognostic and predictive molecular markers are usually defined in molecularly profiled research cohorts, whereas most clinical cohorts with long follow-up have only H\&E slides. Paladin allows such markers to be estimated from routine histology as spatially aligned molecular profiles. Survival models trained on these profiles in TCGA transferred to ten independent cohorts: pretraining raised the pooled Paladin-omics C-index from 0.627 to 0.663 ($P=0.003$), whereas the same procedure gave no gain for matched H\&E features (0.614 to 0.611; $P=0.823$); the difference in pretraining gains was 0.039 (95\% CI, 0.007--0.071; $P=0.017$), and a single mRNA model showed a similar difference. Because the two inputs shared histology features, aggregation models and pretraining data, the result suggests that expressing image information as molecular programs makes risk learned in one population easier to carry to another. The virtual profiles add no new measurement from the target patient: under H\&E-only inference, Paladin reorganizes what is already in the image using molecular supervision acquired during development. Whether this holds in other clinical settings has to be tested directly.

The transferred risk carried recognizable prognostic biology. Survival associations of virtual RNA programs agreed with those of measured RNA. In new cohorts, risk groups defined before any cohort-specific fitting differed along established prognostic axes, with immune markers on the low-risk side and regulatory and genomic alterations on the high-risk side, and pretraining made these marker differences more consistent across cohorts, especially for immune RNA and lymphoid proteins. Because the risk groups and the markers both come from the virtual profiles, these comparisons describe the model and do not validate it; the measured-RNA comparison is the independent check. Spatial maps then show where the relevant programs sit in tissue, which can guide the choice of regions for follow-up assays.

Predictive markers must also hold in patients treated outside the cohort in which they were found. Response models trained in one treated cohort were therefore applied unchanged to another, within a therapy (anti-HER2) or across cancer types and response definitions (checkpoint blockade). Paladin-omics AUROCs were higher than those of the matched H\&E models in all four settings, although cohorts of this size cannot establish a difference. Response was associated with cytotoxic expression, B-cell programs, CXCL9 and epithelial CD8--FoxP3 balance, in line with prior checkpoint-blockade studies~\cite{tumeh2014pd1,cabrita2020tls,helmink2020tls}. These associations do not show which signals the classifiers used, and they do not predict benefit from one treatment over another. Larger, therapy-specific cohorts are needed to evaluate these features alongside established clinical and molecular predictors.

Clinical prediction and biomarker discovery from virtual omics have been shown before. HEX~\cite{li2026ai} linked virtual spatial proteins to lung-cancer outcomes and interpretable tissue patterns, Path2Space~\cite{shulman2026path2space} used virtual RNA for breast-cancer subgroups and treatment-response biomarkers, and GigaTIME~\cite{valanarasu2026multimodal} analyzed protein combinations and clinical associations at population scale. Paladin adds several molecular layers in shared tissue coordinates, a cross-omics hierarchy trained with both bulk and spatial supervision from PanTissue-18K, and a controlled test of whether these layers improve survival transfer. More layers or higher reconstruction accuracy do not by themselves establish clinical value; that has to be measured in independent patients, as done here.

The hierarchy can also use an assay when one is available. In a DBiT+ specimen, measured spatial RNA improved protein reconstruction over H\&E-only prediction (mean PCC, 0.313 versus 0.262; $P=0.022$), although a single specimen does not establish clinical utility. For CNV, a layer trained only with bulk labels, predicted burden was higher in malignant than in non-malignant regions in three of four cancers, and selected signed gene maps matched the measured bulk alteration direction. Direct spatial copy-number measurements are needed to confirm region-level accuracy.

Sword addresses the complementary question of which jointly defined molecular tissue states distinguish patients. Across 20.5 million patches from four cancers, it identified 24 recurrent niches with signatures spanning RNA, methylation, CNV, miRNA and protein. Proliferative tumor, TLS-associated immune and normal-adjacent stromal states linked these signatures to recognizable tissue compartments. Their fractions were associated with Nottingham grade and survival (high-versus-low-risk HR 2.06, 95\% CI 1.44--2.94; threshold-adjusted $P=0.00995$). Co-occurrence analysis described additional spatial relationships, including proliferative-tumor/EMT pairing in high-grade tissue and TLS/stromal pairing in low-risk tissue, without establishing added predictive value beyond niche abundance. Composition differences across measured CNV burden related these tissue states to genomic variation. Because predicted CNV contributed to niche construction and the samples were cross-sectional, these associations are neither fully independent validation nor observed longitudinal progression. The resulting combinations of molecular states and spatial relationships provide candidates for confirmatory assays and subsequent evaluation alongside established biomarkers.

This study has several limitations. The differential pretraining benefit was estimated from ten cohorts of moderate size and varied between them. Pretraining gains were directionally consistent across all five molecular layers and largest for mRNA; larger cohorts will help resolve the contribution of each layer. The separate contributions of molecular coverage and spatial organization also require targeted ablations, and clinical value beyond established patient covariates and validated molecular assays requires further evaluation. Molecular accuracy is uneven across targets, and layers trained with bulk supervision lack direct spatial validation for many readouts. All maps resolve tissue patches rather than individual cells and inherit uncertainty from a frozen pathology encoder and the learned molecular predictors. Treatment cohorts were small and differed in endpoint definition, and response associations among treated patients do not establish treatment-specific benefit. The immediate role of Paladin and Sword is therefore retrospective clinical modeling and prioritization of molecular and spatial hypotheses. Prospective evaluation and confirmatory assays are required before use for treatment selection; virtual profiles should complement, not replace, validated clinical measurements.

In summary, Paladin makes molecular markers defined in profiled research cohorts measurable in clinical cohorts that have only H\&E slides. Survival risk learned from these markers in TCGA carried over to independent cohorts better than risk learned from image features alone, and the transferred risk groups retained recognizable immune and genomic differences; in preliminary analyses, response models also transferred between treated cohorts. Because the inferred profiles are spatially aligned, the same slides can be used to locate candidate tissue niches. Archival slide collections can thus serve as \textbf{virtual populations for spatial multi-omics}, in which molecular markers are discovered and tested before prospective evaluation in treatment-defined cohorts.

\section*{Methods}

\subsection*{Data sources and cohort partitioning}
\textbf{PanTissue-18K} comprised four histology-paired molecular resources used for model development and validation: TCGA bulk multi-omics, HEST spatial transcriptomics, the ENABLE CODEX atlas and ORION-CRC multiplexed immunofluorescence. The HEST v1.1 development set contained 502 slides from 418 donors, while the compendium included 8,741 TCGA patients, 9,336 ENABLE CODEX tissue cores from 6,502 patients and 40 ORION-CRC cases. Patient-, donor- or specimen-disjoint partitions assigned 6,992 TCGA patients, 396 HEST v1.1 slides, 7,064 ENABLE CODEX cores and 40 ORION-CRC cases to model development; internal evaluation used 1,749 TCGA patients, 106 HEST v1.1 slides and 2,272 ENABLE CODEX cores. Applying the same filters to the HEST v1.3 additions yielded 40 slides absent from v1.1 across eight organ groups for external spatial-transcriptomic evaluation. Nine independent CPTAC cohorts supported molecular-prediction evaluation. Downstream clinical evaluation used five CPTAC survival cohorts, CancerScout, HANCOCK, TransNEO, IMPRESS, MISSONI and a treatment-specific subset of the held-out ENABLE CODEX partition. Detailed cohort inclusion criteria and sample inventories are provided in Supplementary Methods and Supplementary Tables.

Public human datasets were analyzed under the governance and consent procedures of their source studies. ENABLE CODEX sample collection and ethics oversight followed the procedures reported for ROSIE~\cite{wu2025rosie}. The University of Pennsylvania Human Research Protection Program determined that the secondary analysis of de-identified data did not constitute human subjects research. The study team had no access to patient identifiers or re-identification keys and could not readily ascertain participant identities. Accordingly, IRB approval and additional informed consent were not required for the analyses reported here.

\subsection*{Molecular target construction and normalization}
Paladin predicted fixed panels of 3,525 variant-allele-frequency (VAF), 7,387 DNA-methylation, 4,033 copy-number, 743 microRNA, 4,048 messenger-RNA and 73 protein features. Bulk feature ranking, panel construction and normalization parameters were estimated using only the 6,992-patient TCGA training partition and then frozen. The mRNA and CNV panels combined the 3,000 highest-variance features measured before normalization with measurable OncoKB cancer genes~\cite{chakravarty2017oncokb}; the methylation panel combined the 6,000 most variable CpG probes with promoter probes mapping to measurable OncoKB genes. All retained microRNAs were used. VAF targets combined the 3,000 most frequently mutated genes after predefined passenger-gene exclusion with OncoKB genes mutated in at least 50 patients. The protein panel was the harmonized 73-marker union across ENABLE CODEX panels. Missing targets were masked rather than imputed. Exact thresholds, annotations and feature lists are given in Supplementary Methods.

\subsection*{Assay-specific preprocessing}
For HEST, records were retained when the metadata identified a human sample with paired H\&E and measured spatial mRNA, at least one measured gene symbol overlapped the fixed 4,048-gene mRNA panel and the organ mapped to the TCGA tissue vocabulary. HEST v1.1 supplied the released $224\times224$ H\&E patches and donor-disjoint training and internal-validation partitions. Applying the same filters to the HEST v1.3 additions yielded 40 slides absent from v1.1 across eight organ groups and reserved for external evaluation. For CODEX/mIF, ENABLE CODEX and ORION-CRC images were registered to H\&E and divided into aligned $112\,\mu$m tissue patches; marker intensities were harmonized to the fixed 0--255 scale, with unavailable markers masked. TCGA bulk layers were harmonized at patient level. mRNA and microRNA were transformed with $\log_2(x+1)$ and globally standardized using training-partition statistics; methylation beta values were converted to M-values. Copy number was gene-wise scaled by the training-partition standard deviation without mean centering, so zero remained copy-neutral and positive or negative values indicated gain or loss. VAF was the maximum alternate-allele fraction among qualifying nonsynonymous variants. Full acquisition, registration, tissue masking, normalization and barcode-matching procedures are provided in Supplementary Methods.

\subsection*{Histology representation}
Histology patching followed the spatial resolution of each source. TCGA and CPTAC whole-slide images were tessellated into non-overlapping $256\times256$-pixel patches at 20$\times$ magnification (approximately $0.5\,\mu$m per pixel) and resized to $224\times224$ before encoding. The larger crop provided a wider field of view when the number of sampled patches was fixed. HEST used the released $224\times224$ patches, each covering approximately $112\,\mu$m, whereas the spatial-proteomics pipelines used $224\times224$ windows aligned to $112\,\mu$m tissue boxes. Patch representations were extracted with pathology foundation models~\cite{hoptimus0,chen2024uni,vorontsov2024virchow}. Backbone ablations evaluated H-optimus-0, UNI2 and Virchow; H-optimus-0 was selected and fixed for the reported Paladin model, yielding a $1{,}536$-dimensional representation after its prescribed image normalization. For each center patch, the mean embedding of its eight nearest spatial neighbors was concatenated with the center embedding to form a $3{,}072$-dimensional context vector.

\subsection*{The Paladin model}
Paladin predicts molecular layers in the fixed order VAF, DNA methylation, CNV, microRNA, messenger RNA and protein, with output dimensions 3,525, 7,387, 4,033, 743, 4,048 and 73, respectively. Each target receives a direct morphology branch ($3{,}072\rightarrow1{,}024\rightarrow$ target, with LeakyReLU) and all permitted upstream molecular branches. Each source--target branch is an image-conditioned mixture of four rank-128 low-rank experts. A softmax gate of temperature 1 reads the histology vector, and a separate scalar source gate, initialized at zero and constrained by a hyperbolic tangent, controls the contribution of that source. Because bulk RNA and spot-level spatial-transcriptomic measurements have distinct sampling distributions, a dedicated rank-128 adapter was attached to the RNA layer to align spatial inputs with the shared RNA representation. Its source gate was initialized at zero and learned jointly, allowing the spatial branch to contribute progressively; the resulting RNA state was then passed to the downstream protein branch. Patch-level outputs constitute spatial maps, whereas slide-level bulk outputs are obtained by averaging patch predictions. The Paladin cross-omics modules contain 98,416,589 parameters.

For the bulk architecture ablation, the direct MLP baseline retained the same H-optimus-0 representations but replaced the directed cross-omics hierarchy with independent prediction heads.

\subsection*{Multimodal training}
The cross-omics modules were initialized from scratch and trained jointly across tissues and modalities. Each batch contained two bulk records, one CODEX/mIF tissue core and one HEST slide. Random sampling provided 4,096 H\&E patch features for each bulk record, 128 spatial-proteomics patches for the CODEX/mIF core and 256 spatial-transcriptomics spots for the HEST slide. Bulk and spatial targets used masked losses; spatial targets additionally used a cosine term on the raw values, whereas the $\log_2(1+\max(x,0))$ transform was applied only within the mean-squared-error term. Adam optimization used a base learning rate of $10^{-4}$, zero weight decay and cosine decay over 50,000 iterations. Training used float16 automatic mixed precision on one CUDA device. All reported Paladin and comparator results use the corresponding final models. Complete loss definitions and optimization settings are provided in Supplementary Methods.

\subsection*{Spatial-proteomics evaluation}
Spatial-proteomics evaluation used the fixed 73-marker vocabulary and specimen-disjoint ENABLE CODEX partitions defined above. Following the ROSIE evaluation procedure~\cite{wu2025rosie}, Pearson correlation was calculated within each tissue core to quantify spatial agreement between predicted and measured marker intensities. Internal comparisons used nine markers shared by Paladin, GigaTIME and MIPHEI across 2,272 cores. External comparisons used method-specific marker intersections, including the independent UPenn Breast cohort of 24 patients and 58 registered tissue-microarray cores. Acquisition, registration, patch construction, intensity harmonization and complete-case rules are detailed in Supplementary Methods.

\subsection*{Spatial-transcriptomics evaluation}
HEST evaluation used the donor-disjoint partitions and fixed 4,048-gene mRNA vocabulary defined above. Released $224\times224$ H\&E patches represented approximately $112\,\mu$m fields of view. Following the HEST evaluation protocol~\cite{jaume2024hest}, PCC was calculated per organ and gene over pooled spots after applying the prescribed $\log_2(1+\max(x,0))$ transform, without library-size normalization. Organ-specific 100-HVG panels were selected from the 396-slide training partition and frozen before evaluation. Trainable comparators used the same partition, whereas published spatial foundation models were evaluated on their available external overlaps. Confidence intervals, paired contrasts and complete-case rules are detailed in Supplementary Methods.

Measured counts were barcode-matched to the fixed mRNA vocabulary, with unavailable genes masked. The primary comparison used trainable H\&E-to-ST models fitted on the same HEST partition and published spatial foundation models evaluated on matched external overlaps. Cell-composition concordance was assessed with Starfysh~\cite{he2025starfysh} using fixed organ-aware marker signatures. Detailed comparator settings, confidence intervals, paired tests and cell-composition scoring are provided in Supplementary Methods.

\subsection*{Bulk multi-omics evaluation}
Bulk evaluation used the patient-disjoint TCGA partitions and fixed molecular panels defined above. Predictions from multiple diagnostic slides were averaged at patient level before per-cancer, per-feature PCC scoring. The 100-feature benchmark used cancer- and modality-specific panels selected from the TCGA training partition; the complete-feature analysis retained all evaluable targets. Path2Omics and DeepPT were evaluated on the same held-out TCGA patients and target panels. External validation applied the frozen TCGA-trained models to nine disease-matched CPTAC cohorts~\cite{edwards2015cptac}. Clinical-gene-panel construction, target availability, cohort matching and normalization details are provided in Supplementary Methods.

\subsection*{Pathology annotation and derivation of tumor-state labels}
Whole-slide H\&E images from TCGA-BRCA, TCGA-COAD, TCGA-ESCA and TCGA-PRAD were reviewed in TissueLab~\cite{li2025tissuelab} and VISTA-PATH~\cite{liang2026vista-path}. Eight pathologists contributed annotations, with each slide reviewed by one pathologist. Reviewers had no access to molecular measurements, clinical outcomes or model predictions. During review, non-overlapping $256\times256$-pixel tissue patches were assigned histologic categories, including tumor, epithelium, lymphocytes and other tissue components. Any patch containing identifiable tumor cells was classified as tumor. These multicategory annotations were then converted to binary tumor-state labels for spatial CNV validation and Sword analyses. Neither the original annotations nor the derived binary labels were provided to Paladin during training.

\subsection*{Spatial copy-number validation}
Each patch was scored by its predicted copy-number burden (the mean absolute predicted copy-number value over the evaluated genes) and compared with independent tumor annotations. For every slide containing both classes, the analysis calculated the mean burden in tumor and non-tumor patches, their ratio and the Spearman correlation between slide-level class means. Signed driver-gene predictions were displayed separately from the unsigned burden. The analysis included breast, colon, prostate and esophageal cancers; the model received neither patch-level copy-number values nor tumor masks during training.

\subsection*{Downstream clinical modeling}
The frozen Paladin model inferred patch-level DNA methylation, CNV, microRNA, mRNA and protein for every eligible patient. All slides of a patient formed one bag. Separate gated-attention ABMIL models~\cite{ilse2018abmil} aggregated each molecular layer or the frozen 1,536-dimensional H-optimus-0 patch features. Models shared a 512-dimensional embedding, 256-dimensional attention layer, dropout of 0.25 and matched patient splits. Paladin-omics was the unweighted mean of the five modality-specific percentile ranks. Models used AdamW with learning rate and weight decay both $10^{-4}$, Cox partial-likelihood loss for survival and class-weighted binary cross-entropy for classification.

For survival pretraining, eligible TCGA projects contained at least 20 patients and five deaths. The resulting 32-project set comprised 9,490 patients, 2,830 deaths and 11,597 diagnostic slides and was assembled independently of the upstream PanTissue-18K partitions, so it included patients whose bulk profiles were used to train Paladin; all survival evaluation cohorts were external to TCGA. One model per virtual layer and one H\&E model were trained for 20 epochs. These checkpoints initialized downstream survival models, with all ABMIL weights trainable during fine-tuning. Scratch models used random initialization. Survival evaluation used five CPTAC cohorts, CancerScout and four HANCOCK sites; no TCGA patient was included in these evaluation cohorts. Treatment and CPTAC molecular-state classifiers were trained from scratch. The complete cohort selection rules, input standardization and training schedules are given in Supplementary Methods.

Nested five-fold cross-validation assigned each patient to one outer test fold and selected the model epoch using an inner validation split. Overall train/validation/test proportions were approximately 60/20/20 for CPTAC survival, CancerScout and CPTAC biomarker tasks and 64/16/20 for HANCOCK, TransNEO and MISSONI. All slides or cores of a patient stayed together. Held-out scores were converted to within-fold percentiles before concatenation across folds. Cohort-stratified pooled C-index counted comparable patient pairs only within the same cohort; task-stratified pooled AUROC counted positive--negative pairs only within the same task. The differential pretraining effect was estimated as $(C_{\mathrm{omics,FT}}-C_{\mathrm{omics,scratch}})-(C_{\mathrm{H\&E,FT}}-C_{\mathrm{H\&E,scratch}})$ on the same 10,000 within-cohort patient resamples used for the pooled C-index, with a percentile 95\% CI and a two-sided bootstrap $P$ value; single-layer models were evaluated identically. External IMPRESS and ENABLE tests applied the five source-cohort fold models without fitting to the external cohort. Scores were ranked within the external cohort and averaged over fold models, then over the five virtual layers.

Treatment evaluation used the TransNEO anti-HER2 arm~\cite{sammut2022transneo} (81 patients, including 18 PBCP patients) and external IMPRESS~\cite{huang2023impress} (62 patients) for pathological complete response versus residual disease. The TransNEO arm included patients with recorded anti-HER2 treatment and HER2-positive PBCP patients lacking released regimen records. Checkpoint-response training used 58 MISSONI patients~\cite{trahearn2025missoni} with complete/partial response versus stable/progressive disease after checkpoint blockade. Known post-treatment slides were excluded. External testing used 32 first-line-treated melanoma patients from the upstream held-out ENABLE CODEX partition, defining disease control as complete/partial response or stable disease versus progressive disease. The four-cohort immune-feature analysis retained these endpoint definitions. CPTAC classification used ten measured molecular labels, with the task-specific criteria in Supplementary Methods.

\subsection*{Clinical molecular interpretation}
Predicted and measured RNA survival analyses scored 59 programs in five CPTAC cohorts. Gene expression was standardized across genes within each patient; program scores averaged at least three available member genes. Univariable Cox models with Breslow ties estimated log hazard ratios per standard deviation of program score. Predicted- and measured-RNA models used their respective patients with available expression and survival data. Spearman correlation compared the resulting 295 program--cohort hazard estimates.

Risk-group analyses used 42 candidate markers spanning promoter methylation, chromosome-arm aneuploidy, miRNA, immune RNA programs and proteins. Marker scores were standardized across patients separately within each cohort. Zero-shot risk tertiles were defined by the TCGA-pretrained model for the marker's own layer. Scratch and fine-tuned models separately defined the tertiles for the ten-cohort consistency analysis. Two-sided Mann--Whitney tests compared the lowest and highest tertiles. BH adjustment covered all 42 markers in the pooled zero-shot analysis and all 42 markers separately within each model--cohort setting in the scratch/fine-tuned analysis. The main-figure selection criteria and all 42 markers, directions and program definitions are provided in Supplementary Methods and the source-data workbook.

Treatment immune analyses used 16 candidate features. RNA programs and miRNAs were summarized at patient level. Predicted protein maps were standardized within slide and smoothed over eight neighbors. Two-cluster $k$-means using epithelial and stromal protein markers identified epithelial compartments; this mask did not itself assign malignant status. CD8 abundance and the CD8/FoxP3 ratio were summarized within these compartments and combined across slides by patch-weighted averaging. Cohort AUROCs quantified responder-high feature levels. RNA and miRNA AUROC standard errors used the Hanley--McNeil approximation~\cite{hanley1982auc}; spatial-feature uncertainty used 1,000 patient-bootstrap resamples. Inverse-variance fixed-effect pooling combined the four cohort estimates, with normal 95\% CIs and two-sided tests against AUROC 0.5. BH adjustment covered all 16 candidate features separately within each cohort and in the pooled analysis. Score construction and the signature resources are described in Supplementary Methods.

\subsection*{Cascade validation (DBiT+)}
The directed cascade was evaluated on the DBiT+ LN\_50um human lymph-node specimen~\cite{enninful2026dbitplus}, comprising 2,145 spots with co-registered H\&E, spatial transcriptomics and multiplexed protein imaging. Each spot was represented by a $221\times221$-pixel H\&E patch at $0.5074\,\mu$m per pixel. Measured protein abundance was the raw mean intensity within the corresponding qptiff channel and patch. Accuracy was the per-marker Pearson correlation between raw predictions and raw measured intensities across spots.

The RNA-direct baseline used an evidence-audited mapping from each protein to its directly encoding gene or clone-supported gene set. Raw counts for mapped genes were summed, normalized to 10,000 total transcripts per spot, $\log_2(x+1)$-transformed and averaged over each spot and its eight nearest spatial neighbors. Thirty of the 33 protein markers had a valid RNA-direct prediction.

For Paladin, H-optimus-0 encoded each H\&E patch and the frozen final model produced the baseline protein vector. The measured-ST correction aligned 3,451 of the model's 4,048 RNA genes to raw DBiT+ counts. Counts were averaged over each spot and its 1,024 nearest neighbors and centered by the specimen-wide mean of each gene. The centered matrix was passed through Paladin's frozen RNA-to-protein mixture-of-experts branch. Its output, scaled by 4.5, was added to the baseline pre-ReLU protein vector before the final ReLU activation; the DAPI correction was fixed at zero. The primary figure used the 30 markers with valid predictions from all three routes.

\subsection*{Sword analysis}
Sword adapts tabular attention~\cite{dong2026stack} to Paladin-predicted multiplex tissue patches. Each input comprised an anchor patch and its 63 nearest neighbors, with view-specific tokenizers for RNA, DNA methylation, CNV, microRNA and protein and alternating within-patch and neighborhood attention. The representation was projected to 15 factors and trained by masked-feature and masked-view reconstruction with a sliced-Wasserstein regularizer~\cite{deshpande2018sliced}. Sword was fitted to 20.5 million patches from 1,819 BRCA, COAD, ESCA and PRAD diagnostic slides; a GPU implementation of MOFA fitted to the same patches and feature panels provided the linear comparator. Detailed tokenization, sampling, optimization, factor export and MOFAFLEX settings are provided in Supplementary Methods.

\subsection*{Patch-level tumor classification}
Both representations were evaluated on patch-level tumor-state prediction with an $L_2$-penalized logistic-regression head on the model factors $Z\in\mathbb{R}^{N_c\times L}$; Sword and MOFA used identical folds and identical hyper-parameters within each protocol.

The \emph{seen-cohort} protocol performed a $5$-fold cross-validation within each cohort, stratified by tumor label, over all patches of the cohort, and reported the mean out-of-fold ROC-AUC and its per-fold standard deviation. Folds were assigned at the patch level, so patches from the same patient can occur in both training and test folds; with $0.4$--$2.0$~M test patches per fold, the per-fold standard deviation reflects patch sampling rather than between-patient variation. The \emph{leave-one-cancer-out} (LOCO) protocol trained on two of the three non-held cohorts and tested on the entire held cohort, enumerating all three training pairs; this yielded three transfer AUROCs per held cohort and, unlike a single-run LOCO, exposed train-side domain-shift variance. Significance between the paired fold AUROCs of Sword and MOFA was assessed by a two-sided paired $t$-test.

\subsection*{Niche clustering and marker signatures}
Per-patch factor scores across all four cohorts were clustered into $K=24$ spatial niches using GPU-accelerated Lloyd $k$-means~\cite{raschka2020rapids} on the full $20.5$~M-patch matrix. The fraction of patches assigned to each niche and the tumor-label proportion per niche were recorded for every cohort, and sorted niches by dominant cohort (BRCA$\to$COAD$\to$ESCA$\to$PRAD$\to$ shared) and, within each block, by tumor proportion.

To assign biology-informed markers, every feature in every view was tested for one-versus-rest enrichment in each niche with a two-sided Welch $t$-test computed on the full patch set. Per-niche sums, sums-of-squares and one-hot indicator products were assembled into $L$-dimensional summaries by a single matrix multiplication per column chunk, so the entire signature analysis fits in GPU memory. Features with $\mathrm{FDR}<0.05$ (Benjamini--Hochberg within niche) and Cohen's $d>0.5$ defined the significant signature of a niche; top-effect markers named each niche by canonical epithelial, stromal, myeloid, lymphoid or tissue-specific programs. Niches are numbered N1--N24 in the order shown in \Figref{\ref{fig:sword}d}.

Representative H\&E patches were selected for each niche from the Sword embedding. Each niche centroid was the mean embedding of its patches, and patches were ranked by Euclidean distance to their niche centroid; the closest patches were taken, at most one per patient. For each selected patch, a $112\times112~\mu$m region centred on the Sword patch was read at full resolution from the TCGA diagnostic whole-slide image and resampled to $224\times224$ pixels ($0.5~\mu$m per pixel).

\subsection*{BRCA grade and survival modeling}
BRCA-focused analyses retained the ten BRCA-dominant and four shared niches (fourteen in total) and computed a per-patient niche-fraction vector $\boldsymbol{\pi}_i\in\Delta^{14}$ from the niche assignments of that patient's patches.

Nottingham grade was predicted with a multinomial $L_1$-penalized logistic regression evaluated by $5$-fold stratified cross-validation; the inverse regularization strength $C$ was selected by maximum mean out-of-fold macro-AUROC and per-class one-versus-rest ROC curves were constructed from concatenated out-of-fold probabilities.

Overall survival was modeled with an elastic-net Cox proportional-hazards model~\cite{simon2011glmnet} at $l_1$-ratio $0.01$ (near-ridge Cox), with the penalty strength $\alpha$ selected by $5$-fold concordance-index CV. OS status and time were taken from cBioPortal~\cite{cerami2012cbioportal}, restricted to patients with recorded survival time and event status, including censored observations.

Patients were stratified by the Cox linear predictor $r_i=\sum_k \hat\beta_k\,\tilde\pi_i^{(k)}$, where $\tilde\pi$ denotes per-cohort $z$-scored niche fractions. Kaplan--Meier curves were computed with lifelines~\cite{davidson2019lifelines}; the risk-score cut-point was chosen by \emph{maximally-selected} log-rank statistic scanning the 10th-to-90th percentile of $r$, and its $P$~value was corrected for threshold-search bias by $200$ label-permutation replicates.

\subsection*{Niche--niche spatial co-occurrence}
Spatial co-occurrence between the twenty-four niches was quantified with MESA~\cite{mesa2024} on BRCA slides with at least $300$ patches. For each slide, the bounding box of its patches was divided into a $20\times20$ grid, so grid-cell size scales with the extent of each slide (about $1.3\times0.9$~mm for the slide shown in \Figref{\ref{fig:sword}g}). For each grid cell, the Shannon diversity of the niche labels of its patches was computed. Diversity hotspots were identified by local Moran's~$I$~\cite{anselin1995local} on the $20\times20$ diversity grid (queen contiguity, row-standardized weights, $999$ permutations, permutation $P<0.05$, high--high quadrant); low--low cells were coldspots.

For each niche pair, the slide-level co-occurrence was the fraction of the slide's hotspot cells that contained at least one patch of each of the two niches. Following MESA, only the $15$ pairs with the highest co-occurrence were retained per slide, and the remaining pairs were set to zero. Slide-level values were averaged within each Nottingham grade (grade~1--3: $83$, $384$ and $324$ slides) and, in a parallel analysis, within Cox-risk groups (low, $506$; high, $415$ slides; split at the maximally-selected cut on $r$). Group differences are reported descriptively, without inferential testing. \Figref{\ref{fig:sword}g}vi shows the four pairs described in the text and the six pairs with the largest difference between grade~1 and grade~3 or between risk groups.

The representative slide in \Figref{\ref{fig:sword}g} was chosen from grade~3, high-risk slides whose hotspots contained the N3--N4 pair, taking the $25$ slides with the highest N3--N4 co-occurrence and selecting the one with the most pure coldspot cells (defined below). For this slide, all steps were recomputed with the same settings, and the resulting co-occurrence values matched the stored per-slide values exactly. The mixed field of view was centred on the hotspot cell with the most hotspot neighbours, with ties broken by higher diversity. The pure field of view was centred on the coldspot tissue cell with the most patches among those in which one niche accounted for at least $80\%$ of patches.

\subsection*{Niche composition across per-patient CNV burden}
Per-patient copy-number burden was defined as the mean absolute gene-level CNV log-ratio taken directly from the TCGA GISTIC ground-truth calls on the $4{,}033$ Paladin CNV panel genes~\cite{mermel2011gistic,goldman2020xena},
\begin{center}$\displaystyle
B_i \;=\; \frac{1}{G}\sum_{g=1}^{G} \big|\mathrm{CNV}_{i,g}\big|,
$\end{center}
which was treated as a scalar proxy for genomic instability. Patients with fewer than ten tumor patches or without gene-level CNV records were excluded before binning, leaving $918$ BRCA, $353$ COAD, $153$ ESCA and $386$ PRAD patients.
Within each cohort, these patients were assigned to ten equal-frequency deciles of $B_i$ (B0, lowest, to B9, highest; \texttt{pandas.qcut}). The cut points were the empirical 10th, 20th, \ldots, 90th percentiles of $B_i$ within that cohort, with linear interpolation between neighbouring patients.
Intervals were right-closed, and B0 also contained the minimum, so a patient whose burden equalled a cut point was assigned to the lower decile. No two patients had identical $B_i$, and no deciles were merged.
Each decile therefore contained $91$--$92$ (BRCA), $35$--$36$ (COAD), $15$--$16$ (ESCA) or $38$--$39$ (PRAD) patients. Decile cut points, patient counts and median burdens are listed in \SuppTabref{\ref{tab:cnv_deciles}}; per-patient burdens and decile assignments are provided as Source Data.
Because deciles are ranks within a cohort, the same decile index corresponds to different absolute burdens across cancer types; for example, the PRAD top decile (B9) begins at $B_i=0.50$, which lies in BRCA decile B3.
For each patient~$i$, niche proportions were computed from tumor patches only (pathologist tumor label; Methods), pooled across all of that patient's slides: $\pi_i^{(k)}=n_{i,k}^{\mathrm{tumor}}/n_i^{\mathrm{tumor}}$. Here $n_{i,k}^{\mathrm{tumor}}$ is the number of patient~$i$'s tumor patches assigned to niche~$k$, and $n_i^{\mathrm{tumor}}$ is the total number of that patient's tumor patches. Non-tumor patches do not contribute to \Figref{\ref{fig:sword_cnv}} (left column) or \EDFigref{\ref{fig:ext7}b}. The decile composition $\bar{\boldsymbol\pi}_b$ is the unweighted mean of $\boldsymbol\pi_i$ over the patients in decile~$b$, so each patient contributes equally regardless of patch count.
Line plots connect the observed decile means without smoothing. Shaded bands show patient-level 95\% bias-corrected and accelerated (BCa) bootstrap confidence intervals of the decile means. Decile assignments were held fixed; within each decile, patients were resampled with replacement $10{,}000$ times, drawing the same number of patients as in the decile, and the unweighted mean of $\pi_i^{(k)}$ was recomputed for each resample. Two-sided 95\% intervals were obtained with BCa correction for bias and skewness. The bands describe uncertainty in each decile mean rather than the spread of patient proportions. They are pointwise rather than simultaneous across deciles and do not include uncertainty in the decile boundaries. Curves show niches selected for interpretation from those whose mean fraction changed by more than $0.05$ between the lowest and highest deciles ($|\bar\pi^{(k)}_{9}-\bar\pi^{(k)}_{0}|>0.05$). This selection is descriptive: not every niche exceeding the threshold is shown, and no formal test was applied to the decile trajectories.

Representative slides (\Figref{\ref{fig:sword_cnv}} (right columns)) were chosen from patients with at least $300$ tumor patches; this yields $898$ BRCA and $356$ PRAD patients.
Three burden groups were defined within each cohort: the bottom 20\%, the 40th--60th percentile and the top 20\% of $B_i$.
In each group, the patient whose tumor-patch proportions $\pi_i^{(k)}$ of the selected niches were closest (Euclidean distance) to the group mean of those proportions was selected. That patient's slide with the most patches was displayed.
The spatial maps show all patches of the slide, with non-tumor patches drawn lighter; the tumor region is outlined along the boundary of pathologist-labelled tumor patches, omitting tumor islands of fewer than ten patches from the outline only. The listed percentages are tumor-only proportions on the displayed slide, $n_{s,k}^{\mathrm{tumor}}/n_s^{\mathrm{tumor}}$, where $n_{s,k}^{\mathrm{tumor}}$ is the number of tumor patches on slide~$s$ assigned to niche~$k$ and $n_s^{\mathrm{tumor}}$ is the number of tumor patches on the slide. Each displayed patient had a single slide, so these equal the patient-level proportions $\pi_i^{(k)}$ used in the left-column curves.
The burden value printed below each map is the displayed patient's own $B_i$.

\subsection*{Software and hardware}
Sword was implemented in PyTorch~\cite{paszke2019pytorch}~2.5 with xFormers~\cite{xformers2022} attention kernels and trained on four NVIDIA H200 GPUs (DDP, bfloat16). MOFAFLEX~\cite{bredikhin2024mofaflex} provided the linear-factor baseline. Downstream analyses used scikit-learn~\cite{pedregosa2011scikit} for logistic regression and cross-validation; scikit-survival~\cite{polsterl2020sksurv} for the elastic-net Cox model; lifelines~\cite{davidson2019lifelines} for Kaplan--Meier and log-rank tests; cuML~\cite{raschka2020rapids} for GPU $k$-means and UMAP~\cite{mcinnes2018umap}; and MESA-py~\cite{mesa2024} for diversity-hotspot analysis and circos rendering.

\subsection*{Statistical Analysis}
All tests were two-sided unless stated otherwise. Method comparisons evaluated the same samples (cores, spots, patients or cancer-type--feature pairs) under each method and were therefore analyzed with paired tests; each patient contributed once to each analysis, with all slides or cores of a patient pooled. Outcome models used histology-derived inputs only, and no clinical covariates were included. Benchmark contrasts used matched units (organ--gene pairs, organ groups, core--marker pairs or patients), as defined for each analysis; these units and their sample sizes are reported in the corresponding legends and supplementary tables. Confidence intervals were estimated at the biological unit whenever patient- or core-level data were available: non-parametric patient bootstrap for clinical endpoints, core bootstrap for mIF summaries and the analysis-specific procedures described above for molecular benchmarks. Empirical $P$ values with no opposing event are reported below the corresponding resampling resolution, $P<1/B$, where $B$ is 2,000 or 10,000 for the clinical analysis concerned. Benjamini--Hochberg adjustment was applied only within the analysis-specific comparison families identified for each analysis; no single multiplicity correction was applied across biologically distinct experiments. Raw probability values are denoted by italic uppercase $P$, and Benjamini--Hochberg-adjusted values by italic lowercase $q$. Star thresholds follow the convention specified in each figure legend. Exact $P$ and $q$ values, effect estimates, confidence intervals and unit counts are reported in the source-data and supplementary tables.

\section*{Acknowledgements}

This project was supported by the Center for AI and Data Science for Integrated Diagnostics (AI2D), startup funding from the Perelman School of Medicine at the University of Pennsylvania, and an Abramson Cancer Center Pilot Award (Z.H.). The development of the biorepository and generation of the UPenn breast cancer dataset used for validation in this study were supported by the Gray Foundation and the Basser Center for BRCA through the Consortium of Investigators of Modifiers of BRCA1/2 (CIMBA). CIMBA is supported by the Cancer Research UK Programme Grant (PPRPGM-Nov20\textbackslash100002), the National Health and Medical Research Council of Australia (NHMRC), and the Gray Foundation. 

This work used Delta at the National Center for Supercomputing Applications, University of Illinois Urbana-Champaign, and Anvil at Purdue University through allocation CIS260245 (W.L.) from the Advanced Cyberinfrastructure Coordination Ecosystem: Services \& Support (ACCESS) program. ACCESS is supported by the U.S. National Science Foundation (NSF) under grants 2138259, 2138286, 2138307, 2137603 and 2138296. Delta is supported by NSF award OAC-2005572 and the State of Illinois.

\section*{Conflicts of Interest}
Aaron T. Mayer and Alexandro E. Trevino are employees of Enable Medicine, Inc.

\section*{Author contributions statement}

W.L., Y.C., M.P.N. and Z.H. conceived the study and designed the Paladin framework. W.L. and Y.C. developed the model and conducted the computational experiments. W.L., Y.C., Y.X. and P.L. analyzed the results. D.P., K.L.N., S.M.D., A.N., A.K.G., P.L.M., R.B., kConFab Investigators, P.A.J., A.C.A. and G.C.-T. contributed data for validation. A.C.A. and G.C.-T. initiated and led the Gray project. Y.D. provided expertise in spatial multi-omics. A.T.M. and A.E.T. contributed data and provided expertise in spatial multi-omics and immunofluorescence analyses. S.K., M.V.R., W.D., S.M.W., A.D., D.A., N.K. and M.P.N. performed pathology annotations and provided pathology expertise across multiple tissue types; these authors are listed in descending order of annotation contribution. M.L. provided computational guidance. M.P.N. and Z.H. supervised the project, and M.P.N. provided pathology and clinical guidance. W.L., Y.C., M.P.N. and Z.H. wrote the manuscript. All authors reviewed and approved the manuscript.

\section*{Data Availability}
\begingroup
\sloppy
\Urlmuskip=0mu plus 1mu\relax
\urlstyle{same}

HEST spatial transcriptomics data used in this study are publicly available at \url{https://huggingface.co/datasets/MahmoodLab/hest}. Histopathology, clinical and molecular data from The Cancer Genome Atlas (TCGA) are publicly available through the National Cancer Institute Genomic Data Commons PanCanAtlas portal (\url{https://gdc.cancer.gov/about-data/publications/pancanatlas}) and Data Portal (\url{https://portal.gdc.cancer.gov}). Gene-level copy-number data are available through UCSC Xena (\url{https://xenabrowser.net}), and MC3 somatic-variant calls are available through the GDC MC3 resource (\url{https://gdc.cancer.gov/about-data/publications/mc3-2017}). CPTAC molecular data are publicly available through the Proteomic Data Commons (\url{https://proteomic.datacommons.cancer.gov/pdc/}); associated histopathology and clinical data are available through the GDC Data Portal (\url{https://portal.gdc.cancer.gov}). Patch-level omics inferred by Paladin from TCGA and CPTAC diagnostic whole-slide images are publicly available at \url{https://huggingface.co/datasets/zhihuanglab/Paladin_TCGA_CPTAC_omics}. ORION-CRC source data are publicly available at Zenodo (\url{https://doi.org/10.5281/zenodo.7637988}), and the processed MIPHEI-ViT tiles used in this study are available at Zenodo (\url{https://doi.org/10.5281/zenodo.15340874}). DBiT+ sequencing data are available through the Gene Expression Omnibus under accession GSE308167 (\url{https://www.ncbi.nlm.nih.gov/geo/query/acc.cgi?acc=GSE308167}). The corresponding multiplexed-imaging and H\&E data are available at Zenodo (\url{https://doi.org/10.5281/zenodo.17153112} and \url{https://doi.org/10.5281/zenodo.17153187}, respectively). The public downstream datasets are available through the HANCOCK collection at The Cancer Imaging Archive (\url{https://www.cancerimagingarchive.net/collection/hancock/}; \url{https://doi.org/10.7937/RCTY-5H16}); CancerScout (\url{https://www.ebi.ac.uk/biostudies/bioimages/studies/S-BIAD3510}); MISSONI (\url{https://www.ebi.ac.uk/biostudies/bioimages/studies/S-BIAD1407}); TransNEO/PBCP histology (\url{https://doi.org/10.5281/zenodo.6337925}); and IMPRESS (\url{https://tinyurl.com/IMPRESS-DATA}). The ENABLE CODEX and UPenn Breast cohorts contain sensitive patient information and are not publicly available. ENABLE CODEX sample collection, ethics oversight, acquisition and processing followed the procedures described for ROSIE~\cite{wu2025rosie}. Requests for access to these cohorts may be directed to the corresponding authors and will be reviewed with the relevant institutional and data custodians in accordance with applicable approvals, licenses and patient-privacy requirements. Source data underlying the main and supplementary figures are provided with this paper. \endgroup

\section*{Code Availability}
\begingroup
\sloppy
\Urlmuskip=0mu plus 1mu\relax
\urlstyle{same}

The GitHub repository at \url{https://github.com/zhihuanglab/Paladin} serves as the central entry point for source code, documentation and access instructions. Paladin model weights and configurations are hosted at \url{https://huggingface.co/zhihuanglab/Paladin}; downloads require an access request and approval. An interactive demo is available at \url{https://zhihuang.ai/paladin}. The upstream DBiT+ analysis code is archived at Zenodo
(\url{https://doi.org/10.5281/zenodo.16827046})~\cite{enninful2026dbitplus}.
Histology features are extracted with the publicly available H-optimus-0 pathology foundation
model~\cite{hoptimus0}
(\url{https://huggingface.co/bioptimus/H-optimus-0}).
\endgroup

\bibliography{references}

\clearpage
\label{MainTextLastPage}
\renewcommand{\MainLastPage}{MainTextLastPage}
\clearpage
\appendix

\renewcommand{\figurename}{Extended Data Figure}
\renewcommand{\tablename}{Extended Data Table}
\renewcommand{\thefigure}{\arabic{figure}}
\renewcommand{\thetable}{\arabic{table}}
\setcounter{figure}{0}
\setcounter{table}{0}

\fancyhf{}                      
\rfoot{\small\sffamily\bfseries\thepage}
\renewcommand{\headrulewidth}{0pt}
\renewcommand{\footrulewidth}{0pt}

\pagestyle{fancy}
\thispagestyle{fancy}

\section*{Extended Data}

\begin{figure*}[!ht]
  \centering
  \includegraphics[width=\linewidth]{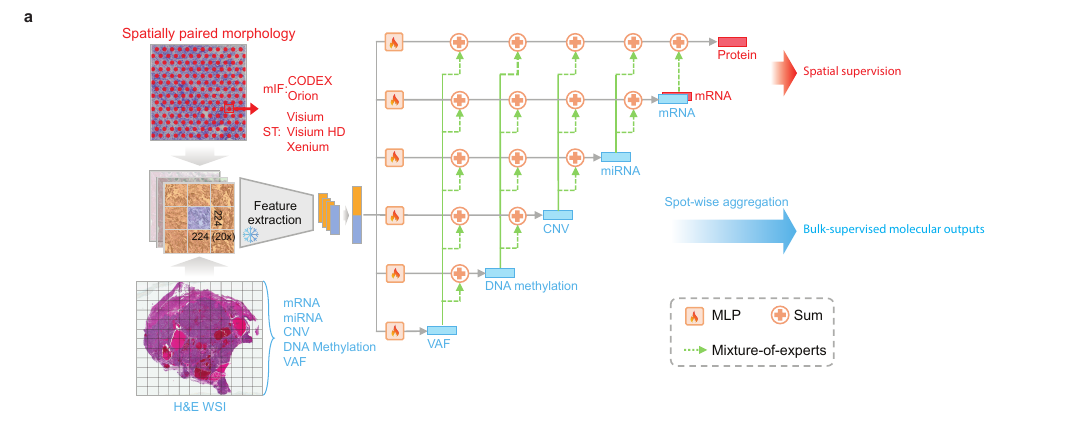}
  \caption{\textbf{Detailed architecture and multimodal supervision of Paladin.} Frozen H-optimus-0 features are extracted from H\&E patches paired with either bulk molecular measurements or spatial assays, including CODEX and Orion mIF and Visium, Visium HD and Xenium spatial transcriptomics. Each molecular layer receives a direct morphology-conditioned multilayer-perceptron head and image-conditioned mixture-of-experts connections from permitted upstream layers. Spatially measured RNA and protein provide local supervision, whereas patch predictions are aggregated for bulk-supervised molecular outputs. Sum nodes combine the direct and routed contributions at each layer.}
  \label{fig:ext_architecture}
\end{figure*}

\clearpage
\begin{figure*}[p]
  \centering
  \includegraphics[width=\linewidth,height=0.76\textheight,keepaspectratio]{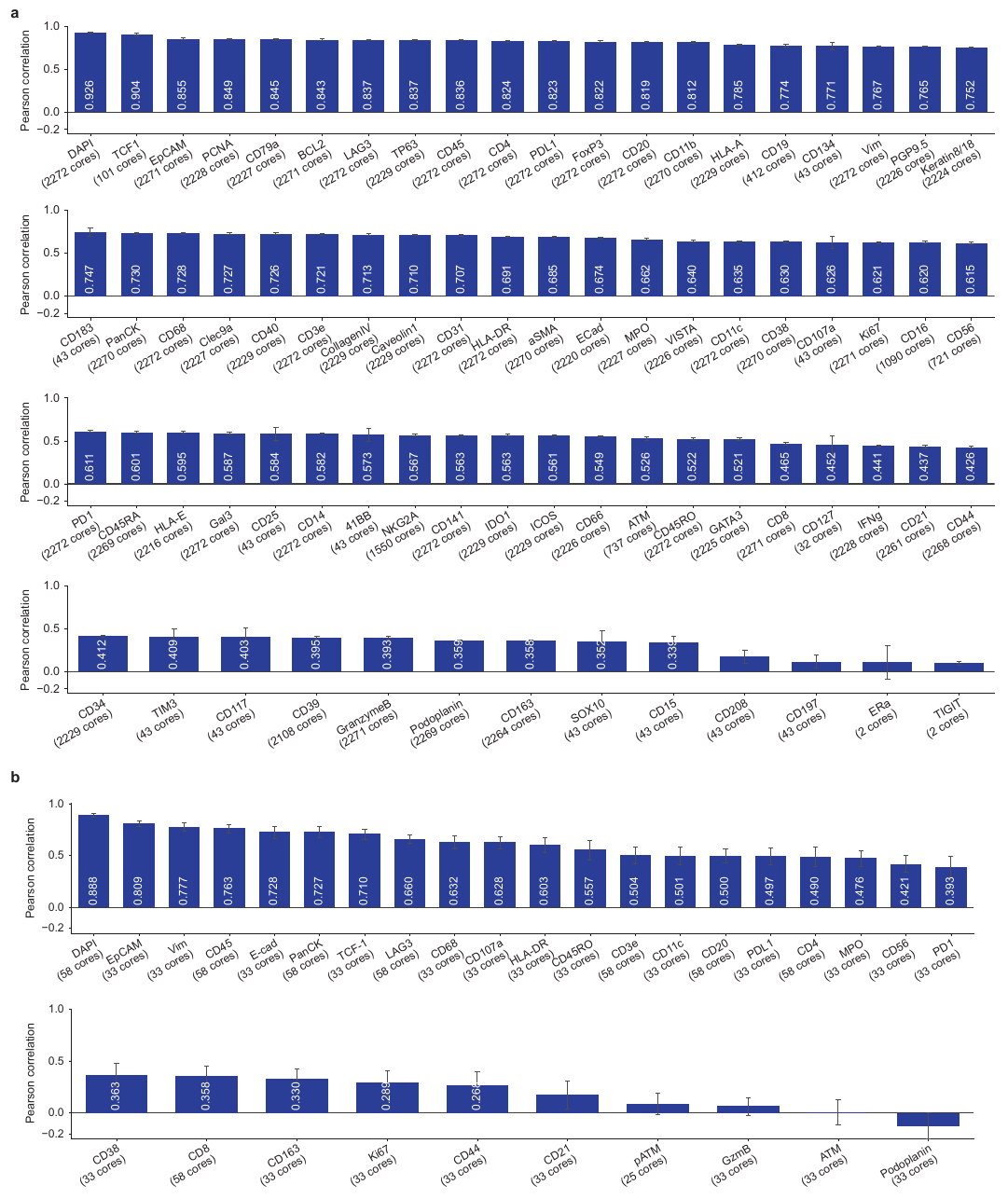}
  \caption{\textbf{Marker-level mIF prediction performance of Paladin.} \textbf{a}, Per-marker PCC between Paladin predictions and measured marker intensities in the internal ENABLE CODEX evaluation. \textbf{b}, Corresponding per-marker PCCs on the external UPenn Breast cohort. The number of evaluable tissue cores is shown below each marker. Error bars denote 95\% percentile-bootstrap CIs obtained from 2,000 non-parametric resamples of tissue cores within each marker.}
  \label{fig:ext4}
\end{figure*}

\clearpage
\begin{figure*}[!ht]
  \centering
  \includegraphics[width=\linewidth]{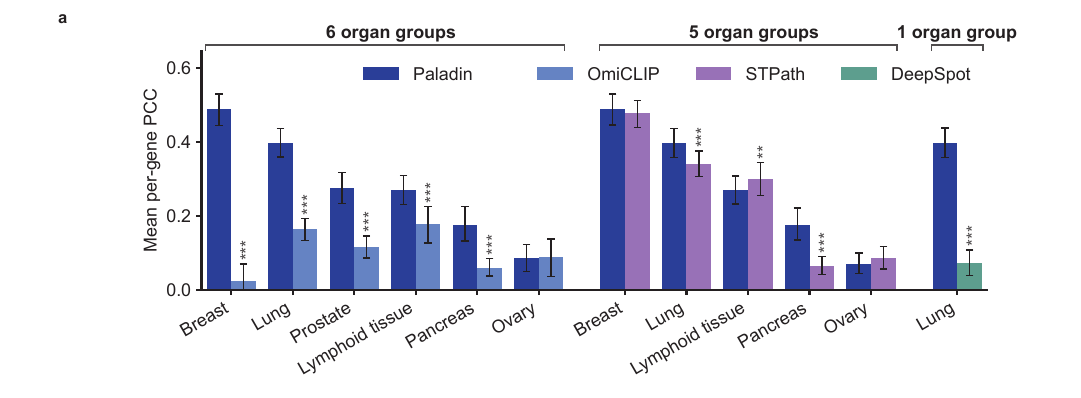}
  \caption{\textbf{Comparison with tissue-specialized spatial-transcriptomics models.} Paladin is compared with OmiCLIP across six organ groups, STPath across five organ groups and DeepSpot in lung. Bars show mean per-gene PCC for the 100 highest-variance genes under the matched source-data evaluation. Error bars are 95\% percentile-bootstrap CIs obtained as the 2.5th and 97.5th percentiles of 2,000 non-parametric resamples of the complete-case paired organ--gene PCC values within each comparator-specific overlap. Paladin and each comparator are tested using two-sided paired Wilcoxon signed-rank tests within each organ group. Raw $P$ values are BH-adjusted across the organ groups available for that comparator; asterisks denote the resulting ${}^{*}q<0.05$, ${}^{**}q<0.01$ and ${}^{***}q<0.001$. These are technical organ--gene-pair intervals and tests rather than donor-level inference.}
  \label{fig:ext1}
\end{figure*}

\clearpage
\begin{figure*}[!t]
  \centering
  \includegraphics[width=\linewidth,height=0.76\textheight,keepaspectratio]{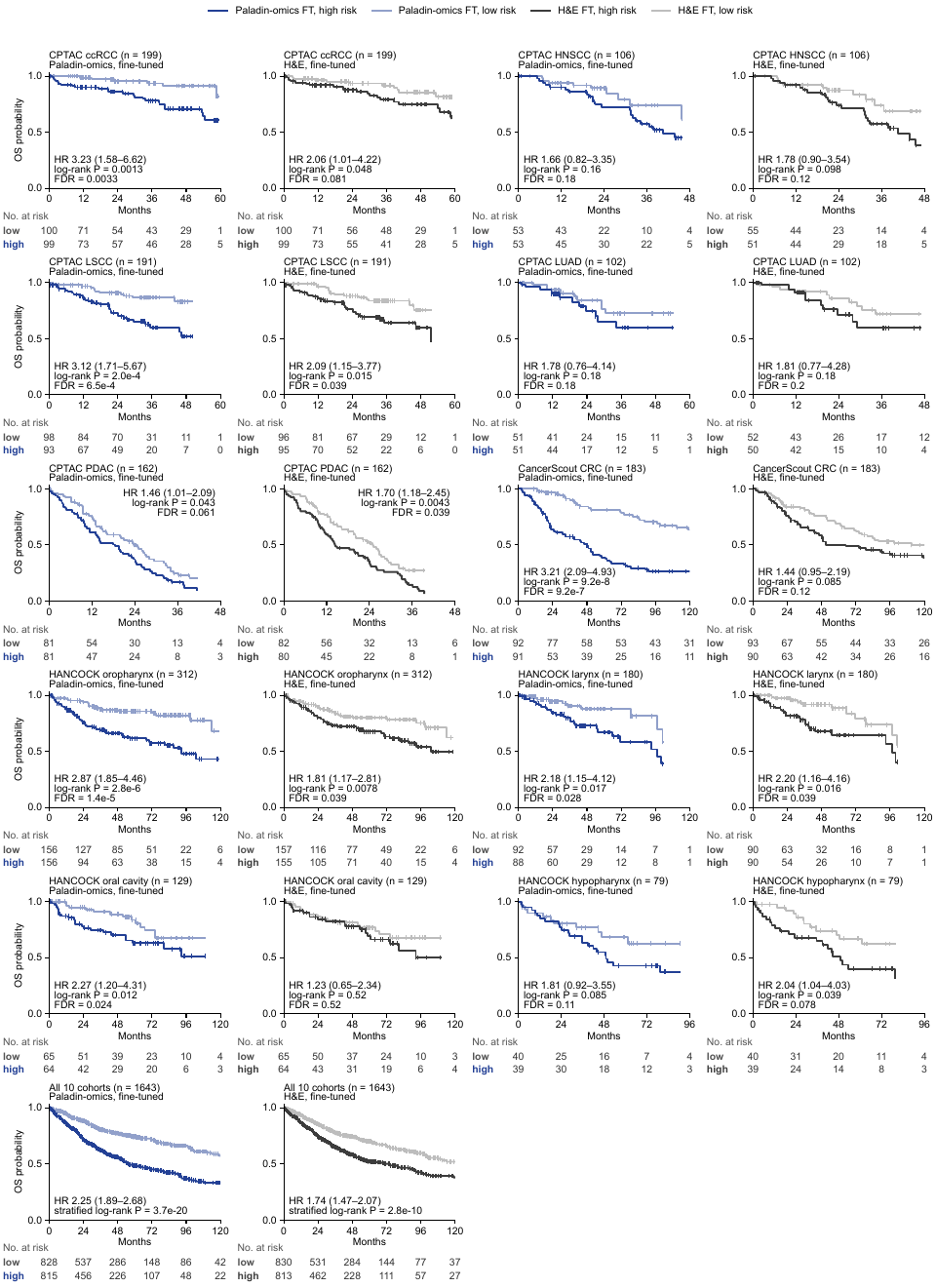}
  \caption{\textbf{Overall-survival risk stratification in ten independent cohorts.} Each cohort is shown for fine-tuned Paladin-omics and fine-tuned H\&E ABMIL. Groups use the within-cohort median held-out percentile score. Shading denotes 95\% survival CIs; tables give patients at risk. Hazard ratios and 95\% CIs use the Peto estimate. Log-rank $P$ values are BH-adjusted across the ten cohorts separately for each model. Combined estimates are cohort-stratified. Exact counts and statistics are given in \SuppTabref{\ref{tab:km_fig4}}.}
  \label{fig:clinical_km}
\end{figure*}

\clearpage
\begin{figure*}[!t]
  \centering
  \includegraphics[width=\linewidth,height=0.76\textheight,keepaspectratio]{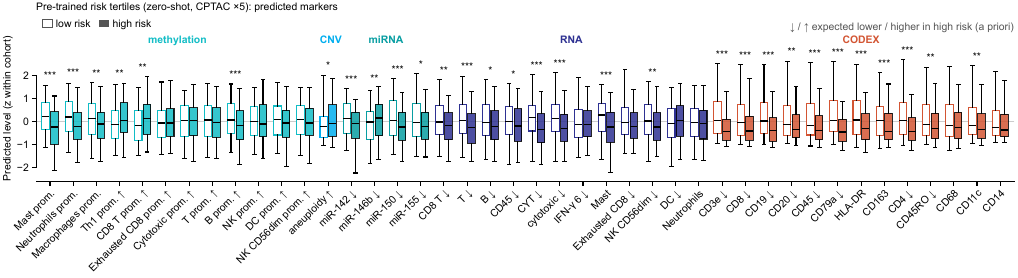}
  \caption{\textbf{Complete zero-shot risk-associated molecular marker panel.} All 42 candidate markers are compared between the lowest and highest risk tertiles in five CPTAC cohorts. Each marker uses the zero-shot risk model of its own molecular layer. Marker levels are standardized within cohort before pooling. Boxes show medians and interquartile ranges; whiskers show the 5th and 95th percentiles. Arrows show predefined expected directions where specified. Asterisks denote two-sided Mann--Whitney ${}^{*}P<0.05$, ${}^{**}P<0.01$ and ${}^{***}P<0.001$. Raw $P$ and BH-adjusted $q$ values across the 42-marker panel, group sizes and estimates are given in \SuppTabref{\ref{tab:clinical_risk_markers}}.}
  \label{fig:clinical_markers}
\end{figure*}

\clearpage
\begin{figure*}[!t]
  \centering
  \includegraphics[width=\linewidth,height=0.76\textheight,keepaspectratio]{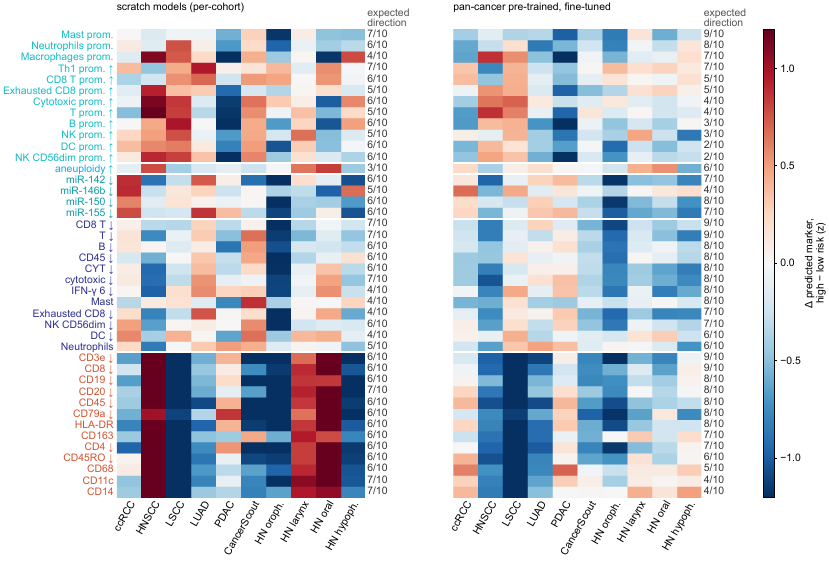}
  \caption{\textbf{Risk-associated marker directionality before and after TCGA pretraining.} For all 42 candidate markers, heat maps show the high-minus-low-risk median marker difference across ten survival cohorts after scratch training or TCGA pretraining followed by fine-tuning. Each marker uses its molecular layer\textquotesingle s risk tertiles. Marker scores are standardized separately within cohort. Counts are descriptive. Predefined directions are used for 32 markers; for the other ten, the sign of the pooled zero-shot difference provides the reference direction. Per-cohort group sizes, differences, two-sided Mann--Whitney $P$ values and BH-adjusted $q$ values across 42 markers within each model--cohort setting are given in \SuppTabref{\ref{tab:clinical_marker_consistency}}.}
  \label{fig:clinical_pretraining}
\end{figure*}

\clearpage
\begin{figure*}[!t]
  \centering
  \includegraphics[width=\linewidth,height=0.76\textheight,keepaspectratio]{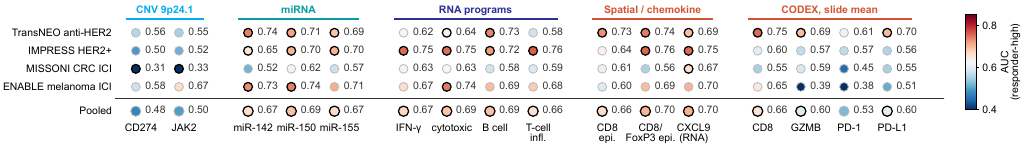}
  \caption{\textbf{Complete treatment-associated immune-feature analysis.} Sixteen candidate responder-high features are evaluated in TransNEO, IMPRESS, MISSONI and ENABLE CODEX. Anti-HER2 cohorts use pathological complete response, MISSONI uses complete/partial response, and ENABLE uses disease control. Dot colors and numbers indicate AUROC; black rings denote raw $P<0.05$. The corresponding 95\% CIs are reported in \SuppTabref{\ref{tab:treatment_immune_features}}. Pooled AUROCs use inverse-variance fixed effects, normal CIs and a two-sided normal test against 0.5. Individual-cohort tests use two-sided Mann--Whitney tests. RNA/miRNA uncertainty uses the Hanley--McNeil approximation; spatial-feature CIs use 1,000 patient-bootstrap resamples. Raw $P$ values and BH-adjusted $q$ values across the 16 candidates within each cohort and in the pooled analysis are reported in \SuppTabref{\ref{tab:treatment_immune_features}}.}
  \label{fig:treatment_immune}
\end{figure*}

\clearpage
\begin{figure*}[!t]
  \centering
  \includegraphics[width=\linewidth,height=0.76\textheight,keepaspectratio]{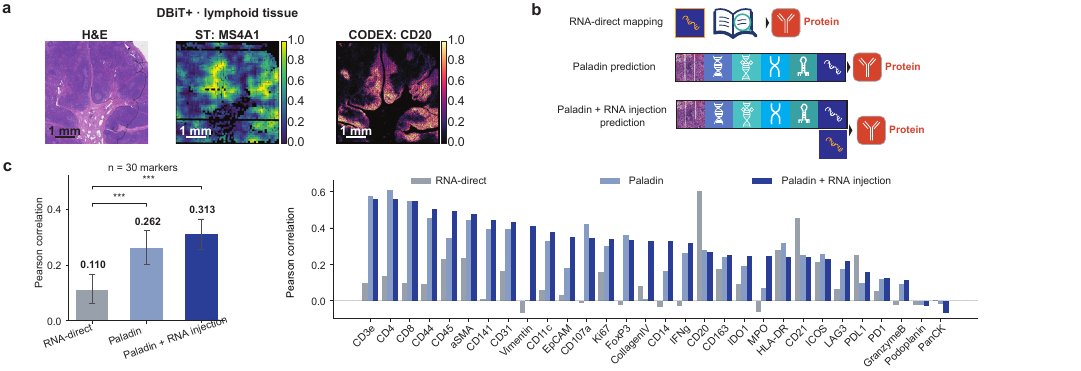}
  \caption{\textbf{Measured-RNA-guided spatial protein reconstruction in DBiT+.} \textbf{a}, Co-registered H\&E, spatial transcriptomics and protein measurements from a human lymph-node section. \textbf{b}, RNA-direct mapping, H\&E-only Paladin prediction and Paladin prediction with measured RNA injection. \textbf{c}, Left, mean PCC across the 30 markers evaluable by all three routes; right, individual-marker PCCs for RNA-direct mapping, H\&E-only Paladin and Paladin with RNA injection. Error bars on the mean-PCC bars show 95\% percentile-bootstrap CIs from 2,000 resamples of paired marker PCC values. Comparisons use two-sided paired Wilcoxon signed-rank tests; asterisks denote raw ${}^{*}P<0.05$, ${}^{**}P<0.01$ and ${}^{***}P<0.001$. Mapping and marker-level results are given in \SuppTabsref{\ref{tab:dbit_mapping} and \ref{tab:dbit_marker_pcc}}.}
  \label{fig:modality_completion}
\end{figure*}

\clearpage
\begin{figure*}[p]
  \centering
  \includegraphics[width=\linewidth,height=0.76\textheight,keepaspectratio]{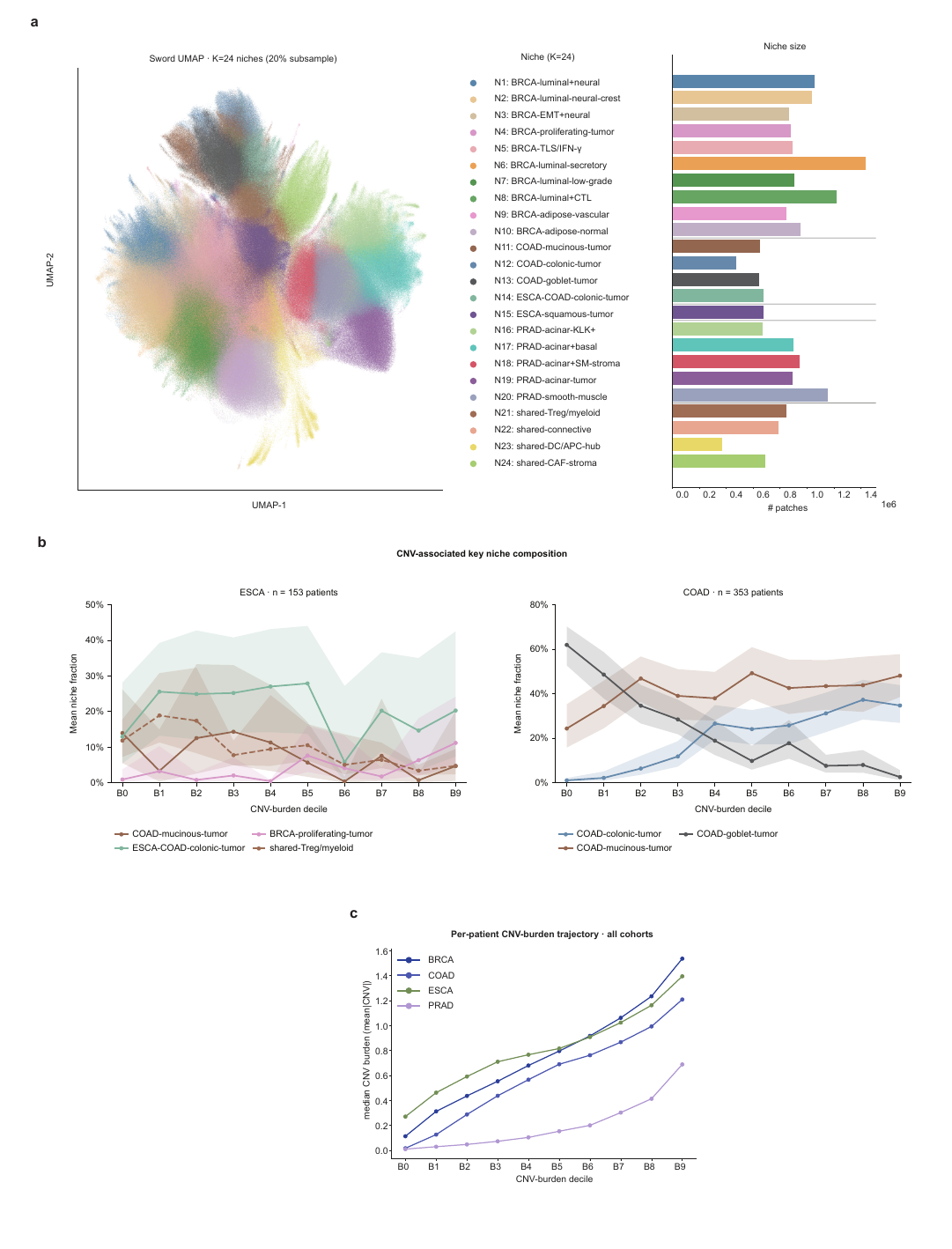}
  \caption{\textbf{Sword niche structure and composition across CNV burden.} \textbf{a}, UMAP of a 20\% subsample of Sword embeddings, colored by the 24 niche assignments. The adjacent horizontal bars report the total number of patches assigned to each niche; the legend gives all niche names. \textbf{b}, Mean patient-level fractions of selected niches across measured CNV-burden deciles in esophageal cancer (ESCA; left, $n=153$ patients) and colon cancer (COAD; right, $n=353$ patients). ESCA curves show COAD-mucinous-tumor, ESCA--COAD-colonic-tumor, BRCA-proliferating-tumor and shared-Treg/myeloid niches; the shared-Treg/myeloid curve is dashed. COAD curves show colonic-tumor, mucinous-tumor and goblet-tumor niches. Points represent decile means, lines connect observed values without smoothing, and shaded bands show patient-level 95\% bias-corrected and accelerated (BCa) bootstrap confidence intervals of the decile means ($10{,}000$ resamples of patients within each decile; pointwise; Methods); vertical-axis ranges differ between cancers. \textbf{c}, Median measured CNV burden within each cohort-specific decile for BRCA, COAD, ESCA and PRAD. B0 and B9 denote the lowest and highest burden deciles, respectively. CNV burden is calculated from measured gene-level profiles as in \Figref{\ref{fig:sword_cnv}}. Niche identities derive from predicted multi-omics. Decile cut points and patient counts are listed in \SuppTabref{\ref{tab:cnv_deciles}}. The curves describe cross-sectional associations; no inferential tests were applied to the decile trajectories.}
  \label{fig:ext7}
\end{figure*}

\clearpage
\begin{figure*}[p]
  \centering
  \includegraphics[width=\linewidth,height=0.76\textheight,keepaspectratio]{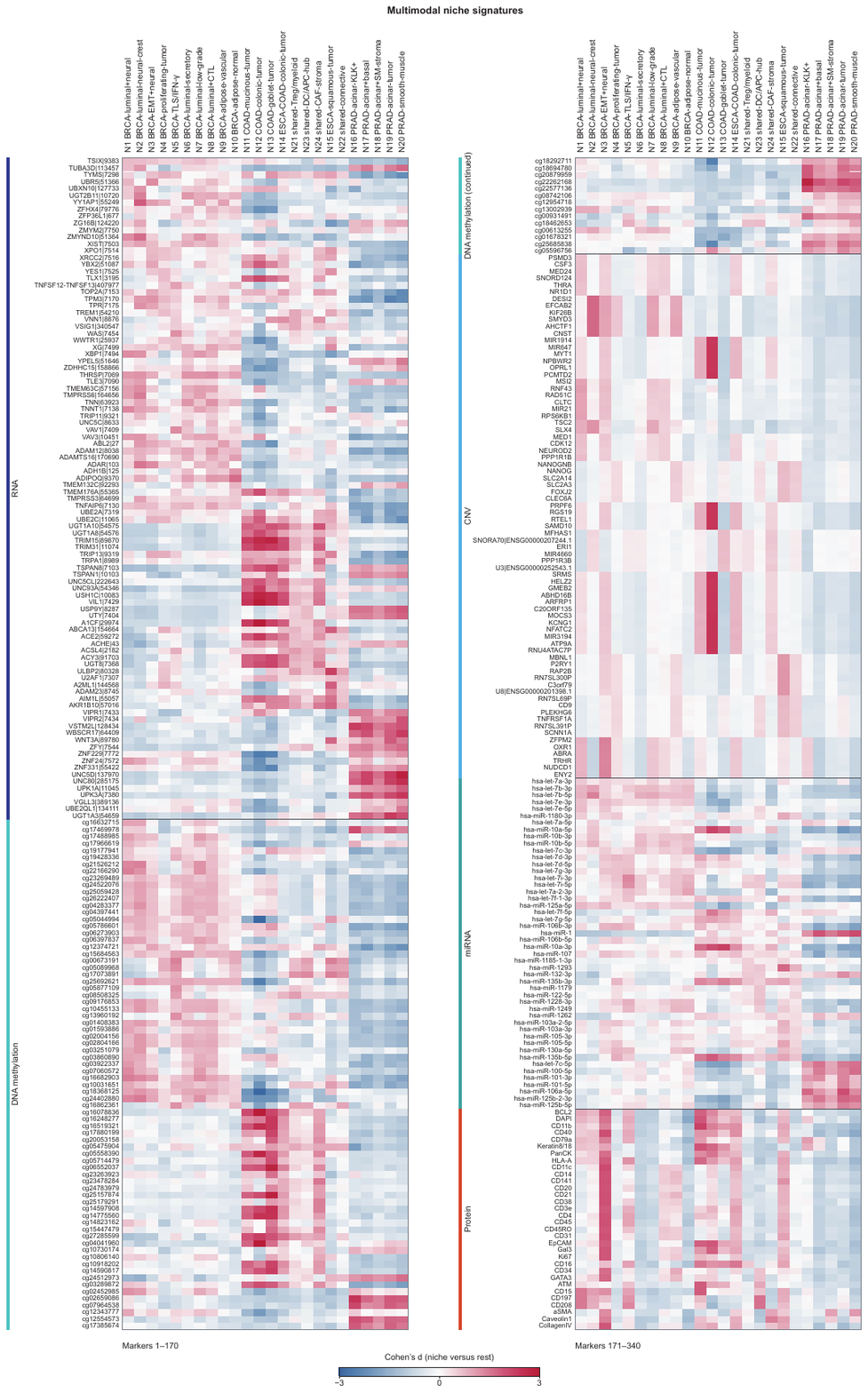}
  \caption{\textbf{Predicted multi-omic signatures of Sword niches.} The heat map shows the leading predicted molecular features associated with each of the 24 niches across the available omics views. Features were ranked using two-sided one-versus-rest Welch tests across 20,497,811 patch-level values. Displayed features have BH-adjusted $q<0.05$ within each niche and Cohen's $d>0.5$.}
  \label{fig:ext8}
\end{figure*}

\clearpage

\clearpage
\renewcommand{\tablename}{Supplementary Table}
\renewcommand{\thetable}{\arabic{table}}
\setcounter{table}{0}
\section*{Supplementary Information}
\subsection*{Supplementary Methods}
\subsection*{Spatial-proteomics processing}

ENABLE CODEX acquisition, staining, autofluorescence correction, post-CODEX H\&E scanning and cross-modal registration followed ROSIE. CODEX images were acquired at $20\times$ using a Keyence microscope configured to an Akoya Biosciences PhenoCycler; H\&E images were scanned at $40\times$ using a MoticEasyScan Pro 6N. Registration matched the CODEX DAPI channel to contrast-enhanced grayscale H\&E using SIFT features and RANSAC estimation of a partial affine transform. The supplied image pairs were already on a common pixel grid.

The UPenn Breast external-validation cohort comprised 24 patients with breast cancer and 58 registered tissue-microarray cores. Multiplex protein images were acquired using the Akoya PhenoCycler platform (formerly CODEX). Image preprocessing and cross-modal registration followed ROSIE~\cite{wu2025rosie}.

Slides were divided into non-overlapping $112\,\mu$m boxes. Tissue was defined by the union of Otsu saturation and brightness masks followed by small-object removal and binary closing; boxes containing at least 1\% foreground were retained. Protein targets were arithmetic mean channel intensities. Mixed 8-bit and 16-bit acquisitions were mapped to 0--255 using tissue- and marker-specific reference percentiles. Native marker names were harmonized across acquisition panels, channels without cohort-level signal were removed, and the resulting 73-marker union defined the protein output vocabulary. Markers absent from an individual acquisition were masked. Non-reference scanners were projected to the reference mean and standard deviation within tissue and marker and clipped to 0--255.

For ORION-CRC, H-optimus-0 features were computed from $224\times224$ windows at approximately $0.5\,\mu$m per pixel. The 17 measured markers were name-matched to the ENABLE CODEX vocabulary. For the shared colon analysis, each distribution was projected to the corresponding ENABLE CODEX-colon mean and standard deviation and clipped to 0--255. Following the ROSIE evaluation procedure~\cite{wu2025rosie}, per-marker PCC was calculated within each tissue core between predicted and measured intensities.

For the shared-marker ENABLE CODEX comparison, complete pairs were defined separately for each organ and marker. The six-organ heat map used the organs with the largest numbers of matched cores, not the highest PCCs. Organ summaries first averaged eligible marker PCCs within each core. Bottom marker bars pooled the matched cores from these six organs, with 614--1,464 cores per marker. The full validation-partition summary was reported separately. Two-sided paired Wilcoxon tests used cores as the paired unit. Heat-map BH correction covered all 477 eligible organ--marker--method contrasts in the full organ set; organ summaries used 36 Paladin--baseline comparisons, and six-organ marker bars used 18 comparisons. The displayed six-organ subset retained the full heat-map and organ-summary adjustments. UPenn Breast marker comparisons used a combined 39-test BH family, with six section-level comparisons adjusted separately. All mIF summary CIs used 2,000 core-bootstrap resamples.

\subsection*{Spatial-transcriptomics processing}

HEST v1.1 slides were retained when the metadata identified a human sample with paired H\&E and measured spatial mRNA, at least one measured gene symbol overlapped the fixed 4,048-gene vocabulary and the annotated organ mapped to the TCGA tissue vocabulary. The resulting 502 slides represented 418 donors, 15 organ groups and 1,068,020 paired spots. A donor-disjoint split assigned 396 slides from 329 donors to training and 106 slides from 89 donors to internal evaluation. Applying the same filters to the later HEST catalogue additions yielded 40 slides absent from v1.1 across eight organ groups, including 19 v1.2 and 21 v1.3 slides.

Gene symbols were matched case-insensitively to the 4,048-gene vocabulary after removing Entrez identifiers from TCGA labels. Raw integer counts were retained; genes absent from a slide's assay were masked. Evaluation pooled spots within each organ and calculated PCC per gene following the HEST evaluation protocol~\cite{jaume2024hest}. Genes with fewer than two valid values, zero observed variance or effectively zero signal were excluded. All-gene comparisons used the complete-case intersection across displayed methods. For the 100-HVG analysis, genes detected in at least 10\% of pooled training spots within an organ were ranked using the Scanpy highly variable gene procedure on $\log(1+x)$ counts. Lists were derived independently in the 15 training organ groups and frozen before internal and external evaluation.

Path2Space, MISO, HiST, EGN and EGGN were trained on the same 396-slide HEST v1.1 partition using their official configurations. DeepSpot and STPath used public pretrained weights on matching slide and organ overlaps; OmiCLIP was fine-tuned by organ on the same training partition. CIs used 2,000 percentile-bootstrap resamples of complete-case organ--gene PCCs. Paired contrasts used two-sided Wilcoxon signed-rank tests after removing exact zero differences. BH adjustment was applied separately within each prespecified evaluation-split, gene-regime and comparator family.

\subsection*{Cell-composition analysis}

Observed and predicted expression were deconvolved independently with the Starfysh v1.2.0 AVAE model using fixed marker signatures. Six shared lineages were used across organs: epithelial, fibroblast, T/NK, B/plasma, myeloid and smooth muscle. Brain additionally included neuronal, astrocytic and oligodendrocytic lineages; liver included hepatocytes; eye and skin included melanocytes; and breast included adipocytes. A lineage was retained when at least three markers were measured, and the same retained set was used for the observed reference and every prediction on that slide.

Matrices were aligned by spot barcode and restricted to measured genes. Negative and non-finite values were set to zero; each spot was normalized to 1,000 counts and rounded to integer pseudocounts. The top 2,000 HVGs selected from observed expression were shared across methods. Slides with more than 4,000 aligned spots were sampled to 4,000 spots without replacement using seed 0. AVAE fitting used 70 epochs, learning rate $10^{-4}$, batch size 32, Dirichlet-prior multiplier 50 and seed 0. Posterior proportions were clipped non-negative and normalized per spot. The implementation used a KD-tree radius query for neighborhood libraries, gradient-norm clipping at 5 and skipped optimizer steps with non-finite loss or gradients.

Metrics were calculated on 106 internal slides from 15 organ groups and 40 external slides from eight organ groups. Spatial PCC was calculated per retained lineage across spots; RMSE and base-2 JSD used complete composition vectors. Metrics were averaged within slide and then within organ group. Paladin was compared with each baseline by two-sided paired Wilcoxon tests across organ groups, with BH adjustment within each split--metric family.

\subsection*{Bulk multi-omics processing}

TCGA samples were harmonized to patient level using cancer-aware selection of a tumor-representative aliquot. Patients were retained when all five modalities were present, although individual targets could remain missing. mRNA and microRNA were transformed as $\log_2(x+1)$. Feature-wise standardization statistics for mRNA, microRNA and DNA methylation were estimated using only the 6,992 TCGA training patients and then fixed for held-out TCGA and CPTAC evaluation. DNA-methylation beta values were clipped to $[10^{-3},1-10^{-3}]$ and converted to M-values before standardization. Copy-number values were continuous gene-level GISTIC2 $\log_2$ ratios. Each gene was divided by its sample standard deviation estimated from the 6,992 TCGA training patients, without mean centering. Zero therefore remained copy-neutral, whereas positive and negative values denoted copy-number gain and loss, respectively. VAF was the maximum alternate-allele fraction among nonsynonymous variants with tumor depth $\geq10$, alternate count $\geq3$ and VAF $\geq0.05$; zero indicated no qualifying mutation.

Production target vocabularies were derived from the harmonized matrices of the 6,992 TCGA training patients before model fitting. For mRNA and CNV, features were ranked by variance before normalization, and the 3,000 highest-ranking features were combined with measurable OncoKB cancer genes~\cite{chakravarty2017oncokb}, yielding 4,048 mRNA and 4,033 CNV targets. The DNA-methylation panel combined the 6,000 most variable CpG probes with promoter probes in TSS200, TSS1500, 5$'$ untranslated-region or first-exon annotations that mapped to measurable OncoKB genes, yielding 7,387 probe-level targets. All 743 retained microRNAs were used. VAF genes were ranked by the number of unique patients with a qualifying nonsynonymous mutation. After excluding a predefined passenger-gene list (TTN, MUC16, MUC4, SYNE1, MUC17, FLG, OBSCN, RYR2, CSMD3, DST, DNAH5 and PCLO), the 3,000 most frequently mutated genes were combined with OncoKB genes mutated in at least 50 patients, yielding 3,525 VAF targets. The fixed 4,048-gene mRNA vocabulary was reused for HEST spatial-transcriptomic training; genes not assayed on an individual slide were masked.

The 100-feature panels were selected only from the 6,992 TCGA training patients by ranking valid targets within cancer and modality by measured-value variance. These panels were frozen for held-out TCGA and CPTAC evaluation. The clinical RNA analysis comprised 93 prespecified TCGA cancer--gene pairs and 27 evaluations of the same frozen genes in disease-matched CPTAC cohorts, totalling 120 evaluated dataset--cohort--gene pairs and 67 unique genes. Correlation differences used exact paired permutation tests when $n\leq16$ and 100,000 Monte Carlo permutations otherwise, with seed 20260801 and an add-one correction. BH correction was applied separately to the four dataset--comparator families.

For TCGA bulk comparisons, patient availability was intersected across all six evaluated models before patient-level PCC calculation, leaving 1,748 held-out patients. Within each cancer and target, at least five valid patients and non-zero measured variance were required. Targets with constant predictions were retained with PCC assigned zero. The resulting measured-target eligibility masks were identical across the benchmark and ablation comparisons. Means were calculated across matched cancer--feature PCCs; 95\% percentile-bootstrap CIs used 2,000 paired resamples with seed zero. Two-sided paired Wilcoxon signed-rank tests excluded exact-zero differences. These intervals and tests summarize variation across cancer--feature pairs, not patient-level uncertainty; features measured in the same patients are not independent biological replicates.

\subsection*{Clinical cohorts and endpoints}
The survival analysis included five CPTAC disease cohorts (ccRCC, HNSCC, LSCC, LUAD and PDAC), the CancerScout colorectal adjuvant-chemotherapy subset and four HANCOCK sites. Patients required positive overall-survival time, event status and usable H\&E features with corresponding Paladin predictions. CPTAC contributed 199/30, 106/33, 191/45, 102/22 and 162/118 patients/deaths, respectively. All 183 CancerScout patients recorded as receiving postoperative chemotherapy were included (90 deaths, 522 slides); regimens were heterogeneous, including FOLFOX in 87 patients. HANCOCK comprised 312/80 oropharyngeal, 180/38 laryngeal, 129/39 oral-cavity and 79/35 hypopharyngeal patients/deaths. All available slides of a patient were combined.

The TransNEO anti-HER2 arm contained 63 TransNEO and 18 PBCP patients, with 31 pathological complete responses and 50 cases of residual disease. Inclusion used recorded anti-HER2 regimens or, for PBCP patients without released regimen information, HER2-positive status. One TransNEO patient was HER2-negative but received trastuzumab and was retained under the regimen-based rule. The 62-patient HER2-positive IMPRESS cohort provided external testing (38 complete responses, 24 residual disease). Checkpoint-response modeling included 58 MISSONI colorectal-cancer patients after excluding two patients without an evaluable response: four complete and 28 partial responses versus 15 stable and 11 progressive cases. Regimens were ipilimumab plus nivolumab (30 patients), nivolumab plus relatlimab (16) or nivolumab (12). Documented post-treatment slides were excluded; slides with unavailable sampling dates were retained. External ENABLE evaluation comprised 32 melanoma patients and 34 cores from the upstream Paladin validation partition, with 14 disease-control and 18 progressive-disease cases after first-line pembrolizumab (15 patients), nivolumab (six), ipilimumab (two) or nivolumab plus ipilimumab (nine).

CPTAC molecular-state tasks covered HER2 and \textit{TP53} in BRCA; \textit{EGFR}, \textit{TP53} and high tumor mutational burden in LUAD; MSI and high tumor mutational burden in COAD; and MSI, high tumor mutational burden and \textit{CTNNB1} hotspots in UCEC. Mutation labels required a qualifying nonsynonymous variant. \textit{CTNNB1} hotspots were D32, S33, G34, S37, T41 or S45. High tumor mutational burden was defined as at least ten nonsynonymous mutations per megabase, using a 38-Mb exome denominator. HER2~\cite{krug2020breast} used the released clinical positivity label rather than an inferred amplification label. MSI used the released cohort calls for COAD~\cite{vasaikar2019colon} and UCEC~\cite{dou2020endometrial}. Patient numbers and class counts are given in \SuppTabref{\ref{tab:downstream_binary_comprehensive}}.

\subsection*{Clinical-model fitting and score fusion}
All ABMIL models used the same gated-attention architecture and optimizer. Survival minibatches contained eight patient bags; Cox loss was computed within each minibatch without tie correction. Binary classification used one patient bag per step and a positive-class weight equal to the training-fold negative-to-positive ratio. For survival and CPTAC biomarker tasks, a fixed seed-0 random subset of at most 4,096 patches per patient was retained for training and evaluation. Treatment models sampled 4,096 patches afresh at each training step and used 4,096 evenly spaced patches during validation and testing. TCGA pretraining sampled 4,096 patches per bag, with replacement for smaller bags.

Scratch virtual-omics inputs were standardized feature-wise using means and standard deviations from at most 500 randomly sampled patches per training-fold patient. Scratch H\&E features were used without this standardization. Pretrained models retained their TCGA feature statistics, estimated from 300 patches from each of three patients per cancer project. External models retained their source-training statistics. There was no rasterization or resizing of virtual molecular maps for ABMIL input.

TCGA survival pretraining used two GPUs and bfloat16. Each optimization step averaged two single-cancer minibatches of eight patients; minibatches with fewer than four patients were skipped. Training lasted 20 epochs. Downstream maximum epochs and early-stopping patience were 20/5 for CPTAC survival and CancerScout, 30/15 for HANCOCK and 20/8 for binary classification. The first epoch achieving the best inner-validation C-index or AUROC was retained. Split seeds were zero except for HANCOCK larynx (one) and the fixed upstream CPTAC survival folds (42); Torch and NumPy seeds were $10\times$ split seed plus fold index.

Within each outer test fold, a patient score $s$ was converted to $(\operatorname{rank}(s)+0.5)/n_f$, where $n_f$ is the fold size. Paladin-omics was the arithmetic mean of these percentile scores across the five molecular layers, without performance weighting. The concatenated held-out patient scores were used to calculate cohort C-index or task AUROC. For external cohorts, each of the five fold models produced a score for every external patient; scores were converted to percentiles within the external cohort and averaged over models, then over layers. The ENABLE H\&E comparator used a repeated MISSONI training run with the same settings and saved checkpoints; its internal run was not reused for the reported MISSONI cross-validation estimate. Cohort-stratified pooled C-index summed concordant and comparable pairs within cohorts; task-stratified pooled AUROC weighted task AUROCs by the number of within-task positive--negative pairs.

Clinical model CIs and paired comparison $P$ values used non-parametric patient bootstrap. Pooled survival and biomarker classification used 10,000 resamples; per-cohort survival and treatment classification used 2,000. A stored zero empirical $P$ value was reported below the corresponding $1/B$ resolution ($10^{-4}$ or $5\times10^{-4}$). Kaplan--Meier groups used the within-cohort median score. Log-rank tests were BH-adjusted across the ten survival cohorts separately for each model; high-versus-low hazard ratios and their 95\% CIs used the Peto estimate, with a cohort-stratified log-rank test for the combined analysis.

\subsection*{Risk-associated molecular markers}
The RNA-program survival analysis included 49 MSigDB Hallmark programs~\cite{liberzon2015hallmarks} and ten immune/stromal programs, with an eight-gene hypoxia signature replacing Hallmark HYPOXIA. Scores were formed from within-patient gene standardization and program-member averaging, retaining programs with at least three available genes. Measured CPTAC RNA used released BCM log$_2$ RSEM values and genes observed in more than 90\% of samples. Predicted-RNA Cox models included 199, 106, 191, 102 and 162 ccRCC, HNSCC, LSCC, LUAD and PDAC patients; measured-RNA models included 105, 105, 107, 102 and 160, respectively.

For risk-tertile marker analysis, patient-level Paladin values were the mean over patches within slide, followed by the mean over slides. RNA gene sets included Danaher cell-type markers~\cite{danaher2017til}, cytolytic activity (\textit{GZMA}, \textit{PRF1})~\cite{rooney2015cyt} and an IFN-$\gamma$ signature~\cite{ayers2017ifng}. Gene values were standardized across patients within cohort, averaged over available members and standardized again. The Th1-associated methylation marker used promoter probes assigned to \textit{TBX21}. Promoter methylation averaged beta values for probes within 1.5 kb of each gene's transcription start site, then used gene-wise standardization and gene-set averaging. The miRNA candidates were drawn from a mammalian expression atlas~\cite{landgraf2007mirna}; individual miRNAs and proteins were standardized within cohort. Aneuploidy scoring followed chromosome-arm summaries~\cite{taylor2018aneuploidy} and averaged predicted CNV per chromosome arm with at least five panel genes, standardized arm values, averaged their absolute values and standardized the resulting burden. These marker standardizations were distinct from ABMIL input normalization.

The fixed 42-marker candidate panel and expected high-risk directions are listed in the source-data workbook. The 13 main-figure markers were selected by requiring a predefined expected direction, a zero-shot CPTAC Mann--Whitney $P<0.05$ in that direction, and fine-tuned directional consistency at least as high as scratch consistency. At most four markers were selected per layer, ranked by consistency and then absolute group difference. The complete candidate panel is reported in \EDFigref{\ref{fig:clinical_markers}} and \EDFigref{\ref{fig:clinical_pretraining}}. The direction count is descriptive. For ten markers without a predefined direction, the sign of the pooled zero-shot effect provides the reference. BH adjustment covers all 42 zero-shot marker tests and, separately, all 42 markers within each model and cohort in the scratch/fine-tuned analysis. Raw Mann--Whitney $P$ values and adjusted $q$ values are reported in \SuppTabref{\ref{tab:clinical_marker_consistency}}.

\subsection*{Treatment-associated immune features and spatial examples}
Sixteen candidate responder-high features comprised miR-142-3p, miR-150-5p, miR-155-5p; IFN-$\gamma$~\cite{ayers2017ifng}, cytotoxic, B-cell and T-cell-inflamed~\cite{cristescu2018pd1} RNA programs; \textit{CXCL9}; \textit{CD274} and \textit{JAK2} CNV; CD8, Granzyme B, PD1 and PDL1 protein; and epithelial-compartment CD8 abundance and CD8/FoxP3 balance. RNA programs used within-patient standardization across genes before averaging. For spatial features, predicted proteins were standardized within slide and smoothed over eight nearest neighbors. Two-cluster $k$-means used PanCK, E-cadherin, EpCAM and keratin 8/18 as epithelial proxies and vimentin, alpha-SMA, collagen IV and podoplanin as stromal proxies, with a fallback when a compartment covered less than 5\% of patches. The epithelial compartment was not assumed to consist exclusively of tumor cells. CD8 and the log$_2$ CD8/FoxP3 ratio were summarized within that compartment. Slides with fewer than 30 patches were omitted from the spatial-feature analysis, retaining 119 MISSONI slides; patient features were patch-weighted means over retained slides.

Responder-high feature AUROCs used the four cohort-specific response definitions. For RNA, miRNA and whole-slide markers, the AUROC standard error used the Hanley--McNeil approximation~\cite{hanley1982auc}. Spatial-feature CIs used 1,000 patient-bootstrap replicates, and their width divided by 3.92 supplied the pooling standard error. Pooled estimates used inverse-variance fixed effects, with 95\% CI $\widehat{A}\pm1.96\,\mathrm{SE}$ and a two-sided normal test against 0.5. Individual-cohort group tests were two-sided Mann--Whitney tests. BH adjustment covers all 16 candidates separately within each cohort and in the pooled analysis. The 16 features and their cohort and pooled estimates are reported in \SuppTabref{\ref{tab:treatment_immune_features}}.

ccRCC example selection required low or high zero-shot risk, concordant measured cytolytic activity, survival of at least 36 months while alive or death within 36 months, and sufficient tissue patches for display. Cytolytic maps used one shared reference from 300 patches sampled from each of 40 ccRCC slides. MISSONI response examples were selected for high or low model score and epithelial-compartment CD8 signal; they illustrate spatial localization rather than an additional independent statistical test.

\subsection*{Sword architecture and training}

Each Sword input comprised an anchor patch and its 63 nearest neighbors on the level-0 grid. View-specific linear heads tokenized RNA, methylation and CNV into 20 tokens each, microRNA into eight and protein into four, each of dimension 16. Modality and token-position embeddings were added to a Fourier encoding of the two-dimensional patch coordinate. Four eight-head blocks alternated intra-patch attention across modality tokens with inter-patch attention across neighbors; the latter included a learned displacement bias. The flattened representation was projected to 15 factors and decoded through view-specific Gaussian heads.

Half of training steps masked contiguous feature blocks and half removed one or two complete views. The loss was the sum of inverse-dimension-weighted masked reconstruction error and a sliced-Wasserstein regularizer of weight 0.1. Sword was trained on 20,497,811 patches from 1,819 BRCA, COAD, ESCA and PRAD slides. RNA, methylation and CNV retained 2,000 pooled-variance features; microRNA and protein retained 743 and 73. Cohort-balanced sampling first selected a cohort uniformly and then sampled an anchor within that cohort. One patient per cohort formed a specimen-disjoint validation set. AdamW used learning rate $10^{-3}$, weight decay 0.01 and batch size 16 per GPU for 30 epochs of 3,000 steps on four NVIDIA H200 GPUs. Final loadings were recovered by streaming ridge regression of pooled-z predictions onto the inferred factor scores.

\clearpage
\renewcommand{\figurename}{Supplementary Figure}
\setcounter{figure}{0}
\clearpage
\begin{figure*}[!t]
  \centering
  \includegraphics[width=\linewidth,height=0.76\textheight,keepaspectratio]{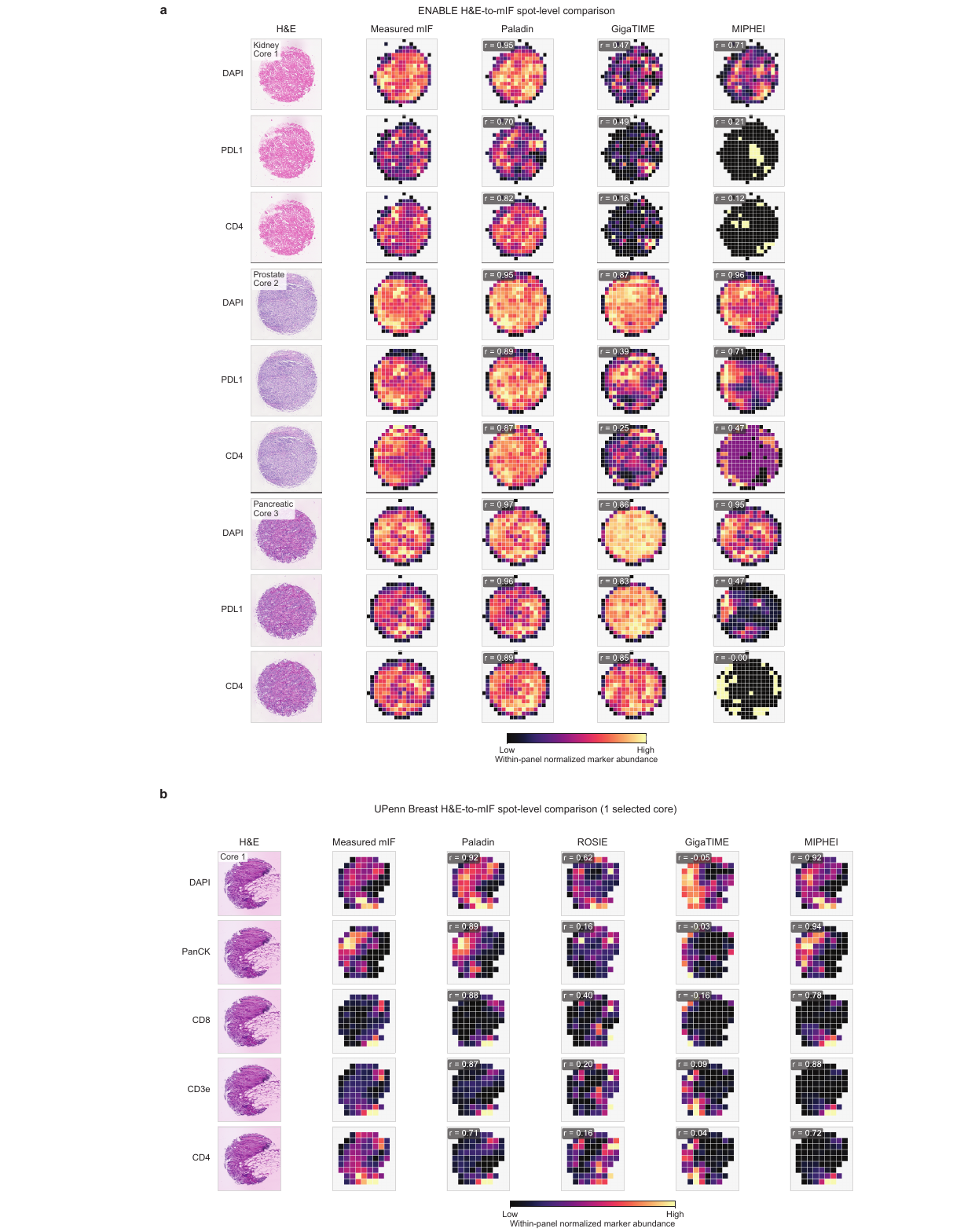}
  \caption{\textbf{Representative mIF predictions in internal and external tissue cores.} \textbf{a}, ENABLE CODEX kidney, prostate and pancreatic cores showing H\&E, measured DAPI, PDL1 and CD4 maps, and predictions from Paladin, GigaTIME and MIPHEI. \textbf{b}, One UPenn Breast core showing measured DAPI, PanCK, CD8, CD3e and CD4 maps and predictions from Paladin, ROSIE, GigaTIME and MIPHEI. Marker abundance is normalized within each displayed panel.}
  \label{fig:ext5}
\end{figure*}

\clearpage
\begin{figure*}[!t]
  \centering
  \includegraphics[width=\linewidth,height=0.76\textheight,keepaspectratio]{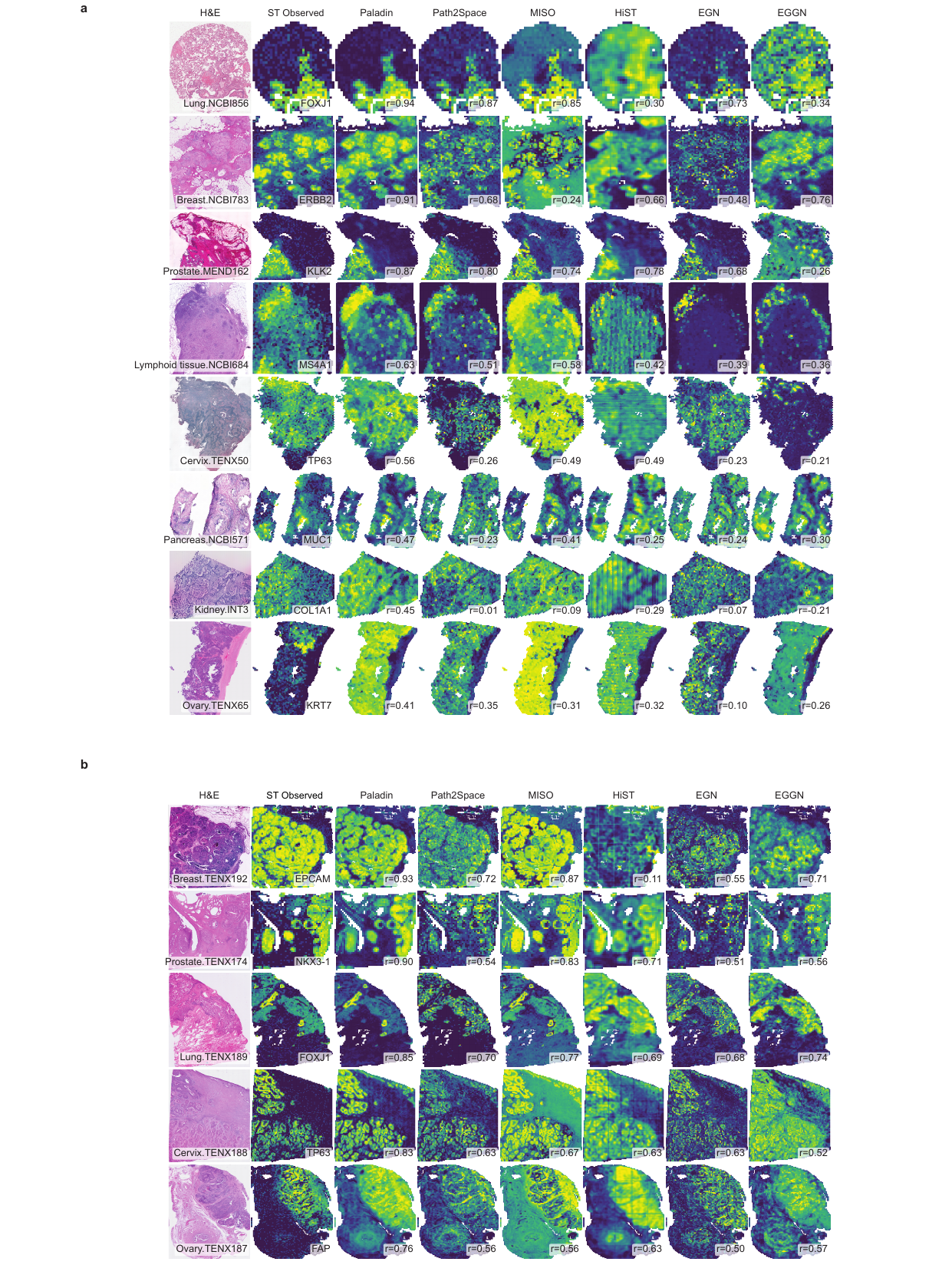}
  \caption{\textbf{Representative spatial gene-expression predictions.} \textbf{a}, Eight internal examples spanning lung, breast, prostate, lymphoid tissue, cervix, pancreas, kidney and ovary. \textbf{b}, Five external examples spanning breast, prostate, lung, cervix and ovary. Each row shows H\&E, observed spatial transcriptomics and predictions from Paladin and five baselines. Displayed Pearson correlation coefficients quantify agreement between observed and predicted spatial maps across spots.}
  \label{fig:ext2}
\end{figure*}

\clearpage
\begin{figure*}[!t]
  \centering
  \includegraphics[width=\linewidth,height=0.76\textheight,keepaspectratio]{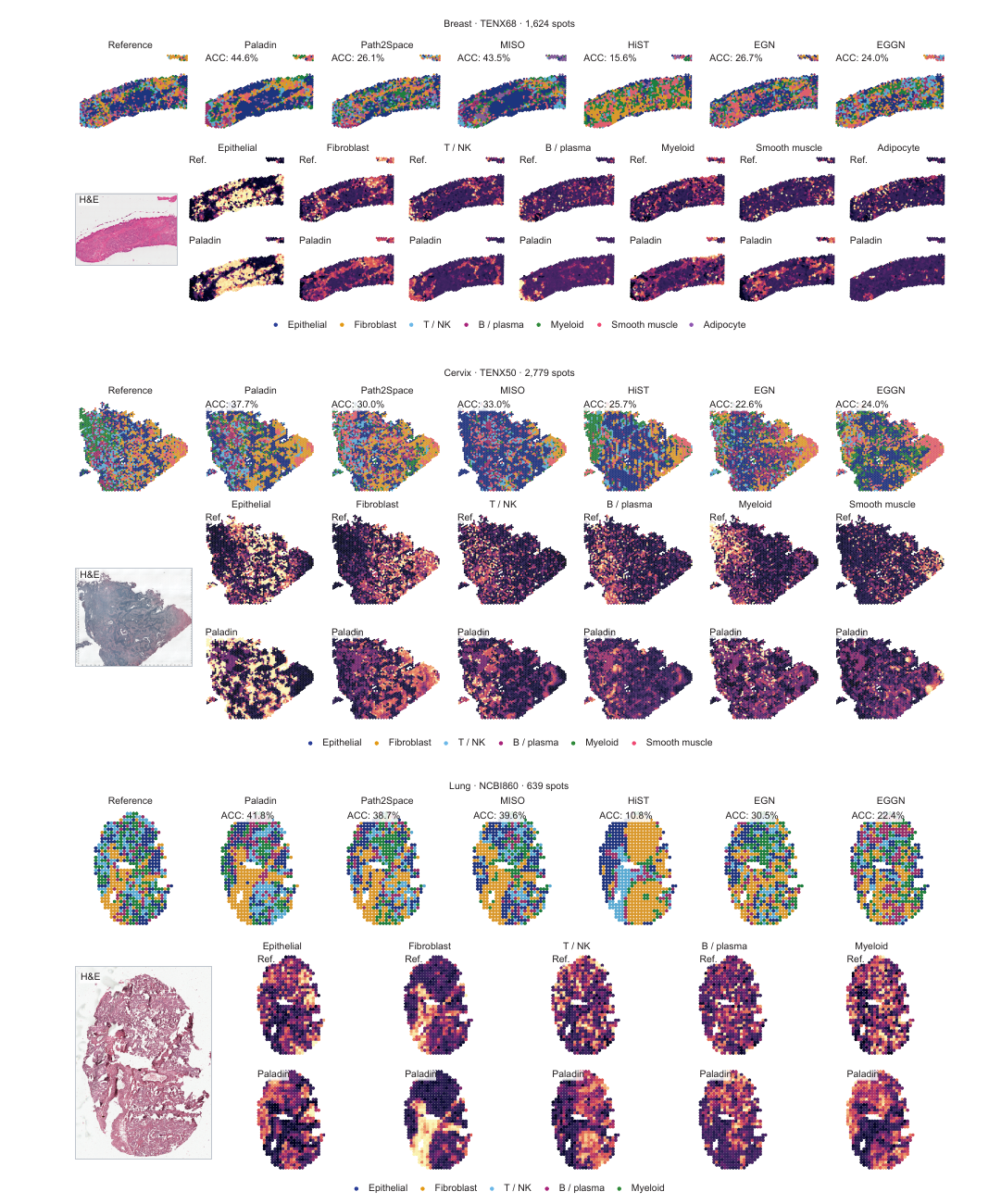}
  \caption{\textbf{Recovery of spatial cell-type composition.} Representative breast, cervical and lung specimens compare compositions inferred from observed expression with predictions derived from Paladin and five spatial-transcriptomics baselines. For each specimen, the upper row shows dominant-lineage assignments; ACC denotes spot-level agreement with the observed-expression-derived reference. The lower rows compare lineage-specific reference proportion maps with the corresponding Paladin maps.}
  \label{fig:ext3}
\end{figure*}

\clearpage
\begin{figure*}[!t]
  \centering
  \includegraphics[width=\linewidth,height=0.76\textheight,keepaspectratio]{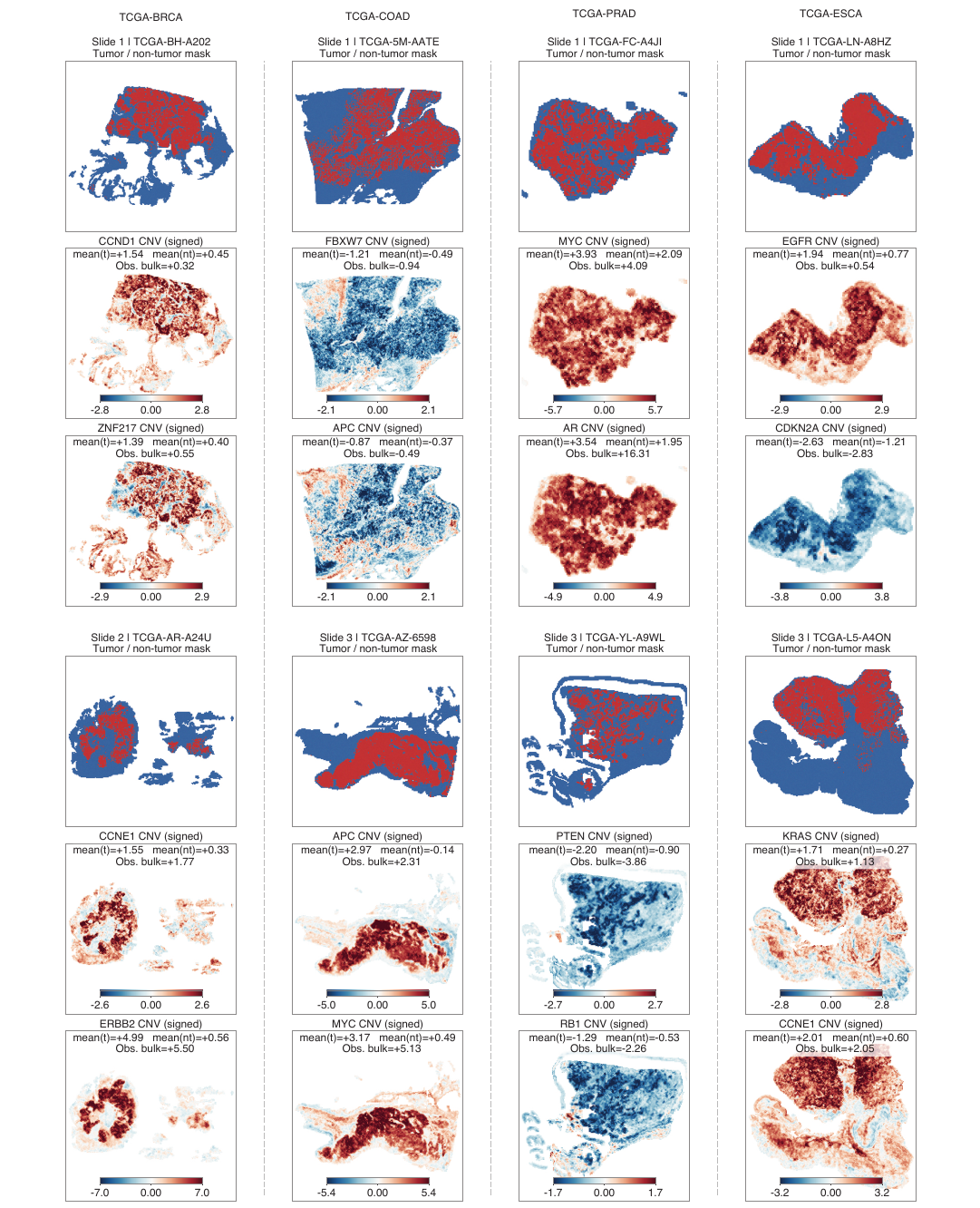}
  \caption{\textbf{Additional examples of spatial CNV prediction.} Two representative slides from each of breast, colon, prostate and esophageal cancer are shown. Each example includes the pathologist tumor mask and signed predictions for two selected driver genes; positive values denote gain and negative values denote loss. Labels report the mean prediction in tumor ($t$) and non-tumor ($nt$) regions and the observed slide-level bulk CNV value.}
  \label{fig:ext6}
\end{figure*}
\clearpage

\clearpage

\begin{table}[H]
\centering
\caption{\textbf{Composition of PanTissue-18K.} The compendium contains 18,619 cohort-specific index units. The unit is defined separately for each source and must not be interpreted as a pooled patient or slide count. ``Biological entities'' denotes TCGA patients, ENABLE CODEX patients, ORION-CRC cases or HEST donors, respectively. Spatial units are WSI patches for TCGA, paired spots for HEST v1.1 and aligned patches for ENABLE CODEX and ORION-CRC.}
\label{tab:pantissue_overview}
\scriptsize
\resizebox{\linewidth}{!}{%
\begin{tabular}{@{}lllrrrrrrl@{}}
\toprule
Source & Molecular modality & Index unit & Train & Validation & Total & Biological entities & Slides & Spatial units & Molecular targets \\
\midrule
TCGA       & Bulk multi-omics        & Patient     & 6,992 & 1,749 & 8,741 & 8,741 & 10,295 & 38,873,133 patches & mRNA, methylation, CNV, miRNA, VAF \\
ENABLE CODEX     & Spatial proteomics      & Tissue core & 7,064 & 2,272 & 9,336 & 6,502 & 9,317  & 1,292,104 patches & 73-marker protein vocabulary \\
ORION-CRC  & Spatial proteomics      & Case        & 40    & 0     & 40    & 40    & 41     & 625,916 patches   & 17 measured markers mapped to 73 \\
HEST-1k    & Spatial transcriptomics & Slide       & 396   & 106   & 502   & 418   & 502    & 1,068,020 spots & 4,048-gene mRNA vocabulary \\
\midrule
\textbf{Cross-cohort total} & & & \textbf{14,493} & \textbf{4,126} & \textbf{18,619} & \textbf{15,701} & \textbf{20,155} & -- & -- \\
\bottomrule
\end{tabular}}
\end{table}
\clearpage

\begin{table}[p]
\centering
\caption{\textbf{TCGA bulk multi-omics distribution across organs in PanTissue-18K.} Counts are totals before the patient-level training--validation partition. Every organ group contains the same five target layers: messenger RNA (mRNA), DNA methylation, copy number (CNV), microRNA (miRNA) and somatic mutation represented by variant allele frequency (VAF). The 28 organ groups contain 31 TCGA cancer cohorts.}
\label{tab:pantissue_bulk}
\scriptsize
\setlength{\tabcolsep}{5pt}
\begin{tabular}{@{}lrrrl@{}}
\toprule
Organ group & Patients & Slides & Patches & Omics layers available \\
\midrule
Adrenocortical tissue & 76 & 244 & 939,663 & mRNA, methylation, CNV, miRNA, VAF \\
Bile duct tissue & 36 & 36 & 147,039 & mRNA, methylation, CNV, miRNA, VAF \\
Bladder urothelial tissue & 400 & 462 & 1,827,028 & mRNA, methylation, CNV, miRNA, VAF \\
Brain tissue & 501 & 854 & 3,050,824 & mRNA, methylation, CNV, miRNA, VAF \\
Breast tissue & 953 & 1,017 & 3,864,283 & mRNA, methylation, CNV, miRNA, VAF \\
Cervical and endocervical tissue & 275 & 279 & 903,377 & mRNA, methylation, CNV, miRNA, VAF \\
Colon tissue & 364 & 371 & 1,357,711 & mRNA, methylation, CNV, miRNA, VAF \\
Connective tissue & 229 & 553 & 2,233,148 & mRNA, methylation, CNV, miRNA, VAF \\
Endometrium & 499 & 557 & 2,152,582 & mRNA, methylation, CNV, miRNA, VAF \\
Esophageal tissue & 180 & 182 & 630,277 & mRNA, methylation, CNV, miRNA, VAF \\
Head and Neck tissue & 432 & 452 & 1,712,667 & mRNA, methylation, CNV, miRNA, VAF \\
Kidney tissue & 688 & 717 & 2,807,253 & mRNA, methylation, CNV, miRNA, VAF \\
Liver tissue & 343 & 351 & 1,373,132 & mRNA, methylation, CNV, miRNA, VAF \\
Lung tissue & 928 & 1,025 & 3,835,814 & mRNA, methylation, CNV, miRNA, VAF \\
Lymphoid tissue & 37 & 37 & 138,234 & mRNA, methylation, CNV, miRNA, VAF \\
Mesothelial tissue & 82 & 94 & 346,619 & mRNA, methylation, CNV, miRNA, VAF \\
Neuroendocrine tissue & 160 & 180 & 717,681 & mRNA, methylation, CNV, miRNA, VAF \\
Ovarian tissue & 202 & 203 & 673,684 & mRNA, methylation, CNV, miRNA, VAF \\
Pancreatic tissue & 161 & 175 & 659,439 & mRNA, methylation, CNV, miRNA, VAF \\
Prostate tissue & 479 & 525 & 1,892,314 & mRNA, methylation, CNV, miRNA, VAF \\
Rectum tissue & 126 & 126 & 432,854 & mRNA, methylation, CNV, miRNA, VAF \\
Skin tissue & 348 & 379 & 1,423,788 & mRNA, methylation, CNV, miRNA, VAF \\
Stomach tissue & 371 & 395 & 1,471,342 & mRNA, methylation, CNV, miRNA, VAF \\
Testes & 143 & 248 & 1,012,556 & mRNA, methylation, CNV, miRNA, VAF \\
Thymus & 119 & 178 & 700,058 & mRNA, methylation, CNV, miRNA, VAF \\
Thyroid tissue & 478 & 490 & 1,894,500 & mRNA, methylation, CNV, miRNA, VAF \\
Uterus & 51 & 85 & 347,586 & mRNA, methylation, CNV, miRNA, VAF \\
Uveal tract & 80 & 80 & 327,680 & mRNA, methylation, CNV, miRNA, VAF \\
\midrule
\textbf{Total} & \textbf{8,741} & \textbf{10,295} & \textbf{38,873,133} & \\
\bottomrule
\end{tabular}
\end{table}
\clearpage

\begin{table}[p]
\centering
\caption{\textbf{HEST-1k spatial-transcriptomics distribution across organs in PanTissue-18K.} Donors are the highest available biological level; slides are the cohort-specific index units and paired spots are the barcode intersection between H\&E features and gene-expression matrices.}
\label{tab:pantissue_st}
\small
\begin{tabular}{@{}lrrr@{}}
\toprule
Organ group & Donors & Slides & Paired spots \\
\midrule
Bladder urothelial tissue & 6 & 6 & 6,132 \\
Brain tissue & 40 & 43 & 149,377 \\
Breast tissue & 27 & 57 & 123,936 \\
Cervical and endocervical tissue & 5 & 5 & 6,927 \\
Colon tissue & 67 & 84 & 239,460 \\
Kidney tissue & 63 & 64 & 123,072 \\
Liver tissue & 16 & 16 & 45,525 \\
Lung tissue & 57 & 58 & 88,165 \\
Lymphoid tissue & 10 & 10 & 41,541 \\
Ovarian tissue & 3 & 3 & 10,834 \\
Pancreatic tissue & 8 & 8 & 22,245 \\
Prostate tissue & 39 & 60 & 115,411 \\
Skin tissue & 69 & 80 & 83,985 \\
Uterus & 2 & 2 & 3,310 \\
Uveal tract & 6 & 6 & 8,100 \\
\midrule
\textbf{Total} & \textbf{418} & \textbf{502} & \textbf{1,068,020} \\
\bottomrule
\end{tabular}
\end{table}
\clearpage

\begin{table}[p]
\centering
\caption{\textbf{CODEX/mIF distribution across organs in PanTissue-18K.} ENABLE CODEX is indexed by tissue core and ORION-CRC by case. ENABLE CODEX targets were harmonized to a 73-marker vocabulary; ORION-CRC measured 17 markers that were mapped into the same vocabulary, with unmeasured markers masked.}
\label{tab:pantissue_codex}
\scriptsize
\setlength{\tabcolsep}{5pt}
\begin{tabular}{@{}llrrrr@{}}
\toprule
Source & Organ group & Patients/cases & Slides & Cores & Protein patches \\
\midrule
ENABLE CODEX & Adrenocortical tissue & 26 & 26 & 26 & 3,009 \\
ENABLE CODEX & Bladder urothelial tissue & 259 & 370 & 370 & 66,439 \\
ENABLE CODEX & Brain tissue & 7 & 10 & 10 & 1,692 \\
ENABLE CODEX & Breast tissue & 821 & 1,404 & 1,404 & 169,626 \\
ENABLE CODEX & Cervical and endocervical tissue & 67 & 70 & 70 & 6,836 \\
ENABLE CODEX & Colon tissue & 785 & 984 & 984 & 109,791 \\
ENABLE CODEX & Connective tissue & 15 & 18 & 18 & 2,850 \\
ENABLE CODEX & Esophageal tissue & 232 & 444 & 444 & 64,316 \\
ENABLE CODEX & Head and Neck tissue & 103 & 122 & 122 & 17,451 \\
ENABLE CODEX & Kidney tissue & 310 & 441 & 441 & 59,055 \\
ENABLE CODEX & Liver tissue & 451 & 731 & 731 & 93,031 \\
ENABLE CODEX & Lung tissue & 854 & 1,171 & 1,171 & 152,457 \\
ENABLE CODEX & Lymphoid tissue & 678 & 853 & 853 & 121,808 \\
ENABLE CODEX & Ovarian tissue & 378 & 413 & 413 & 82,271 \\
ENABLE CODEX & Pancreatic tissue & 349 & 549 & 549 & 83,389 \\
ENABLE CODEX & Prostate tissue & 467 & 627 & 627 & 94,282 \\
ENABLE CODEX & Rectum tissue & 181 & 346 & 346 & 52,555 \\
ENABLE CODEX & Skin tissue & 124 & 198 & 217 & 23,024 \\
ENABLE CODEX & Stomach tissue & 166 & 251 & 251 & 35,040 \\
ENABLE CODEX & Testes & 3 & 4 & 4 & 462 \\
ENABLE CODEX & Thyroid tissue & 222 & 280 & 280 & 52,029 \\
ENABLE CODEX & Uterus & 1 & 2 & 2 & 118 \\
ENABLE CODEX & Uveal tract & 3 & 3 & 3 & 573 \\
\midrule
\multicolumn{2}{l}{\textbf{ENABLE CODEX total}} & \textbf{6,502} & \textbf{9,317} & \textbf{9,336} & \textbf{1,292,104} \\
ORION-CRC & Colon tissue & 40 & 41 & -- & 625,916 \\
\bottomrule
\end{tabular}
\end{table}
\clearpage


\begin{table}[p]
\centering
\caption{\textbf{Paladin development manifest.}}
\label{tab:training_manifest}
\small
\begin{tabular}{@{}llllr@{}}
\toprule
Source & Biological/index unit & Training & Held-out & Training-manifest records \\
\midrule
TCGA & Patient & 6,992 patients & 1,749 patients & 6,992 \\
HEST-1k & Slide & 396 slides & 106 slides & 396 \\
ENABLE CODEX & Tissue core & 7,064 cores & 2,272 cores & 7,064 \\
ORION-CRC & Case & 40 cases & None & 6,280 image regions \\
\bottomrule
\end{tabular}
\end{table}
\clearpage


\clearpage
\scriptsize
\setlength{\tabcolsep}{2pt}
\setlength{\LTpre}{0pt}
\setlength{\LTpost}{4pt}
\begin{longtable}{@{}p{0.13\linewidth}p{0.18\linewidth}p{0.19\linewidth}r r p{0.20\linewidth}p{0.13\linewidth}@{}}
\caption{\textbf{Spatial-proteomic performance comparisons.} The best performance within each comparison setting is shown in bold.}\label{tab:mif_comprehensive}\\
\toprule
Evaluation & Matched marker set & Method & $n$ & Markers & Mean PCC (95\% CI) & $P$ versus Paladin \\
\midrule
\endfirsthead
\multicolumn{7}{c}{\tablename~\thetable\ continued}\\
\toprule
Evaluation & Matched marker set & Method & $n$ & Markers & Mean PCC (95\% CI) & $P$ versus Paladin \\
\midrule
\endhead
\midrule
\multicolumn{7}{r}{Continued on next page}\\
\endfoot
\bottomrule
\endlastfoot
ENABLE CODEX internal & shared by all 3 & \textbf{Paladin} & 2,272 & 9 & \textbf{0.750 (0.745--0.756)} & -- \\
ENABLE CODEX internal & shared by all 3 & GigaTIME & 2,272 & 9 & 0.439 (0.431--0.447) & $<1\times10^{-300}$ \\
ENABLE CODEX internal & shared by all 3 & MIPHEI & 2,272 & 9 & 0.481 (0.474--0.488) & $<1\times10^{-300}$ \\
ENABLE CODEX internal & Paladin + GigaTIME only & \textbf{Paladin} & 2,269 & 5 & \textbf{0.565 (0.557--0.573)} & -- \\
ENABLE CODEX internal & Paladin + GigaTIME only & GigaTIME & 2,269 & 5 & 0.297 (0.289--0.306) & $<1\times10^{-300}$ \\
ENABLE CODEX internal & Paladin + MIPHEI only & \textbf{Paladin} & 2,270 & 7 & \textbf{0.643 (0.636--0.649)} & -- \\
ENABLE CODEX internal & Paladin + MIPHEI only & MIPHEI & 2,270 & 7 & 0.419 (0.412--0.426) & $<1\times10^{-300}$ \\
UPenn Breast external & 8 markers shared by all four methods & \textbf{Paladin} & 58 & 8 & \textbf{0.540 (0.489--0.585)} & -- \\
UPenn Breast external & 8 markers shared by all four methods & ROSIE & 58 & 8 & 0.182 (0.131--0.230) & $4.80\times10^{-11}$ \\
UPenn Breast external & 8 markers shared by all four methods & GigaTIME & 58 & 8 & -0.154 (-0.203---0.102) & $3.69\times10^{-11}$ \\
UPenn Breast external & 8 markers shared by all four methods & MIPHEI & 58 & 8 & 0.513 (0.466--0.558) & 0.312 \\
UPenn Breast external & 10 additional Paladin--ROSIE markers & \textbf{Paladin} & 58 & 10 & \textbf{0.612 (0.571--0.648)} & -- \\
UPenn Breast external & 10 additional Paladin--ROSIE markers & ROSIE & 58 & 10 & 0.082 (0.019--0.149) & $3.51\times10^{-11}$ \\
UPenn Breast external & PD-1 (Paladin--GigaTIME) & \textbf{Paladin} & 33 & 1 & \textbf{0.393 (0.283--0.498)} & -- \\
UPenn Breast external & PD-1 (Paladin--GigaTIME) & GigaTIME & 33 & 1 & -0.026 (-0.118--0.066) & $1.21\times10^{-4}$ \\
UPenn Breast external & 4 additional Paladin--MIPHEI markers & \textbf{Paladin} & 58 & 4 & \textbf{0.669 (0.619--0.714)} & -- \\
UPenn Breast external & 4 additional Paladin--MIPHEI markers & MIPHEI & 58 & 4 & 0.577 (0.523--0.632) & $2.62\times10^{-4}$ \\
\end{longtable}
\noindent{\scriptsize
For ENABLE CODEX, the overall mean and 2,000-resample percentile CI use the tissue core as the resampling unit after averaging matched marker PCCs within each core; two-sided paired Wilcoxon signed-rank tests compare core-level values, and $n$ is the number of paired cores. The UPenn Breast values use the same core-macro aggregation for the shared-marker comparison in \Figref{2b}, the ROSIE overlap in \Figref{2c}, the PD-1 comparison in \Figref{2d} and the MIPHEI overlap in \Figref{2e}: marker PCCs were first averaged within each breast tissue core and section-specific marker set, then cores were summarized. CIs use 2,000 core-level bootstrap resamples and $P$ values use two-sided paired Wilcoxon signed-rank tests. Section-level BH-adjusted values are reported in \SuppTabref{\ref{tab:mif_external_detailed}}.
\par}
\normalsize

\clearpage
\scriptsize
\setlength{\tabcolsep}{2pt}
\setlength{\LTpre}{0pt}
\setlength{\LTpost}{4pt}
\begin{longtable}{@{}p{0.09\linewidth}p{0.14\linewidth}p{0.14\linewidth}r p{0.22\linewidth}p{0.12\linewidth}p{0.11\linewidth}@{}}
\caption{\textbf{ENABLE CODEX internal mIF comparisons by organ and marker shown in \Figref{2a}.} The best performance within each comparison setting is shown in bold.}\label{tab:mif_internal_detailed}\\
\toprule
Level & Organ/marker & Method & $n$ cores & Mean PCC (95\% CI) & Raw $P$ & BH $q$ \\
\midrule
\endfirsthead
\multicolumn{7}{c}{\tablename~\thetable\ continued}\\
\toprule
Level & Organ/marker & Method & $n$ cores & Mean PCC (95\% CI) & Raw $P$ & BH $q$ \\
\midrule
\endhead
\midrule
\multicolumn{7}{r}{Continued on next page}\\
\endfoot
\bottomrule
\endlastfoot
Organ & Colon & \textbf{Paladin} & 407 & \textbf{0.809 (0.798--0.819)} & -- & -- \\
Organ & Breast & \textbf{Paladin} & 378 & \textbf{0.768 (0.755--0.781)} & -- & -- \\
Organ & Esophageal & \textbf{Paladin} & 132 & \textbf{0.759 (0.740--0.777)} & -- & -- \\
Organ & Lung & \textbf{Paladin} & 230 & \textbf{0.739 (0.720--0.755)} & -- & -- \\
Organ & Lymphoid & \textbf{Paladin} & 164 & \textbf{0.721 (0.690--0.750)} & -- & -- \\
Organ & Liver & \textbf{Paladin} & 153 & \textbf{0.696 (0.672--0.719)} & -- & -- \\
Organ & Colon & GigaTIME & 407 & 0.426 (0.404--0.446) & $1.33\times10^{-67}$ & $2.39\times10^{-66}$ \\
Organ & Breast & GigaTIME & 378 & 0.434 (0.413--0.455) & $1.10\times10^{-63}$ & $1.32\times10^{-62}$ \\
\end{longtable}
\noindent{\scriptsize
Organ summaries, pooled marker summaries and organ-by-marker rows reproduce the three quantitative components of \Figref{2a}. Marker summaries pool complete matched cores from the six displayed organs, rather than the full internal validation partition. Means and percentile 95\% CIs use 2,000 core-bootstrap resamples; organ-by-marker CIs were generated from the complete paired-core values with seed 20261003. Tests compare each baseline with Paladin using two-sided paired Wilcoxon signed-rank tests. Organ bars retain the full 36-comparison organ family, marker bars use an 18-comparison six-organ family, and organ-by-marker tests retain the full 477-comparison heat-map family across all eligible organs. The heat-map family includes all three method pairs, although only comparisons with Paladin are listed here. Each row reports the actual paired-core count for its setting.
\par}
\normalsize

\clearpage
\scriptsize
\setlength{\tabcolsep}{2pt}
\setlength{\LTpre}{0pt}
\setlength{\LTpost}{4pt}
\begin{longtable}{@{}p{0.15\linewidth}p{0.13\linewidth}p{0.13\linewidth}r p{0.21\linewidth}p{0.11\linewidth}p{0.10\linewidth}@{}}
\caption{\textbf{UPenn Breast external mIF comparisons by marker.} The shared-marker comparison is shown in \Figref{2b}, the ROSIE overlap in \Figref{2c}, the PD-1 comparison in \Figref{2d} and the MIPHEI overlap in \Figref{2e}. The best performance within each comparison setting is shown in bold.}\label{tab:mif_external_detailed}\\
\toprule
Panel set & Marker & Method & $n$ cores & Mean PCC (95\% CI) & Raw $P$ & BH $q$ \\
\midrule
\endfirsthead
\multicolumn{7}{c}{\tablename~\thetable\ continued}\\
\toprule
Panel set & Marker & Method & $n$ cores & Mean PCC (95\% CI) & Raw $P$ & BH $q$ \\
\midrule
\endhead
\midrule
\multicolumn{7}{r}{Continued on next page}\\
\endfoot
\bottomrule
\endlastfoot
Shared 8 & DAPI & Paladin & 58 & 0.888 (0.871--0.903) & -- & -- \\
Shared 8 & DAPI & ROSIE & 58 & 0.587 (0.540--0.633) & $4.32\times10^{-11}$ & $4.21\times10^{-10}$ \\
Shared 8 & DAPI & GigaTIME & 58 & -0.256 (-0.364---0.145) & $3.51\times10^{-11}$ & $4.21\times10^{-10}$ \\
Shared 8 & DAPI & \textbf{MIPHEI} & 58 & \textbf{0.896 (0.863--0.922)} & 0.063 & 0.076 \\
Shared 8 & Pan-Cytokeratin & Paladin & 58 & 0.727 (0.669--0.776) & -- & -- \\
Shared 8 & Pan-Cytokeratin & ROSIE & 58 & -0.129 (-0.215---0.043) & $4.32\times10^{-11}$ & $4.21\times10^{-10}$ \\
Shared 8 & Pan-Cytokeratin & GigaTIME & 58 & -0.294 (-0.360---0.233) & $3.51\times10^{-11}$ & $4.21\times10^{-10}$ \\
Shared 8 & Pan-Cytokeratin & \textbf{MIPHEI} & 58 & \textbf{0.734 (0.664--0.796)} & 0.327 & 0.345 \\
Shared 8 & Ki67 & Paladin & 33 & 0.289 (0.165--0.403) & -- & -- \\
Shared 8 & Ki67 & ROSIE & 33 & -0.115 (-0.199---0.032) & $1.45\times10^{-4}$ & $2.56\times10^{-4}$ \\
Shared 8 & Ki67 & GigaTIME & 33 & -0.125 (-0.216---0.032) & $1.02\times10^{-5}$ & $2.34\times10^{-5}$ \\
Shared 8 & Ki67 & \textbf{MIPHEI} & 33 & \textbf{0.511 (0.433--0.586)} & $1.89\times10^{-4}$ & $3.20\times10^{-4}$ \\
Shared 8 & PD-L1 & \textbf{Paladin} & 33 & \textbf{0.497 (0.410--0.581)} & -- & -- \\
Shared 8 & PD-L1 & ROSIE & 33 & 0.239 (0.148--0.324) & $2.23\times10^{-5}$ & $4.57\times10^{-5}$ \\
Shared 8 & PD-L1 & GigaTIME & 33 & -0.060 (-0.134--0.016) & $1.00\times10^{-8}$ & $2.79\times10^{-8}$ \\
Shared 8 & PD-L1 & MIPHEI & 33 & 0.229 (0.143--0.311) & $7.54\times10^{-5}$ & $1.47\times10^{-4}$ \\
Shared 8 & CD3e & Paladin & 58 & 0.504 (0.420--0.589) & -- & -- \\
Shared 8 & CD3e & ROSIE & 58 & 0.034 (-0.054--0.123) & $1.91\times10^{-10}$ & $1.07\times10^{-9}$ \\
Shared 8 & CD3e & GigaTIME & 58 & -0.068 (-0.130---0.006) & $6.97\times10^{-10}$ & $2.47\times10^{-9}$ \\
Shared 8 & CD3e & \textbf{MIPHEI} & 58 & \textbf{0.508 (0.433--0.585)} & 0.862 & 0.862 \\
Shared 8 & CD4 & \textbf{Paladin} & 58 & \textbf{0.490 (0.391--0.576)} & -- & -- \\
Shared 8 & CD4 & ROSIE & 58 & 0.169 (0.077--0.259) & $3.46\times10^{-8}$ & $9.00\times10^{-8}$ \\
Shared 8 & CD4 & GigaTIME & 58 & -0.081 (-0.139---0.025) & $9.41\times10^{-9}$ & $2.79\times10^{-8}$ \\
Shared 8 & CD4 & MIPHEI & 58 & 0.434 (0.357--0.505) & 0.027 & 0.035 \\
Shared 8 & CD8 & \textbf{Paladin} & 58 & \textbf{0.358 (0.263--0.450)} & -- & -- \\
Shared 8 & CD8 & ROSIE & 58 & 0.316 (0.235--0.394) & 0.244 & 0.264 \\
Shared 8 & CD8 & GigaTIME & 58 & -0.192 (-0.272---0.108) & $1.07\times10^{-7}$ & $2.60\times10^{-7}$ \\
Shared 8 & CD8 & MIPHEI & 58 & 0.332 (0.233--0.427) & 0.455 & 0.467 \\
Shared 8 & CD20 & \textbf{Paladin} & 58 & \textbf{0.500 (0.430--0.567)} & -- & -- \\
Shared 8 & CD20 & ROSIE & 58 & 0.318 (0.227--0.404) & $2.54\times10^{-4}$ & $3.81\times10^{-4}$ \\
Shared 8 & CD20 & GigaTIME & 58 & -0.191 (-0.259---0.118) & $1.28\times10^{-10}$ & $8.29\times10^{-10}$ \\
Shared 8 & CD20 & MIPHEI & 58 & 0.363 (0.282--0.447) & 0.001 & 0.002 \\
ROSIE extra 10 & CD163 & \textbf{Paladin} & 33 & \textbf{0.330 (0.226--0.422)} & -- & -- \\
ROSIE extra 10 & CD163 & ROSIE & 33 & -0.119 (-0.217---0.015) & $1.14\times10^{-5}$ & $2.48\times10^{-5}$ \\
ROSIE extra 10 & CD38 & \textbf{Paladin} & 33 & \textbf{0.363 (0.254--0.469)} & -- & -- \\
ROSIE extra 10 & CD38 & ROSIE & 33 & 0.198 (0.077--0.318) & 0.015 & 0.02 \\
ROSIE extra 10 & CD45 & \textbf{Paladin} & 58 & \textbf{0.763 (0.722--0.799)} & -- & -- \\
ROSIE extra 10 & CD45 & ROSIE & 58 & 0.361 (0.270--0.451) & $2.46\times10^{-10}$ & $1.07\times10^{-9}$ \\
ROSIE extra 10 & CD45RO & \textbf{Paladin} & 33 & \textbf{0.557 (0.462--0.646)} & -- & -- \\
ROSIE extra 10 & CD45RO & ROSIE & 33 & 0.479 (0.367--0.578) & 0.171 & 0.196 \\
ROSIE extra 10 & E-cadherin & \textbf{Paladin} & 33 & \textbf{0.728 (0.665--0.780)} & -- & -- \\
ROSIE extra 10 & E-cadherin & ROSIE & 33 & -0.003 (-0.061--0.050) & $4.66\times10^{-10}$ & $1.82\times10^{-9}$ \\
ROSIE extra 10 & EpCAM & \textbf{Paladin} & 33 & \textbf{0.809 (0.782--0.836)} & -- & -- \\
ROSIE extra 10 & EpCAM & ROSIE & 33 & 0.158 (0.055--0.259) & $2.33\times10^{-10}$ & $1.07\times10^{-9}$ \\
ROSIE extra 10 & Granzyme B & \textbf{Paladin} & 33 & \textbf{0.066 (-0.018--0.145)} & -- & -- \\
ROSIE extra 10 & Granzyme B & ROSIE & 33 & -0.073 (-0.167--0.021) & 0.037 & 0.047 \\
ROSIE extra 10 & LAG3 & \textbf{Paladin} & 58 & \textbf{0.660 (0.616--0.699)} & -- & -- \\
ROSIE extra 10 & LAG3 & ROSIE & 58 & -0.136 (-0.223---0.051) & $5.61\times10^{-11}$ & $4.37\times10^{-10}$ \\
ROSIE extra 10 & PD-1 & \textbf{Paladin} & 33 & \textbf{0.393 (0.285--0.499)} & -- & -- \\
ROSIE extra 10 & PD-1 & ROSIE & 33 & -0.049 (-0.161--0.066) & $2.06\times10^{-4}$ & $3.35\times10^{-4}$ \\
ROSIE extra 10 & Vimentin & \textbf{Paladin} & 33 & \textbf{0.777 (0.735--0.817)} & -- & -- \\
ROSIE extra 10 & Vimentin & ROSIE & 33 & 0.302 (0.189--0.408) & $1.16\times10^{-9}$ & $3.78\times10^{-9}$ \\
GigaTIME PD-1 & PD-1 & \textbf{Paladin} & 33 & \textbf{0.393 (0.286--0.497)} & -- & -- \\
GigaTIME PD-1 & PD-1 & GigaTIME & 33 & -0.026 (-0.121--0.071) & $1.21\times10^{-4}$ & $2.24\times10^{-4}$ \\
MIPHEI extra 4 & CD163 & \textbf{Paladin} & 33 & \textbf{0.330 (0.223--0.426)} & -- & -- \\
MIPHEI extra 4 & CD163 & MIPHEI & 33 & 0.124 (0.035--0.216) & 0.007 & 0.01 \\
MIPHEI extra 4 & CD45 & \textbf{Paladin} & 58 & \textbf{0.763 (0.721--0.801)} & -- & -- \\
MIPHEI extra 4 & CD45 & MIPHEI & 58 & 0.653 (0.584--0.716) & $2.39\times10^{-4}$ & $3.73\times10^{-4}$ \\
MIPHEI extra 4 & CD45RO & \textbf{Paladin} & 33 & \textbf{0.557 (0.462--0.649)} & -- & -- \\
MIPHEI extra 4 & CD45RO & MIPHEI & 33 & 0.501 (0.398--0.601) & 0.155 & 0.183 \\
MIPHEI extra 4 & E-cadherin & \textbf{Paladin} & 33 & \textbf{0.728 (0.667--0.780)} & -- & -- \\
MIPHEI extra 4 & E-cadherin & MIPHEI & 33 & 0.668 (0.592--0.741) & 0.177 & 0.197 \\
\end{longtable}
\noindent{\scriptsize
Rows reproduce the shared-marker comparison in \Figref{2b}, the ROSIE overlap in \Figref{2c}, the PD-1 comparison in \Figref{2d} and the MIPHEI overlap in \Figref{2e}. Means are the supplied paired-core estimates. Because the combined marker source table did not include CIs, percentile 95\% CIs were regenerated deterministically from the supplied complete paired-core PCCs using 2,000 non-parametric core-level bootstrap resamples (seed sequence beginning 20260801). Raw $P$ values are from two-sided paired Wilcoxon signed-rank tests across matched cores. BH correction was applied globally across the 39 marker-level comparisons in the combined external panel.
\par}
\normalsize


\clearpage
\scriptsize
\setlength{\tabcolsep}{1.6pt}
\setlength{\LTpre}{0pt}
\setlength{\LTpost}{4pt}
\begin{longtable}{@{}p{0.08\linewidth}p{0.10\linewidth}p{0.13\linewidth}r r p{0.24\linewidth}p{0.10\linewidth}p{0.10\linewidth}@{}}
\caption{\textbf{Pooled HEST-1k spatial-transcriptomics performance against general-purpose methods.} The best performance within each comparison setting is shown in bold.}\label{tab:hest_comprehensive}\\
\toprule
Evaluation & Gene set & Method & Slides & $n$ pairs & Mean PCC (95\% CI) & Raw $P$ & BH $q$ \\
\midrule
\endfirsthead
\multicolumn{8}{c}{\tablename~\thetable\ continued}\\
\toprule
Evaluation & Gene set & Method & Slides & $n$ pairs & Mean PCC (95\% CI) & Raw $P$ & BH $q$ \\
\midrule
\endhead
\midrule
\multicolumn{8}{r}{Continued on next page}\\
\endfoot
\bottomrule
\endlastfoot
internal & All genes & \textbf{Paladin} & 106 & 53,035 & \textbf{0.197 (0.195--0.199)} & -- & -- \\
internal & All genes & Path2Space & 106 & 53,035 & 0.152 (0.150--0.153) & $<1\times10^{-300}$ & $<1\times10^{-300}$ \\
internal & All genes & MISO & 106 & 53,035 & 0.144 (0.142--0.145) & $<1\times10^{-300}$ & $<1\times10^{-300}$ \\
internal & All genes & HiST & 106 & 53,035 & 0.149 (0.147--0.150) & $<1\times10^{-300}$ & $<1\times10^{-300}$ \\
internal & All genes & EGN & 106 & 53,035 & 0.142 (0.141--0.144) & $<1\times10^{-300}$ & $<1\times10^{-300}$ \\
internal & All genes & EGGN & 106 & 53,035 & 0.130 (0.129--0.132) & $<1\times10^{-300}$ & $<1\times10^{-300}$ \\
internal & 100-HVG panel & \textbf{Paladin} & 106 & 1,481 & \textbf{0.321 (0.306--0.335)} & -- & -- \\
internal & 100-HVG panel & Path2Space & 106 & 1,481 & 0.271 (0.257--0.285) & $3.04\times10^{-53}$ & $3.04\times10^{-53}$ \\
internal & 100-HVG panel & MISO & 106 & 1,481 & 0.221 (0.210--0.232) & $4.33\times10^{-78}$ & $5.41\times10^{-78}$ \\
internal & 100-HVG panel & HiST & 106 & 1,481 & 0.226 (0.213--0.239) & $1.68\times10^{-101}$ & $4.20\times10^{-101}$ \\
internal & 100-HVG panel & EGN & 106 & 1,481 & 0.247 (0.234--0.261) & $2.24\times10^{-91}$ & $3.74\times10^{-91}$ \\
internal & 100-HVG panel & EGGN & 106 & 1,481 & 0.207 (0.194--0.222) & $6.86\times10^{-139}$ & $3.43\times10^{-138}$ \\
external & All genes & Paladin & 40 & 26,060 & 0.153 (0.151--0.156) & -- & -- \\
external & All genes & Path2Space & 40 & 26,060 & 0.084 (0.082--0.085) & $<1\times10^{-300}$ & $<1\times10^{-300}$ \\
external & All genes & \textbf{MISO} & 40 & 26,060 & \textbf{0.154 (0.151--0.156)} & $4.27\times10^{-69}$ & $4.27\times10^{-69}$ \\
external & All genes & HiST & 40 & 26,060 & 0.083 (0.081--0.086) & $<1\times10^{-300}$ & $<1\times10^{-300}$ \\
external & All genes & EGN & 40 & 26,060 & 0.040 (0.039--0.042) & $<1\times10^{-300}$ & $<1\times10^{-300}$ \\
external & All genes & EGGN & 40 & 26,060 & 0.050 (0.048--0.052) & $<1\times10^{-300}$ & $<1\times10^{-300}$ \\
external & 100-HVG panel & \textbf{Paladin} & 40 & 711 & \textbf{0.209 (0.192--0.225)} & -- & -- \\
external & 100-HVG panel & Path2Space & 40 & 711 & 0.104 (0.090--0.118) & $6.88\times10^{-68}$ & $8.60\times10^{-68}$ \\
external & 100-HVG panel & MISO & 40 & 711 & 0.204 (0.189--0.219) & 0.245 & 0.245 \\
external & 100-HVG panel & HiST & 40 & 711 & 0.070 (0.055--0.086) & $3.17\times10^{-83}$ & $5.29\times10^{-83}$ \\
external & 100-HVG panel & EGN & 40 & 711 & 0.034 (0.021--0.047) & $4.32\times10^{-103}$ & $2.16\times10^{-102}$ \\
external & 100-HVG panel & EGGN & 40 & 711 & 0.048 (0.034--0.060) & $3.01\times10^{-92}$ & $7.54\times10^{-92}$ \\
\end{longtable}
\noindent{\scriptsize PCC was calculated for each organ--gene pair after pooling matched spots within the organ group. Means and 95\% percentile-bootstrap CIs use the 2.5th and 97.5th percentiles of 2,000 non-parametric resamples of complete-case organ--gene pairs. Raw $P$ values are two-sided paired Wilcoxon signed-rank tests comparing each method with Paladin. BH correction was applied across the five Paladin--baseline comparisons separately within each evaluation split and gene regime. Here $n$ denotes the number of organ--gene pairs.\par}
\normalsize

\clearpage
\scriptsize
\setlength{\tabcolsep}{1.6pt}
\setlength{\LTpre}{0pt}
\setlength{\LTpost}{4pt}
\begin{longtable}{@{}p{0.09\linewidth}p{0.13\linewidth}p{0.14\linewidth}r r p{0.23\linewidth}p{0.11\linewidth}p{0.10\linewidth}@{}}
\caption{\textbf{HEST-1k all-gene spatial-transcriptomics performance by organ group.} The best performance within each comparison setting is shown in bold.}\label{tab:hest_tissue_all}\\
\toprule
Evaluation & Organ group & Method & Slides & $n$ pairs & Mean PCC (95\% CI) & Raw $P$ & BH $q$ \\
\midrule
\endfirsthead
\multicolumn{8}{c}{\tablename~\thetable\ continued}\\
\toprule
Evaluation & Organ group & Method & Slides & $n$ pairs & Mean PCC (95\% CI) & Raw $P$ & BH $q$ \\
\midrule
\endhead
\midrule
\multicolumn{8}{r}{Continued on next page}\\
\endfoot
\bottomrule
\endlastfoot
internal & Bladder & Paladin & 2 & 3,325 & 0.096 (0.089--0.102) & -- & -- \\
internal & Bladder & Path2Space & 2 & 3,325 & 0.050 (0.046--0.054) & $4.31\times10^{-110}$ & $5.63\times10^{-110}$ \\
internal & Bladder & \textbf{MISO} & 2 & 3,325 & \textbf{0.111 (0.105--0.117)} & $3.50\times10^{-24}$ & $3.73\times10^{-24}$ \\
internal & Bladder & HiST & 2 & 3,325 & 0.018 (0.015--0.020) & $6.10\times10^{-155}$ & $8.99\times10^{-155}$ \\
internal & Bladder & EGN & 2 & 3,325 & 0.054 (0.050--0.057) & $3.00\times10^{-97}$ & $3.66\times10^{-97}$ \\
internal & Bladder & EGGN & 2 & 3,325 & 0.068 (0.062--0.073) & $1.97\times10^{-103}$ & $2.46\times10^{-103}$ \\
internal & Colon & \textbf{Paladin} & 17 & 3,700 & \textbf{0.230 (0.225--0.236)} & -- & -- \\
internal & Colon & Path2Space & 17 & 3,700 & 0.213 (0.206--0.219) & $2.86\times10^{-108}$ & $3.70\times10^{-108}$ \\
internal & Colon & MISO & 17 & 3,700 & 0.101 (0.098--0.105) & $<1\times10^{-300}$ & $<1\times10^{-300}$ \\
internal & Colon & HiST & 17 & 3,700 & 0.163 (0.158--0.168) & $<1\times10^{-300}$ & $<1\times10^{-300}$ \\
internal & Colon & EGN & 17 & 3,700 & 0.173 (0.168--0.178) & $<1\times10^{-300}$ & $<1\times10^{-300}$ \\
internal & Colon & EGGN & 17 & 3,700 & 0.126 (0.122--0.131) & $<1\times10^{-300}$ & $<1\times10^{-300}$ \\
internal & Brain & \textbf{Paladin} & 9 & 3,622 & \textbf{0.239 (0.231--0.247)} & -- & -- \\
internal & Brain & Path2Space & 9 & 3,622 & 0.227 (0.219--0.234) & $6.96\times10^{-45}$ & $7.77\times10^{-45}$ \\
internal & Brain & MISO & 9 & 3,622 & 0.151 (0.146--0.155) & $3.48\times10^{-305}$ & $8.02\times10^{-305}$ \\
internal & Brain & HiST & 9 & 3,622 & 0.195 (0.188--0.202) & $1.59\times10^{-168}$ & $2.44\times10^{-168}$ \\
internal & Brain & EGN & 9 & 3,622 & 0.237 (0.229--0.244) & $6.90\times10^{-8}$ & $7.15\times10^{-8}$ \\
internal & Brain & EGGN & 9 & 3,622 & 0.135 (0.130--0.141) & $<1\times10^{-300}$ & $<1\times10^{-300}$ \\
internal & Breast & \textbf{Paladin} & 12 & 3,680 & \textbf{0.193 (0.186--0.200)} & -- & -- \\
internal & Breast & Path2Space & 12 & 3,680 & 0.152 (0.146--0.158) & $1.31\times10^{-174}$ & $2.04\times10^{-174}$ \\
internal & Breast & MISO & 12 & 3,680 & 0.102 (0.098--0.105) & $7.47\times10^{-269}$ & $1.62\times10^{-268}$ \\
internal & Breast & HiST & 12 & 3,680 & 0.139 (0.133--0.145) & $7.11\times10^{-198}$ & $1.19\times10^{-197}$ \\
internal & Breast & EGN & 12 & 3,680 & 0.163 (0.157--0.169) & $1.72\times10^{-104}$ & $2.17\times10^{-104}$ \\
internal & Breast & EGGN & 12 & 3,680 & 0.139 (0.133--0.145) & $6.56\times10^{-219}$ & $1.22\times10^{-218}$ \\
internal & Cervix & \textbf{Paladin} & 1 & 3,498 & \textbf{0.145 (0.140--0.151)} & -- & -- \\
internal & Cervix & Path2Space & 1 & 3,498 & 0.037 (0.035--0.039) & $<1\times10^{-300}$ & $<1\times10^{-300}$ \\
internal & Cervix & MISO & 1 & 3,498 & 0.141 (0.136--0.146) & 0.351 & 0.351 \\
internal & Cervix & HiST & 1 & 3,498 & 0.084 (0.080--0.087) & $1.28\times10^{-207}$ & $2.22\times10^{-207}$ \\
internal & Cervix & EGN & 1 & 3,498 & 0.051 (0.048--0.054) & $<1\times10^{-300}$ & $<1\times10^{-300}$ \\
internal & Cervix & EGGN & 1 & 3,498 & 0.028 (0.026--0.030) & $<1\times10^{-300}$ & $<1\times10^{-300}$ \\
internal & Uveal tract & \textbf{Paladin} & 2 & 3,224 & \textbf{0.421 (0.411--0.431)} & -- & -- \\
internal & Uveal tract & Path2Space & 2 & 3,224 & 0.358 (0.348--0.368) & $<1\times10^{-300}$ & $<1\times10^{-300}$ \\
internal & Uveal tract & MISO & 2 & 3,224 & 0.378 (0.369--0.388) & $6.39\times10^{-275}$ & $1.41\times10^{-274}$ \\
internal & Uveal tract & HiST & 2 & 3,224 & 0.325 (0.317--0.335) & $<1\times10^{-300}$ & $<1\times10^{-300}$ \\
internal & Uveal tract & EGN & 2 & 3,224 & 0.342 (0.333--0.352) & $<1\times10^{-300}$ & $<1\times10^{-300}$ \\
internal & Uveal tract & EGGN & 2 & 3,224 & 0.344 (0.335--0.353) & $<1\times10^{-300}$ & $<1\times10^{-300}$ \\
internal & Kidney & \textbf{Paladin} & 13 & 3,614 & \textbf{0.140 (0.134--0.146)} & -- & -- \\
internal & Kidney & Path2Space & 13 & 3,614 & 0.115 (0.109--0.120) & $5.42\times10^{-131}$ & $7.33\times10^{-131}$ \\
internal & Kidney & MISO & 13 & 3,614 & 0.044 (0.040--0.047) & $5.14\times10^{-233}$ & $1.02\times10^{-232}$ \\
internal & Kidney & HiST & 13 & 3,614 & 0.095 (0.090--0.101) & $1.44\times10^{-153}$ & $2.09\times10^{-153}$ \\
internal & Kidney & EGN & 13 & 3,614 & 0.120 (0.115--0.126) & $3.35\times10^{-76}$ & $3.97\times10^{-76}$ \\
internal & Kidney & EGGN & 13 & 3,614 & 0.093 (0.088--0.098) & $6.11\times10^{-150}$ & $8.79\times10^{-150}$ \\
internal & Liver & \textbf{Paladin} & 4 & 3,488 & \textbf{0.143 (0.137--0.148)} & -- & -- \\
internal & Liver & Path2Space & 4 & 3,488 & 0.107 (0.102--0.113) & $6.42\times10^{-148}$ & $8.89\times10^{-148}$ \\
internal & Liver & MISO & 4 & 3,488 & 0.086 (0.082--0.089) & $7.37\times10^{-149}$ & $1.05\times10^{-148}$ \\
internal & Liver & HiST & 4 & 3,488 & 0.104 (0.098--0.109) & $1.51\times10^{-119}$ & $2.02\times10^{-119}$ \\
internal & Liver & EGN & 4 & 3,488 & 0.100 (0.095--0.104) & $6.46\times10^{-165}$ & $9.65\times10^{-165}$ \\
internal & Liver & EGGN & 4 & 3,488 & 0.118 (0.111--0.125) & $5.35\times10^{-14}$ & $5.60\times10^{-14}$ \\
internal & Lung & \textbf{Paladin} & 12 & 3,629 & \textbf{0.365 (0.357--0.374)} & -- & -- \\
internal & Lung & Path2Space & 12 & 3,629 & 0.307 (0.298--0.317) & $<1\times10^{-300}$ & $<1\times10^{-300}$ \\
internal & Lung & MISO & 12 & 3,629 & 0.196 (0.191--0.201) & $<1\times10^{-300}$ & $<1\times10^{-300}$ \\
internal & Lung & HiST & 12 & 3,629 & 0.280 (0.271--0.289) & $<1\times10^{-300}$ & $<1\times10^{-300}$ \\
internal & Lung & EGN & 12 & 3,629 & 0.290 (0.281--0.298) & $<1\times10^{-300}$ & $<1\times10^{-300}$ \\
internal & Lung & EGGN & 12 & 3,629 & 0.263 (0.255--0.272) & $<1\times10^{-300}$ & $<1\times10^{-300}$ \\
internal & Lymphoid tissue & Paladin & 2 & 3,639 & 0.122 (0.115--0.129) & -- & -- \\
internal & Lymphoid tissue & Path2Space & 2 & 3,639 & 0.089 (0.083--0.095) & $7.97\times10^{-101}$ & $9.85\times10^{-101}$ \\
internal & Lymphoid tissue & MISO & 2 & 3,639 & 0.073 (0.069--0.078) & $9.98\times10^{-26}$ & $1.08\times10^{-25}$ \\
internal & Lymphoid tissue & \textbf{HiST} & 2 & 3,639 & \textbf{0.125 (0.117--0.132)} & 0.032 & 0.033 \\
internal & Lymphoid tissue & EGN & 2 & 3,639 & 0.081 (0.076--0.087) & $5.54\times10^{-191}$ & $9.11\times10^{-191}$ \\
internal & Lymphoid tissue & EGGN & 2 & 3,639 & 0.084 (0.078--0.091) & $3.44\times10^{-138}$ & $4.71\times10^{-138}$ \\
internal & Ovary & Paladin & 1 & 3,554 & 0.224 (0.216--0.231) & -- & -- \\
internal & Ovary & Path2Space & 1 & 3,554 & 0.148 (0.141--0.154) & $<1\times10^{-300}$ & $<1\times10^{-300}$ \\
internal & Ovary & \textbf{MISO} & 1 & 3,554 & \textbf{0.250 (0.241--0.258)} & $1.61\times10^{-233}$ & $3.24\times10^{-233}$ \\
internal & Ovary & HiST & 1 & 3,554 & 0.212 (0.205--0.220) & $5.21\times10^{-67}$ & $6.12\times10^{-67}$ \\
internal & Ovary & EGN & 1 & 3,554 & 0.089 (0.084--0.093) & $<1\times10^{-300}$ & $<1\times10^{-300}$ \\
internal & Ovary & EGGN & 1 & 3,554 & 0.158 (0.149--0.166) & $2.22\times10^{-92}$ & $2.66\times10^{-92}$ \\
internal & Pancreas & \textbf{Paladin} & 2 & 3,486 & \textbf{0.165 (0.160--0.171)} & -- & -- \\
internal & Pancreas & Path2Space & 2 & 3,486 & 0.104 (0.099--0.109) & $<1\times10^{-300}$ & $<1\times10^{-300}$ \\
internal & Pancreas & MISO & 2 & 3,486 & 0.129 (0.125--0.132) & $2.76\times10^{-94}$ & $3.34\times10^{-94}$ \\
internal & Pancreas & HiST & 2 & 3,486 & 0.108 (0.103--0.114) & $<1\times10^{-300}$ & $<1\times10^{-300}$ \\
internal & Pancreas & EGN & 2 & 3,486 & 0.099 (0.094--0.104) & $<1\times10^{-300}$ & $<1\times10^{-300}$ \\
internal & Pancreas & EGGN & 2 & 3,486 & 0.118 (0.113--0.124) & $<1\times10^{-300}$ & $<1\times10^{-300}$ \\
internal & Prostate & \textbf{Paladin} & 12 & 3,744 & \textbf{0.122 (0.118--0.127)} & -- & -- \\
internal & Prostate & Path2Space & 12 & 3,744 & 0.103 (0.099--0.108) & $7.67\times10^{-105}$ & $9.81\times10^{-105}$ \\
internal & Prostate & MISO & 12 & 3,744 & 0.096 (0.092--0.099) & $3.99\times10^{-66}$ & $4.63\times10^{-66}$ \\
internal & Prostate & HiST & 12 & 3,744 & 0.084 (0.080--0.089) & $4.38\times10^{-210}$ & $7.76\times10^{-210}$ \\
internal & Prostate & EGN & 12 & 3,744 & 0.095 (0.090--0.100) & $4.63\times10^{-181}$ & $7.51\times10^{-181}$ \\
internal & Prostate & EGGN & 12 & 3,744 & 0.102 (0.097--0.107) & $9.19\times10^{-64}$ & $1.05\times10^{-63}$ \\
internal & Skin & \textbf{Paladin} & 16 & 3,669 & \textbf{0.205 (0.199--0.212)} & -- & -- \\
internal & Skin & Path2Space & 16 & 3,669 & 0.169 (0.163--0.176) & $5.99\times10^{-211}$ & $1.08\times10^{-210}$ \\
internal & Skin & MISO & 16 & 3,669 & 0.168 (0.162--0.173) & $4.21\times10^{-168}$ & $6.37\times10^{-168}$ \\
internal & Skin & HiST & 16 & 3,669 & 0.191 (0.185--0.197) & $1.24\times10^{-16}$ & $1.31\times10^{-16}$ \\
internal & Skin & EGN & 16 & 3,669 & 0.184 (0.177--0.191) & $1.04\times10^{-65}$ & $1.19\times10^{-65}$ \\
internal & Skin & EGGN & 16 & 3,669 & 0.154 (0.148--0.160) & $<1\times10^{-300}$ & $<1\times10^{-300}$ \\
internal & Uterus & Paladin & 1 & 3,163 & 0.153 (0.148--0.158) & -- & -- \\
internal & Uterus & Path2Space & 1 & 3,163 & 0.094 (0.090--0.098) & $9.28\times10^{-310}$ & $2.18\times10^{-309}$ \\
internal & Uterus & \textbf{MISO} & 1 & 3,163 & \textbf{0.156 (0.151--0.160)} & 0.013 & 0.013 \\
internal & Uterus & HiST & 1 & 3,163 & 0.108 (0.104--0.112) & $3.27\times10^{-148}$ & $4.58\times10^{-148}$ \\
internal & Uterus & EGN & 1 & 3,163 & 0.053 (0.050--0.056) & $<1\times10^{-300}$ & $<1\times10^{-300}$ \\
internal & Uterus & EGGN & 1 & 3,163 & 0.025 (0.023--0.027) & $<1\times10^{-300}$ & $<1\times10^{-300}$ \\
external & Breast & Paladin & 15 & 3,539 & 0.036 (0.031--0.042) & -- & -- \\
external & Breast & Path2Space & 15 & 3,539 & -0.016 (-0.021--(-0.012)) & $3.24\times10^{-203}$ & $5.48\times10^{-203}$ \\
external & Breast & \textbf{MISO} & 15 & 3,539 & \textbf{0.094 (0.089--0.099)} & $1.75\times10^{-175}$ & $2.75\times10^{-175}$ \\
external & Breast & HiST & 15 & 3,539 & -0.056 (-0.061--(-0.051)) & $<1\times10^{-300}$ & $<1\times10^{-300}$ \\
external & Breast & EGN & 15 & 3,539 & -0.042 (-0.047--(-0.038)) & $<1\times10^{-300}$ & $<1\times10^{-300}$ \\
external & Breast & EGGN & 15 & 3,539 & -0.016 (-0.020--(-0.011)) & $4.44\times10^{-230}$ & $8.51\times10^{-230}$ \\
external & Cervix & \textbf{Paladin} & 1 & 1,611 & \textbf{0.324 (0.312--0.337)} & -- & -- \\
external & Cervix & Path2Space & 1 & 1,611 & 0.256 (0.244--0.267) & $4.01\times10^{-178}$ & $6.41\times10^{-178}$ \\
external & Cervix & MISO & 1 & 1,611 & 0.312 (0.301--0.324) & $3.26\times10^{-35}$ & $3.60\times10^{-35}$ \\
external & Cervix & HiST & 1 & 1,611 & 0.223 (0.210--0.234) & $5.35\times10^{-239}$ & $1.10\times10^{-238}$ \\
external & Cervix & EGN & 1 & 1,611 & 0.147 (0.139--0.155) & $1.98\times10^{-254}$ & $4.22\times10^{-254}$ \\
external & Cervix & EGGN & 1 & 1,611 & 0.155 (0.146--0.162) & $1.65\times10^{-246}$ & $3.44\times10^{-246}$ \\
external & Kidney & \textbf{Paladin} & 1 & 3,369 & \textbf{0.069 (0.066--0.072)} & -- & -- \\
external & Kidney & Path2Space & 1 & 3,369 & 0.023 (0.021--0.025) & $<1\times10^{-300}$ & $<1\times10^{-300}$ \\
external & Kidney & MISO & 1 & 3,369 & 0.045 (0.043--0.047) & $1.34\times10^{-204}$ & $2.31\times10^{-204}$ \\
external & Kidney & HiST & 1 & 3,369 & 0.011 (0.010--0.012) & $<1\times10^{-300}$ & $<1\times10^{-300}$ \\
external & Kidney & EGN & 1 & 3,369 & -0.007 (-0.008--(-0.006)) & $<1\times10^{-300}$ & $<1\times10^{-300}$ \\
external & Kidney & EGGN & 1 & 3,369 & 0.016 (0.014--0.017) & $<1\times10^{-300}$ & $<1\times10^{-300}$ \\
external & Lung & \textbf{Paladin} & 11 & 3,600 & \textbf{0.163 (0.158--0.169)} & -- & -- \\
external & Lung & Path2Space & 11 & 3,600 & 0.105 (0.100--0.109) & $<1\times10^{-300}$ & $<1\times10^{-300}$ \\
external & Lung & MISO & 11 & 3,600 & 0.085 (0.082--0.090) & $<1\times10^{-300}$ & $<1\times10^{-300}$ \\
external & Lung & HiST & 11 & 3,600 & 0.140 (0.135--0.145) & $5.06\times10^{-57}$ & $5.70\times10^{-57}$ \\
external & Lung & EGN & 11 & 3,600 & 0.027 (0.023--0.030) & $<1\times10^{-300}$ & $<1\times10^{-300}$ \\
external & Lung & EGGN & 11 & 3,600 & 0.043 (0.040--0.046) & $<1\times10^{-300}$ & $<1\times10^{-300}$ \\
external & Lymphoid tissue & Paladin & 3 & 3,563 & 0.089 (0.086--0.093) & -- & -- \\
external & Lymphoid tissue & Path2Space & 3 & 3,563 & 0.051 (0.048--0.053) & $1.84\times10^{-232}$ & $3.58\times10^{-232}$ \\
external & Lymphoid tissue & \textbf{MISO} & 3 & 3,563 & \textbf{0.123 (0.117--0.128)} & $1.18\times10^{-24}$ & $1.27\times10^{-24}$ \\
external & Lymphoid tissue & HiST & 3 & 3,563 & 0.016 (0.013--0.019) & $<1\times10^{-300}$ & $<1\times10^{-300}$ \\
external & Lymphoid tissue & EGN & 3 & 3,563 & 0.024 (0.022--0.027) & $<1\times10^{-300}$ & $<1\times10^{-300}$ \\
external & Lymphoid tissue & EGGN & 3 & 3,563 & 0.053 (0.050--0.056) & $2.95\times10^{-119}$ & $3.89\times10^{-119}$ \\
external & Ovary & Paladin & 7 & 3,536 & 0.181 (0.175--0.187) & -- & -- \\
external & Ovary & Path2Space & 7 & 3,536 & 0.043 (0.038--0.048) & $<1\times10^{-300}$ & $<1\times10^{-300}$ \\
external & Ovary & \textbf{MISO} & 7 & 3,536 & \textbf{0.220 (0.214--0.226)} & $3.02\times10^{-33}$ & $3.31\times10^{-33}$ \\
external & Ovary & HiST & 7 & 3,536 & 0.038 (0.034--0.042) & $<1\times10^{-300}$ & $<1\times10^{-300}$ \\
external & Ovary & EGN & 7 & 3,536 & -0.024 (-0.030--(-0.019)) & $<1\times10^{-300}$ & $<1\times10^{-300}$ \\
external & Ovary & EGGN & 7 & 3,536 & 0.006 (0.000--0.013) & $2.23\times10^{-286}$ & $5.03\times10^{-286}$ \\
external & Pancreas & Paladin & 1 & 3,328 & 0.247 (0.239--0.255) & -- & -- \\
external & Pancreas & Path2Space & 1 & 3,328 & 0.138 (0.132--0.144) & $<1\times10^{-300}$ & $<1\times10^{-300}$ \\
external & Pancreas & \textbf{MISO} & 1 & 3,328 & \textbf{0.249 (0.241--0.258)} & $5.35\times10^{-7}$ & $5.49\times10^{-7}$ \\
external & Pancreas & HiST & 1 & 3,328 & 0.217 (0.209--0.225) & $2.55\times10^{-223}$ & $4.82\times10^{-223}$ \\
external & Pancreas & EGN & 1 & 3,328 & 0.163 (0.157--0.169) & $<1\times10^{-300}$ & $<1\times10^{-300}$ \\
external & Pancreas & EGGN & 1 & 3,328 & 0.115 (0.110--0.121) & $<1\times10^{-300}$ & $<1\times10^{-300}$ \\
external & Prostate & \textbf{Paladin} & 1 & 3,514 & \textbf{0.212 (0.205--0.220)} & -- & -- \\
external & Prostate & Path2Space & 1 & 3,514 & 0.164 (0.158--0.171) & $<1\times10^{-300}$ & $<1\times10^{-300}$ \\
external & Prostate & MISO & 1 & 3,514 & 0.189 (0.183--0.196) & $2.44\times10^{-211}$ & $4.46\times10^{-211}$ \\
external & Prostate & HiST & 1 & 3,514 & 0.159 (0.152--0.166) & $<1\times10^{-300}$ & $<1\times10^{-300}$ \\
external & Prostate & EGN & 1 & 3,514 & 0.099 (0.094--0.104) & $<1\times10^{-300}$ & $<1\times10^{-300}$ \\
external & Prostate & EGGN & 1 & 3,514 & 0.087 (0.081--0.092) & $<1\times10^{-300}$ & $<1\times10^{-300}$ \\
\end{longtable}
\noindent{\scriptsize Rows use complete-case organ--gene pairs shared by Paladin and all five comparators. Means and 95\% percentile-bootstrap CIs use 2,000 resamples across paired genes within an organ group. Raw $P$ values are two-sided paired Wilcoxon signed-rank tests against Paladin. BH adjustment was applied across the 115 organ-group--comparator tests in this gene regime (23 organ groups $\times$ five comparators). $n$ denotes the paired-gene count; slide counts are reported separately. Bold indicates the highest mean PCC within each organ group.\par}
\normalsize

\clearpage
\scriptsize
\setlength{\tabcolsep}{1.6pt}
\setlength{\LTpre}{0pt}
\setlength{\LTpost}{4pt}
\begin{longtable}{@{}p{0.09\linewidth}p{0.13\linewidth}p{0.14\linewidth}r r p{0.23\linewidth}p{0.11\linewidth}p{0.10\linewidth}@{}}
\caption{\textbf{HEST-1k performance for frozen organ-specific 100-HVG panels by organ group.} The best performance within each comparison setting is shown in bold.}\label{tab:hest_tissue_resolved}\\
\toprule
Evaluation & Organ group & Method & Slides & $n$ pairs & Mean PCC (95\% CI) & Raw $P$ & BH $q$ \\
\midrule
\endfirsthead
\multicolumn{8}{c}{\tablename~\thetable\ continued}\\
\toprule
Evaluation & Organ group & Method & Slides & $n$ pairs & Mean PCC (95\% CI) & Raw $P$ & BH $q$ \\
\midrule
\endhead
\midrule
\multicolumn{8}{r}{Continued on next page}\\
\endfoot
\bottomrule
\endlastfoot
internal & Bladder & Paladin & 2 & 90 & 0.032 (-0.021--0.086) & -- & -- \\
internal & Bladder & Path2Space & 2 & 90 & -0.002 (-0.033--0.027) & 0.227 & 0.246 \\
internal & Bladder & \textbf{MISO} & 2 & 90 & \textbf{0.107 (0.053--0.159)} & 0.011 & 0.013 \\
internal & Bladder & HiST & 2 & 90 & -0.005 (-0.030--0.019) & 0.161 & 0.18 \\
internal & Bladder & EGN & 2 & 90 & 0.064 (0.031--0.096) & 0.749 & 0.756 \\
internal & Bladder & EGGN & 2 & 90 & 0.017 (-0.025--0.058) & 0.325 & 0.35 \\
internal & Colon & \textbf{Paladin} & 17 & 100 & \textbf{0.306 (0.282--0.333)} & -- & -- \\
internal & Colon & Path2Space & 17 & 100 & 0.288 (0.254--0.322) & 0.001 & 0.002 \\
internal & Colon & MISO & 17 & 100 & 0.163 (0.144--0.184) & $1.33\times10^{-17}$ & $2.51\times10^{-16}$ \\
internal & Colon & HiST & 17 & 100 & 0.138 (0.111--0.166) & $8.52\times10^{-18}$ & $2.02\times10^{-16}$ \\
internal & Colon & EGN & 17 & 100 & 0.190 (0.163--0.219) & $1.74\times10^{-17}$ & $2.51\times10^{-16}$ \\
internal & Colon & EGGN & 17 & 100 & 0.125 (0.102--0.149) & $4.02\times10^{-18}$ & $1.90\times10^{-16}$ \\
internal & Brain & Paladin & 9 & 100 & 0.378 (0.331--0.425) & -- & -- \\
internal & Brain & Path2Space & 9 & 100 & 0.366 (0.310--0.427) & 0.375 & 0.396 \\
internal & Brain & MISO & 9 & 100 & 0.221 (0.196--0.244) & $7.56\times10^{-13}$ & $2.12\times10^{-12}$ \\
internal & Brain & HiST & 9 & 100 & 0.282 (0.242--0.326) & $4.96\times10^{-9}$ & $8.91\times10^{-9}$ \\
internal & Brain & \textbf{EGN} & 9 & 100 & \textbf{0.384 (0.328--0.441)} & 0.789 & 0.789 \\
internal & Brain & EGGN & 9 & 100 & 0.195 (0.163--0.229) & $3.38\times10^{-11}$ & $7.62\times10^{-11}$ \\
internal & Breast & \textbf{Paladin} & 12 & 100 & \textbf{0.465 (0.426--0.500)} & -- & -- \\
internal & Breast & Path2Space & 12 & 100 & 0.379 (0.343--0.415) & $3.58\times10^{-10}$ & $7.34\times10^{-10}$ \\
internal & Breast & MISO & 12 & 100 & 0.225 (0.198--0.252) & $1.10\times10^{-15}$ & $5.77\times10^{-15}$ \\
internal & Breast & HiST & 12 & 100 & 0.278 (0.231--0.327) & $3.92\times10^{-13}$ & $1.13\times10^{-12}$ \\
internal & Breast & EGN & 12 & 100 & 0.378 (0.341--0.416) & $5.01\times10^{-11}$ & $1.09\times10^{-10}$ \\
internal & Breast & EGGN & 12 & 100 & 0.363 (0.322--0.400) & $5.13\times10^{-11}$ & $1.09\times10^{-10}$ \\
internal & Cervix & \textbf{Paladin} & 1 & 95 & \textbf{0.200 (0.166--0.236)} & -- & -- \\
internal & Cervix & Path2Space & 1 & 95 & 0.053 (0.035--0.072) & $3.59\times10^{-12}$ & $8.98\times10^{-12}$ \\
internal & Cervix & MISO & 1 & 95 & 0.161 (0.134--0.188) & $6.70\times10^{-5}$ & $9.29\times10^{-5}$ \\
internal & Cervix & HiST & 1 & 95 & 0.158 (0.127--0.187) & 0.001 & 0.001 \\
internal & Cervix & EGN & 1 & 95 & 0.054 (0.034--0.074) & $1.74\times10^{-14}$ & $5.71\times10^{-14}$ \\
internal & Cervix & EGGN & 1 & 95 & 0.056 (0.037--0.074) & $1.00\times10^{-12}$ & $2.67\times10^{-12}$ \\
internal & Uveal tract & \textbf{Paladin} & 2 & 100 & \textbf{0.752 (0.710--0.790)} & -- & -- \\
internal & Uveal tract & Path2Space & 2 & 100 & 0.722 (0.680--0.761) & $7.33\times10^{-9}$ & $1.28\times10^{-8}$ \\
internal & Uveal tract & MISO & 2 & 100 & 0.667 (0.622--0.706) & $5.18\times10^{-17}$ & $5.41\times10^{-16}$ \\
internal & Uveal tract & HiST & 2 & 100 & 0.542 (0.494--0.591) & $4.96\times10^{-18}$ & $1.90\times10^{-16}$ \\
internal & Uveal tract & EGN & 2 & 100 & 0.664 (0.618--0.706) & $1.10\times10^{-16}$ & $7.92\times10^{-16}$ \\
internal & Uveal tract & EGGN & 2 & 100 & 0.638 (0.589--0.684) & $8.78\times10^{-18}$ & $2.02\times10^{-16}$ \\
internal & Kidney & \textbf{Paladin} & 13 & 100 & \textbf{0.334 (0.289--0.382)} & -- & -- \\
internal & Kidney & Path2Space & 13 & 100 & 0.271 (0.229--0.315) & $2.23\times10^{-6}$ & $3.33\times10^{-6}$ \\
internal & Kidney & MISO & 13 & 100 & 0.098 (0.065--0.128) & $1.93\times10^{-15}$ & $9.23\times10^{-15}$ \\
internal & Kidney & HiST & 13 & 100 & 0.189 (0.136--0.243) & $5.05\times10^{-15}$ & $2.23\times10^{-14}$ \\
internal & Kidney & EGN & 13 & 100 & 0.275 (0.236--0.317) & $4.36\times10^{-6}$ & $6.42\times10^{-6}$ \\
internal & Kidney & EGGN & 13 & 100 & 0.190 (0.148--0.231) & $1.20\times10^{-14}$ & $4.20\times10^{-14}$ \\
internal & Liver & \textbf{Paladin} & 4 & 100 & \textbf{0.285 (0.227--0.336)} & -- & -- \\
internal & Liver & Path2Space & 4 & 100 & 0.266 (0.218--0.311) & 0.186 & 0.205 \\
internal & Liver & MISO & 4 & 100 & 0.145 (0.104--0.182) & $5.26\times10^{-7}$ & $8.18\times10^{-7}$ \\
internal & Liver & HiST & 4 & 100 & 0.226 (0.175--0.280) & $2.75\times10^{-4}$ & $3.68\times10^{-4}$ \\
internal & Liver & EGN & 4 & 100 & 0.208 (0.163--0.250) & $4.89\times10^{-4}$ & $6.40\times10^{-4}$ \\
internal & Liver & EGGN & 4 & 100 & 0.229 (0.173--0.287) & $6.32\times10^{-4}$ & $8.16\times10^{-4}$ \\
internal & Lung & \textbf{Paladin} & 12 & 100 & \textbf{0.549 (0.515--0.586)} & -- & -- \\
internal & Lung & Path2Space & 12 & 100 & 0.487 (0.442--0.529) & $6.06\times10^{-10}$ & $1.22\times10^{-9}$ \\
internal & Lung & MISO & 12 & 100 & 0.278 (0.250--0.305) & $3.90\times10^{-18}$ & $1.90\times10^{-16}$ \\
internal & Lung & HiST & 12 & 100 & 0.411 (0.371--0.450) & $9.54\times10^{-17}$ & $7.31\times10^{-16}$ \\
internal & Lung & EGN & 12 & 100 & 0.436 (0.395--0.474) & $1.80\times10^{-16}$ & $1.22\times10^{-15}$ \\
internal & Lung & EGGN & 12 & 100 & 0.353 (0.311--0.395) & $2.63\times10^{-17}$ & $3.37\times10^{-16}$ \\
internal & Lymphoid tissue & \textbf{Paladin} & 2 & 100 & \textbf{0.098 (0.055--0.142)} & -- & -- \\
internal & Lymphoid tissue & Path2Space & 2 & 100 & 0.068 (0.032--0.107) & 0.001 & 0.002 \\
internal & Lymphoid tissue & MISO & 2 & 100 & 0.075 (0.051--0.101) & 0.357 & 0.38 \\
internal & Lymphoid tissue & \textbf{HiST} & 2 & 100 & \textbf{0.098 (0.053--0.145)} & 0.421 & 0.44 \\
internal & Lymphoid tissue & EGN & 2 & 100 & 0.060 (0.025--0.099) & $5.57\times10^{-6}$ & $8.11\times10^{-6}$ \\
internal & Lymphoid tissue & EGGN & 2 & 100 & 0.053 (0.013--0.091) & $7.96\times10^{-6}$ & $1.14\times10^{-5}$ \\
internal & Ovary & Paladin & 1 & 97 & 0.165 (0.114--0.217) & -- & -- \\
internal & Ovary & Path2Space & 1 & 97 & 0.106 (0.070--0.142) & $4.13\times10^{-5}$ & $5.79\times10^{-5}$ \\
internal & Ovary & \textbf{MISO} & 1 & 97 & \textbf{0.181 (0.130--0.231)} & 0.002 & 0.002 \\
internal & Ovary & HiST & 1 & 97 & 0.120 (0.070--0.174) & 0.001 & 0.001 \\
internal & Ovary & EGN & 1 & 97 & 0.060 (0.025--0.094) & $5.63\times10^{-9}$ & $9.96\times10^{-9}$ \\
internal & Ovary & EGGN & 1 & 97 & 0.137 (0.085--0.190) & 0.011 & 0.013 \\
internal & Pancreas & \textbf{Paladin} & 2 & 100 & \textbf{0.360 (0.304--0.418)} & -- & -- \\
internal & Pancreas & Path2Space & 2 & 100 & 0.297 (0.240--0.353) & $9.90\times10^{-12}$ & $2.37\times10^{-11}$ \\
internal & Pancreas & MISO & 2 & 100 & 0.183 (0.151--0.216) & $1.60\times10^{-9}$ & $3.06\times10^{-9}$ \\
internal & Pancreas & HiST & 2 & 100 & 0.298 (0.237--0.357) & $7.13\times10^{-8}$ & $1.15\times10^{-7}$ \\
internal & Pancreas & EGN & 2 & 100 & 0.284 (0.228--0.340) & $6.55\times10^{-15}$ & $2.69\times10^{-14}$ \\
internal & Pancreas & EGGN & 2 & 100 & 0.305 (0.246--0.365) & $3.58\times10^{-10}$ & $7.34\times10^{-10}$ \\
internal & Prostate & Paladin & 12 & 100 & 0.154 (0.130--0.179) & -- & -- \\
internal & Prostate & Path2Space & 12 & 100 & 0.149 (0.124--0.176) & 0.148 & 0.167 \\
internal & Prostate & \textbf{MISO} & 12 & 100 & \textbf{0.175 (0.153--0.198)} & 0.042 & 0.049 \\
internal & Prostate & HiST & 12 & 100 & 0.070 (0.044--0.100) & $1.23\times10^{-11}$ & $2.88\times10^{-11}$ \\
internal & Prostate & EGN & 12 & 100 & 0.112 (0.086--0.138) & $9.64\times10^{-6}$ & $1.37\times10^{-5}$ \\
internal & Prostate & EGGN & 12 & 100 & 0.069 (0.048--0.091) & $1.93\times10^{-9}$ & $3.64\times10^{-9}$ \\
internal & Skin & \textbf{Paladin} & 16 & 100 & \textbf{0.413 (0.383--0.443)} & -- & -- \\
internal & Skin & Path2Space & 16 & 100 & 0.393 (0.361--0.425) & 0.132 & 0.15 \\
internal & Skin & MISO & 16 & 100 & 0.327 (0.302--0.353) & $1.14\times10^{-14}$ & $4.10\times10^{-14}$ \\
internal & Skin & HiST & 16 & 100 & 0.380 (0.351--0.407) & 0.004 & 0.005 \\
internal & Skin & \textbf{EGN} & 16 & 100 & \textbf{0.413 (0.390--0.437)} & 0.744 & 0.756 \\
internal & Skin & EGGN & 16 & 100 & 0.336 (0.303--0.368) & $3.07\times10^{-9}$ & $5.61\times10^{-9}$ \\
internal & Uterus & Paladin & 1 & 99 & 0.274 (0.237--0.314) & -- & -- \\
internal & Uterus & Path2Space & 1 & 99 & 0.180 (0.149--0.216) & $1.36\times10^{-8}$ & $2.33\times10^{-8}$ \\
internal & Uterus & \textbf{MISO} & 1 & 99 & \textbf{0.298 (0.265--0.333)} & 0.223 & 0.244 \\
internal & Uterus & HiST & 1 & 99 & 0.178 (0.149--0.206) & $1.31\times10^{-6}$ & $2.02\times10^{-6}$ \\
internal & Uterus & EGN & 1 & 99 & 0.089 (0.061--0.116) & $3.82\times10^{-14}$ & $1.22\times10^{-13}$ \\
internal & Uterus & EGGN & 1 & 99 & 0.014 (-0.012--0.038) & $5.78\times10^{-17}$ & $5.54\times10^{-16}$ \\
external & Breast & Paladin & 15 & 99 & 0.190 (0.135--0.244) & -- & -- \\
external & Breast & Path2Space & 15 & 99 & 0.038 (-0.000--0.078) & $1.66\times10^{-11}$ & $3.83\times10^{-11}$ \\
external & Breast & \textbf{MISO} & 15 & 99 & \textbf{0.278 (0.237--0.320)} & $1.66\times10^{-8}$ & $2.81\times10^{-8}$ \\
external & Breast & HiST & 15 & 99 & -0.080 (-0.119--(-0.039)) & $8.23\times10^{-17}$ & $6.76\times10^{-16}$ \\
external & Breast & EGN & 15 & 99 & -0.034 (-0.077--0.006) & $6.31\times10^{-17}$ & $5.58\times10^{-16}$ \\
external & Breast & EGGN & 15 & 99 & 0.026 (-0.018--0.070) & $2.25\times10^{-13}$ & $6.63\times10^{-13}$ \\
external & Cervix & \textbf{Paladin} & 1 & 32 & \textbf{0.463 (0.375--0.548)} & -- & -- \\
external & Cervix & Path2Space & 1 & 32 & 0.372 (0.297--0.450) & $2.80\times10^{-4}$ & $3.71\times10^{-4}$ \\
external & Cervix & MISO & 1 & 32 & 0.455 (0.382--0.526) & 0.443 & 0.459 \\
external & Cervix & HiST & 1 & 32 & 0.283 (0.177--0.380) & $1.40\times10^{-9}$ & $2.72\times10^{-9}$ \\
external & Cervix & EGN & 1 & 32 & 0.234 (0.181--0.286) & $3.26\times10^{-8}$ & $5.36\times10^{-8}$ \\
external & Cervix & EGGN & 1 & 32 & 0.202 (0.144--0.265) & $2.33\times10^{-9}$ & $4.32\times10^{-9}$ \\
external & Kidney & \textbf{Paladin} & 1 & 93 & \textbf{0.166 (0.133--0.198)} & -- & -- \\
external & Kidney & Path2Space & 1 & 93 & 0.058 (0.038--0.081) & $7.47\times10^{-15}$ & $2.95\times10^{-14}$ \\
external & Kidney & MISO & 1 & 93 & 0.105 (0.082--0.129) & $3.79\times10^{-12}$ & $9.28\times10^{-12}$ \\
external & Kidney & HiST & 1 & 93 & 0.020 (0.011--0.029) & $3.16\times10^{-16}$ & $1.91\times10^{-15}$ \\
external & Kidney & EGN & 1 & 93 & 0.002 (-0.011--0.015) & $6.96\times10^{-16}$ & $3.81\times10^{-15}$ \\
external & Kidney & EGGN & 1 & 93 & 0.031 (0.017--0.048) & $6.42\times10^{-15}$ & $2.69\times10^{-14}$ \\
external & Lung & \textbf{Paladin} & 11 & 99 & \textbf{0.272 (0.237--0.310)} & -- & -- \\
external & Lung & Path2Space & 11 & 99 & 0.167 (0.132--0.203) & $1.61\times10^{-12}$ & $4.12\times10^{-12}$ \\
external & Lung & MISO & 11 & 99 & 0.164 (0.131--0.197) & $7.10\times10^{-10}$ & $1.41\times10^{-9}$ \\
external & Lung & HiST & 11 & 99 & 0.200 (0.169--0.229) & $2.65\times10^{-4}$ & $3.58\times10^{-4}$ \\
external & Lung & EGN & 11 & 99 & 0.022 (-0.011--0.055) & $1.75\times10^{-17}$ & $2.51\times10^{-16}$ \\
external & Lung & EGGN & 11 & 99 & 0.060 (0.032--0.088) & $3.48\times10^{-17}$ & $4.01\times10^{-16}$ \\
external & Lymphoid tissue & Paladin & 3 & 98 & 0.075 (0.053--0.098) & -- & -- \\
external & Lymphoid tissue & Path2Space & 3 & 98 & 0.040 (0.025--0.055) & $1.57\times10^{-4}$ & $2.15\times10^{-4}$ \\
external & Lymphoid tissue & \textbf{MISO} & 3 & 98 & \textbf{0.144 (0.120--0.169)} & $4.90\times10^{-7}$ & $7.79\times10^{-7}$ \\
external & Lymphoid tissue & HiST & 3 & 98 & -0.014 (-0.033--0.005) & $5.08\times10^{-16}$ & $2.92\times10^{-15}$ \\
external & Lymphoid tissue & EGN & 3 & 98 & 0.000 (-0.013--0.013) & $9.31\times10^{-14}$ & $2.89\times10^{-13}$ \\
external & Lymphoid tissue & EGGN & 3 & 98 & 0.018 (0.004--0.031) & $1.70\times10^{-6}$ & $2.58\times10^{-6}$ \\
external & Ovary & \textbf{Paladin} & 7 & 100 & \textbf{0.222 (0.176--0.270)} & -- & -- \\
external & Ovary & Path2Space & 7 & 100 & 0.045 (0.005--0.088) & $1.13\times10^{-12}$ & $2.95\times10^{-12}$ \\
external & Ovary & MISO & 7 & 100 & 0.213 (0.172--0.254) & 0.65 & 0.667 \\
external & Ovary & HiST & 7 & 100 & 0.009 (-0.018--0.036) & $3.17\times10^{-15}$ & $1.46\times10^{-14}$ \\
external & Ovary & EGN & 7 & 100 & -0.056 (-0.088--(-0.024)) & $1.38\times10^{-15}$ & $6.90\times10^{-15}$ \\
external & Ovary & EGGN & 7 & 100 & -0.020 (-0.064--0.027) & $1.73\times10^{-13}$ & $5.23\times10^{-13}$ \\
external & Pancreas & \textbf{Paladin} & 1 & 97 & \textbf{0.177 (0.133--0.224)} & -- & -- \\
external & Pancreas & Path2Space & 1 & 97 & 0.092 (0.063--0.125) & $4.29\times10^{-11}$ & $9.48\times10^{-11}$ \\
external & Pancreas & MISO & 1 & 97 & 0.175 (0.129--0.223) & 0.062 & 0.072 \\
external & Pancreas & HiST & 1 & 97 & 0.141 (0.094--0.187) & $4.94\times10^{-7}$ & $7.79\times10^{-7}$ \\
external & Pancreas & EGN & 1 & 97 & 0.130 (0.096--0.165) & $8.58\times10^{-13}$ & $2.35\times10^{-12}$ \\
external & Pancreas & EGGN & 1 & 97 & 0.096 (0.065--0.129) & $1.30\times10^{-14}$ & $4.40\times10^{-14}$ \\
external & Prostate & \textbf{Paladin} & 1 & 93 & \textbf{0.277 (0.236--0.320)} & -- & -- \\
external & Prostate & Path2Space & 1 & 93 & 0.206 (0.173--0.239) & $2.10\times10^{-8}$ & $3.50\times10^{-8}$ \\
external & Prostate & MISO & 1 & 93 & 0.265 (0.233--0.297) & 0.077 & 0.089 \\
external & Prostate & HiST & 1 & 93 & 0.149 (0.105--0.192) & $9.23\times10^{-15}$ & $3.43\times10^{-14}$ \\
external & Prostate & EGN & 1 & 93 & 0.116 (0.089--0.144) & $7.70\times10^{-15}$ & $2.95\times10^{-14}$ \\
external & Prostate & EGGN & 1 & 93 & 0.074 (0.035--0.115) & $2.70\times10^{-16}$ & $1.72\times10^{-15}$ \\
\end{longtable}
\noindent{\scriptsize Rows use complete-case organ--gene pairs shared by Paladin and all five comparators. Means and 95\% percentile-bootstrap CIs use 2,000 resamples across paired genes within an organ group. Raw $P$ values are two-sided paired Wilcoxon signed-rank tests against Paladin. BH adjustment was applied across the 115 organ-group--comparator tests in this gene regime (23 organ groups $\times$ five comparators). $n$ denotes the paired-gene count; slide counts are reported separately. Bold indicates the highest mean PCC within each organ group.\par}
\normalsize

\clearpage
\scriptsize
\setlength{\tabcolsep}{1.6pt}
\setlength{\LTpre}{0pt}
\setlength{\LTpost}{4pt}
\begin{longtable}{@{}p{0.12\linewidth}p{0.09\linewidth}p{0.11\linewidth}p{0.14\linewidth}r p{0.27\linewidth}p{0.12\linewidth}@{}}
\caption{\textbf{Pooled comparisons with specialized spatial-transcriptomics foundation models.} The best performance within each comparison setting is shown in bold.}\label{tab:hest_specialized_ablation}\\
\toprule
Comparison & Evaluation & Gene set & Method & $n$ pairs & Mean PCC (95\% CI) & Raw $P$ \\
\midrule
\endfirsthead
\multicolumn{7}{c}{\tablename~\thetable\ continued}\\
\toprule
Comparison & Evaluation & Gene set & Method & $n$ pairs & Mean PCC (95\% CI) & Raw $P$ \\
\midrule
\endhead
\midrule
\multicolumn{7}{r}{Continued on next page}\\
\endfoot
\bottomrule
\endlastfoot
OmiCLIP & external & All genes & \textbf{Paladin} & 18,826 & \textbf{0.227 (0.224--0.231)} & -- \\
OmiCLIP & external & All genes & OmiCLIP & 18,826 & 0.075 (0.072--0.078) & $<1\times10^{-300}$ \\
OmiCLIP & external & 100-HVG panel & \textbf{Paladin} & 555 & \textbf{0.277 (0.257--0.297)} & -- \\
OmiCLIP & external & 100-HVG panel & OmiCLIP & 555 & 0.102 (0.085--0.119) & $8.83\times10^{-61}$ \\
STPath & external & All genes & \textbf{Paladin} & 15,264 & \textbf{0.225 (0.221--0.228)} & -- \\
STPath & external & All genes & STPath & 15,264 & 0.171 (0.168--0.174) & $<1\times10^{-300}$ \\
STPath & external & 100-HVG panel & \textbf{Paladin} & 461 & \textbf{0.274 (0.252--0.297)} & -- \\
STPath & external & 100-HVG panel & STPath & 461 & 0.250 (0.230--0.271) & $4.76\times10^{-6}$ \\
DeepSpot & external & All genes & \textbf{Paladin} & 1,674 & \textbf{0.290 (0.280--0.300)} & -- \\
DeepSpot & external & All genes & DeepSpot & 1,674 & 0.040 (0.034--0.046) & $2.63\times10^{-247}$ \\
DeepSpot & external & 100-HVG panel & \textbf{Paladin} & 69 & \textbf{0.398 (0.358--0.437)} & -- \\
DeepSpot & external & 100-HVG panel & DeepSpot & 69 & 0.073 (0.040--0.108) & $6.78\times10^{-13}$ \\
\end{longtable}
\noindent{\scriptsize Each specialized foundation-model comparison uses its own overlap with Paladin: OmiCLIP, 25 external slides from six organ groups; STPath, 23 slides from five organ groups; and DeepSpot, four lung slides. Means, CIs and raw $P$ values use the same technical pair-level procedures as \SuppTabref{\ref{tab:hest_comprehensive}}.\par}
\normalsize

\clearpage
\scriptsize
\setlength{\tabcolsep}{1.6pt}
\setlength{\LTpre}{0pt}
\setlength{\LTpost}{4pt}
\begin{longtable}{@{}p{0.09\linewidth}p{0.09\linewidth}p{0.11\linewidth}p{0.12\linewidth}r r p{0.20\linewidth}p{0.10\linewidth}p{0.09\linewidth}@{}}
\caption{\textbf{Specialized spatial-transcriptomics foundation-model comparisons by organ group.} The best performance within each comparison setting is shown in bold.}\label{tab:hest_foundation_detailed}\\
\toprule
Comparison & Gene set & Organ group & Method & Slides & $n$ pairs & Mean PCC (95\% CI) & Raw $P$ & BH $q$ \\
\midrule
\endfirsthead
\multicolumn{9}{c}{\tablename~\thetable\ continued}\\
\toprule
Comparison & Gene set & Organ group & Method & Slides & $n$ pairs & Mean PCC (95\% CI) & Raw $P$ & BH $q$ \\
\midrule
\endhead
\midrule
\multicolumn{9}{r}{Continued on next page}\\
\endfoot
\bottomrule
\endlastfoot
OmiCLIP & All genes & Breast & \textbf{Paladin} & 13 & 3,350 & \textbf{0.253 (0.244--0.261)} & -- & -- \\
OmiCLIP & All genes & Breast & OmiCLIP & 13 & 3,350 & -0.023 (-0.028--(-0.017)) & $<1\times10^{-300}$ & $<1\times10^{-300}$ \\
OmiCLIP & All genes & Lung & \textbf{Paladin} & 4 & 1,674 & \textbf{0.290 (0.280--0.300)} & -- & -- \\
OmiCLIP & All genes & Lung & OmiCLIP & 4 & 1,674 & 0.121 (0.116--0.126) & $6.69\times10^{-190}$ & $8.03\times10^{-190}$ \\
OmiCLIP & All genes & Lymphoid tissue & \textbf{Paladin} & 1 & 3,502 & \textbf{0.268 (0.260--0.275)} & -- & -- \\
OmiCLIP & All genes & Lymphoid tissue & OmiCLIP & 1 & 3,502 & 0.130 (0.123--0.138) & $<1\times10^{-300}$ & $<1\times10^{-300}$ \\
OmiCLIP & All genes & Ovary & \textbf{Paladin} & 5 & 3,458 & \textbf{0.128 (0.123--0.134)} & -- & -- \\
OmiCLIP & All genes & Ovary & OmiCLIP & 5 & 3,458 & 0.119 (0.112--0.126) & 0.006 & 0.006 \\
OmiCLIP & All genes & Pancreas & \textbf{Paladin} & 1 & 3,328 & \textbf{0.247 (0.239--0.255)} & -- & -- \\
OmiCLIP & All genes & Pancreas & OmiCLIP & 1 & 3,328 & -0.007 (-0.011--(-0.003)) & $<1\times10^{-300}$ & $<1\times10^{-300}$ \\
OmiCLIP & All genes & Prostate & \textbf{Paladin} & 1 & 3,514 & \textbf{0.212 (0.205--0.220)} & -- & -- \\
OmiCLIP & All genes & Prostate & OmiCLIP & 1 & 3,514 & 0.124 (0.119--0.129) & $<1\times10^{-300}$ & $<1\times10^{-300}$ \\
OmiCLIP & 100-HVG panel & Breast & \textbf{Paladin} & 13 & 99 & \textbf{0.488 (0.445--0.530)} & -- & -- \\
OmiCLIP & 100-HVG panel & Breast & OmiCLIP & 13 & 99 & 0.025 (-0.020--0.070) & $2.29\times10^{-17}$ & $1.38\times10^{-16}$ \\
OmiCLIP & 100-HVG panel & Lung & \textbf{Paladin} & 4 & 69 & \textbf{0.398 (0.359--0.436)} & -- & -- \\
OmiCLIP & 100-HVG panel & Lung & OmiCLIP & 4 & 69 & 0.164 (0.134--0.193) & $2.38\times10^{-12}$ & $2.85\times10^{-12}$ \\
OmiCLIP & 100-HVG panel & Lymphoid tissue & \textbf{Paladin} & 1 & 98 & \textbf{0.270 (0.231--0.310)} & -- & -- \\
OmiCLIP & 100-HVG panel & Lymphoid tissue & OmiCLIP & 1 & 98 & 0.178 (0.127--0.226) & $1.32\times10^{-13}$ & $2.64\times10^{-13}$ \\
OmiCLIP & 100-HVG panel & Ovary & Paladin & 5 & 99 & 0.085 (0.050--0.123) & -- & -- \\
OmiCLIP & 100-HVG panel & Ovary & \textbf{OmiCLIP} & 5 & 99 & \textbf{0.088 (0.036--0.138)} & 0.544 & 0.544 \\
OmiCLIP & 100-HVG panel & Pancreas & \textbf{Paladin} & 1 & 97 & \textbf{0.177 (0.132--0.226)} & -- & -- \\
OmiCLIP & 100-HVG panel & Pancreas & OmiCLIP & 1 & 97 & 0.060 (0.037--0.085) & $1.17\times10^{-12}$ & $1.76\times10^{-12}$ \\
OmiCLIP & 100-HVG panel & Prostate & \textbf{Paladin} & 1 & 93 & \textbf{0.277 (0.234--0.318)} & -- & -- \\
OmiCLIP & 100-HVG panel & Prostate & OmiCLIP & 1 & 93 & 0.117 (0.087--0.147) & $1.30\times10^{-15}$ & $3.90\times10^{-15}$ \\
STPath & All genes & Breast & \textbf{Paladin} & 13 & 3,350 & \textbf{0.253 (0.245--0.261)} & -- & -- \\
STPath & All genes & Breast & STPath & 13 & 3,350 & 0.205 (0.197--0.213) & $5.03\times10^{-194}$ & $1.26\times10^{-193}$ \\
STPath & All genes & Lung & \textbf{Paladin} & 4 & 1,674 & \textbf{0.290 (0.279--0.300)} & -- & -- \\
STPath & All genes & Lung & STPath & 4 & 1,674 & 0.232 (0.223--0.241) & $7.82\times10^{-106}$ & $1.30\times10^{-105}$ \\
STPath & All genes & Lymphoid tissue & \textbf{Paladin} & 1 & 3,502 & \textbf{0.268 (0.260--0.275)} & -- & -- \\
STPath & All genes & Lymphoid tissue & STPath & 1 & 3,502 & 0.253 (0.245--0.261) & $1.01\times10^{-64}$ & $1.26\times10^{-64}$ \\
STPath & All genes & Ovary & \textbf{Paladin} & 4 & 3,410 & \textbf{0.099 (0.094--0.103)} & -- & -- \\
STPath & All genes & Ovary & \textbf{STPath} & 4 & 3,410 & \textbf{0.099 (0.095--0.104)} & 0.578 & 0.578 \\
STPath & All genes & Pancreas & \textbf{Paladin} & 1 & 3,328 & \textbf{0.247 (0.239--0.255)} & -- & -- \\
STPath & All genes & Pancreas & STPath & 1 & 3,328 & 0.094 (0.090--0.099) & $<1\times10^{-300}$ & $<1\times10^{-300}$ \\
STPath & 100-HVG panel & Breast & \textbf{Paladin} & 13 & 99 & \textbf{0.488 (0.446--0.530)} & -- & -- \\
STPath & 100-HVG panel & Breast & STPath & 13 & 99 & 0.478 (0.439--0.513) & 0.164 & 0.205 \\
STPath & 100-HVG panel & Lung & \textbf{Paladin} & 4 & 69 & \textbf{0.398 (0.358--0.437)} & -- & -- \\
STPath & 100-HVG panel & Lung & STPath & 4 & 69 & 0.342 (0.306--0.376) & $4.72\times10^{-6}$ & $1.18\times10^{-5}$ \\
STPath & 100-HVG panel & Lymphoid tissue & Paladin & 1 & 98 & 0.270 (0.233--0.309) & -- & -- \\
STPath & 100-HVG panel & Lymphoid tissue & \textbf{STPath} & 1 & 98 & \textbf{0.301 (0.256--0.345)} & 0.002 & 0.003 \\
STPath & 100-HVG panel & Ovary & Paladin & 4 & 98 & 0.071 (0.044--0.100) & -- & -- \\
STPath & 100-HVG panel & Ovary & \textbf{STPath} & 4 & 98 & \textbf{0.087 (0.057--0.117)} & 0.435 & 0.435 \\
STPath & 100-HVG panel & Pancreas & \textbf{Paladin} & 1 & 97 & \textbf{0.177 (0.135--0.222)} & -- & -- \\
STPath & 100-HVG panel & Pancreas & STPath & 1 & 97 & 0.066 (0.042--0.091) & $1.56\times10^{-13}$ & $7.81\times10^{-13}$ \\
DeepSpot & All genes & Lung & \textbf{Paladin} & 4 & 1,674 & \textbf{0.290 (0.280--0.300)} & -- & -- \\
DeepSpot & All genes & Lung & DeepSpot & 4 & 1,674 & 0.040 (0.034--0.046) & $2.63\times10^{-247}$ & $2.63\times10^{-247}$ \\
DeepSpot & 100-HVG panel & Lung & \textbf{Paladin} & 4 & 69 & \textbf{0.398 (0.358--0.438)} & -- & -- \\
DeepSpot & 100-HVG panel & Lung & DeepSpot & 4 & 69 & 0.073 (0.040--0.109) & $6.78\times10^{-13}$ & $6.78\times10^{-13}$ \\
\end{longtable}
\noindent{\scriptsize All rows are external HEST comparisons on the organ- and method-specific slide overlap. Raw $P$ values are two-sided paired Wilcoxon signed-rank tests across matched gene-level PCC values. BH adjustment was performed separately within the six OmiCLIP organ tests, five STPath organ tests and one DeepSpot organ test for each gene regime. $n$ is the number of paired genes; organ-specific slide counts are given in the Methods and source-data ledger.\par}
\normalsize

\clearpage
\begin{longtable}{@{}p{0.16\linewidth}p{0.16\linewidth}p{0.60\linewidth}@{}}
\caption{\textbf{Fixed marker-gene signatures used for Starfysh-derived cell-composition consistency.} Before each slide was analyzed, markers were intersected with the anchored 4,048-gene panel and the genes measured on that slide. A lineage was retained only when at least three listed markers were measurable; the identical retained signature was used for observed expression and every prediction method.}
\label{tab:starfysh_markers}\\
\toprule
Scope & Lineage & Marker genes before per-slide filtering \\
\midrule
\endfirsthead
\multicolumn{3}{l}{\textit{Supplementary Table~\thetable{} continued}}\\
\toprule
Scope & Lineage & Marker genes before per-slide filtering \\
\midrule
\endhead
All organs & Epithelial & EPCAM, KRT8, KRT18, KRT19, KRT7, CDH1, ELF3, KRT5, CLDN4, KRT17, MUC1, CEACAM5, CLDN7, CLDN3 \\
All organs & Fibroblast & COL1A1, COL1A2, COL3A1, DCN, LUM, PDGFRA, FN1, COL6A3, COL5A1, COL5A2, POSTN, FBLN1, COL14A1, SFRP2, FAP \\
All organs & T/NK & CD3D, CD3E, CD2, IL7R, GZMK, SKAP1, CD28, LCK, GZMB, PRF1, NCAM1 \\
All organs & B/plasma & MS4A1, CD79A, CD79B, CD19, BANK1, TCL1A, XBP1, PRDM1, SLAMF7, IRF4, POU2AF1, TNFRSF17 \\
All organs & Myeloid & LYZ, APOE, SPP1, MARCO, CSF1R, VCAN, S100A8, S100A9 \\
All organs & Smooth muscle & MYH11, DES, CNN1, PLN, ACTG2, PCP4, TAGLN, MYLK \\
Brain & Neuronal & SYT1, SNAP25, MAP2, NEFL, NEFM, STMN2, GAP43, RBFOX3 \\
Brain & Astrocytic & GFAP, AQP4, ALDH1L1, SLC1A3, S100B \\
Brain & Oligodendrocytic & MOG, PLP1, MAG, OLIG1, OLIG2, SOX10 \\
Liver & Hepatocyte & ALB, APOB, TTR, APOA1, TF, CYP2E1, HP, FGA, FGB, SERPINA1 \\
Eye and skin & Melanocyte & MLANA, TYR, DCT, TYRP1, MITF, SOX10 \\
Breast & Adipocyte & ADIPOQ, FABP4, PLIN1, LPL, GPD1 \\
\bottomrule
\end{longtable}
\clearpage

\clearpage
\scriptsize
\setlength{\tabcolsep}{1.6pt}
\setlength{\LTpre}{0pt}
\setlength{\LTpost}{4pt}
\begin{longtable}{@{}p{0.10\linewidth}p{0.19\linewidth}p{0.15\linewidth}r p{0.18\linewidth}p{0.12\linewidth}p{0.10\linewidth}@{}}
\caption{\textbf{Cell-composition consistency results shown in \Figref{2k}.} The best performance within each comparison setting is shown in bold.}\label{tab:composition_consistency}\\
\toprule
Evaluation & Metric & Method & $n$ groups & Mean $\pm$ s.e.m. & Raw $P$ & BH $q$ \\
\midrule
\endfirsthead
\multicolumn{7}{c}{\tablename~\thetable\ continued}\\
\toprule
Evaluation & Metric & Method & $n$ groups & Mean $\pm$ s.e.m. & Raw $P$ & BH $q$ \\
\midrule
\endhead
\midrule
\multicolumn{7}{r}{Continued on next page}\\
\endfoot
\bottomrule
\endlastfoot
internal & Cell-type spatial PCC & \textbf{Paladin} & 15 & \textbf{0.186 $\pm$ 0.022} & -- & -- \\
internal & Cell-type spatial PCC & Path2Space & 15 & 0.126 $\pm$ 0.019 & $6.10\times10^{-5}$ & $7.63\times10^{-5}$ \\
internal & Cell-type spatial PCC & MISO & 15 & 0.126 $\pm$ 0.027 & 0.00153 & 0.00153 \\
internal & Cell-type spatial PCC & HiST & 15 & 0.034 $\pm$ 0.012 & $6.10\times10^{-5}$ & $7.63\times10^{-5}$ \\
internal & Cell-type spatial PCC & EGN & 15 & 0.081 $\pm$ 0.019 & $6.10\times10^{-5}$ & $7.63\times10^{-5}$ \\
internal & Cell-type spatial PCC & EGGN & 15 & 0.056 $\pm$ 0.012 & $6.10\times10^{-5}$ & $7.63\times10^{-5}$ \\
internal & RMSE & \textbf{Paladin} & 15 & \textbf{0.230 $\pm$ 0.006} & -- & -- \\
internal & RMSE & Path2Space & 15 & 0.247 $\pm$ 0.006 & $8.54\times10^{-4}$ & 0.00107 \\
internal & RMSE & MISO & 15 & 0.242 $\pm$ 0.005 & 0.0125 & 0.0125 \\
internal & RMSE & HiST & 15 & 0.262 $\pm$ 0.004 & $1.22\times10^{-4}$ & $6.10\times10^{-4}$ \\
internal & RMSE & EGN & 15 & 0.254 $\pm$ 0.006 & $8.54\times10^{-4}$ & 0.00107 \\
internal & RMSE & EGGN & 15 & 0.258 $\pm$ 0.004 & $6.10\times10^{-4}$ & 0.00107 \\
internal & JSD & \textbf{Paladin} & 15 & \textbf{0.291 $\pm$ 0.014} & -- & -- \\
internal & JSD & Path2Space & 15 & 0.321 $\pm$ 0.011 & $8.54\times10^{-4}$ & 0.00107 \\
internal & JSD & MISO & 15 & 0.314 $\pm$ 0.013 & 0.00836 & 0.00836 \\
internal & JSD & HiST & 15 & 0.352 $\pm$ 0.008 & $6.10\times10^{-5}$ & $3.05\times10^{-4}$ \\
internal & JSD & EGN & 15 & 0.335 $\pm$ 0.010 & $6.10\times10^{-4}$ & 0.00102 \\
internal & JSD & EGGN & 15 & 0.343 $\pm$ 0.008 & $6.10\times10^{-4}$ & 0.00102 \\
external & Cell-type spatial PCC & \textbf{Paladin} & 8 & \textbf{0.344 $\pm$ 0.063} & -- & -- \\
external & Cell-type spatial PCC & Path2Space & 8 & 0.238 $\pm$ 0.050 & 0.00781 & 0.00977 \\
external & Cell-type spatial PCC & MISO & 8 & 0.297 $\pm$ 0.068 & 0.0156 & 0.0156 \\
external & Cell-type spatial PCC & HiST & 8 & 0.089 $\pm$ 0.015 & 0.00781 & 0.00977 \\
external & Cell-type spatial PCC & EGN & 8 & 0.184 $\pm$ 0.046 & 0.00781 & 0.00977 \\
external & Cell-type spatial PCC & EGGN & 8 & 0.119 $\pm$ 0.025 & 0.00781 & 0.00977 \\
external & RMSE & \textbf{Paladin} & 8 & \textbf{0.212 $\pm$ 0.020} & -- & -- \\
external & RMSE & Path2Space & 8 & 0.244 $\pm$ 0.018 & 0.00781 & 0.00781 \\
external & RMSE & MISO & 8 & 0.226 $\pm$ 0.019 & 0.00781 & 0.00781 \\
external & RMSE & HiST & 8 & 0.281 $\pm$ 0.010 & 0.00781 & 0.00781 \\
external & RMSE & EGN & 8 & 0.256 $\pm$ 0.013 & 0.00781 & 0.00781 \\
external & RMSE & EGGN & 8 & 0.272 $\pm$ 0.010 & 0.00781 & 0.00781 \\
external & JSD & \textbf{Paladin} & 8 & \textbf{0.227 $\pm$ 0.030} & -- & -- \\
external & JSD & Path2Space & 8 & 0.276 $\pm$ 0.025 & 0.00781 & 0.00781 \\
external & JSD & MISO & 8 & 0.251 $\pm$ 0.033 & 0.00781 & 0.00781 \\
external & JSD & HiST & 8 & 0.339 $\pm$ 0.015 & 0.00781 & 0.00781 \\
external & JSD & EGN & 8 & 0.299 $\pm$ 0.025 & 0.00781 & 0.00781 \\
external & JSD & EGGN & 8 & 0.326 $\pm$ 0.017 & 0.00781 & 0.00781 \\
\end{longtable}
\noindent{\scriptsize The organ group is the analysis unit. All six methods use identical complete slide sets: 106 internal slides from 15 organ groups and 40 external slides from eight organ groups. Cell-type spatial PCC is higher-is-better, whereas RMSE and base-2 Jensen--Shannon divergence (JSD) are lower-is-better. Slide-level metrics were averaged within organ group, and values are unweighted organ-group means $\pm$ s.e.m. Raw $P$ values are two-sided paired Wilcoxon signed-rank tests across organ-group values. BH $q$ values were regenerated from the supplied raw values within each evaluation-split--metric family of five Paladin-versus-baseline comparisons. Cell types are nested within organs and are not treated as independent replicates. The reference composition is inferred from observed expression rather than measured cell counts; the table therefore reports expression-implied composition consistency rather than absolute cell-composition accuracy.\par}
\normalsize

\clearpage
\scriptsize
\setlength{\tabcolsep}{2pt}
\setlength{\LTpre}{0pt}
\setlength{\LTpost}{4pt}
\begin{longtable}{@{}p{0.13\linewidth}p{0.10\linewidth}p{0.12\linewidth}p{0.13\linewidth}r p{0.21\linewidth}p{0.13\linewidth}@{}}
\caption{\textbf{Bulk molecular performance against Path2Omics and DeepPT.} The 100-feature panels were selected separately for each cancer type and omics task using only TCGA training patients and were frozen before internal and external evaluation. The best performance within each comparison setting is shown in bold.}\label{tab:bulk_comprehensive}\\
\toprule
Evaluation & Modality & Feature set & Method & $n$ & Mean PCC (95\% CI) & $P$ versus Paladin \\
\midrule
\endfirsthead
\multicolumn{7}{c}{\tablename~\thetable\ continued}\\
\toprule
Evaluation & Modality & Feature set & Method & $n$ & Mean PCC (95\% CI) & $P$ versus Paladin \\
\midrule
\endhead
\midrule
\multicolumn{7}{r}{Continued on next page}\\
\endfoot
\bottomrule
\endlastfoot
TCGA internal & mRNA & All features & \textbf{Paladin} & 124,724 & \textbf{0.273 (0.271--0.274)} & -- \\
TCGA internal & mRNA & All features & Path2Omics & 124,724 & 0.133 (0.132--0.135) & $<1\times10^{-300}$ \\
TCGA internal & mRNA & All features & DeepPT & 124,724 & 0.135 (0.134--0.136) & $<1\times10^{-300}$ \\
TCGA internal & DNA methylation & All features & \textbf{Paladin} & 228,925 & \textbf{0.230 (0.229--0.231)} & -- \\
TCGA internal & DNA methylation & All features & Path2Omics & 228,925 & 0.119 (0.118--0.120) & $<1\times10^{-300}$ \\
TCGA internal & DNA methylation & All features & DeepPT & 228,925 & 0.120 (0.119--0.121) & $<1\times10^{-300}$ \\
TCGA internal & CNV & All features & \textbf{Paladin} & 125,023 & \textbf{0.174 (0.173--0.175)} & -- \\
TCGA internal & CNV & All features & Path2Omics & 125,023 & 0.107 (0.106--0.108) & $<1\times10^{-300}$ \\
TCGA internal & CNV & All features & DeepPT & 125,023 & 0.104 (0.102--0.105) & $<1\times10^{-300}$ \\
TCGA internal & miRNA & All features & \textbf{Paladin} & 22,352 & \textbf{0.221 (0.218--0.224)} & -- \\
TCGA internal & miRNA & All features & Path2Omics & 22,352 & 0.100 (0.097--0.103) & $<1\times10^{-300}$ \\
TCGA internal & miRNA & All features & DeepPT & 22,352 & 0.100 (0.098--0.103) & $<1\times10^{-300}$ \\
TCGA internal & VAF & All features & \textbf{Paladin} & 46,891 & \textbf{0.066 (0.064--0.068)} & -- \\
TCGA internal & VAF & All features & Path2Omics & 46,891 & 0.017 (0.015--0.018) & $1.36\times10^{-152}$ \\
TCGA internal & VAF & All features & DeepPT & 46,891 & 0.014 (0.013--0.015) & $2.59\times10^{-183}$ \\
CPTAC external & mRNA & All features & \textbf{Paladin} & 36,601 & \textbf{0.216 (0.214--0.218)} & -- \\
CPTAC external & mRNA & All features & Path2Omics & 36,601 & 0.141 (0.139--0.142) & $<1\times10^{-300}$ \\
CPTAC external & mRNA & All features & DeepPT & 36,601 & 0.144 (0.143--0.146) & $<1\times10^{-300}$ \\
CPTAC external & CNV & All features & \textbf{Paladin} & 35,284 & \textbf{0.144 (0.142--0.146)} & -- \\
CPTAC external & CNV & All features & Path2Omics & 35,284 & 0.112 (0.110--0.113) & $<1\times10^{-300}$ \\
CPTAC external & CNV & All features & DeepPT & 35,284 & 0.114 (0.112--0.115) & $3.35\times10^{-269}$ \\
CPTAC external & miRNA & All features & \textbf{Paladin} & 6,468 & \textbf{0.128 (0.124--0.132)} & -- \\
CPTAC external & miRNA & All features & Path2Omics & 6,468 & 0.096 (0.093--0.100) & $1.16\times10^{-69}$ \\
CPTAC external & miRNA & All features & DeepPT & 6,468 & 0.106 (0.102--0.109) & $3.36\times10^{-36}$ \\
CPTAC external & VAF & All features & \textbf{Paladin} & 7,247 & \textbf{0.021 (0.019--0.024)} & -- \\
CPTAC external & VAF & All features & Path2Omics & 7,247 & 0.009 (0.007--0.010) & $5.25\times10^{-47}$ \\
CPTAC external & VAF & All features & DeepPT & 7,247 & 0.006 (0.005--0.008) & $5.54\times10^{-34}$ \\
TCGA internal & mRNA & 100-feature panel & \textbf{Paladin} & 3,093 & \textbf{0.351 (0.341--0.360)} & -- \\
TCGA internal & mRNA & 100-feature panel & Path2Omics & 3,093 & 0.159 (0.150--0.167) & $<1\times10^{-300}$ \\
TCGA internal & mRNA & 100-feature panel & DeepPT & 3,093 & 0.158 (0.149--0.166) & $<1\times10^{-300}$ \\
TCGA internal & DNA methylation & 100-feature panel & \textbf{Paladin} & 3,096 & \textbf{0.260 (0.250--0.269)} & -- \\
TCGA internal & DNA methylation & 100-feature panel & Path2Omics & 3,096 & 0.111 (0.102--0.119) & $1.87\times10^{-230}$ \\
TCGA internal & DNA methylation & 100-feature panel & DeepPT & 3,096 & 0.112 (0.103--0.120) & $3.10\times10^{-227}$ \\
TCGA internal & CNV & 100-feature panel & \textbf{Paladin} & 3,100 & \textbf{0.282 (0.273--0.291)} & -- \\
TCGA internal & CNV & 100-feature panel & Path2Omics & 3,100 & 0.145 (0.138--0.152) & $2.97\times10^{-196}$ \\
TCGA internal & CNV & 100-feature panel & DeepPT & 3,100 & 0.122 (0.115--0.130) & $9.71\times10^{-221}$ \\
TCGA internal & miRNA & 100-feature panel & \textbf{Paladin} & 3,098 & \textbf{0.298 (0.289--0.307)} & -- \\
TCGA internal & miRNA & 100-feature panel & Path2Omics & 3,098 & 0.103 (0.094--0.111) & $1.91\times10^{-289}$ \\
TCGA internal & miRNA & 100-feature panel & DeepPT & 3,098 & 0.104 (0.096--0.112) & $2.19\times10^{-289}$ \\
TCGA internal & VAF & 100-feature panel & \textbf{Paladin} & 1,784 & \textbf{0.091 (0.081--0.101)} & -- \\
TCGA internal & VAF & 100-feature panel & Path2Omics & 1,784 & 0.030 (0.023--0.038) & $4.63\times10^{-16}$ \\
TCGA internal & VAF & 100-feature panel & DeepPT & 1,784 & 0.028 (0.020--0.035) & $1.85\times10^{-17}$ \\
CPTAC external & mRNA & 100-feature panel & \textbf{Paladin} & 780 & \textbf{0.280 (0.267--0.292)} & -- \\
CPTAC external & mRNA & 100-feature panel & Path2Omics & 780 & 0.141 (0.131--0.152) & $3.35\times10^{-88}$ \\
CPTAC external & mRNA & 100-feature panel & DeepPT & 780 & 0.141 (0.130--0.153) & $1.93\times10^{-88}$ \\
CPTAC external & CNV & 100-feature panel & \textbf{Paladin} & 811 & \textbf{0.239 (0.223--0.254)} & -- \\
CPTAC external & CNV & 100-feature panel & Path2Omics & 811 & 0.139 (0.127--0.150) & $7.11\times10^{-61}$ \\
CPTAC external & CNV & 100-feature panel & DeepPT & 811 & 0.140 (0.129--0.150) & $8.26\times10^{-54}$ \\
CPTAC external & miRNA & 100-feature panel & \textbf{Paladin} & 778 & \textbf{0.155 (0.143--0.167)} & -- \\
CPTAC external & miRNA & 100-feature panel & Path2Omics & 778 & 0.099 (0.089--0.109) & $1.39\times10^{-22}$ \\
CPTAC external & miRNA & 100-feature panel & DeepPT & 778 & 0.108 (0.098--0.118) & $2.32\times10^{-17}$ \\
CPTAC external & VAF & 100-feature panel & \textbf{Paladin} & 188 & \textbf{0.087 (0.067--0.107)} & -- \\
CPTAC external & VAF & 100-feature panel & Path2Omics & 188 & 0.038 (0.024--0.051) & $1.61\times10^{-4}$ \\
CPTAC external & VAF & 100-feature panel & DeepPT & 188 & 0.040 (0.025--0.053) & $7.65\times10^{-5}$ \\
\end{longtable}
\noindent{\scriptsize Means and 2,000-resample percentile-bootstrap 95\% CIs were calculated across matched cancer-type--feature PCC values. Each baseline was compared with Paladin using a two-sided paired Wilcoxon signed-rank test across the same cancer-type--feature values. $n$ denotes the number of matched cancer-type--feature pairs. In TCGA, all six methods use the same measured-target eligibility mask; targets with zero measured variance are excluded, whereas undefined PCCs from constant predictions are assigned zero.\par}
\normalsize

\clearpage
\scriptsize
\setlength{\tabcolsep}{2pt}
\setlength{\LTpre}{0pt}
\setlength{\LTpost}{4pt}
\begin{longtable}{@{}p{0.13\linewidth}p{0.10\linewidth}p{0.12\linewidth}p{0.15\linewidth}r p{0.20\linewidth}p{0.12\linewidth}@{}}
\caption{\textbf{Bulk pathology-backbone and Paladin-architecture ablations.} PA-H0, PA-UNI2 and PA-VI use the Paladin architecture with H-optimus-0, UNI2 and Virchow features, respectively. MLP-H0 uses independent MLP prediction heads on the same H-optimus-0 features. The 100-feature panels were selected separately for each cancer type and omics task using only TCGA training patients and were frozen before internal and external evaluation. The best performance within each comparison setting is shown in bold.}\label{tab:bulk_ablation_comprehensive}\\
\toprule
Evaluation & Modality & Feature set & Model & $n$ & Mean PCC (95\% CI) & $P$ versus PA-H0 \\
\midrule
\endfirsthead
\multicolumn{7}{c}{\tablename~\thetable\ continued}\\
\toprule
Evaluation & Modality & Feature set & Model & $n$ & Mean PCC (95\% CI) & $P$ versus PA-H0 \\
\midrule
\endhead
\midrule
\multicolumn{7}{r}{Continued on next page}\\
\endfoot
\bottomrule
\endlastfoot
TCGA internal & mRNA & All features & \textbf{PA-H0} & 124,724 & \textbf{0.273 (0.271--0.274)} & -- \\
TCGA internal & mRNA & All features & PA-UNI2 & 124,724 & 0.257 (0.255--0.258) & $<1\times10^{-300}$ \\
TCGA internal & mRNA & All features & PA-VI & 124,724 & 0.240 (0.239--0.242) & $<1\times10^{-300}$ \\
TCGA internal & mRNA & All features & MLP-H0 & 124,724 & 0.253 (0.251--0.254) & $<1\times10^{-300}$ \\
TCGA internal & DNA methylation & All features & \textbf{PA-H0} & 228,925 & \textbf{0.230 (0.229--0.231)} & -- \\
TCGA internal & DNA methylation & All features & PA-UNI2 & 228,925 & 0.230 (0.229--0.231) & $7.82\times10^{-20}$ \\
TCGA internal & DNA methylation & All features & PA-VI & 228,925 & 0.203 (0.202--0.204) & $<1\times10^{-300}$ \\
TCGA internal & DNA methylation & All features & MLP-H0 & 228,925 & 0.215 (0.214--0.216) & $<1\times10^{-300}$ \\
TCGA internal & CNV & All features & \textbf{PA-H0} & 125,023 & \textbf{0.174 (0.173--0.175)} & -- \\
TCGA internal & CNV & All features & PA-UNI2 & 125,023 & 0.171 (0.169--0.172) & $2.99\times10^{-21}$ \\
TCGA internal & CNV & All features & PA-VI & 125,023 & 0.135 (0.134--0.136) & $<1\times10^{-300}$ \\
TCGA internal & CNV & All features & MLP-H0 & 125,023 & 0.160 (0.158--0.161) & $<1\times10^{-300}$ \\
TCGA internal & miRNA & All features & \textbf{PA-H0} & 22,352 & \textbf{0.221 (0.218--0.224)} & -- \\
TCGA internal & miRNA & All features & PA-UNI2 & 22,352 & 0.218 (0.215--0.222) & $2.11\times10^{-5}$ \\
TCGA internal & miRNA & All features & PA-VI & 22,352 & 0.192 (0.189--0.195) & $6.14\times10^{-180}$ \\
TCGA internal & miRNA & All features & MLP-H0 & 22,352 & 0.197 (0.194--0.200) & $1.45\times10^{-227}$ \\
TCGA internal & VAF & All features & PA-H0 & 46,891 & 0.066 (0.064--0.068) & -- \\
TCGA internal & VAF & All features & \textbf{PA-UNI2} & 46,891 & \textbf{0.095 (0.093--0.097)} & $2.88\times10^{-128}$ \\
TCGA internal & VAF & All features & PA-VI & 46,891 & 0.042 (0.040--0.044) & $2.30\times10^{-42}$ \\
TCGA internal & VAF & All features & MLP-H0 & 46,891 & 0.055 (0.053--0.057) & $5.23\times10^{-148}$ \\
CPTAC external & mRNA & All features & PA-H0 & 36,601 & 0.216 (0.214--0.218) & -- \\
CPTAC external & mRNA & All features & \textbf{PA-UNI2} & 36,601 & \textbf{0.219 (0.217--0.220)} & $9.47\times10^{-7}$ \\
CPTAC external & mRNA & All features & PA-VI & 36,601 & 0.197 (0.195--0.199) & $1.22\times10^{-227}$ \\
CPTAC external & mRNA & All features & MLP-H0 & 36,601 & 0.185 (0.183--0.186) & $<1\times10^{-300}$ \\
CPTAC external & CNV & All features & PA-H0 & 35,284 & 0.144 (0.142--0.146) & -- \\
CPTAC external & CNV & All features & \textbf{PA-UNI2} & 35,284 & \textbf{0.147 (0.146--0.149)} & $2.45\times10^{-18}$ \\
CPTAC external & CNV & All features & PA-VI & 35,284 & 0.122 (0.121--0.124) & $1.35\times10^{-155}$ \\
CPTAC external & CNV & All features & MLP-H0 & 35,284 & 0.121 (0.119--0.123) & $<1\times10^{-300}$ \\
CPTAC external & miRNA & All features & PA-H0 & 6,468 & 0.128 (0.124--0.132) & -- \\
CPTAC external & miRNA & All features & \textbf{PA-UNI2} & 6,468 & \textbf{0.139 (0.135--0.143)} & $1.64\times10^{-14}$ \\
CPTAC external & miRNA & All features & PA-VI & 6,468 & 0.136 (0.132--0.139) & $3.57\times10^{-7}$ \\
CPTAC external & miRNA & All features & MLP-H0 & 6,468 & 0.105 (0.101--0.108) & $2.58\times10^{-126}$ \\
CPTAC external & VAF & All features & \textbf{PA-H0} & 7,247 & \textbf{0.021 (0.019--0.024)} & -- \\
CPTAC external & VAF & All features & PA-UNI2 & 7,247 & 0.009 (0.008--0.011) & $1.23\times10^{-10}$ \\
CPTAC external & VAF & All features & PA-VI & 7,247 & 0.007 (0.005--0.008) & $6.77\times10^{-80}$ \\
CPTAC external & VAF & All features & MLP-H0 & 7,247 & 0.002 (0.001--0.003) & $2.70\times10^{-33}$ \\
TCGA internal & mRNA & 100-feature panel & \textbf{PA-H0} & 3,093 & \textbf{0.351 (0.341--0.360)} & -- \\
TCGA internal & mRNA & 100-feature panel & PA-UNI2 & 3,093 & 0.320 (0.311--0.330) & $2.06\times10^{-51}$ \\
TCGA internal & mRNA & 100-feature panel & PA-VI & 3,093 & 0.310 (0.301--0.319) & $4.54\times10^{-81}$ \\
TCGA internal & mRNA & 100-feature panel & MLP-H0 & 3,093 & 0.340 (0.331--0.349) & $1.14\times10^{-17}$ \\
TCGA internal & DNA methylation & 100-feature panel & \textbf{PA-H0} & 3,096 & \textbf{0.260 (0.250--0.269)} & -- \\
TCGA internal & DNA methylation & 100-feature panel & PA-UNI2 & 3,096 & 0.240 (0.231--0.250) & $1.05\times10^{-22}$ \\
TCGA internal & DNA methylation & 100-feature panel & PA-VI & 3,096 & 0.219 (0.209--0.228) & $2.48\times10^{-88}$ \\
TCGA internal & DNA methylation & 100-feature panel & MLP-H0 & 3,096 & 0.253 (0.244--0.262) & 0.00774 \\
TCGA internal & CNV & 100-feature panel & \textbf{PA-H0} & 3,100 & \textbf{0.282 (0.273--0.291)} & -- \\
TCGA internal & CNV & 100-feature panel & PA-UNI2 & 3,100 & 0.266 (0.258--0.275) & $4.46\times10^{-22}$ \\
TCGA internal & CNV & 100-feature panel & PA-VI & 3,100 & 0.229 (0.220--0.237) & $2.99\times10^{-64}$ \\
TCGA internal & CNV & 100-feature panel & MLP-H0 & 3,100 & 0.276 (0.267--0.285) & 0.0346 \\
TCGA internal & miRNA & 100-feature panel & \textbf{PA-H0} & 3,098 & \textbf{0.298 (0.289--0.307)} & -- \\
TCGA internal & miRNA & 100-feature panel & PA-UNI2 & 3,098 & 0.284 (0.275--0.292) & $1.30\times10^{-11}$ \\
TCGA internal & miRNA & 100-feature panel & PA-VI & 3,098 & 0.247 (0.238--0.256) & $4.14\times10^{-87}$ \\
TCGA internal & miRNA & 100-feature panel & MLP-H0 & 3,098 & 0.276 (0.268--0.285) & $3.69\times10^{-37}$ \\
TCGA internal & VAF & 100-feature panel & \textbf{PA-H0} & 1,784 & \textbf{0.091 (0.081--0.101)} & -- \\
TCGA internal & VAF & 100-feature panel & PA-UNI2 & 1,784 & 0.088 (0.077--0.100) & $1.16\times10^{-4}$ \\
TCGA internal & VAF & 100-feature panel & PA-VI & 1,784 & 0.054 (0.044--0.065) & $9.57\times10^{-26}$ \\
TCGA internal & VAF & 100-feature panel & MLP-H0 & 1,784 & 0.080 (0.070--0.090) & $5.39\times10^{-10}$ \\
CPTAC external & mRNA & 100-feature panel & \textbf{PA-H0} & 780 & \textbf{0.280 (0.267--0.292)} & -- \\
CPTAC external & mRNA & 100-feature panel & PA-UNI2 & 780 & 0.264 (0.251--0.278) & $2.87\times10^{-6}$ \\
CPTAC external & mRNA & 100-feature panel & PA-VI & 780 & 0.234 (0.221--0.247) & $7.52\times10^{-31}$ \\
CPTAC external & mRNA & 100-feature panel & MLP-H0 & 780 & 0.257 (0.245--0.270) & $1.51\times10^{-18}$ \\
CPTAC external & CNV & 100-feature panel & \textbf{PA-H0} & 811 & \textbf{0.239 (0.223--0.254)} & -- \\
CPTAC external & CNV & 100-feature panel & PA-UNI2 & 811 & 0.227 (0.212--0.241) & $4.25\times10^{-6}$ \\
CPTAC external & CNV & 100-feature panel & PA-VI & 811 & 0.210 (0.194--0.224) & $1.14\times10^{-25}$ \\
CPTAC external & CNV & 100-feature panel & MLP-H0 & 811 & 0.192 (0.177--0.207) & $1.28\times10^{-48}$ \\
CPTAC external & miRNA & 100-feature panel & PA-H0 & 778 & 0.155 (0.143--0.167) & -- \\
CPTAC external & miRNA & 100-feature panel & PA-UNI2 & 778 & 0.156 (0.144--0.167) & 0.786 \\
CPTAC external & miRNA & 100-feature panel & \textbf{PA-VI} & 778 & \textbf{0.159 (0.148--0.171)} & 0.17 \\
CPTAC external & miRNA & 100-feature panel & MLP-H0 & 778 & 0.125 (0.114--0.137) & $4.16\times10^{-25}$ \\
CPTAC external & VAF & 100-feature panel & \textbf{PA-H0} & 188 & \textbf{0.087 (0.067--0.107)} & -- \\
CPTAC external & VAF & 100-feature panel & PA-UNI2 & 188 & 0.061 (0.043--0.079) & 0.007 \\
CPTAC external & VAF & 100-feature panel & PA-VI & 188 & 0.055 (0.040--0.071) & $5.01\times10^{-4}$ \\
CPTAC external & VAF & 100-feature panel & MLP-H0 & 188 & 0.033 (0.019--0.047) & $4.68\times10^{-9}$ \\
\end{longtable}
\noindent{\scriptsize Means and 2,000-resample percentile-bootstrap 95\% CIs were calculated across matched cancer-type--feature PCC values. Comparisons use two-sided paired Wilcoxon signed-rank tests across the same matched cancer-type--feature values; $n$ denotes the number of matched pairs. In TCGA, all six methods use the same measured-target eligibility mask; targets with zero measured variance are excluded, whereas undefined PCCs from constant predictions are assigned zero.\par}
\normalsize

\clearpage
\scriptsize
\setlength{\tabcolsep}{3pt}
\renewcommand{\arraystretch}{1.08}
\setlength{\LTpre}{0pt}
\setlength{\LTpost}{4pt}
\begin{longtable}{@{}p{0.07\linewidth}p{0.28\linewidth}p{0.22\linewidth}p{0.37\linewidth}@{}}
\caption{\textbf{Prespecified clinical-RNA panel and selection rationale.} Three disease-matched genes were selected for each of 31 TCGA cancers before model evaluation to represent diagnostic or lineage identity, molecular subtyping, prognosis, risk stratification or treatment-associated biology. Selection was guided primarily by clinical guidelines, regulatory biomarker lists, consensus recommendations and peer-reviewed pathology evidence, supplemented where necessary by disease-specific biological candidates. The resulting 93 TCGA cancer--gene definitions comprised 67 unique genes. The same frozen genes were evaluated in nine disease-matched CPTAC cohorts, yielding 27 additional external evaluations and 120 evaluated dataset--cohort--gene pairs in total.}\label{tab:clinical_gene_panel}\\
\toprule
Cancer & Disease & Prespecified genes & Selection rationale \\
\midrule
\endfirsthead
\multicolumn{4}{c}{\tablename~\thetable\ continued}\\
\toprule
Cancer & Disease & Prespecified genes & Selection rationale \\
\midrule
\endhead
\midrule
\multicolumn{4}{r}{Continued on next page}\\
\endfoot
\bottomrule
\endlastfoot
ACC & Adrenocortical carcinoma & \textit{IGF2, NR5A1, MKI67} & Diagnostic/lineage and prognostic relevance \\
BLCA & Bladder urothelial carcinoma & \textit{GATA3, KRT5, KRT14} & Luminal--basal subtyping \\
BRCA & Breast invasive carcinoma & \textit{ESR1, PGR, ERBB2} & Predictive biomarker and molecular subtyping \\
CESC & Cervical squamous cell carcinoma and endocervical adenocarcinoma & \textit{CDKN2A, KRT17, CD274} & Diagnostic, prognostic and treatment-response relevance \\
CHOL & Cholangiocarcinoma & \textit{KRT19, EPCAM, MUC1} & Diagnostic/lineage and prognostic relevance \\
COAD & Colon adenocarcinoma & \textit{CDX2, CEACAM5, MLH1} & Diagnostic lineage and mismatch-repair status \\
DLBC & Diffuse large B-cell lymphoma & \textit{MYC, BCL2, BCL6} & Diagnostic subtyping and prognostic relevance \\
ESCA & Esophageal carcinoma & \textit{ERBB2, TP63, KRT5} & Predictive biomarker and histologic subtyping \\
\end{longtable}
\normalsize

\clearpage
\scriptsize
\setlength{\tabcolsep}{2.5pt}
\renewcommand{\arraystretch}{1.08}
\setlength{\LTpre}{0pt}
\setlength{\LTpost}{4pt}
\begin{longtable}{@{}p{0.075\linewidth}p{0.075\linewidth}p{0.075\linewidth}r r p{0.265\linewidth}p{0.265\linewidth}@{}}
\caption{\textbf{Performance across all 120 prespecified clinically relevant RNA cohort--gene pairs.} The best performance within each comparison setting is shown in bold.}\label{tab:clinical_genes_all}\\
\toprule
Dataset & Cohort & Gene & $n$ & Paladin $r$ & Path2Omics comparison & DeepPT comparison \\
\midrule
\endfirsthead
\multicolumn{7}{c}{\tablename~\thetable\ continued}\\
\toprule
Dataset & Cohort & Gene & $n$ & Paladin $r$ & Path2Omics comparison & DeepPT comparison \\
\midrule
\endhead
\midrule
\multicolumn{7}{r}{Continued on next page}\\
\endfoot
\bottomrule
\endlastfoot
TCGA & ACC & \textit{IGF2} & 15 & 0.206 & \shortstack[l]{$\mathbf{r=0.411}$; $\Delta r=-0.206$\\raw $P=0.279$; BH $q=0.436$} & \shortstack[l]{$r=0.288$; $\Delta r=-0.082$\\raw $P=0.654$; BH $q=0.742$} \\
TCGA & ACC & \textit{NR5A1} & 15 & \textbf{-0.023} & \shortstack[l]{$r=-0.130$; $\Delta r=0.107$\\raw $P=0.474$; BH $q=0.638$} & \shortstack[l]{$r=-0.049$; $\Delta r=0.026$\\raw $P=0.855$; BH $q=0.903$} \\
TCGA & ACC & \textit{MKI67} & 15 & \textbf{0.478} & \shortstack[l]{$r=0.287$; $\Delta r=0.191$\\raw $P=0.18$; BH $q=0.341$} & \shortstack[l]{$r=0.284$; $\Delta r=0.194$\\raw $P=0.208$; BH $q=0.346$} \\
TCGA & BLCA & \textit{GATA3} & 80 & \textbf{0.450} & \shortstack[l]{$r=0.013$; $\Delta r=0.436$\\raw $P=0.001$; BH $q=0.012$} & \shortstack[l]{$r=0.028$; $\Delta r=0.421$\\raw $P=0.002$; BH $q=0.016$} \\
TCGA & BLCA & \textit{KRT5} & 80 & \textbf{0.589} & \shortstack[l]{$r=0.333$; $\Delta r=0.256$\\raw $P=1.10\times10^{-4}$; BH $q=0.003$} & \shortstack[l]{$r=0.353$; $\Delta r=0.236$\\raw $P=3.70\times10^{-4}$; BH $q=0.007$} \\
TCGA & BLCA & \textit{KRT14} & 80 & \textbf{0.498} & \shortstack[l]{$r=0.280$; $\Delta r=0.218$\\raw $P=0.009$; BH $q=0.044$} & \shortstack[l]{$r=0.333$; $\Delta r=0.165$\\raw $P=0.026$; BH $q=0.081$} \\
TCGA & BRCA & \textit{ESR1} & 191 & \textbf{0.774} & \shortstack[l]{$r=0.520$; $\Delta r=0.254$\\raw $P=10.00\times10^{-6}$; BH $q=4.65\times10^{-4}$} & \shortstack[l]{$r=0.583$; $\Delta r=0.191$\\raw $P=10.00\times10^{-6}$; BH $q=4.65\times10^{-4}$} \\
TCGA & BRCA & \textit{PGR} & 191 & \textbf{0.610} & \shortstack[l]{$r=0.464$; $\Delta r=0.146$\\raw $P=3.90\times10^{-4}$; BH $q=0.005$} & \shortstack[l]{$r=0.485$; $\Delta r=0.125$\\raw $P=0.001$; BH $q=0.013$} \\
\end{longtable}
\noindent The patient is the analysis unit, and multiple slides from the same patient were aggregated before correlation. $r$ is the patient-level Pearson correlation. $\Delta r$ is Paladin minus the indicated comparator. Raw $P$ values are two-sided paired permutation tests of the null hypothesis that Paladin and comparator predictions are exchangeable within patient. BH adjustment was applied separately to the 93 TCGA and 27 CPTAC prespecified cohort--gene pairs for each comparator. Exact enumeration was used when $n\leq16$; otherwise, 100,000 Monte Carlo permutations with an add-one correction were used.\par
\renewcommand{\arraystretch}{1}
\normalsize

\clearpage
\begingroup
\scriptsize
\setlength{\tabcolsep}{2pt}
\setlength{\LTpre}{0pt}
\setlength{\LTpost}{4pt}
\begin{longtable}{@{}>{\raggedright\arraybackslash}p{0.18\linewidth}>{\raggedright\arraybackslash}p{0.19\linewidth}>{\raggedright\arraybackslash}p{0.18\linewidth}>{\raggedright\arraybackslash}p{0.09\linewidth}>{\raggedright\arraybackslash}p{0.12\linewidth}>{\raggedright\arraybackslash}p{0.18\linewidth}@{}}
\caption{\textbf{Clinical cohorts and endpoint definitions.} }\label{tab:clinical_cohorts}\\
\toprule
Cohort & Endpoint & Evaluation & Patients & Events/positive & Histology units \\
\midrule
\endfirsthead
\multicolumn{6}{c}{\tablename~\thetable\ continued}\\
\toprule
Cohort & Endpoint & Evaluation & Patients & Events/positive & Histology units \\
\midrule
\endhead
\bottomrule
\endfoot
CPTAC ccRCC & Overall survival & Nested CV, 60/20/20 & 199 & 30 & 199 slides \\
CPTAC HNSCC & Overall survival & Nested CV, 60/20/20 & 106 & 33 & 106 slides \\
CPTAC LSCC & Overall survival & Nested CV, 60/20/20 & 191 & 45 & 191 slides \\
CPTAC LUAD & Overall survival & Nested CV, 60/20/20 & 102 & 22 & 102 slides \\
CPTAC PDAC & Overall survival & Nested CV, 60/20/20 & 162 & 118 & 162 slides \\
CancerScout & Overall survival; postoperative chemotherapy & Nested CV, 60/20/20 & 183 & 90 & 522 slides \\
HANCOCK oropharynx & Overall survival & Nested CV, 64/16/20 & 312 & 80 & 317 slides \\
HANCOCK larynx & Overall survival & Nested CV, 64/16/20 & 180 & 38 & 182 slides \\
HANCOCK oral cavity & Overall survival & Nested CV, 64/16/20 & 129 & 39 & 129 slides \\
HANCOCK hypopharynx & Overall survival & Nested CV, 64/16/20 & 79 & 35 & 80 slides \\
TransNEO anti-HER2 arm & Pathological complete response & Nested CV, 64/16/20 & 81 & 31 & 81 slides \\
IMPRESS HER2+ & Pathological complete response & External; TransNEO models & 62 & 38 & 62 slides \\
MISSONI & Complete/partial response to checkpoint blockade & Nested CV, 64/16/20 & 58 & 32 & 142 images \\
ENABLE CODEX melanoma & Disease control under first-line checkpoint blockade & External; MISSONI models & 32 & 14 & 34 cores \\
\end{longtable}
\noindent{\scriptsize CV denotes nested five-fold cross-validation; proportions denote overall training/validation/test allocation. Survival events are deaths. Binary positives are defined by the endpoint shown. MISSONI spatial-feature analysis retained 119 images after the minimum-patch filter. All slides or cores from one patient remained together.\par}
\endgroup

\clearpage
\begingroup
\scriptsize
\setlength{\tabcolsep}{2pt}
\setlength{\LTpre}{0pt}
\setlength{\LTpost}{4pt}
\begin{longtable}{@{}>{\raggedright\arraybackslash}p{0.14\linewidth}>{\raggedright\arraybackslash}p{0.24\linewidth}>{\raggedright\arraybackslash}p{0.1\linewidth}>{\raggedright\arraybackslash}p{0.24\linewidth}>{\raggedright\arraybackslash}p{0.07\linewidth}>{\raggedright\arraybackslash}p{0.15\linewidth}@{}}
\caption{\textbf{Patient-level survival prediction before and after TCGA pretraining.} The best model and C-index in each cohort are shown in bold.}\label{tab:downstream_survival_comprehensive}\\
\toprule
Cohort & Model & $n$/deaths & C-index (95\% CI) & $\Delta C$ & $P$ versus fine-tuned Paladin-omics \\
\midrule
\endfirsthead
\multicolumn{6}{c}{\tablename~\thetable\ continued}\\
\toprule
Cohort & Model & $n$/deaths & C-index (95\% CI) & $\Delta C$ & $P$ versus fine-tuned Paladin-omics \\
\midrule
\endhead
\bottomrule
\endfoot
ccRCC & H\&E, scratch & 199/30 & 0.561 (0.443--0.673) & 0.158 & 0.003 \\
ccRCC & H\&E, fine-tuned & 199/30 & 0.667 (0.549--0.777) & 0.052 & 0.174 \\
ccRCC & Paladin-omics, scratch & 199/30 & 0.607 (0.478--0.732) & 0.112 & 0.056 \\
ccRCC & \textbf{Paladin-omics, fine-tuned} & 199/30 & \textbf{0.719 (0.628--0.804)} & -- & -- \\
HNSCC & \textbf{H\&E, scratch} & 106/33 & \textbf{0.649 (0.544--0.748)} & -0.017 & 0.698 \\
HNSCC & H\&E, fine-tuned & 106/33 & 0.567 (0.457--0.678) & 0.064 & 0.242 \\
HNSCC & Paladin-omics, scratch & 106/33 & 0.610 (0.507--0.717) & 0.021 & 0.725 \\
HNSCC & Paladin-omics, fine-tuned & 106/33 & 0.632 (0.525--0.733) & -- & -- \\
LSCC & H\&E, scratch & 191/45 & 0.654 (0.557--0.747) & 0.042 & 0.18 \\
LSCC & H\&E, fine-tuned & 191/45 & 0.655 (0.560--0.743) & 0.040 & 0.298 \\
LSCC & Paladin-omics, scratch & 191/45 & 0.686 (0.592--0.777) & 0.010 & 0.677 \\
LSCC & \textbf{Paladin-omics, fine-tuned} & 191/45 & \textbf{0.696 (0.601--0.790)} & -- & -- \\
LUAD & H\&E, scratch & 102/22 & 0.474 (0.325--0.620) & 0.115 & 0.058 \\
LUAD & H\&E, fine-tuned & 102/22 & 0.546 (0.425--0.666) & 0.042 & 0.654 \\
LUAD & Paladin-omics, scratch & 102/22 & 0.430 (0.305--0.564) & 0.158 & 0.069 \\
LUAD & \textbf{Paladin-omics, fine-tuned} & 102/22 & \textbf{0.589 (0.440--0.730)} & -- & -- \\
PDAC & H\&E, scratch & 162/118 & 0.596 (0.533--0.658) & -0.009 & 0.791 \\
PDAC & H\&E, fine-tuned & 162/118 & 0.556 (0.495--0.617) & 0.032 & 0.303 \\
PDAC & \textbf{Paladin-omics, scratch} & 162/118 & \textbf{0.611 (0.551--0.668)} & -0.024 & 0.403 \\
PDAC & Paladin-omics, fine-tuned & 162/118 & 0.587 (0.529--0.647) & -- & -- \\
CancerScout & H\&E, scratch & 183/90 & 0.626 (0.559--0.692) & 0.067 & 0.083 \\
CancerScout & H\&E, fine-tuned & 183/90 & 0.615 (0.555--0.679) & 0.078 & 0.013 \\
CancerScout & Paladin-omics, scratch & 183/90 & 0.597 (0.529--0.664) & 0.096 & 0.01 \\
CancerScout & \textbf{Paladin-omics, fine-tuned} & 183/90 & \textbf{0.693 (0.640--0.747)} & -- & -- \\
HN oroph. & H\&E, scratch & 312/80 & 0.620 (0.550--0.687) & 0.068 & 0.016 \\
HN oroph. & H\&E, fine-tuned & 312/80 & 0.620 (0.553--0.689) & 0.069 & 0.029 \\
HN oroph. & Paladin-omics, scratch & 312/80 & 0.650 (0.579--0.712) & 0.039 & 0.043 \\
HN oroph. & \textbf{Paladin-omics, fine-tuned} & 312/80 & \textbf{0.688 (0.623--0.751)} & -- & -- \\
HN larynx & H\&E, scratch & 180/38 & 0.650 (0.534--0.757) & 0.028 & 0.634 \\
HN larynx & H\&E, fine-tuned & 180/38 & 0.658 (0.549--0.757) & 0.019 & 0.717 \\
HN larynx & \textbf{Paladin-omics, scratch} & 180/38 & \textbf{0.680 (0.573--0.780)} & -0.002 & 0.968 \\
HN larynx & Paladin-omics, fine-tuned & 180/38 & 0.678 (0.563--0.779) & -- & -- \\
HN oral & \textbf{H\&E, scratch} & 129/39 & \textbf{0.653 (0.559--0.748)} & -0.030 & 0.548 \\
HN oral & H\&E, fine-tuned & 129/39 & 0.583 (0.484--0.680) & 0.040 & 0.421 \\
HN oral & Paladin-omics, scratch & 129/39 & 0.634 (0.529--0.737) & -0.011 & 0.859 \\
HN oral & Paladin-omics, fine-tuned & 129/39 & 0.623 (0.528--0.718) & -- & -- \\
HN hypoph. & H\&E, scratch & 79/35 & 0.504 (0.384--0.616) & 0.086 & 0.267 \\
HN hypoph. & \textbf{H\&E, fine-tuned} & 79/35 & \textbf{0.622 (0.513--0.724)} & -0.032 & 0.672 \\
HN hypoph. & Paladin-omics, scratch & 79/35 & 0.595 (0.496--0.692) & -0.005 & 0.921 \\
HN hypoph. & Paladin-omics, fine-tuned & 79/35 & 0.590 (0.477--0.705) & -- & -- \\
Pooled & H\&E, scratch & 1,643/530 & 0.614 (0.584--0.644) & 0.048 & $2.00\times10^{-4}$ \\
Pooled & H\&E, fine-tuned & 1,643/530 & 0.611 (0.581--0.640) & 0.052 & $2.00\times10^{-4}$ \\
Pooled & Paladin-omics, scratch & 1,643/530 & 0.627 (0.597--0.657) & 0.035 & 0.003 \\
Pooled & \textbf{Paladin-omics, fine-tuned} & 1,643/530 & \textbf{0.663 (0.635--0.690)} & 0.000 & -- \\
\end{longtable}
\noindent{\scriptsize Cohort C-index uses concatenated held-out percentile scores. Pooled C-index counts comparable pairs within cohort only. Differences are fine-tuned Paladin-omics minus the named comparator. CIs and two-sided paired patient-bootstrap tests use 2,000 resamples per cohort and 10,000 for pooled results. Scratch models are trained only on the target cohort; fine-tuned models are initialized from TCGA survival pretraining.\par}
\endgroup
\clearpage
\begingroup
\scriptsize
\setlength{\tabcolsep}{2pt}
\setlength{\LTpre}{0pt}
\setlength{\LTpost}{4pt}
\begin{longtable}{@{}>{\raggedright\arraybackslash}p{0.12\linewidth}>{\raggedright\arraybackslash}p{0.18\linewidth}>{\raggedright\arraybackslash}p{0.08\linewidth}>{\raggedright\arraybackslash}p{0.1\linewidth}>{\raggedright\arraybackslash}p{0.1\linewidth}>{\raggedright\arraybackslash}p{0.21\linewidth}>{\raggedright\arraybackslash}p{0.08\linewidth}>{\raggedright\arraybackslash}p{0.07\linewidth}@{}}
\caption{\textbf{Median-split overall-survival risk stratification.} }\label{tab:km_fig4}\\
\toprule
Cohort & Model & $n$/deaths & Low/high $n$ & Low/high deaths & HR (95\% CI) & $P$ log-rank & $q$ \\
\midrule
\endfirsthead
\multicolumn{8}{c}{\tablename~\thetable\ continued}\\
\toprule
Cohort & Model & $n$/deaths & Low/high $n$ & Low/high deaths & HR (95\% CI) & $P$ log-rank & $q$ \\
\midrule
\endhead
\bottomrule
\endfoot
ccRCC & Paladin-omics, fine-tuned & 199/30 & 100/99 & 6/24 & 3.232 (1.578--6.617) & 0.00134 & 0.00334 \\
ccRCC & H\&E, fine-tuned & 199/30 & 100/99 & 10/20 & 2.060 (1.005--4.220) & 0.0483 & 0.0806 \\
HNSCC & Paladin-omics, fine-tuned & 106/33 & 53/53 & 10/23 & 1.658 (0.822--3.348) & 0.158 & 0.176 \\
HNSCC & H\&E, fine-tuned & 106/33 & 55/51 & 11/22 & 1.782 (0.898--3.535) & 0.0982 & 0.123 \\
LSCC & Paladin-omics, fine-tuned & 191/45 & 98/93 & 14/31 & 3.118 (1.714--5.674) & $1.96\times10^{-4}$ & $6.53\times10^{-4}$ \\
LSCC & H\&E, fine-tuned & 191/45 & 96/95 & 17/28 & 2.086 (1.155--3.768) & 0.0148 & 0.0393 \\
LUAD & Paladin-omics, fine-tuned & 102/22 & 51/51 & 9/13 & 1.779 (0.764--4.144) & 0.182 & 0.182 \\
LUAD & H\&E, fine-tuned & 102/22 & 52/50 & 10/12 & 1.812 (0.767--4.281) & 0.176 & 0.195 \\
PDAC & Paladin-omics, fine-tuned & 162/118 & 81/81 & 53/65 & 1.456 (1.012--2.094) & 0.043 & 0.0614 \\
PDAC & H\&E, fine-tuned & 162/118 & 82/80 & 50/68 & 1.700 (1.181--2.447) & 0.00434 & 0.0391 \\
CancerScout & Paladin-omics, fine-tuned & 183/90 & 92/91 & 30/60 & 3.215 (2.095--4.934) & $9.17\times10^{-8}$ & $9.17\times10^{-7}$ \\
CancerScout & H\&E, fine-tuned & 183/90 & 93/90 & 41/49 & 1.443 (0.950--2.193) & 0.0853 & 0.122 \\
HN oroph. & Paladin-omics, fine-tuned & 312/80 & 156/156 & 23/57 & 2.869 (1.846--4.461) & $2.84\times10^{-6}$ & $1.42\times10^{-5}$ \\
HN oroph. & H\&E, fine-tuned & 312/80 & 157/155 & 30/50 & 1.815 (1.170--2.815) & 0.00782 & 0.0391 \\
HN larynx & Paladin-omics, fine-tuned & 180/38 & 92/88 & 11/27 & 2.178 (1.151--4.120) & 0.0167 & 0.0279 \\
HN larynx & H\&E, fine-tuned & 180/38 & 90/90 & 13/25 & 2.198 (1.160--4.164) & 0.0157 & 0.0393 \\
HN oral & Paladin-omics, fine-tuned & 129/39 & 65/64 & 14/25 & 2.273 (1.197--4.314) & 0.0121 & 0.0241 \\
HN oral & H\&E, fine-tuned & 129/39 & 65/64 & 18/21 & 1.231 (0.649--2.336) & 0.524 & 0.524 \\
HN hypoph. & Paladin-omics, fine-tuned & 79/35 & 40/39 & 11/24 & 1.808 (0.922--3.548) & 0.085 & 0.106 \\
HN hypoph. & H\&E, fine-tuned & 79/35 & 40/39 & 13/22 & 2.043 (1.037--4.027) & 0.039 & 0.0781 \\
All & Paladin-omics, fine-tuned & 1643/530 & 828/815 & 181/349 & 2.252 (1.894--2.677) & $3.68\times10^{-20}$ & -- \\
All & H\&E, fine-tuned & 1643/530 & 830/813 & 213/317 & 1.740 (1.465--2.067) & $2.78\times10^{-10}$ & -- \\
\end{longtable}
\noindent{\scriptsize Risk groups use the within-cohort median held-out score. HR is high versus low risk, using the Peto estimate and its 95\% CI. BH correction is applied over the ten cohort log-rank tests separately for each model. Combined results use cohort-stratified log-rank analyses.\par}
\endgroup

\clearpage
\begingroup
\scriptsize
\setlength{\tabcolsep}{2pt}
\setlength{\LTpre}{0pt}
\setlength{\LTpost}{4pt}
\begin{longtable}{@{}>{\raggedright\arraybackslash}p{0.17\linewidth}>{\raggedright\arraybackslash}p{0.08\linewidth}>{\raggedright\arraybackslash}p{0.08\linewidth}>{\raggedright\arraybackslash}p{0.2\linewidth}>{\raggedright\arraybackslash}p{0.07\linewidth}>{\raggedright\arraybackslash}p{0.08\linewidth}>{\raggedright\arraybackslash}p{0.28\linewidth}@{}}
\caption{\textbf{Pretraining effect by input representation and difference from the H\&E pretraining effect.} Cohort-stratified pooled C-index across ten survival cohorts (1,643 patients, 530 deaths).}\label{tab:survival_pretraining_layers}\\
\toprule
Representation & C, scratch & C, fine-tuned & $\Delta C$ (95\% CI) & $P$ & Cohorts improved & Difference from H\&E $\Delta C$ (95\% CI); $P$ \\
\midrule
\endfirsthead
\multicolumn{7}{c}{\tablename~\thetable\ continued}\\
\toprule
Representation & C, scratch & C, fine-tuned & $\Delta C$ (95\% CI) & $P$ & Cohorts improved & Difference from H\&E $\Delta C$ (95\% CI); $P$ \\
\midrule
\endhead
\bottomrule
\endfoot
DNA methylation & 0.583 & 0.615 & +0.032 ($-$0.001 to 0.065) & 0.060 & 7/10 & +0.036 ($-$0.004 to 0.075); 0.074 \\
CNV & 0.590 & 0.605 & +0.015 ($-$0.018 to 0.048) & 0.39 & 8/10 & +0.018 ($-$0.021 to 0.058); 0.36 \\
miRNA & 0.615 & 0.623 & +0.008 ($-$0.022 to 0.038) & 0.61 & 4/10 & +0.012 ($-$0.027 to 0.051); 0.56 \\
mRNA & 0.613 & 0.651 & +0.038 (0.009 to 0.068) & 0.010 & 5/10 & +0.041 (0.005 to 0.080); 0.029 \\
protein (CODEX) & 0.580 & 0.590 & +0.009 ($-$0.022 to 0.040) & 0.57 & 6/10 & +0.013 ($-$0.029 to 0.054); 0.56 \\
Paladin-omics (fused) & 0.627 & 0.663 & +0.035 (0.011 to 0.059) & 0.003 & 6/10 & +0.039 (0.007 to 0.071); 0.017 \\
H\&E & 0.614 & 0.611 & $-$0.004 ($-$0.035 to 0.027) & 0.82 & 5/10 & -- \\
\end{longtable}
\noindent{\scriptsize $\Delta C$ is fine-tuned minus scratch C-index. The difference from H\&E is $\Delta C_{\mathrm{representation}}-\Delta C_{\mathrm{H\&E}}$. CIs and two-sided $P$ values use the same 10,000 within-cohort paired patient-bootstrap resamples as the pooled C-index. Paladin-omics is the unweighted mean of the five single-layer percentile scores. Fine-tuned Paladin-omics exceeded each fine-tuned single layer ($P<0.001$) except mRNA (difference, 0.012; 95\% CI, $-0.009$ to 0.032; $P=0.26$). The Paladin-omics difference from the H\&E pretraining effect was positive in eight of ten cohorts (cohort-level Wilcoxon signed-rank $P=0.16$).}
\endgroup

\clearpage
\begingroup
\scriptsize
\setlength{\tabcolsep}{2pt}
\setlength{\LTpre}{0pt}
\setlength{\LTpost}{4pt}
\begin{longtable}{@{}>{\raggedright\arraybackslash}p{0.25\linewidth}>{\raggedright\arraybackslash}p{0.08\linewidth}>{\raggedright\arraybackslash}p{0.2\linewidth}>{\raggedright\arraybackslash}p{0.07\linewidth}>{\raggedright\arraybackslash}p{0.08\linewidth}>{\raggedright\arraybackslash}p{0.2\linewidth}>{\raggedright\arraybackslash}p{0.07\linewidth}@{}}
\caption{\textbf{Survival associations of predicted and measured RNA programs.} }\label{tab:clinical_rna_programs}\\
\toprule
Cohort/program & Predicted $n$/deaths & Predicted log HR (95\% CI) & $P$ & Measured $n$/deaths & Measured log HR (95\% CI) & $P$ \\
\midrule
\endfirsthead
\multicolumn{7}{c}{\tablename~\thetable\ continued}\\
\toprule
Cohort/program & Predicted $n$/deaths & Predicted log HR (95\% CI) & $P$ & Measured $n$/deaths & Measured log HR (95\% CI) & $P$ \\
\midrule
\endhead
\bottomrule
\endfoot
ccRCC / ADIPOGENESIS & 199/30 & 0.007 (-0.333--0.347) & 0.967 & 105/21 & 0.110 (-0.317--0.538) & 0.613 \\
ccRCC / ALLOGRAFT REJECTION & 199/30 & 0.065 (-0.263--0.393) & 0.697 & 105/21 & 0.072 (-0.318--0.462) & 0.717 \\
ccRCC / ANDROGEN RESPONSE & 199/30 & -0.149 (-0.471--0.173) & 0.364 & 105/21 & 0.295 (-0.129--0.719) & 0.173 \\
ccRCC / ANGIOGENESIS & 199/30 & 0.551 (0.223--0.879) & $9.91\times10^{-4}$ & 105/21 & 0.174 (-0.269--0.617) & 0.441 \\
ccRCC / APICAL JUNCTION & 199/30 & 0.511 (0.106--0.916) & 0.0133 & 105/21 & 0.300 (-0.146--0.745) & 0.188 \\
ccRCC / APICAL SURFACE & 199/30 & -0.048 (-0.393--0.297) & 0.787 & 105/21 & -0.143 (-0.644--0.358) & 0.575 \\
ccRCC / APOPTOSIS & 199/30 & 0.255 (-0.118--0.628) & 0.18 & 105/21 & 0.185 (-0.237--0.607) & 0.39 \\
ccRCC / BILE ACID METABOLISM & 199/30 & -0.078 (-0.415--0.260) & 0.652 & 105/21 & -0.193 (-0.595--0.210) & 0.348 \\
\end{longtable}
\noindent{\scriptsize Univariable Cox estimates are log hazard ratios per standard deviation of program score, with Wald 95\% CIs from the stored standard errors. Predicted and measured RNA use their respective available patient sets. The analysis includes 59 programs in five CPTAC cohorts (295 combinations); Spearman correlation of log HRs is 0.567 ($P=1.57\times10^{-26}$).\par}
\endgroup

\clearpage
\begingroup
\scriptsize
\setlength{\tabcolsep}{2pt}
\setlength{\LTpre}{0pt}
\setlength{\LTpost}{4pt}
\begin{longtable}{@{}>{\raggedright\arraybackslash}p{0.23\linewidth}>{\raggedright\arraybackslash}p{0.1\linewidth}>{\raggedright\arraybackslash}p{0.08\linewidth}>{\raggedright\arraybackslash}p{0.18\linewidth}>{\raggedright\arraybackslash}p{0.18\linewidth}>{\raggedright\arraybackslash}p{0.09\linewidth}>{\raggedright\arraybackslash}p{0.09\linewidth}@{}}
\caption{\textbf{Complete zero-shot risk-associated marker comparisons.} }\label{tab:clinical_risk_markers}\\
\toprule
Layer / marker & Expected high-risk direction & Low/high $n$ & Low median (Q1--Q3) & High median (Q1--Q3) & $P$ & $q$ \\
\midrule
\endfirsthead
\multicolumn{7}{c}{\tablename~\thetable\ continued}\\
\toprule
Layer / marker & Expected high-risk direction & Low/high $n$ & Low median (Q1--Q3) & High median (Q1--Q3) & $P$ & $q$ \\
\midrule
\endhead
\bottomrule
\endfoot
DNA methylation / \textit{TBX21} promoter (Th1) & higher & 253/254 & -0.117 (-0.714--0.507) & 0.046 (-0.460--0.832) & 0.0022 & 0.00463 \\
CNV / Aneuploidy (arm burden) & higher & 255/255 & -0.212 (-0.668--0.222) & -0.062 (-0.620--0.736) & 0.0131 & 0.0196 \\
miRNA / hsa-miR-142-3p & lower & 254/254 & 0.158 (-0.502--0.808) & -0.073 (-0.710--0.417) & $1.56\times10^{-4}$ & $4.37\times10^{-4}$ \\
miRNA / hsa-miR-150-5p & lower & 254/254 & 0.067 (-0.605--0.918) & -0.221 (-0.790--0.423) & $3.31\times10^{-4}$ & $8.69\times10^{-4}$ \\
miRNA / hsa-miR-155-5p & lower & 254/254 & -0.034 (-0.626--0.799) & -0.202 (-0.761--0.414) & 0.0115 & 0.0179 \\
mRNA / CD8 T cells & lower & 254/254 & -0.001 (-0.527--0.712) & -0.168 (-0.765--0.394) & 0.00276 & 0.00552 \\
mRNA / Cytolytic (CYT) & lower & 254/254 & 0.188 (-0.396--0.728) & -0.314 (-0.909--0.358) & $5.97\times10^{-8}$ & $4.18\times10^{-7}$ \\
mRNA / Cytotoxic cells & lower & 254/254 & 0.153 (-0.435--0.748) & -0.289 (-0.837--0.326) & $1.67\times10^{-6}$ & $8.77\times10^{-6}$ \\
\end{longtable}
\noindent{\scriptsize Marker scores are standardized within cohort before pooling five CPTAC cohorts. Risk tertiles come from the zero-shot TCGA model for each marker\textquotesingle s own layer. Parentheses report quartiles, not CIs. Group comparisons use two-sided Mann--Whitney tests; $q$ values are BH-adjusted across all 42 markers. The main figure displays 13 markers selected from this complete panel using the rule in Supplementary Methods.\par}
\endgroup

\clearpage
\begingroup
\scriptsize
\setlength{\tabcolsep}{2pt}
\setlength{\LTpre}{0pt}
\setlength{\LTpost}{4pt}
\begin{longtable}{@{}>{\raggedright\arraybackslash}p{0.2\linewidth}>{\raggedright\arraybackslash}p{0.11\linewidth}>{\raggedright\arraybackslash}p{0.09\linewidth}>{\raggedright\arraybackslash}p{0.1\linewidth}>{\raggedright\arraybackslash}p{0.09\linewidth}>{\raggedright\arraybackslash}p{0.1\linewidth}>{\raggedright\arraybackslash}p{0.11\linewidth}>{\raggedright\arraybackslash}p{0.1\linewidth}@{}}
\caption{\textbf{Cohort-specific marker directionality after scratch training and TCGA pretraining.} }\label{tab:clinical_marker_consistency}\\
\toprule
Layer / marker & Cohort & Scratch low/high $n$ & Scratch $\Delta z$ & Scratch $P$; $q$ & Fine-tuned low/high $n$ & Fine-tuned $\Delta z$ & Fine-tuned $P$; $q$ \\
\midrule
\endfirsthead
\multicolumn{8}{c}{\tablename~\thetable\ continued}\\
\toprule
Layer / marker & Cohort & Scratch low/high $n$ & Scratch $\Delta z$ & Scratch $P$; $q$ & Fine-tuned low/high $n$ & Fine-tuned $\Delta z$ & Fine-tuned $P$; $q$ \\
\midrule
\endhead
\bottomrule
\endfoot
CNV / Aneuploidy (arm burden) & CancerScout & 63/60 & -0.245 & 0.136; \newline 0.168 & 63/60 & -0.011 & 0.806; \newline 0.885 \\
CNV / Aneuploidy (arm burden) & HN hypoph. & 29/25 & -0.430 & 0.103; \newline 0.206 & 29/25 & -0.572 & 0.238; \newline 0.476 \\
CNV / Aneuploidy (arm burden) & HN larynx & 60/60 & 0.645 & 0.00227; \newline 0.00734 & 60/60 & 0.425 & 0.0399; \newline 0.152 \\
CNV / Aneuploidy (arm burden) & HN oral & 44/40 & 0.829 & $4.11\times10^{-4}$; \newline 0.00101 & 44/40 & 0.553 & 0.106; \newline 0.297 \\
CNV / Aneuploidy (arm burden) & HN oroph. & 105/102 & -0.015 & 0.523; \newline 0.535 & 105/102 & -0.220 & 0.328; \newline 0.353 \\
CNV / Aneuploidy (arm burden) & HNSCC & 35/36 & 0.779 & $5.72\times10^{-4}$; \newline 0.0012 & 35/36 & -0.393 & 0.272; \newline 0.301 \\
CNV / Aneuploidy (arm burden) & LSCC & 65/61 & -0.409 & 0.0121; \newline 0.0203 & 65/61 & 0.080 & 0.241; \newline 0.327 \\
CNV / Aneuploidy (arm burden) & LUAD & 35/32 & -0.182 & 0.318; \newline 0.47 & 35/32 & 0.195 & 0.19; \newline 0.362 \\
\end{longtable}
\noindent{\scriptsize Each difference is the median standardized marker value in the highest risk tertile minus that in the lowest. Scratch and fine-tuned models define their own layer-specific risk tertiles. $P$ values are two-sided Mann--Whitney tests; $q$ values are BH-adjusted over all 42 markers separately within each model and cohort. Direction counts are descriptive: predefined directions are used for 32 markers, and the sign of the pooled zero-shot difference is used for the other ten. Full counts are included in the source-data workbook.\par}
\endgroup

\clearpage
\begingroup
\scriptsize
\setlength{\tabcolsep}{2pt}
\setlength{\LTpre}{0pt}
\setlength{\LTpost}{4pt}
\begin{longtable}{@{}>{\raggedright\arraybackslash}p{0.24\linewidth}>{\raggedright\arraybackslash}p{0.2\linewidth}>{\raggedright\arraybackslash}p{0.1\linewidth}>{\raggedright\arraybackslash}p{0.24\linewidth}>{\raggedright\arraybackslash}p{0.08\linewidth}>{\raggedright\arraybackslash}p{0.1\linewidth}@{}}
\caption{\textbf{Treatment-response prediction in internal and external cohorts.} The best model and AUROC within each setting are shown in bold.}\label{tab:downstream_response_comprehensive}\\
\toprule
Cohort / setting & Model & $n$/positive & AUROC (95\% CI) & $\Delta$ AUROC & $P$ versus H\&E \\
\midrule
\endfirsthead
\multicolumn{6}{c}{\tablename~\thetable\ continued}\\
\toprule
Cohort / setting & Model & $n$/positive & AUROC (95\% CI) & $\Delta$ AUROC & $P$ versus H\&E \\
\midrule
\endhead
\bottomrule
\endfoot
TransNEO anti-HER2 arm / 5-fold CV (internal) & H\&E ABMIL & 81/31 & 0.658 (0.531--0.778) & -- & -- \\
TransNEO anti-HER2 arm / 5-fold CV (internal) & Paladin-omics & 81/31 & 0.703 (0.568--0.820) & 0.045 & 0.294 \\
TransNEO anti-HER2 arm / 5-fold CV (internal) & omics ABMIL, mRNA & 81/31 & 0.652 (0.521--0.774) & -0.006 & 0.935 \\
TransNEO anti-HER2 arm / 5-fold CV (internal) & \textbf{omics ABMIL, CNV} & 81/31 & \textbf{0.729 (0.607--0.836)} & 0.071 & 0.235 \\
TransNEO anti-HER2 arm / 5-fold CV (internal) & omics ABMIL, DNA methylation & 81/31 & 0.590 (0.457--0.717) & -0.068 & 0.311 \\
TransNEO anti-HER2 arm / 5-fold CV (internal) & omics ABMIL, miRNA & 81/31 & 0.652 (0.522--0.777) & -0.006 & 0.951 \\
TransNEO anti-HER2 arm / 5-fold CV (internal) & omics ABMIL, Protein & 81/31 & 0.674 (0.552--0.789) & 0.016 & 0.727 \\
IMPRESS HER2+ / external, 5-fold ensemble & H\&E ABMIL & 62/38 & 0.632 (0.483--0.774) & -- & -- \\
IMPRESS HER2+ / external, 5-fold ensemble & Paladin-omics & 62/38 & 0.722 (0.586--0.854) & 0.090 & 0.167 \\
IMPRESS HER2+ / external, 5-fold ensemble & \textbf{omics ABMIL, mRNA} & 62/38 & \textbf{0.734 (0.602--0.862)} & 0.102 & 0.166 \\
IMPRESS HER2+ / external, 5-fold ensemble & omics ABMIL, CNV & 62/38 & 0.655 (0.511--0.790) & 0.024 & 0.767 \\
IMPRESS HER2+ / external, 5-fold ensemble & omics ABMIL, DNA methylation & 62/38 & 0.577 (0.424--0.725) & -0.055 & 0.596 \\
IMPRESS HER2+ / external, 5-fold ensemble & omics ABMIL, miRNA & 62/38 & 0.645 (0.506--0.777) & 0.013 & 0.838 \\
IMPRESS HER2+ / external, 5-fold ensemble & omics ABMIL, Protein & 62/38 & 0.628 (0.473--0.777) & -0.003 & 0.957 \\
MISSONI CRC ICI / 5-fold CV (internal) & H\&E ABMIL & 58/32 & 0.596 (0.443--0.742) & -- & -- \\
MISSONI CRC ICI / 5-fold CV (internal) & Paladin-omics & 58/32 & 0.688 (0.550--0.811) & 0.092 & 0.249 \\
MISSONI CRC ICI / 5-fold CV (internal) & \textbf{omics ABMIL, mRNA} & 58/32 & \textbf{0.710 (0.568--0.834)} & 0.114 & 0.231 \\
MISSONI CRC ICI / 5-fold CV (internal) & omics ABMIL, CNV & 58/32 & 0.614 (0.460--0.772) & 0.018 & 0.772 \\
MISSONI CRC ICI / 5-fold CV (internal) & omics ABMIL, DNA methylation & 58/32 & 0.680 (0.529--0.808) & 0.084 & 0.376 \\
MISSONI CRC ICI / 5-fold CV (internal) & omics ABMIL, miRNA & 58/32 & 0.680 (0.536--0.819) & 0.084 & 0.41 \\
MISSONI CRC ICI / 5-fold CV (internal) & omics ABMIL, Protein & 58/32 & 0.386 (0.238--0.529) & -0.210 & 0.04 \\
ENABLE melanoma ICI / zero-shot from MISSONI models & H\&E ABMIL & 32/14 & 0.563 (0.336--0.777) & -- & -- \\
ENABLE melanoma ICI / zero-shot from MISSONI models & Paladin-omics & 32/14 & 0.692 (0.483--0.881) & 0.129 & 0.353 \\
ENABLE melanoma ICI / zero-shot from MISSONI models & \textbf{omics ABMIL, mRNA} & 32/14 & \textbf{0.750 (0.567--0.914)} & 0.187 & 0.195 \\
ENABLE melanoma ICI / zero-shot from MISSONI models & omics ABMIL, CNV & 32/14 & 0.397 (0.196--0.602) & -0.167 & 0.234 \\
ENABLE melanoma ICI / zero-shot from MISSONI models & omics ABMIL, DNA methylation & 32/14 & 0.675 (0.441--0.880) & 0.111 & 0.537 \\
ENABLE melanoma ICI / zero-shot from MISSONI models & omics ABMIL, miRNA & 32/14 & 0.591 (0.389--0.792) & 0.028 & 0.859 \\
ENABLE melanoma ICI / zero-shot from MISSONI models & omics ABMIL, Protein & 32/14 & 0.433 (0.239--0.634) & -0.131 & 0.279 \\
\end{longtable}
\noindent{\scriptsize TransNEO and IMPRESS predict pathological complete response versus residual disease. MISSONI predicts complete/partial response versus stable/progressive disease; ENABLE predicts disease control versus progression. Internal estimates are held-out predictions from nested five-fold cross-validation. External estimates use source-cohort fold models without adaptation. CIs and two-sided paired bootstrap tests use 2,000 patient resamples.\par}
\endgroup

\clearpage
\begingroup
\scriptsize
\setlength{\tabcolsep}{2pt}
\setlength{\LTpre}{0pt}
\setlength{\LTpost}{4pt}
\begin{longtable}{@{}>{\raggedright\arraybackslash}p{0.25\linewidth}>{\raggedright\arraybackslash}p{0.16\linewidth}>{\raggedright\arraybackslash}p{0.15\linewidth}>{\raggedright\arraybackslash}p{0.24\linewidth}>{\raggedright\arraybackslash}p{0.08\linewidth}>{\raggedright\arraybackslash}p{0.08\linewidth}@{}}
\caption{\textbf{Treatment-associated immune features across four cohorts.} }\label{tab:treatment_immune_features}\\
\toprule
Layer / feature & Cohort & Responders/ nonresponders & AUROC (95\% CI) & $P$ & $q$ \\
\midrule
\endfirsthead
\multicolumn{6}{c}{\tablename~\thetable\ continued}\\
\toprule
Layer / feature & Cohort & Responders/ nonresponders & AUROC (95\% CI) & $P$ & $q$ \\
\midrule
\endhead
\bottomrule
\endfoot
miRNA / miR-142 & TransNEO anti-HER2 & 31/50 & 0.737 (0.621--0.853) & $3.69\times10^{-4}$ & 0.00171 \\
miRNA / miR-142 & IMPRESS HER2+ & 38/24 & 0.650 (0.513--0.787) & 0.0485 & 0.0863 \\
miRNA / miR-142 & MISSONI CRC ICI & 32/26 & 0.518 (0.368--0.668) & 0.821 & 0.821 \\
miRNA / miR-142 & ENABLE melanoma ICI & 14/18 & 0.730 (0.549--0.911) & 0.0289 & 0.15 \\
miRNA / miR-150 & TransNEO anti-HER2 & 31/50 & 0.714 (0.595--0.833) & 0.00128 & 0.00341 \\
miRNA / miR-150 & IMPRESS HER2+ & 38/24 & 0.701 (0.571--0.830) & 0.00835 & 0.0167 \\
miRNA / miR-150 & MISSONI CRC ICI & 32/26 & 0.618 (0.473--0.762) & 0.127 & 0.34 \\
miRNA / miR-150 & ENABLE melanoma ICI & 14/18 & 0.738 (0.559--0.917) & 0.0238 & 0.15 \\
miRNA / miR-155 & TransNEO anti-HER2 & 31/50 & 0.689 (0.567--0.811) & 0.00448 & 0.00717 \\
miRNA / miR-155 & IMPRESS HER2+ & 38/24 & 0.701 (0.571--0.830) & 0.00835 & 0.0167 \\
miRNA / miR-155 & MISSONI CRC ICI & 32/26 & 0.575 (0.427--0.722) & 0.336 & 0.489 \\
miRNA / miR-155 & ENABLE melanoma ICI & 14/18 & 0.706 (0.520--0.893) & 0.0504 & 0.15 \\
mRNA programs / IFN-$\gamma$ & TransNEO anti-HER2 & 31/50 & 0.620 (0.492--0.748) & 0.0715 & 0.0953 \\
mRNA programs / IFN-$\gamma$ & IMPRESS HER2+ & 38/24 & 0.753 (0.634--0.873) & $8.65\times10^{-4}$ & 0.00323 \\
mRNA programs / IFN-$\gamma$ & MISSONI CRC ICI & 32/26 & 0.630 (0.487--0.773) & 0.0928 & 0.327 \\
mRNA programs / IFN-$\gamma$ & ENABLE melanoma ICI & 14/18 & 0.667 (0.473--0.860) & 0.115 & 0.184 \\
mRNA programs / cytotoxic & TransNEO anti-HER2 & 31/50 & 0.637 (0.510--0.764) & 0.0399 & 0.058 \\
mRNA programs / cytotoxic & IMPRESS HER2+ & 38/24 & 0.750 (0.630--0.870) & 0.00101 & 0.00323 \\
mRNA programs / cytotoxic & MISSONI CRC ICI & 32/26 & 0.626 (0.483--0.770) & 0.102 & 0.327 \\
mRNA programs / cytotoxic & ENABLE melanoma ICI & 14/18 & 0.742 (0.564--0.920) & 0.0215 & 0.15 \\
mRNA programs / B cell & TransNEO anti-HER2 & 31/50 & 0.734 (0.618--0.851) & $4.28\times10^{-4}$ & 0.00171 \\
mRNA programs / B cell & IMPRESS HER2+ & 38/24 & 0.720 (0.594--0.846) & 0.00376 & 0.01 \\
mRNA programs / B cell & MISSONI CRC ICI & 32/26 & 0.582 (0.434--0.729) & 0.291 & 0.466 \\
mRNA programs / B cell & ENABLE melanoma ICI & 14/18 & 0.694 (0.506--0.883) & 0.0654 & 0.15 \\
mRNA programs / T-cell inflamed & TransNEO anti-HER2 & 31/50 & 0.581 (0.451--0.710) & 0.226 & 0.259 \\
mRNA programs / T-cell inflamed & IMPRESS HER2+ & 38/24 & 0.760 (0.642--0.878) & $6.31\times10^{-4}$ & 0.00323 \\
mRNA programs / T-cell inflamed & MISSONI CRC ICI & 32/26 & 0.593 (0.446--0.739) & 0.232 & 0.445 \\
mRNA programs / T-cell inflamed & ENABLE melanoma ICI & 14/18 & 0.682 (0.492--0.873) & 0.0839 & 0.168 \\
Spatial / chemokine / CD8 in epithelium & TransNEO anti-HER2 & 31/50 & 0.727 (0.616--0.838) & $6.37\times10^{-4}$ & 0.00204 \\
Spatial / chemokine / CD8 in epithelium & IMPRESS HER2+ & 38/24 & 0.636 (0.488--0.784) & 0.0743 & 0.119 \\
Spatial / chemokine / CD8 in epithelium & MISSONI CRC ICI & 32/26 & 0.609 (0.454--0.764) & 0.157 & 0.359 \\
Spatial / chemokine / CD8 in epithelium & ENABLE melanoma ICI & 14/18 & 0.595 (0.381--0.809) & 0.372 & 0.425 \\
Spatial / chemokine / CD8/FoxP3 in epithelium & TransNEO anti-HER2 & 31/50 & 0.742 (0.629--0.855) & $2.74\times10^{-4}$ & 0.00171 \\
Spatial / chemokine / CD8/FoxP3 in epithelium & IMPRESS HER2+ & 38/24 & 0.757 (0.631--0.882) & $7.39\times10^{-4}$ & 0.00323 \\
Spatial / chemokine / CD8/FoxP3 in epithelium & MISSONI CRC ICI & 32/26 & 0.555 (0.403--0.707) & 0.477 & 0.567 \\
Spatial / chemokine / CD8/FoxP3 in epithelium & ENABLE melanoma ICI & 14/18 & 0.694 (0.499--0.890) & 0.0654 & 0.15 \\
Spatial / chemokine / CXCL9 (RNA) & TransNEO anti-HER2 & 31/50 & 0.692 (0.569--0.815) & 0.00384 & 0.00683 \\
Spatial / chemokine / CXCL9 (RNA) & IMPRESS HER2+ & 38/24 & 0.753 (0.616--0.890) & $8.65\times10^{-4}$ & 0.00323 \\
Spatial / chemokine / CXCL9 (RNA) & MISSONI CRC ICI & 32/26 & 0.666 (0.523--0.809) & 0.0316 & 0.168 \\
Spatial / chemokine / CXCL9 (RNA) & ENABLE melanoma ICI & 14/18 & 0.702 (0.506--0.899) & 0.0551 & 0.15 \\
miRNA / miR-142 & Pooled & 115/118 & 0.665 (0.595--0.735) & $4.23\times10^{-6}$ & $8.46\times10^{-6}$ \\
miRNA / miR-150 & Pooled & 115/118 & 0.692 (0.623--0.761) & $5.50\times10^{-8}$ & $2.20\times10^{-7}$ \\
miRNA / miR-155 & Pooled & 115/118 & 0.669 (0.598--0.739) & $2.67\times10^{-6}$ & $6.11\times10^{-6}$ \\
mRNA programs / IFN-$\gamma$ & Pooled & 115/118 & 0.674 (0.604--0.743) & $9.95\times10^{-7}$ & $2.65\times10^{-6}$ \\
mRNA programs / cytotoxic & Pooled & 115/118 & 0.687 (0.618--0.756) & $9.61\times10^{-8}$ & $3.07\times10^{-7}$ \\
mRNA programs / B cell & Pooled & 115/118 & 0.691 (0.623--0.760) & $5.07\times10^{-8}$ & $2.20\times10^{-7}$ \\
mRNA programs / T-cell inflamed & Pooled & 115/118 & 0.660 (0.590--0.729) & $7.27\times10^{-6}$ & $1.29\times10^{-5}$ \\
Spatial / chemokine / CD8 in epithelium & Pooled & 115/118 & 0.664 (0.592--0.737) & $9.33\times10^{-6}$ & $1.49\times10^{-5}$ \\
Spatial / chemokine / CD8/FoxP3 in epithelium & Pooled & 115/118 & 0.702 (0.633--0.771) & $8.82\times10^{-9}$ & $1.41\times10^{-7}$ \\
Spatial / chemokine / CXCL9 (RNA) & Pooled & 115/118 & 0.704 (0.632--0.776) & $2.69\times10^{-8}$ & $2.15\times10^{-7}$ \\
CNV 9p24.1 / CD274 & TransNEO anti-HER2 & 31/50 & 0.560 (0.430--0.690) & 0.369 & 0.393 \\
CNV 9p24.1 / CD274 & IMPRESS HER2+ & 38/24 & 0.496 (0.347--0.644) & 0.96 & 0.96 \\
CNV 9p24.1 / CD274 & MISSONI CRC ICI & 32/26 & 0.315 (0.175--0.455) & 0.0164 & 0.168 \\
CNV 9p24.1 / CD274 & ENABLE melanoma ICI & 14/18 & 0.575 (0.372--0.779) & 0.482 & 0.514 \\
CNV 9p24.1 / JAK2 & TransNEO anti-HER2 & 31/50 & 0.551 (0.421--0.681) & 0.446 & 0.446 \\
CNV 9p24.1 / JAK2 & IMPRESS HER2+ & 38/24 & 0.517 (0.369--0.666) & 0.823 & 0.878 \\
CNV 9p24.1 / JAK2 & MISSONI CRC ICI & 32/26 & 0.332 (0.190--0.474) & 0.0292 & 0.168 \\
CNV 9p24.1 / JAK2 & ENABLE melanoma ICI & 14/18 & 0.667 (0.473--0.860) & 0.115 & 0.184 \\
Protein (CODEX), slide mean / CD8 & TransNEO anti-HER2 & 31/50 & 0.752 (0.638--0.865) & $1.54\times10^{-4}$ & 0.00171 \\
Protein (CODEX), slide mean / CD8 & IMPRESS HER2+ & 38/24 & 0.602 (0.459--0.745) & 0.181 & 0.264 \\
Protein (CODEX), slide mean / CD8 & MISSONI CRC ICI & 32/26 & 0.553 (0.404--0.702) & 0.496 & 0.567 \\
Protein (CODEX), slide mean / CD8 & ENABLE melanoma ICI & 14/18 & 0.647 (0.450--0.843) & 0.166 & 0.241 \\
Protein (CODEX), slide mean / GZMB & TransNEO anti-HER2 & 31/50 & 0.694 (0.572--0.815) & 0.00361 & 0.00683 \\
Protein (CODEX), slide mean / GZMB & IMPRESS HER2+ & 38/24 & 0.570 (0.425--0.716) & 0.359 & 0.478 \\
Protein (CODEX), slide mean / GZMB & MISSONI CRC ICI & 32/26 & 0.589 (0.442--0.736) & 0.251 & 0.445 \\
Protein (CODEX), slide mean / GZMB & ENABLE melanoma ICI & 14/18 & 0.393 (0.196--0.590) & 0.314 & 0.387 \\
Protein (CODEX), slide mean / PD-1 & TransNEO anti-HER2 & 31/50 & 0.611 (0.483--0.739) & 0.0956 & 0.118 \\
Protein (CODEX), slide mean / PD-1 & IMPRESS HER2+ & 38/24 & 0.566 (0.420--0.711) & 0.39 & 0.48 \\
Protein (CODEX), slide mean / PD-1 & MISSONI CRC ICI & 32/26 & 0.452 (0.302--0.602) & 0.537 & 0.573 \\
Protein (CODEX), slide mean / PD-1 & ENABLE melanoma ICI & 14/18 & 0.377 (0.182--0.572) & 0.247 & 0.329 \\
Protein (CODEX), slide mean / PD-L1 & TransNEO anti-HER2 & 31/50 & 0.698 (0.577--0.819) & 0.0029 & 0.00663 \\
Protein (CODEX), slide mean / PD-L1 & IMPRESS HER2+ & 38/24 & 0.558 (0.412--0.704) & 0.448 & 0.512 \\
Protein (CODEX), slide mean / PD-L1 & MISSONI CRC ICI & 32/26 & 0.553 (0.404--0.702) & 0.496 & 0.567 \\
Protein (CODEX), slide mean / PD-L1 & ENABLE melanoma ICI & 14/18 & 0.512 (0.307--0.717) & 0.924 & 0.924 \\
CNV 9p24.1 / CD274 & Pooled & 115/118 & 0.476 (0.401--0.551) & 0.528 & 0.563 \\
CNV 9p24.1 / JAK2 & Pooled & 115/118 & 0.499 (0.425--0.574) & 0.986 & 0.986 \\
Protein (CODEX), slide mean / CD8 & Pooled & 115/118 & 0.655 (0.584--0.726) & $1.93\times10^{-5}$ & $2.80\times10^{-5}$ \\
Protein (CODEX), slide mean / GZMB & Pooled & 115/118 & 0.595 (0.522--0.668) & 0.0109 & 0.0134 \\
Protein (CODEX), slide mean / PD-1 & Pooled & 115/118 & 0.525 (0.450--0.600) & 0.511 & 0.563 \\
Protein (CODEX), slide mean / PD-L1 & Pooled & 115/118 & 0.603 (0.529--0.677) & 0.00634 & 0.00845 \\
\end{longtable}
\noindent{\scriptsize AUROC measures responder-high feature values, not a trained multifeature classifier. Cohort-specific response definitions follow Supplementary Methods. Individual-cohort $P$ values use two-sided Mann--Whitney tests. Pooled estimates use inverse-variance fixed effects, normal 95\% CIs and a two-sided normal test against AUROC 0.5. BH adjustment covers all 16 candidate features separately within each cohort and in the pooled analysis. Hanley--McNeil standard errors and 1,000-resample spatial-feature bootstrap intervals follow the procedures in Methods.\par}
\endgroup

\clearpage
\begingroup
\scriptsize
\setlength{\tabcolsep}{2pt}
\setlength{\LTpre}{0pt}
\setlength{\LTpost}{4pt}
\begin{longtable}{@{}>{\raggedright\arraybackslash}p{0.22\linewidth}>{\raggedright\arraybackslash}p{0.22\linewidth}>{\raggedright\arraybackslash}p{0.14\linewidth}>{\raggedright\arraybackslash}p{0.27\linewidth}>{\raggedright\arraybackslash}p{0.11\linewidth}@{}}
\caption{\textbf{CPTAC molecular-state classification.} The best model and AUROC within each task are shown in bold.}\label{tab:downstream_binary_comprehensive}\\
\toprule
Cohort / label & Model & $n$/positive & AUROC (95\% CI) & $P$ versus H\&E \\
\midrule
\endfirsthead
\multicolumn{5}{c}{\tablename~\thetable\ continued}\\
\toprule
Cohort / label & Model & $n$/positive & AUROC (95\% CI) & $P$ versus H\&E \\
\midrule
\endhead
\bottomrule
\endfoot
BRCA / HER2 & H\&E ABMIL & 94/13 & 0.780 (0.624--0.908) & -- \\
BRCA / HER2 & \textbf{Paladin-omics} & 94/13 & \textbf{0.868 (0.767--0.948)} & 0.0454 \\
BRCA / \textit{TP53} & H\&E ABMIL & 119/54 & 0.782 (0.697--0.862) & -- \\
BRCA / \textit{TP53} & \textbf{Paladin-omics} & 119/54 & \textbf{0.870 (0.800--0.932)} & $2.00\times10^{-4}$ \\
LUAD / \textit{EGFR} & H\&E ABMIL & 108/41 & 0.754 (0.653--0.845) & -- \\
LUAD / \textit{EGFR} & \textbf{Paladin-omics} & 108/41 & \textbf{0.765 (0.672--0.849)} & 0.725 \\
LUAD / \textit{TP53} & H\&E ABMIL & 108/67 & 0.754 (0.655--0.843) & -- \\
LUAD / \textit{TP53} & \textbf{Paladin-omics} & 108/67 & \textbf{0.812 (0.724--0.887)} & 0.122 \\
LUAD / TMB-high & H\&E ABMIL & 108/29 & 0.797 (0.703--0.881) & -- \\
LUAD / TMB-high & \textbf{Paladin-omics} & 108/29 & \textbf{0.801 (0.706--0.885)} & 0.896 \\
COAD / MSI-H & H\&E ABMIL & 106/24 & 0.870 (0.775--0.948) & -- \\
COAD / MSI-H & \textbf{Paladin-omics} & 106/24 & \textbf{0.970 (0.938--0.992)} & 0.0056 \\
COAD / TMB-high & H\&E ABMIL & 96/23 & 0.802 (0.677--0.910) & -- \\
COAD / TMB-high & \textbf{Paladin-omics} & 96/23 & \textbf{0.972 (0.939--0.994)} & $<10^{-4}$ \\
UCEC / MSI-H & H\&E ABMIL & 95/25 & 0.657 (0.523--0.784) & -- \\
UCEC / MSI-H & \textbf{Paladin-omics} & 95/25 & \textbf{0.731 (0.607--0.843)} & 0.251 \\
UCEC / TMB-high & H\&E ABMIL & 95/29 & 0.591 (0.454--0.724) & -- \\
UCEC / TMB-high & \textbf{Paladin-omics} & 95/29 & \textbf{0.688 (0.559--0.804)} & 0.177 \\
UCEC / \textit{CTNNB1} & H\&E ABMIL & 95/24 & 0.600 (0.455--0.739) & -- \\
UCEC / \textit{CTNNB1} & \textbf{Paladin-omics} & 95/24 & \textbf{0.688 (0.557--0.811)} & 0.122 \\
10 tasks / pooled & H\&E ABMIL & 1024/329 & 0.744 (0.708--0.777) & -- \\
10 tasks / pooled & \textbf{Paladin-omics} & 1024/329 & \textbf{0.817 (0.787--0.844)} & $<10^{-4}$ \\
\end{longtable}
\noindent{\scriptsize All models are trained from scratch and evaluated by nested five-fold cross-validation. The pooled AUROC combines positive--negative pairs formed within the same task; $n=1,024$ denotes patient--task records rather than unique patients. CIs and two-sided paired bootstrap comparisons use 10,000 patient resamples. Zero empirical values are shown as $P<10^{-4}$.\par}
\endgroup

\clearpage
\scriptsize
\setlength{\tabcolsep}{4pt}
\begin{longtable}{@{}p{0.15\linewidth}p{0.15\linewidth}p{0.40\linewidth}p{0.20\linewidth}@{}}
\caption{\textbf{Protein-to-RNA mappings used for the RNA-direct baseline in DBiT+.} Mappings were restricted to directly encoding genes, clone-supported targets or clone-supported composite targets.}\label{tab:dbit_mapping}\\
\toprule
Protein marker & Antibody clone & RNA gene(s) & Handling \\
\midrule
\endfirsthead
\multicolumn{4}{c}{\tablename~\thetable\ continued}\\
\toprule
Protein marker & Antibody clone & RNA gene(s) & Handling \\
\midrule
\endhead
\midrule
\multicolumn{4}{r}{Continued on next page}\\
\endfoot
\bottomrule
\endlastfoot
CD3e & EP449E & \textit{CD3E} & Direct target \\
CD20 & L26 & \textit{MS4A1} & Direct target \\
CD4 & EPR6855 & \textit{CD4} & Direct target \\
CD8 & C8/144B & \textit{CD8A} & Direct target; \textit{CD8B} excluded \\
CD68 & KP1 & \textit{CD68} & Mapped; transcript absent in DBiT+ ST \\
CD163 & EPR19518 & \textit{CD163} & Direct target \\
CD11c & 118/A5 & \textit{ITGAX} & Direct target \\
CD14 & EPR3653 & \textit{CD14} & Direct target \\
CD21 & EP3093 & \textit{CR2} & Direct target \\
Ki67 & B56 & \textit{MKI67} & Direct target \\
PD1 & D4W2J & \textit{PDCD1} & Direct target \\
PDL1 & 73-10 & \textit{CD274} & Direct target \\
FoxP3 & 236A/E7 & \textit{FOXP3} & Direct target \\
CD45 & D9M8I & \textit{PTPRC} & Direct target \\
CD45RO & UCHL1 & -- & Excluded; gene-level \textit{PTPRC} does not resolve the isoform \\
EpCAM & D9S3P & \textit{EPCAM} & Direct target \\
CD31 & EP3095 & \textit{PECAM1} & Direct target \\
PanCK & AE-1/AE-3 & \textit{KRT1}, \textit{KRT2}, \textit{KRT3}, \textit{KRT4}, \textit{KRT5}, \textit{KRT6A}, \textit{KRT6B}, \textit{KRT6C}, \textit{KRT7}, \textit{KRT8}, \textit{KRT10}, \textit{KRT13}, \textit{KRT14}, \textit{KRT15}, \textit{KRT16}, \textit{KRT19} & Composite target; \textit{KRT18} excluded \\
CD107a & H4A3 & \textit{LAMP1} & Direct target \\
GranzymeB & D6E9W & \textit{GZMB} & Direct target \\
IDO1 & V1NC3IDO & \textit{IDO1} & Direct target \\
IFNg & EPR21704 & \textit{IFNG} & Direct target \\
aSMA & 1A4 & \textit{ACTA2} & Direct target \\
CollagenIV & EPR20966 & \textit{COL4A1} & Direct target; \textit{COL4A2} excluded \\
CD141 & E7Y9P & \textit{THBD} & Direct target \\
MPO & E1E7I & \textit{MPO} & Direct target \\
Podoplanin & NC-08 & \textit{PDPN} & Direct target \\
HLA-DR & EPR3692 & \textit{HLA-DRA} & Direct target; \textit{HLA-DRB1} excluded \\
Vimentin & 091D3 & \textit{VIM} & Direct target \\
LAG3 & EPR20261 & \textit{LAG3} & Direct target \\
CD44 & 156-3C11 & \textit{CD44} & Direct target \\
DAPI & -- & -- & Excluded; DNA stain rather than gene-encoded protein \\
ICOS & D1K2T & \textit{ICOS} & Direct target \\
\end{longtable}
\noindent{\scriptsize Thirty of the 33 measured protein markers yielded a valid RNA-direct prediction. The complete evidence audit and assay provenance are described in Supplementary Methods.\par}
\normalsize
\clearpage

\clearpage
\scriptsize
\setlength{\tabcolsep}{5pt}
\begin{longtable}{@{}lrrr@{}}
\caption{\textbf{Marker-level protein prediction in the DBiT+ lymph-node specimen.} The best performance within each comparison setting is shown in bold.}
\label{tab:dbit_marker_pcc}\\
\toprule
Marker & RNA-direct & Paladin & Paladin--RNA injection \\
\midrule
\endfirsthead
\multicolumn{4}{c}{\tablename~\thetable\ continued}\\
\toprule
Marker & RNA-direct & Paladin & Paladin--RNA injection \\
\midrule
\endhead
\midrule
\multicolumn{4}{r}{Continued on next page}\\
\endfoot
\bottomrule
\endlastfoot
CD3e & 0.099 & \textbf{0.577} & 0.560 \\
CD4 & 0.134 & \textbf{0.611} & 0.559 \\
CD8 & 0.098 & 0.546 & \textbf{0.551} \\
CD44 & 0.090 & 0.454 & \textbf{0.505} \\
CD45 & 0.231 & 0.347 & \textbf{0.494} \\
aSMA & 0.234 & 0.443 & \textbf{0.476} \\
CD141 & 0.011 & 0.395 & \textbf{0.443} \\
CD31 & 0.162 & 0.394 & \textbf{0.431} \\
Vimentin & -0.068 & 0.002 & \textbf{0.410} \\
CD11c & 0.060 & 0.327 & \textbf{0.375} \\
EpCAM & 0.030 & 0.181 & \textbf{0.349} \\
CD107a & -0.011 & \textbf{0.421} & 0.347 \\
Ki67 & 0.160 & 0.299 & \textbf{0.338} \\
FoxP3 & -0.025 & \textbf{0.362} & 0.335 \\
CollagenIV & 0.083 & 0.010 & \textbf{0.328} \\
CD14 & -0.037 & 0.162 & \textbf{0.327} \\
IFNg & -0.031 & 0.264 & \textbf{0.317} \\
CD20 & \textbf{0.602} & 0.280 & 0.267 \\
CD163 & 0.174 & 0.241 & \textbf{0.249} \\
IDO1 & 0.091 & 0.190 & \textbf{0.245} \\
MPO & -0.064 & 0.072 & \textbf{0.244} \\
HLA-DR & 0.276 & \textbf{0.317} & 0.240 \\
CD21 & \textbf{0.454} & 0.249 & 0.239 \\
ICOS & 0.212 & \textbf{0.259} & 0.229 \\
LAG3 & 0.063 & 0.177 & \textbf{0.219} \\
PDL1 & \textbf{0.250} & 0.099 & 0.156 \\
PD1 & 0.051 & 0.120 & \textbf{0.125} \\
GranzymeB & -0.023 & 0.094 & \textbf{0.116} \\
Podoplanin & \textbf{-0.023} & -0.022 & -0.032 \\
PanCK & \textbf{0.002} & -0.017 & -0.065 \\
\midrule
Mean & 0.110 & 0.262 & \textbf{0.313} \\
\end{longtable}
\noindent{\scriptsize Values are marker-wise Pearson correlations across 2,145 aligned spots.\par}
\normalsize
\clearpage

\begin{table}[p]
\centering
\caption{\textbf{CNV-burden decile definition per cancer type.} Per-patient burden $B_i$ is the mean absolute TCGA GISTIC gene-level CNV log-ratio over the $4{,}033$ CNV panel genes. Within each cohort, patients with at least ten tumor patches and gene-level CNV records were split into ten equal-frequency deciles of $B_i$ (\texttt{pandas.qcut}), with the empirical 10th--90th percentiles as cut points. Intervals are right-closed, $(\text{lower},\text{upper}]$, and B0 also includes the minimum. $n$, patients per decile; Median, median $B_i$ within the decile (plotted in Extended Data Figure~\ref{fig:ext7}c).}
\label{tab:cnv_deciles}
\scriptsize\setlength{\tabcolsep}{3pt}
\resizebox{\textwidth}{!}{%
\begin{tabular}{@{}lrccrccrccrcc@{}}
\toprule
 & \multicolumn{3}{c}{BRCA ($n=918$)} & \multicolumn{3}{c}{COAD ($n=353$)} & \multicolumn{3}{c}{ESCA ($n=153$)} & \multicolumn{3}{c}{PRAD ($n=386$)} \\
\cmidrule(lr){2-4}\cmidrule(lr){5-7}\cmidrule(lr){8-10}\cmidrule(lr){11-13}
Decile & $n$ & $B_i$ interval & Median & $n$ & $B_i$ interval & Median & $n$ & $B_i$ interval & Median & $n$ & $B_i$ interval & Median \\
\midrule
B0 & 92 & $[0.004,\,0.228]$ & 0.113 & 36 & $[0.007,\,0.051]$ & 0.017 & 16 & $[0.006,\,0.416]$ & 0.271 & 39 & $[0.004,\,0.020]$ & 0.010 \\
B1 & 92 & $(0.228,\,0.372]$ & 0.313 & 35 & $(0.051,\,0.211]$ & 0.127 & 15 & $(0.416,\,0.530]$ & 0.462 & 39 & $(0.020,\,0.036]$ & 0.030 \\
B2 & 92 & $(0.372,\,0.490]$ & 0.436 & 35 & $(0.211,\,0.357]$ & 0.288 & 15 & $(0.530,\,0.645]$ & 0.591 & 38 & $(0.036,\,0.061]$ & 0.048 \\
B3 & 91 & $(0.490,\,0.611]$ & 0.554 & 35 & $(0.357,\,0.507]$ & 0.437 & 15 & $(0.645,\,0.746]$ & 0.710 & 39 & $(0.061,\,0.082]$ & 0.073 \\
B4 & 92 & $(0.611,\,0.724]$ & 0.680 & 36 & $(0.507,\,0.611]$ & 0.566 & 16 & $(0.746,\,0.790]$ & 0.766 & 38 & $(0.082,\,0.125]$ & 0.104 \\
B5 & 92 & $(0.724,\,0.850]$ & 0.795 & 35 & $(0.611,\,0.719]$ & 0.690 & 15 & $(0.790,\,0.873]$ & 0.816 & 39 & $(0.125,\,0.182]$ & 0.154 \\
B6 & 91 & $(0.850,\,0.998]$ & 0.916 & 35 & $(0.719,\,0.802]$ & 0.762 & 15 & $(0.873,\,0.955]$ & 0.907 & 38 & $(0.182,\,0.250]$ & 0.201 \\
B7 & 92 & $(0.998,\,1.133]$ & 1.061 & 35 & $(0.802,\,0.915]$ & 0.867 & 15 & $(0.955,\,1.081]$ & 1.023 & 39 & $(0.250,\,0.348]$ & 0.303 \\
B8 & 92 & $(1.133,\,1.364]$ & 1.234 & 35 & $(0.915,\,1.067]$ & 0.992 & 15 & $(1.081,\,1.231]$ & 1.162 & 38 & $(0.348,\,0.499]$ & 0.413 \\
B9 & 92 & $(1.364,\,2.906]$ & 1.535 & 36 & $(1.067,\,1.629]$ & 1.208 & 16 & $(1.231,\,1.555]$ & 1.394 & 39 & $(0.499,\,1.567]$ & 0.688 \\
\bottomrule
\end{tabular}}
\end{table}
\clearpage

\end{document}